\documentclass[11pt]{article}
\usepackage{etoolbox}
\usepackage{placeins}
\usepackage[numbers,square,sort&compress]{natbib}
\usepackage{jheppub}
\IfFileExists{christmasmarks.sty}{\usepackage{christmasmarks}}{%
\newcommand{\TreeMark}{\dagger}\newcommand{\SnowMark}{\star}}

\usepackage{amsmath,amssymb,mathtools}
\usepackage{xcolor}
\usepackage{tikz}
\usetikzlibrary{arrows.meta,decorations.markings,fadings}
\tikzfading[name=dsSoft,
  inner color=transparent!0,
  outer color=transparent!100]
\usepackage[T1]{fontenc}
\usepackage{lmodern}
\usepackage{enumitem}
\usepackage{microtype}
\usepackage{bbm}
\usepackage{mathrsfs}
\usepackage{braket}

\usepackage[normalem]{ulem}

\hypersetup{
  colorlinks=true,
  linkcolor=blue,
  citecolor=blue,
  urlcolor=blue
}

\makeatletter
\let\SYKcontents\tableofcontents
\renewcommand{\tableofcontents}{%
  \begingroup
  \normalsize
  \setlength{\parskip}{3pt plus 1pt minus 1pt}%
  \let\SYKsubentry\l@subsection
  \renewcommand*{\l@subsection}{\nobreak\SYKsubentry}%
  \SYKcontents
  \endgroup
}
\makeatother
\renewcommand{\afterTocRuleSpace}{\clearpage}

\newcommand{\Id}{\mathbf{1}}
\newcommand{\STAB}{\operatorname{STAB}}
\newcommand{\Cliff}{\operatorname{Cliff}}
\newcommand{\Tr}{\operatorname{Tr}}

\renewcommand{\afterProceedingsSpace}{\vskip 8pt}
\renewcommand{\afterTitleSpace}{\vskip 12pt}
\renewcommand{\afterRuleSpace}{\vskip 12pt}
\renewcommand{\afterEmailSpace}{\par\vskip 10pt}

\makeatletter

\patchcmd{\maketitle}
  {.9\textwidth}
  {.98\textwidth}
  {}
  {\PackageWarning{syk}{Email width patch failed}}

\renewcommand{\@email}[1]{%
  \href{mailto:#1}{{%
    \fontfamily{lmvtt}%
    \fontsize{12pt}{14pt}\selectfont #1}}%
}

\makeatother

\makeatletter
\providecommand{\preprint}[1]{}
\renewcommand{\preprint}[1]{%
  \gdef\@fpheader{\hfill\upshape\shortstack[r]{#1}}%
}
\makeatother

\preprint{OU-HET-1343\\RIKEN-iTHEMS-Report-26}

\title{\Huge\texorpdfstring{%
  \usefont{T1}{Cinzel-LF}{b}{n}%
  {\usefont{T1}{CinzelDecorative-LF}{b}{n}Magic}
  Gives SYK Its Spacetime%
}{Magic Gives SYK Its Spacetime}}

\author[\TreeMark\SnowMark]{Kanato Goto}
\author[\TreeMark]{Harunobu Fujimura}

\affiliation[\TreeMark]{%
Department of Physics, The University of Osaka,
Toyonaka, Osaka 560-0043, Japan}

\affiliation[\SnowMark]{%
RIKEN Center for Interdisciplinary Theoretical and
Mathematical Sciences (iTHEMS), RIKEN,
2-1 Hirosawa, Wako, Saitama 351-0198, Japan}

\emailAdd{goto@het.phys.sci.osaka-u.ac.jp}
\emailAdd{fujimura@het.phys.sci.osaka-u.ac.jp}

\abstract{%
\begingroup
\fontsize{11pt}{14pt}\selectfont
\setlength{\parskip}{4pt}

We study the relation between quantum magic and holographic
spacetime in the Sachdev--Ye--Kitaev (SYK) model. We show that the
Kourkoulou--Maldacena (KM) boundary states are exact Majorana
stabilizer states with zero magic. The Euclidean time-evolved
states are pure and admit a semiclassical description as one-sided
black holes at low energies and large $N$.

We quantify magic by the min-relative entropy of magic, the negative
logarithm of the largest squared overlap with a stabilizer state.
For short Euclidean times, the original KM state is closest.
Magic grows quadratically in the preparation time, with a coefficient
given by the initial energy variance, whose disorder average scales
linearly with $N$ at fixed interaction order. In ordinary SYK at fixed
even interaction order $p\geq4$, we prove that with high probability
magic is necessary to reach the energy regime of a low-temperature
black hole.

In double-scaled SYK, amplitudes to all stabilizers share a common
time dependence at leading order, weighted by their overlaps with
the original KM state. We propose that the common time dependence
reflects a shared bulk geometry and the weights encode overlaps
between internal states of an end-of-the-world brane.

In the subsequent Schwarzian limit, the original KM state remains
the unique closest stabilizer throughout any fixed finite interval
of $t/\beta$ with probability approaching one.
A single overlap thus determines the growth of magic.
The classical increase equals twice the real part of the change in
the on-shell Jackiw--Teitelboim disk action at complex time and
approaches twice the black hole entropy above extremality.
This entropy also fixes the classical curvature of the information
geometry of the evolving states. Magic serves as a local K\"ahler
potential for their Fubini--Study metric.

We find a Mpemba-type reversal in the growth of magic.
The warmer state starts with less magic and overtakes the colder
one exactly once in the Schwarzian limit.
We observe an early reversal in quartic SYK samples up to $N=52$.

\par
\endgroup
}

\begin{document}
\maketitle
\section{Introduction}

The holographic principle offers a way to understand how spacetime
emerges from quantum many-body systems~\cite{HooftReduction,SusskindHologram}.
In AdS/CFT~\cite{MaldacenaAdSCFT,GKPAdSCFT,WittenAdSCFT}, the Ryu--Takayanagi formula and
its extensions relate bulk areas to boundary entanglement~\cite{Ryu:2006ef,Hubeny:2007xt}.
The recovery of bulk information from boundary subsystems further
reveals how a quantum state encodes geometry~\cite{Almheiri:2014lwa,Jafferis:2015del,Dong:2016eik}.

If entanglement captures the structure of geometry, what role does
magic play? Stabilizer states can be highly entangled and provide
useful models of holographic quantum error correction~\cite{Gottesman:1997stabilizer,Pastawski:2015holographic}. Yet Clifford circuits acting on these states can be
simulated efficiently on a classical computer~\cite{Gottesman:1998heisenberg}.
The additional resource that enables universal quantum computation
is known as magic, or nonstabilizerness~\cite{Bravyi:2005magic,Veitch:2014magic,Howard:2016gjo}.
Recent work has linked nonlocal magic to gravitational backreaction
and changes in bulk areas~\cite{Cao:2024gby,Cao:2024qrv}.

In the Sachdev--Ye--Kitaev (SYK) model~\cite{SachdevYe1993,Kitaev2015,MaldacenaStanford2016},
studies of many-body magic~\cite{White:2020zoz} have traced its
real-time growth using stabilizer R\'enyi entropy~\cite{Bera:2025syk,LeoneSRE}
and compared thermal pure states with thermal density matrices~\cite{Malvimat:2026syk}.
Related work explores black hole teleportation~\cite{Joshi:2026wormhole},
Majorana correlations and wormholes~\cite{Bettaque:2026swingle}, and Hawking
radiation~\cite{Basu:2025hawking}.

Here we use SYK to follow the generation of magic as we prepare a black hole.
We show that the boundary states $|B\rangle$ introduced by Kourkoulou
and Maldacena (KM)~\cite{Kourkoulou:2017zaj} are exact Majorana stabilizer states
with zero magic. Starting from such a state, Euclidean evolution
prepares $|B(\beta)\rangle\propto e^{-\beta H/2}|B\rangle$, which
at low temperatures and large $N$ describes a one-sided black hole.
How much magic does this preparation generate, and what can gravity
tell us about its subsequent growth in real time?

Could a different stabilizer reach the same energy without any magic?
In ordinary SYK at fixed even interaction order $p\geq4$, we prove
that with high probability every stabilizer in the chosen Majorana
basis has mean energy within $O(J\sqrt N)$ of the infinite-temperature
value. A cold black hole lies an energy of order $NJ$ below it.
\emph{Magic is therefore necessary to reach the black hole energy
regime in ordinary SYK.}

We quantify this requirement using the min-relative entropy
of magic $\mathcal M_{\min}$, the negative logarithm of the largest
squared overlap with a stabilizer. For pure states in this energy
range with energy standard deviation $O(J\sqrt N)$, the same argument
gives $\mathcal M_{\min}\geq\log N-O(1)$ (Section~\ref{sec:stabilizer-energy}).
This bound survives real-time evolution because the energy distribution
is conserved. Yet the overlaps can change as the energy components
acquire different phases.

For short Euclidean preparations $B$ is still closest, so the negative
logarithm $\mathcal M_B$ of its squared overlap with the prepared
state gives $\mathcal M_{\min}$ exactly. Can this single overlap
still determine magic once the state has evolved far from $B$?
To rule out a closer stabilizer we must control all overlaps at once.
In double-scaled SYK (DSSYK)~\cite{BINT2019,BerkoozMamroudDS},
we take $N,p\to\infty$ at fixed $\lambda=2p^2/N$ and show that
the amplitudes to all stabilizers share a common time dependence
at leading order, with coefficients fixed by their initial overlaps
with $B$. This suggests that the reference stabilizer labels
an internal state of an end-of-the-world (EOW) brane in a common
bulk geometry.

We then resolve the lower spectral edge in the
Schwarzian limit (Fig.~\ref{fig:ds-jt-limits}). At fixed inverse
temperature in Schwarzian units, $B$ remains uniquely closest
throughout $|t|\leq L\beta$ for any fixed $L>0$ with probability
tending to one, even as its overlap vanishes.

The overlap reveals how preparation and real-time evolution
generate magic in different ways. Euclidean evolution selects a narrow
window near the spectral edge carrying a vanishing fraction of the
original state's spectral weight. The negative logarithm of this
fraction gives the leading preparation magic,
\begin{equation}
 \mathcal M_{\min}(0;\beta)\sim S_\infty-S_0 .
 \label{eq:intro-preparation-entropy}
\end{equation}
Here $S_\infty=(N/2)\log 2$ and $S_0$ are the infinite-temperature
and large-$N$ residual entropies. The Schwarzian limit of DSSYK and
the large-$p$ expansion of ordinary SYK give the same leading term
$\pi^2/(2\lambda)$ on the two sides (Section~\ref{sec:jt-entropy}).
This deficit measures the reduction in the number of accessible
states, even though the prepared state remains pure.

Real-time evolution leaves these weights unchanged but shifts the
relative phases. Taking the ratio of squared overlaps at $t$ and zero
cancels the small edge weight and isolates the effect of dephasing.
The resulting classical increase in magic equals twice the real part
of the change in the on-shell Jackiw--Teitelboim (JT) disk action
as the boundary length continues from $\beta/2$ to $\beta/2+it$,
\begin{equation}
 \Delta\mathcal M_{\min}^{\rm cl}(t;\beta)
 =2\bigl[S_{\rm cl}(\beta)-S_{\rm top}\bigr]\frac{t^2}{(\beta/2)^2+t^2}.
 \label{eq:intro-entropy-profile}
\end{equation}
The classical increase thus approaches twice the black hole entropy
above extremality $S_{\rm cl}(\beta)-S_{\rm top}$ as $t/\beta\to\infty$ after the ordered limits.
Schwarzian fluctuations add logarithmic growth. Section~\ref{sec:jt-disk-action}
compares this continuation with the Lorentzian action used in
holographic complexity~\cite{Susskind:2014rva,Susskind:2014moa,Stanford:2014jda,Brown:2015bva,Brown:2015lvg,Belin:2021bga,Belin:2022xmt,BrownMissingGates,Goto:2018iay}.

Magic also encodes the \emph{information geometry} of the KM states.
The Fubini--Study metric measures how distinguishable two nearby
states become when we vary the preparation time $\beta/2$ or the
real time $t$. Since $B$ stays closest, the full magic serves as a
local K\"ahler potential for this metric,
$g_{z\bar z}=\partial_z\partial_{\bar z}\mathcal M_{\min}$ with
$z=\beta/2+it$. The entropy that sets the scale of magic growth
also fixes the classical scalar curvature of this state space,
$-12/[S_{\rm cl}(\beta)-S_{\rm top}]$.

A warmer black hole has more entropy above extremality and a shorter
thermal time. Equation~\eqref{eq:intro-entropy-profile} thus predicts
both a larger and a faster increase in magic. In fact, the warmer
state starts with less magic but overtakes the colder one, a
nonstabilizerness Mpemba effect~\cite{Xiao:2026mpemba}.
We prove that a crossing occurs for every fixed $0<q=e^{-\lambda}<1$
and is unique in the Schwarzian limit. In quartic SYK we observe an early
reversal up to $N=52$. At $N=18$ the initial ordering returns for
$\mathcal M_B$ averaged over the even KM basis and disorder. We ask
whether spectral correlations associated with wormholes explain when
this happens.

\clearpage
\begingroup
\noindent\begin{minipage}{\linewidth}
\setlength{\parskip}{4pt}
\textbf{Organization of the paper.}
Sections~\ref{sec:Stabilizer_magic_fermion} and~\ref{sec:Review_SYK_Clifford}
introduce magic and the SYK model, explain the double-scaling and
Schwarzian limits, and identify KM boundary states as Majorana
stabilizers. Section~\ref{sec:KM_states} reviews how Euclidean
evolution prepares a one-sided black hole. Section~\ref{sec:Magic_KM_state}
derives the initial growth of magic and shows why reaching black
hole energies in ordinary SYK requires magic.

Section~\ref{sec:ds-high-temperature} shows how self-averaging of the
KM amplitude and a uniform bound on competing overlaps determine
the closest stabilizer in DSSYK. Readers interested primarily in
gravity can go directly from Section~\ref{sec:km-overlap-criterion}
to Section~\ref{sec:schwarzian-overlap}, where we compute the magic
generated by Euclidean preparation and its subsequent real-time
growth in the Schwarzian limit.

Section~\ref{sec:Holographic_magic} proposes an EOW brane interpretation
of stabilizer optimization and relates magic to the JT disk action,
black hole entropy and the information geometry of KM states.
Section~\ref{sec:Mpemba} establishes the uniqueness of the Mpemba
crossing in the Schwarzian limit and tests the reversal and its
late-time fate in quartic SYK. Section~\ref{sec:summary_discussion}
discusses what these results imply for the emergence of gravity
and how they might extend to higher dimensions.

Appendices~\ref{app:closest-stabilizer}--\ref{app:KM-overlap-geometry}
develop the stabilizer formalism and the geometry of KM states.
Appendix~\ref{app:pair-variance} proves the energy and fidelity bounds
in ordinary SYK. Appendix~\ref{app:ds-to-mpemba} proves the uniform
overlap estimates, justifies the Schwarzian limit at complex time
and establishes a Mpemba reversal even at fixed $0<q<1$.
Appendices~\ref{app:clifford-defect-optimization} and~\ref{app:sch-km}
examine the brane interpretation and the limits of the JT description.
Appendix~\ref{app:opt-large} details the finite-$N$ numerical tests.
\par\medskip
\centering
\begingroup
\definecolor{kmnavy}{HTML}{183C56}
\definecolor{kmteal}{HTML}{075F5A}
\begin{tikzpicture}[
 x=.244\linewidth,y=1pt,
 topic/.style={draw=kmnavy!70,fill=kmnavy!4,rounded corners=3pt,
 line width=.7pt,text=kmnavy,align=center,inner sep=4pt,
 minimum height=34pt,text width=.78\linewidth,font=\normalsize},
 route/.style={draw=kmnavy,line width=.9pt,-{Stealth[length=5pt,width=5pt]}},
 result/.style={topic,text width=.45\linewidth,fill=kmteal!5,
 draw=kmteal!80,text=kmteal,minimum height=49pt}]
\node[topic] (basis) at (0,0)
 {\textbf{Sections~\ref*{sec:Stabilizer_magic_fermion}--\ref*{sec:Review_SYK_Clifford}}\\
 Stabilizer states and the SYK model};
\node[topic] (km) at (0,-47)
 {\textbf{Sections~\ref*{sec:KM_states}--\ref*{sec:Magic_KM_state}}\\
 Why black hole preparation requires magic};
\node[topic] (ds) at (0,-94)
 {\textbf{Section~\ref*{sec:ds-high-temperature}}\\
 Stabilizer optimization in double-scaled SYK};
\node[topic] (sch) at (0,-141)
 {\textbf{Section~\ref*{sec:schwarzian-overlap}}\\
 Preparation and growth of magic in the Schwarzian limit};
\node[result] (jt) at (-1,-197)
 {\textbf{Section~\ref*{sec:Holographic_magic}}\\
 JT gravity, black hole entropy\\and information geometry};
\node[result] (mp) at (1,-197)
 {\textbf{Section~\ref*{sec:Mpemba}}\\
 The Mpemba effect\\and late-time dynamics};
\node[topic] (end) at (0,-253)
 {\textbf{Section~\ref*{sec:summary_discussion}}\\
 Summary and discussion};
\draw[route] (basis.south) -- (km.north);
\draw[route] (km.south) -- (ds.north);
\draw[route] (ds.south) -- (sch.north);
\draw[route] (sch.south -| jt.north) -- (jt.north);
\draw[route] (sch.south -| mp.north) -- (mp.north);
\draw[route] (jt.south) -- (end.north -| jt.south);
\draw[route] (mp.south) -- (end.north -| mp.south);
\end{tikzpicture}
\endgroup
\end{minipage}\par
\endgroup

\clearpage
\begingroup
\setlength{\parskip}{3pt}
\setlength{\abovedisplayskip}{5pt}
\setlength{\belowdisplayskip}{5pt}
\paragraph{Notation and conventions.}
\begin{center}
\small\renewcommand{\arraystretch}{1.05}
\begin{tabular}{@{}p{.30\linewidth}@{\hspace{.02\linewidth}}p{.68\linewidth}@{}}
\hline
$N$, $n=N/2$ & Number of Majoranas and number of qubits.\\
$p$, $A$, $J_A$ & Interaction order, set of $p$ indices and its coupling.\\
$J$, $\mathcal J$ & Microscopic scale and DSSYK scale
$\mathcal J=\sqrt{\lambda}\,(\Delta H)_\infty$.\\
$(\Delta H)_{\infty,N}$ & Spectral width
$\bigl(2^{-N/2}\overline{\Tr H^2}\bigr)^{1/2}$ with double-scaling
limit $(\Delta H)_\infty$.\\
$\STAB_n$ & Pure $n$-qubit stabilizer states up to phase.
We often omit $n$.\\
$z=\beta/2+it$ & Euclidean preparation time $\beta/2$ and real time $t$.\\
$Z_B(z)$, $Z(z)$ & $\langle B|e^{-zH}|B\rangle$ for the initial KM
state $B$, and $\Tr e^{-zH}$.\\
$F_B$, $F_{\rm stab}$ & Squared overlap with $B$ and maximum squared
overlap over all stabilizers.\\
$\langle H^k\rangle_B$, $\langle E^k\rangle_q$ &
Moments in the KM state $B$ and in the limiting spectral density
$\rho_q(E)$, respectively.\\
$\mathcal M_B$, $\mathcal M_{\min}$ & $-\log F_B$ and $-\log F_{\rm stab}$,
so $\mathcal M_{\min}\leq\mathcal M_B$.\\
$\mathrm{DS}$, $\lambda$, $q$ & Double scaling takes $N,p\to\infty$
with $2p^2/N\to\lambda>0$. Each chord crossing carries weight $q=e^{-\lambda}$.\\
$C_\lambda$, $b$, $s$ & After double scaling, the Schwarzian limit takes
$\lambda\to0$ at fixed $b=\beta/C_\lambda>0$ and $s=t/C_\lambda$,
where $C_\lambda$ is the Schwarzian time scale.\\
\hline
\end{tabular}
\end{center}

\paragraph{Probability and averaging.}
The subscript specifies which variables are random.
We write $\Pr_J(\mathcal E)$ for the probability that an event
$\mathcal E$ occurs when the couplings $J_A$ are drawn independently
from their Gaussian distributions. The corresponding expectation
and variance are $\mathbb E_J[X]=\overline{X}$ and
$\operatorname{Var}_J(X)$, respectively.

Similarly, $\Pr_A(\mathcal E)$ is the probability that $\mathcal E$
occurs when we choose a $p$-element subset $A$ uniformly at random
from the $N$ Majorana indices. 
For example,
\[
 \Pr_J(J_A>0)=\frac12,\qquad
 \Pr_A(i\in A)=\frac{p}{N}.
\]
In the first expression we fix the label $A$ and draw the coupling
$J_A$. In the second we fix the Majorana index $i$ and draw the label $A$.

\paragraph{Asymptotic notation.}
For a positive scale $g$, we write $f=O(g)$ if $|f|/g$ stays
bounded in the stated limit and $f=o(g)$ if $|f|/g$ tends to zero.
For a vector we use its norm in place of $|f|$. The bound may
depend on parameters held fixed. For instance, $p=o(N)$ means
$p/N\to0$ and allows both fixed $p$ and $p$ of order $\sqrt N$.

For a random quantity $X_N$ and a deterministic scale $a_N>0$,
the same distinction applies in probability. Under a probability
law $\mathbb P$, we use
\[
\begin{aligned}
 X_N=O_{\mathbb P}(a_N)
 &\quad\Longleftrightarrow\quad
 \lim_{M\to\infty}\limsup_{N\to\infty}
 \mathbb P\!\left(|X_N|>M a_N\right)=0,\\
 X_N=o_{\mathbb P}(a_N)
 &\quad\Longleftrightarrow\quad
 \lim_{N\to\infty}\mathbb P\!\left(|X_N|>\epsilon a_N\right)=0
 \quad\text{for every }\epsilon>0 .
\end{aligned}
\]
Thus $O_{\mathbb P}(1)$ means bounded in probability, while
$o_{\mathbb P}(1)$ means convergence to zero in probability.
In $\xrightarrow[\mathrm{DS}]{\mathbb P_J}$ the lower label specifies
the limit and the upper label denotes convergence in probability
over the couplings.

\par\endgroup
\section{Stabilizer states and magic in fermionic systems}
\label{sec:Stabilizer_magic_fermion}

A state orthogonal to its initial stabilizer can still have zero magic.
For example, flipping two occupations maps a Fock state to another
stabilizer of the same fermion parity. We must therefore compare the
final state with all stabilizers. We identify states that differ only
by an overall phase.

For $n$ qubits the Pauli group $\mathcal P_n$ is generated by the
single-qubit Pauli matrices and the phases $\{\pm1,\pm i\}$.
Let $g_1,\ldots,g_n$ be independent commuting Hermitian Pauli
operators whose group excludes $-\Id$. They define a unique
pure stabilizer state up to a phase~\cite{NielsenChuang},
\[
 g_a|\phi\rangle=|\phi\rangle,\qquad [g_a,g_b]=0,\qquad a,b=1,\ldots,n .
\]
Its projector is
\begin{equation}
 |\phi\rangle\langle\phi|=2^{-n}\prod_{a=1}^n(\Id+g_a).
\end{equation}
The Clifford group consists of unitaries that preserve the Pauli group
under conjugation,
\[
 \Cliff_n=\{U\in U(2^n)\mid U\mathcal P_nU^\dagger=\mathcal P_n\}.
\]
For $U\in\Cliff_n$, the operators $Ug_aU^\dagger$ are again
independent commuting Pauli operators, and
\[
 (Ug_aU^\dagger)U|\phi\rangle=U|\phi\rangle .
\]
Thus $U|\phi\rangle$ is also a stabilizer state.

By the Gottesman--Knill theorem, circuits composed of stabilizer
preparations, Clifford gates and Pauli measurements can be simulated
efficiently on a classical computer~\cite{AaronsonGottesman2004}.
Adding suitable nonstabilizer states enables universal quantum
computation~\cite{Bravyi:2005magic}. This motivates treating
nonstabilizerness, or magic, as a computational
resource~\cite{Veitch:2014magic,Ahmadi:2017hgi}.

The stabilizer fidelity $F_{\rm stab}$ is the largest squared overlap
of $|\psi\rangle$ with any stabilizer state. We use its negative
logarithm to quantify magic~\cite{Bravyi:2019stabilizer,LiuWinter2022,Rubboli:2023vqt},
\begin{equation}
 F_{\rm stab}(\psi)=\max_{\phi\in\STAB}|\langle\phi|\psi\rangle|^2,
 \qquad \mathcal M_{\min}(\psi)=-\log F_{\rm stab}(\psi).
\end{equation}

For a pure state $|\psi\rangle$, the min-relative entropy with respect
to $\rho$ is $-\log\langle\psi|\rho|\psi\rangle$~\cite{Datta2009}.
A mixture of stabilizers gives a weighted average of their squared
overlaps with $|\psi\rangle$, so a pure stabilizer attains the optimum.
Thus $\mathcal M_{\min}$ vanishes precisely when $|\psi\rangle$ is a stabilizer state.\footnote{For the relative entropy of magic and related
measures see Refs.~\cite{Veitch:2014magic,Haug:2023yig}.}

In SYK, the choice of Pauli operators specifies which states enter
this optimization~\cite{BravyiMajorana,BettaqueSwingle2024,Bera:2025syk}.
For $N=2n$ Majoranas satisfying $\{\gamma_i,\gamma_j\}=2\delta_{ij}$
and an ordered set $A=\{a_1<\cdots<a_{|A|}\}$, define
\begin{equation}
 \Gamma_A=i^{|A|(|A|-1)/2}\gamma_{a_1}\cdots\gamma_{a_{|A|}},
 \qquad \mathcal P_N^{\rm Maj}=\{i^\alpha\Gamma_A:\alpha\in\mathbb Z_4,\ A\subseteq\{1,\ldots,N\}\}.
\end{equation}
With the alternative convention $\{\psi_i,\psi_j\}=\delta_{ij}$
used in Ref.~\cite{MaldacenaStanford2016}, our Majoranas are
$\gamma_i=\sqrt{2}\,\psi_i$. This choice gives $\gamma_i^2=\Id$.
The phase makes $\Gamma_A$ Hermitian with $\Gamma_A^2=\Id$.
The same projector construction applies with $g_a$ in $\mathcal P_N^{\rm Maj}$.

The product of two Majorana strings is again a
Majorana string up to a phase,
\[
 \Gamma_A\Gamma_B\propto\Gamma_{A\triangle B},
\]
where $A\triangle B$ denotes the symmetric difference
of the two index sets. This follows from
$\gamma_i^2=\Id$, since repeated Majorana indices
cancel up to a sign. Appendix~\ref{app:majorana-string-products}
derives this identity and explains its action on
KM boundary states.

Throughout this paper, magic is defined relative to the chosen
Majorana--Pauli group. A fermionic Gaussian state can have
nonzero magic in this sense~\cite{Collura2024}. The pairing used
to prepare a KM boundary state singles out an especially simple commuting
set of these strings.

\section{The SYK model and its stabilizer structure}
\label{sec:Review_SYK_Clifford}

\subsection{The SYK Hamiltonian and its large-\texorpdfstring{$N$}{N} limits}

We consider the SYK model of $N$ Majorana fermions
with random $p$-body interactions
\cite{SachdevYe1993,Kitaev2015,MaldacenaStanford2016}.
We take $p$ to be even and denote the Hamiltonian by
\begin{equation}
H_{\rm SYK}=\sum_{|A|=p}J_A\Gamma_A.
\end{equation}
The couplings $J_A$ are independent real Gaussian variables with
\begin{equation}
\overline{J_A} = 0, \qquad \overline{J_AJ_B} = \frac{(p-1)!J^2}{N^{p-1}}\delta_{AB}.
\end{equation}
At fixed $p$ and $J$, this normalization gives an extensive
thermodynamic energy at large $N$. In the double-scaling limit
of Section~\ref{sec:ds-high-temperature}, we instead keep the
standard deviation of the energy spectrum fixed.

For fixed even $p\geq4$ at large $N$ and strong coupling, the
leading thermal Lyapunov exponent of SYK~\cite{MaldacenaStanford2016}
saturates the chaos bound~\cite{MaldacenaShenkerStanford2016}.
The low-energy reparametrization mode is governed by the
Schwarzian action~\cite{MaldacenaStanford2016,KitaevSuh2018}.

\paragraph{From double-scaled SYK to JT gravity.}
To compare the overlaps with all stabilizers, we use a different
large-$N$ limit in which the interaction order also grows.
In double-scaled SYK (DSSYK) we take $N,p\to\infty$ together,
keeping $\lambda=2p^2/N$ finite and positive
\cite{BINT2019,BerkoozMamroudDS}. The number $m$ of Majorana
indices shared by two independently chosen $p$-body interactions
approaches a Poisson distribution with mean $p^2/N\to\lambda/2$.
For even $p$, exchanging the two strings gives a sign $(-1)^m$.
Its average gives the crossing weight $q=e^{-\lambda}$
in the chord expansion of the spectral moments
(Section~\ref{sec:ds-high-temperature}).

The small-$\lambda$ limit depends on how we scale the temperature.
We measure it using $\beta\mathcal J$, where
$\mathcal J=\sqrt{\lambda}\,(\Delta H)_\infty$ and
$(\Delta H)_\infty$ is the spectral standard deviation.
This energy scale differs from the microscopic coupling $J$.
At fixed $\beta\mathcal J$, the semiclassical limit
$\lambda\to0$ of DSSYK reproduces the leading thermal saddle of
ordinary SYK obtained by taking $N\to\infty$ first and then
$p\to\infty$~\cite{MaldacenaStanford2016,BerkoozMamroudDS}.
The two expansions can differ at subleading orders.
This semiclassical limit of DSSYK allows any fixed $\beta\mathcal J$.
To obtain classical JT gravity we first isolate the low-energy
Schwarzian sector and then take its classical limit.

\begin{figure}[tbp]
\centering
\begingroup
\definecolor{ink}{HTML}{182B3C}
\definecolor{minus}{HTML}{B4431C}
\definecolor{dssky}{HTML}{EFFCFC}
\definecolor{eu}{HTML}{2256AC}
\definecolor{plus}{HTML}{00796E}
\definecolor{guide}{HTML}{748493}
\definecolor{dsbase}{HTML}{C5D9ED}
\definecolor{dsrose}{HTML}{F3B7A6}
\resizebox{.80\linewidth}{!}{%
\begin{tikzpicture}[
 y=1.25cm,
 font=\rmfamily\fontsize{9}{11}\selectfont,text=ink,
heading/.style={
  anchor=base,
  font=\rmfamily\bfseries\fontsize{12}{14}\selectfont},
 annotation/.style={
   anchor=base,
   font=\fontsize{8}{9.5}\selectfont},
 axis/.style={ink!75,line width=.95pt,
   -{Stealth[length=5pt]}},
 direction/.style={ink!85,line width=1.45pt,
   -{Stealth[length=6pt,width=5.4pt]}}]
\node[anchor=west,font=\sffamily\bfseries\fontsize{10}{12}\selectfont]
 at (-.23,4.75) {(a)\enspace Two limits of double-scaled SYK};
\shade[bottom color=dsbase,top color=dssky,opacity=.48]
  (1.25,.50) rectangle (12.05,2.175);

\fill[dssky,opacity=.48]
  (1.25,2.175) rectangle (12.05,2.51);

\shade[bottom color=dssky,top color=dsrose,opacity=.48]
  (1.25,2.51) rectangle (12.05,3.85);

\draw[axis] (1.25,.32)--(1.25,3.85);
\draw[axis] (1.07,.50)--(12.05,.50);

\node[font=\fontsize{12}{14}\selectfont] at (1.25,4.15)
  {$1/\lambda=N/(2p^2)$};

\node[anchor=west,font=\fontsize{12}{14}\selectfont] at (12.07,.50)
  {$\beta\mathcal J$};

\node[font=\rmfamily\bfseries\fontsize{14}{17}\selectfont]
  at (6.65,1.40) {Double-scaled SYK};

\node at (6.65,.87)
  {$N,p\to\infty$ at fixed $\lambda\equiv 2p^2/N$
   and $\beta\mathcal J$};

\draw[direction] (5.20,1.73)--(5.20,2.65);

\coordinate (origin) at (1.25,.50);
\coordinate (sch) at (9.63,2.65);
\path (origin)--(sch) coordinate[pos=.70] (raystart);

\draw[direction,dash pattern=on 4pt off 2.6pt]
  (raystart)--(sch);

\node[heading,text=minus] at (5.20,3.48)
  {Semiclassical limit};
\node[annotation] at (5.20,3.03)
  {Large-$p$ SYK};

\node[heading,text=blue] at (9.63,3.48)
  {Schwarzian limit};
\node[annotation] at (9.63,3.03)
  {Low temperature, JT gravity};

\begin{scope}[shift={(0,-4.25cm)},y=1cm,
  tick/.style={font=\fontsize{9}{10}\selectfont,inner sep=2pt},
  curve/.style={line width=1.15pt,line join=round,line cap=round},
  specaxis/.style={guide!90!ink,line width=.72pt,-{Stealth[length=4pt]}}]
\node[anchor=west,font=\sffamily\bfseries\fontsize{10}{12}\selectfont]
 at (-.23,3.84) {(b)\enspace The full DSSYK spectrum and its Schwarzian limit};
\node[anchor=west] at (.31,3.18) {$E_0\rho_q(E)$};
\node[anchor=west] at (7.51,3.18) {$\rho_q(E)/(C_\lambda A_\lambda)$};
\fill[eu!12] (.50,0) rectangle (.941,2.60);
\fill[eu!6] (7.70,0) rectangle (12.35,2.60);
\foreach \y/\val in {1.05/0.5,2.1/1}{
 \draw[guide!32] (.50,\y)--(5.40,\y);
 \node[tick,left] at (.46,\y) {$\val$};}
\foreach \y/\val in {.55/10,1.10/20,1.65/30,2.20/40}{
 \draw[guide!32] (7.7,\y)--(12.35,\y);
 \node[tick,left] at (7.66,\y) {$\val$};}
\draw[specaxis] (.5,0)--(.5,2.83);
\draw[specaxis] (.5,0)--(5.84,0) node[right,text=ink] {$E$};
\draw[specaxis] (7.7,0)--(7.7,2.83);
\draw[specaxis] (7.7,0)--(12.76,0) node[right,text=ink] {$x$};
\foreach \xx/\lab in {.50/{-E_0},2.95/0,5.40/{E_0},7.70/0,10.025/0.25,12.35/0.5}{
 \draw[guide] (\xx,0)--++(0,-.075) node[tick,below,text=ink] {$\lab$};}
\draw[eu,densely dashed] (.941,0)--(.941,2.60);
\draw[eu,curve] plot coordinates {(0.50000,0.00000) (0.50047,0.00026) (0.50189,0.00053) (0.50425,0.00081) (0.50755,0.00112)
(0.51180,0.00148) (0.51698,0.00187) (0.52311,0.00234) (0.53016,0.00287) (0.53815,0.00349)
(0.54708,0.00422) (0.55692,0.00508) (0.56769,0.00608) (0.57938,0.00725) (0.59198,0.00861)
(0.60550,0.01020) (0.61991,0.01205) (0.63523,0.01419) (0.65143,0.01667) (0.66852,0.01953)
(0.68650,0.02282) (0.70534,0.02659) (0.72505,0.03091) (0.74562,0.03584) (0.76703,0.04144)
(0.78929,0.04779) (0.81238,0.05498) (0.83630,0.06308) (0.86103,0.07220) (0.88657,0.08241)
(0.91290,0.09384) (0.94002,0.10657) (0.96791,0.12071) (0.99656,0.13639) (1.02597,0.15370)
(1.05612,0.17277) (1.08701,0.19371) (1.11860,0.21662) (1.15091,0.24163) (1.18391,0.26882)
(1.21759,0.29831) (1.25194,0.33019) (1.28694,0.36454) (1.32258,0.40142) (1.35885,0.44090)
(1.39574,0.48302) (1.43322,0.52781) (1.47129,0.57527) (1.50993,0.62538) (1.54912,0.67812)
(1.58885,0.73342) (1.62911,0.79119) (1.66988,0.85132) (1.71114,0.91367) (1.75288,0.97807)
(1.79508,1.04432) (1.83772,1.11220) (1.88080,1.18145) (1.92428,1.25178) (1.96817,1.32290)
(2.01243,1.39447) (2.05705,1.46614) (2.10201,1.53754) (2.14731,1.60828) (2.19291,1.67795)
(2.23880,1.74614) (2.28497,1.81245) (2.33140,1.87644) (2.37806,1.93770) (2.42494,1.99583)
(2.47203,2.05043) (2.51930,2.10111) (2.56674,2.14752) (2.61432,2.18931) (2.66203,2.22620)
(2.70986,2.25789) (2.75778,2.28416) (2.80577,2.30480) (2.85381,2.31965) (2.90190,2.32862)
(2.95000,2.33161) (2.99810,2.32862) (3.04619,2.31965) (3.09423,2.30480) (3.14222,2.28416)
(3.19014,2.25789) (3.23797,2.22620) (3.28568,2.18931) (3.33326,2.14752) (3.38070,2.10111)
(3.42797,2.05043) (3.47506,1.99583) (3.52194,1.93770) (3.56860,1.87644) (3.61503,1.81245)
(3.66120,1.74614) (3.70709,1.67795) (3.75269,1.60828) (3.79799,1.53754) (3.84295,1.46614)
(3.88757,1.39447) (3.93183,1.32290) (3.97572,1.25178) (4.01920,1.18145) (4.06228,1.11220)
(4.10492,1.04432) (4.14712,0.97807) (4.18886,0.91367) (4.23012,0.85132) (4.27089,0.79119)
(4.31115,0.73342) (4.35088,0.67812) (4.39007,0.62538) (4.42871,0.57527) (4.46678,0.52781)
(4.50426,0.48302) (4.54115,0.44090) (4.57742,0.40142) (4.61306,0.36454) (4.64806,0.33019)
(4.68241,0.29831) (4.71609,0.26882) (4.74909,0.24163) (4.78140,0.21662) (4.81299,0.19371)
(4.84388,0.17277) (4.87403,0.15370) (4.90344,0.13639) (4.93209,0.12071) (4.95998,0.10657)
(4.98710,0.09384) (5.01343,0.08241) (5.03897,0.07220) (5.06370,0.06308) (5.08762,0.05498)
(5.11071,0.04779) (5.13297,0.04144) (5.15438,0.03584) (5.17495,0.03091) (5.19466,0.02659)
(5.21350,0.02282) (5.23148,0.01953) (5.24857,0.01667) (5.26477,0.01419) (5.28009,0.01205)
(5.29450,0.01020) (5.30802,0.00861) (5.32062,0.00725) (5.33231,0.00608) (5.34308,0.00508)
(5.35292,0.00422) (5.36185,0.00349) (5.36984,0.00287) (5.37689,0.00234) (5.38302,0.00187)
(5.38820,0.00148) (5.39245,0.00112) (5.39575,0.00081) (5.39811,0.00053) (5.39953,0.00026)
(5.40000,0.00000)};
\node[text=eu] at (4.68,2.43) {$\lambda=0.6$};
\draw[eu,line width=.75pt,-{Stealth[length=3.6pt]}] (1.59,1.59)--(.76,1.11);
\node[text=eu,anchor=west,tick] at (1.10,1.79) {Edge};
\draw[eu,line width=1.1pt,-{Stealth[length=5pt]}] (5.55,1.35)--(6.97,1.35);
\node[text=eu,tick] at (6.26,1.68) {Zoom};
\draw[eu,curve] plot coordinates {(7.70000,0.00000) (7.70032,0.00046) (7.70129,0.00092) (7.70291,0.00138) (7.70517,0.00184)
(7.70807,0.00231) (7.71163,0.00279) (7.71582,0.00327) (7.72067,0.00376) (7.72616,0.00425)
(7.73229,0.00476) (7.73907,0.00527) (7.74650,0.00580) (7.75457,0.00634) (7.76329,0.00690)
(7.77266,0.00746) (7.78267,0.00805) (7.79332,0.00865) (7.80463,0.00928) (7.81657,0.00992)
(7.82917,0.01058) (7.84241,0.01127) (7.85629,0.01198) (7.87082,0.01272) (7.88600,0.01348)
(7.90182,0.01427) (7.91829,0.01510) (7.93541,0.01595) (7.95317,0.01684) (7.97157,0.01776)
(7.99063,0.01872) (8.01032,0.01971) (8.03067,0.02075) (8.05166,0.02183) (8.07329,0.02295)
(8.09557,0.02412) (8.11850,0.02534) (8.14207,0.02661) (8.16629,0.02793) (8.19116,0.02930)
(8.21667,0.03073) (8.24282,0.03222) (8.26962,0.03377) (8.29707,0.03539) (8.32517,0.03707)
(8.35391,0.03883) (8.38329,0.04065) (8.41332,0.04255) (8.44400,0.04453) (8.47532,0.04659)
(8.50729,0.04874) (8.53991,0.05097) (8.57317,0.05330) (8.60707,0.05572) (8.64163,0.05823)
(8.67682,0.06085) (8.71267,0.06358) (8.74916,0.06641) (8.78629,0.06936) (8.82407,0.07243)
(8.86250,0.07562) (8.90157,0.07893) (8.94129,0.08238) (8.98166,0.08596) (9.02267,0.08969)
(9.06432,0.09356) (9.10663,0.09758) (9.14957,0.10175) (9.19317,0.10609) (9.23741,0.11059)
(9.28229,0.11527) (9.32782,0.12012) (9.37400,0.12516) (9.42082,0.13039) (9.46829,0.13582)
(9.51641,0.14145) (9.56517,0.14729) (9.61457,0.15335) (9.66463,0.15963) (9.71532,0.16615)
(9.76667,0.17290) (9.81866,0.17990) (9.87129,0.18715) (9.92457,0.19467) (9.97850,0.20246)
(10.03307,0.21052) (10.08829,0.21888) (10.14416,0.22753) (10.20067,0.23648) (10.25782,0.24575)
(10.31563,0.25534) (10.37407,0.26527) (10.43317,0.27554) (10.49291,0.28617) (10.55329,0.29715)
(10.61432,0.30852) (10.67600,0.32027) (10.73832,0.33241) (10.80129,0.34496) (10.86491,0.35793)
(10.92917,0.37134) (10.99407,0.38518) (11.05963,0.39948) (11.12582,0.41425) (11.19267,0.42949)
(11.26016,0.44523) (11.32829,0.46148) (11.39707,0.47824) (11.46650,0.49554) (11.53657,0.51338)
(11.60729,0.53179) (11.67866,0.55076) (11.75067,0.57033) (11.82332,0.59050) (11.89663,0.61129)
(11.97057,0.63272) (12.04517,0.65479) (12.12041,0.67753) (12.19629,0.70095) (12.27282,0.72507)
(12.35000,0.74990)};
\draw[plus,curve] plot coordinates {(7.70000,0.00000) (7.70032,0.00046) (7.70129,0.00092) (7.70291,0.00138) (7.70517,0.00185)
(7.70807,0.00232) (7.71163,0.00279) (7.71582,0.00328) (7.72067,0.00377) (7.72616,0.00427)
(7.73229,0.00479) (7.73907,0.00532) (7.74650,0.00586) (7.75457,0.00641) (7.76329,0.00699)
(7.77266,0.00758) (7.78267,0.00819) (7.79332,0.00883) (7.80463,0.00948) (7.81657,0.01017)
(7.82917,0.01088) (7.84241,0.01161) (7.85629,0.01238) (7.87082,0.01318) (7.88600,0.01402)
(7.90182,0.01489) (7.91829,0.01581) (7.93541,0.01676) (7.95317,0.01776) (7.97157,0.01880)
(7.99063,0.01990) (8.01032,0.02104) (8.03067,0.02224) (8.05166,0.02350) (8.07329,0.02482)
(8.09557,0.02621) (8.11850,0.02766) (8.14207,0.02919) (8.16629,0.03079) (8.19116,0.03247)
(8.21667,0.03424) (8.24282,0.03609) (8.26962,0.03804) (8.29707,0.04009) (8.32517,0.04224)
(8.35391,0.04450) (8.38329,0.04688) (8.41332,0.04937) (8.44400,0.05200) (8.47532,0.05475)
(8.50729,0.05765) (8.53991,0.06070) (8.57317,0.06390) (8.60707,0.06727) (8.64163,0.07081)
(8.67682,0.07453) (8.71267,0.07844) (8.74916,0.08255) (8.78629,0.08687) (8.82407,0.09142)
(8.86250,0.09619) (8.90157,0.10121) (8.94129,0.10649) (8.98166,0.11204) (9.02267,0.11787)
(9.06432,0.12400) (9.10663,0.13045) (9.14957,0.13722) (9.19317,0.14435) (9.23741,0.15183)
(9.28229,0.15970) (9.32782,0.16797) (9.37400,0.17666) (9.42082,0.18580) (9.46829,0.19540)
(9.51641,0.20549) (9.56517,0.21610) (9.61457,0.22724) (9.66463,0.23896) (9.71532,0.25127)
(9.76667,0.26420) (9.81866,0.27780) (9.87129,0.29208) (9.92457,0.30710) (9.97850,0.32287)
(10.03307,0.33944) (10.08829,0.35686) (10.14416,0.37515) (10.20067,0.39438) (10.25782,0.41457)
(10.31563,0.43579) (10.37407,0.45809) (10.43317,0.48151) (10.49291,0.50611) (10.55329,0.53195)
(10.61432,0.55910) (10.67600,0.58762) (10.73832,0.61758) (10.80129,0.64905) (10.86491,0.68210)
(10.92917,0.71681) (10.99407,0.75327) (11.05963,0.79157) (11.12582,0.83179) (11.19267,0.87402)
(11.26016,0.91838) (11.32829,0.96496) (11.39707,1.01388) (11.46650,1.06525) (11.53657,1.11919)
(11.60729,1.17583) (11.67866,1.23531) (11.75067,1.29775) (11.82332,1.36332) (11.89663,1.43216)
(11.97057,1.50444) (12.04517,1.58032) (12.12041,1.65998) (12.19629,1.74362) (12.27282,1.83142)
(12.35000,1.92358)};
\draw[ink,curve,dash pattern=on 3pt off 2pt] plot coordinates {(7.70000,0.00000) (7.70032,0.00046) (7.70129,0.00092) (7.70291,0.00138) (7.70517,0.00185)
(7.70807,0.00232) (7.71163,0.00280) (7.71582,0.00328) (7.72067,0.00377) (7.72616,0.00428)
(7.73229,0.00480) (7.73907,0.00533) (7.74650,0.00587) (7.75457,0.00643) (7.76329,0.00701)
(7.77266,0.00760) (7.78267,0.00822) (7.79332,0.00886) (7.80463,0.00953) (7.81657,0.01022)
(7.82917,0.01094) (7.84241,0.01169) (7.85629,0.01247) (7.87082,0.01328) (7.88600,0.01413)
(7.90182,0.01502) (7.91829,0.01595) (7.93541,0.01693) (7.95317,0.01795) (7.97157,0.01902)
(7.99063,0.02014) (8.01032,0.02132) (8.03067,0.02256) (8.05166,0.02386) (8.07329,0.02522)
(8.09557,0.02665) (8.11850,0.02816) (8.14207,0.02974) (8.16629,0.03141) (8.19116,0.03316)
(8.21667,0.03500) (8.24282,0.03694) (8.26962,0.03898) (8.29707,0.04113) (8.32517,0.04339)
(8.35391,0.04576) (8.38329,0.04827) (8.41332,0.05090) (8.44400,0.05368) (8.47532,0.05660)
(8.50729,0.05968) (8.53991,0.06292) (8.57317,0.06633) (8.60707,0.06993) (8.64163,0.07372)
(8.67682,0.07771) (8.71267,0.08191) (8.74916,0.08634) (8.78629,0.09100) (8.82407,0.09592)
(8.86250,0.10109) (8.90157,0.10655) (8.94129,0.11229) (8.98166,0.11835) (9.02267,0.12473)
(9.06432,0.13145) (9.10663,0.13853) (9.14957,0.14599) (9.19317,0.15385) (9.23741,0.16213)
(9.28229,0.17086) (9.32782,0.18006) (9.37400,0.18975) (9.42082,0.19996) (9.46829,0.21072)
(9.51641,0.22205) (9.56517,0.23400) (9.61457,0.24658) (9.66463,0.25985) (9.71532,0.27382)
(9.76667,0.28855) (9.81866,0.30407) (9.87129,0.32042) (9.92457,0.33765) (9.97850,0.35581)
(10.03307,0.37494) (10.08829,0.39510) (10.14416,0.41634) (10.20067,0.43873) (10.25782,0.46232)
(10.31563,0.48717) (10.37407,0.51336) (10.43317,0.54096) (10.49291,0.57005) (10.55329,0.60069)
(10.61432,0.63299) (10.67600,0.66702) (10.73832,0.70287) (10.80129,0.74066) (10.86491,0.78048)
(10.92917,0.82243) (10.99407,0.86665) (11.05963,0.91324) (11.12582,0.96233) (11.19267,1.01406)
(11.26016,1.06857) (11.32829,1.12602) (11.39707,1.18655) (11.46650,1.25033) (11.53657,1.31754)
(11.60729,1.38837) (11.67866,1.46300) (11.75067,1.54165) (11.82332,1.62452) (11.89663,1.71185)
(11.97057,1.80387) (12.04517,1.90084) (12.12041,2.00302) (12.19629,2.11069) (12.27282,2.22415)
(12.35000,2.34371)};
\foreach \yy/\col/\lab in {1.88/plus/{0.1},1.51/eu/{0.6}}{
 \draw[\col,curve] (7.96,\yy)--(8.51,\yy);
 \node[tick,anchor=west] at (8.58,\yy) {$\lambda=\lab$};}
\draw[ink,curve,dash pattern=on 3pt off 2pt] (7.96,2.25)--(8.51,2.25);
\node[tick,anchor=west] at (8.58,2.25) {Schwarzian limit};
\node at (10.025,-.74) {$x=C_\lambda(E+E_0)$};
\end{scope}
\end{tikzpicture}}
\endgroup
\caption{Two limits of DSSYK and the emergence of the Schwarzian spectrum.
(a) As $\lambda\to0$, the solid arrow at fixed $\beta\mathcal J$
recovers the leading thermal saddle of large-$p$ SYK. The dashed
arrow at fixed $b=\beta/C_\lambda$ resolves the low-energy excitations
described by Schwarzian theory. The classical JT saddle dominates
when we subsequently take $b\ll1$ at fixed $t/\beta$.
(b) The shaded strip in the full $q$-Hermite spectrum at $\lambda=0.6$
(left) spans $0\leq x\leq0.5$ in the enlarged view (right),
where $x=C_\lambda(E+E_0)$. The rescaled densities at $\lambda=0.6$ and $0.1$ illustrate
the approach to the Schwarzian density (dashed curve) as $\lambda\to0$.}
\label{fig:ds-jt-limits}
\end{figure}
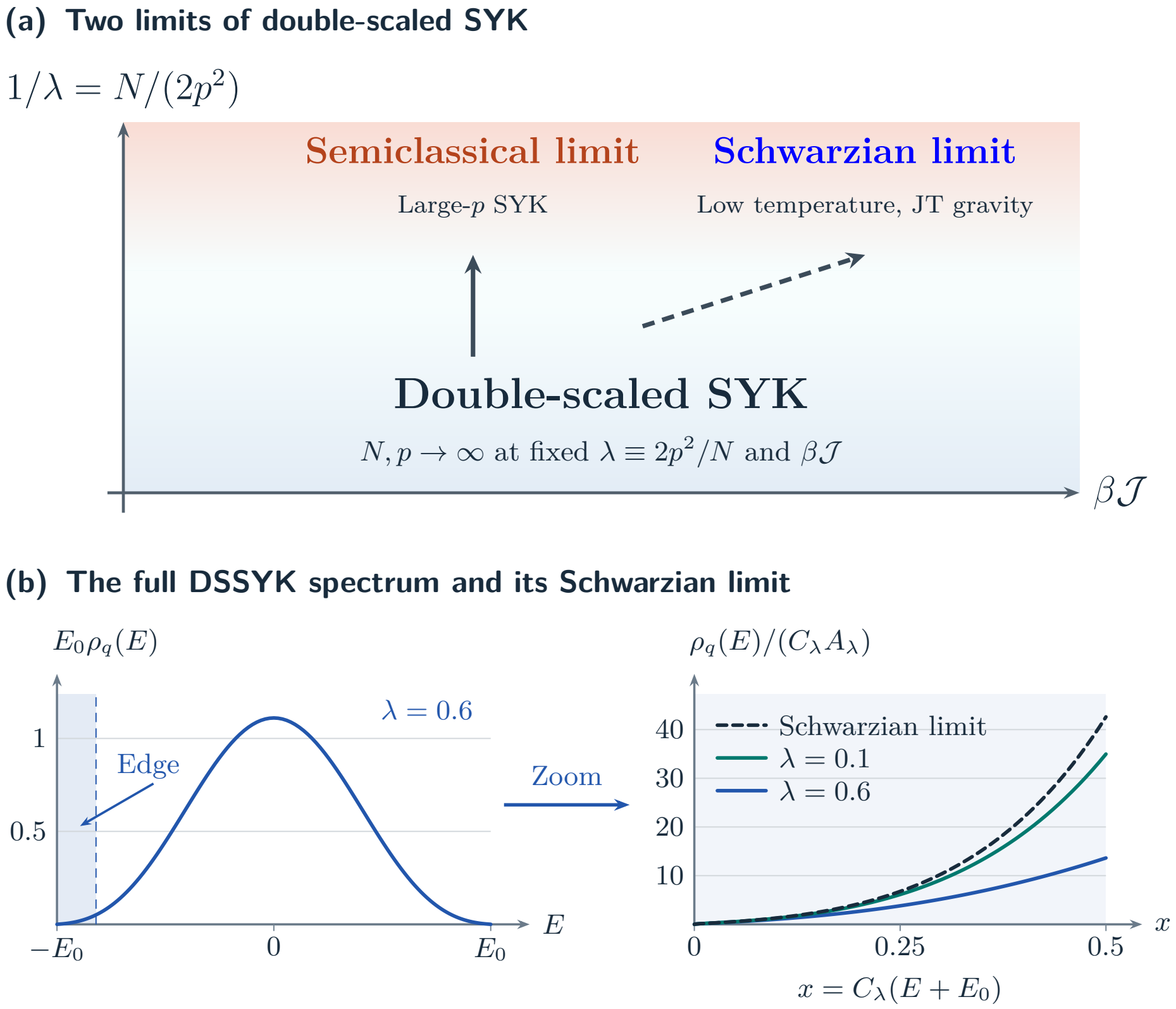

To understand the other limit in Fig.~\ref{fig:ds-jt-limits}(a),
consider first the spectrum in panel~(b). Its lower edge is
$-E_0$, where $E_0=2(\Delta H)_\infty/\sqrt{1-e^{-\lambda}}$.
The Schwarzian density emerges when we magnify a shrinking
interval above this edge. The right-hand plot measures excitation
energies in units of $1/C_\lambda$,
\[
 x=C_\lambda(E+E_0),\qquad
 \frac{1}{C_\lambda}=E_0\lambda^2\simeq 2\lambda\mathcal J .
\]
Two excitations at fixed $x_1<x_2$ are therefore separated by
$(x_2-x_1)/C_\lambda$. As $\lambda$ decreases, this separation
shrinks even in units of $\mathcal J$.

The relative weight of these two excitations in the thermal trace
depends on their energy difference. Along the solid arrow in
panel~(a), $\beta\mathcal J$ is fixed, so
$\beta/C_\lambda\simeq 2\lambda\beta\mathcal J$ tends to zero.
Their Boltzmann weights then become equal in the limit,
\[
 \frac{e^{-\beta E_2}}{e^{-\beta E_1}}
 =\exp\!\left[-\frac{\beta}{C_\lambda}(x_2-x_1)\right]
 \xrightarrow[\lambda\to0]{\beta\mathcal J\ \mathrm{fixed}}1 .
\]
To retain a finite dependence on the excitation energy, we lower
the temperature in proportion to $1/C_\lambda$. This gives the
dashed arrow in panel~(a). In this \emph{Schwarzian limit},
\begin{equation}
 b=\frac{\beta}{C_\lambda}\simeq 2\lambda\beta\mathcal J
 \quad\text{is held fixed at }0<b<\infty,\qquad
 e^{-\beta(E+E_0)}=e^{-bx}.
 \label{eq:thermal-edge-variables}
\end{equation}
The relative weight of the higher excitation is now
$e^{-b(x_2-x_1)}$. For real-time evolution we also keep $t/\beta$
fixed, so the relative phase $t(E_2-E_1)=b(t/\beta)(x_2-x_1)$
remains finite. Section~\ref{sec:schwarzian-overlap} shows how
the small spectral weight of this interval enters the magic
generated by Euclidean preparation.

The holographic connection follows from the boundary dynamics of
nearly-$\mathrm{AdS}_2$ Jackiw--Teitelboim (JT) gravity
\cite{AlmheiriPolchinski2015}. The dilaton equation fixes the bulk
curvature. The resulting boundary reparametrization mode is governed
by the Schwarzian action~\cite{Jensen2016,MaldacenaStanfordYang2016},
the same effective action that emerges at low energies in
SYK~\cite{MaldacenaStanford2016}.
The Schwarzian limit retains quantum fluctuations of this mode.
The classical contribution to $\log Z_{\rm Sch}(\beta)$ is
$2\pi^2 C_\lambda/\beta=2\pi^2/b$. Thus, when we subsequently
consider $b\ll1$ at fixed $t/\beta$, the classical JT disk
dominates the growth of magic (Section~\ref{sec:jt-disk-action}).
A small $b$ alone does not guarantee low temperature in microscopic
units. For example, $b=\lambda$ gives $\beta\mathcal J\simeq1/2$
(Appendix~\ref{app:complex-edge}). The large-$p$ and classical JT saddles overlap for
$1\ll\beta\mathcal J\ll1/(2\lambda)$.
Indeed, Eq.~\eqref{eq:ds-energy-spectrum} gives
\[
 C_\lambda=\frac{1}{E_0\lambda^2}
 \simeq\frac{1}{2\lambda\mathcal J}
 =\frac{N}{4p^2\mathcal J},
\]
which is the leading large-$p$ Schwarzian coupling
\cite{MaldacenaStanford2016,BerkoozMamroudDS}. The agreement concerns
the low-energy saddle. Our proof that the original KM state remains
closest uses the ordered limits of DSSYK.
\subsection{KM boundary states as stabilizers}
\label{sec:syk-majorana-clifford}

The boundary condition introduced by Kourkoulou and Maldacena
\cite{Kourkoulou:2017zaj} fixes the occupation of each of $n=N/2$
fermionic modes. We first show how these occupations are encoded
in the Majorana bilinears. The Jordan--Wigner transformation then
identifies the KM boundary states with the computational basis
of $n$ qubits.

Pair the Majoranas into complex fermions,
\begin{equation}
 c_k=\frac{\gamma_{2k-1}+i\gamma_{2k}}{2},
 \qquad c_k^\dagger=\frac{\gamma_{2k-1}-i\gamma_{2k}}{2},
 \qquad k=1,\ldots,n .
\end{equation}
Since $\{\gamma_i,\gamma_j\}=2\delta_{ij}$, the occupation operator
of the $k$th mode is
\begin{equation}
 \hat n_k=c_k^\dagger c_k
 =\frac{1+i\gamma_{2k-1}\gamma_{2k}}{2}
 =\frac{1+S_k}{2},
 \qquad S_k=i\gamma_{2k-1}\gamma_{2k}.
\end{equation}
The $S_k$ commute because exchanging two disjoint bilinears gives
four minus signs. Each satisfies $S_k^2=\Id$, so the KM boundary
conditions take the form
\begin{equation}
 S_k|B_{\mathbf s}\rangle=s_k|B_{\mathbf s}\rangle,
 \qquad \mathbf s=(s_1,\ldots,s_n),\quad s_k=\pm1 .
 \label{eq:boundary-state-condition}
\end{equation}
Thus $s_k=-1$ selects an empty mode and $s_k=+1$ an occupied mode.
Fixing all $n$ signs selects a single Fock state,
\begin{equation}
 |B_{\mathbf s}\rangle=|n_1,\ldots,n_n\rangle,
 \qquad n_k=\frac{1+s_k}{2}.
\end{equation}

To see how this state fits into the qubit stabilizer formalism,
let $X_k,Y_k,Z_k$ denote the Pauli matrices acting on qubit $k$.
The Jordan--Wigner transformation~\cite{JordanWigner1928} represents
the Majoranas as Pauli strings,
\begin{equation}
 \gamma_{2k-1}=\left(\prod_{j<k}Z_j\right)X_k,
 \qquad
 \gamma_{2k}=\left(\prod_{j<k}Z_j\right)Y_k .
\end{equation}
The string of $Z$ operators supplies the sign required by fermionic
anticommutation. For example, the first two pairs are
\[
 (\gamma_1,\gamma_2)=(X_1,Y_1),\qquad
 (\gamma_3,\gamma_4)=(Z_1X_2,Z_1Y_2).
\]
Although $X_1$ and $X_2$ commute, $X_1$ anticommutes with the
$Z_1$ in $\gamma_3$, so $\gamma_1\gamma_3=-\gamma_3\gamma_1$.
For any two different modes, the same minus sign comes from the
$Z$ acting on the earlier qubit.

Within each pair the two strings cancel. Using $X_kY_k=iZ_k$,
we obtain
\begin{equation}
 S_k=-Z_k,
 \qquad \hat n_k=\frac{\Id-Z_k}{2}.
\end{equation}
With $Z|0\rangle=|0\rangle$ and $Z|1\rangle=-|1\rangle$, an empty
mode corresponds to $|0\rangle$ and an occupied mode to $|1\rangle$.
For example, $(s_1,s_2)=(-1,+1)$ gives $|01\rangle$, stabilized
by $Z_1$ and $-Z_2$.

In general, the $n$ independent commuting Pauli operators
\begin{equation}
 g_k=s_kS_k=-s_kZ_k,\qquad
 g_k|B_{\mathbf s}\rangle=|B_{\mathbf s}\rangle
\end{equation}
uniquely specify $|B_{\mathbf s}\rangle$ up to an overall phase.
The $2^n$ KM boundary states therefore form an orthonormal
stabilizer basis, and each has zero magic,
\begin{equation}
 \mathcal M_{\min}(|B_{\mathbf s}\rangle)=0 .
 \label{eq:km-bare-zero}
\end{equation}

Changing the pairing of the same Majoranas selects a different
commuting set of stabilizers within the same Pauli group.
A general orthogonal rotation of the Majorana basis, however,
can change the Pauli group itself. We keep this basis fixed
throughout the evolution.

Generic real-time evolution in SYK is non-Clifford.
Even at $p=2$, the Gaussian evolution is Clifford only when it acts
on the Majoranas by a signed permutation. Appendix~\ref{app:majorana-clifford}
derives these statements and distinguishes Clifford from Gaussian
transformations.

A non-Clifford unitary can still leave a particular stabilizer state
unchanged. To establish magic generation, we must follow a specific
initial state. We turn to the KM boundary states and their Euclidean
preparation.

\section{Preparing one-sided black holes from KM boundary states}
\label{sec:KM_states}
In the KM construction~\cite{Kourkoulou:2017zaj}, the product state
$|B_{\mathbf s}\rangle$ fixes the boundary condition. For a preparation
time $\beta/2$, the normalized Euclidean time-evolved state is
\begin{equation}
|B_{\mathbf s}(\beta)\rangle = \frac{ e^{-\beta H_{\rm SYK}/2}|B_{\mathbf s}\rangle }{ \sqrt{ Z_{\mathbf s}(\beta) } }, \qquad Z_{\mathbf s}(\beta) = \langle B_{\mathbf s}|e^{-\beta H_{\rm SYK}}|B_{\mathbf s}\rangle.
\label{eq:km-normalized-preparation}
\end{equation}
Let $\Pi_E$ project onto the full eigenspace of energy $E$.
Summing over distinct energies, we have
\[
 H_{\rm SYK}=\sum_E E\,\Pi_E,\qquad \sum_E\Pi_E=\Id .
\]
The probability of measuring $E$ in the KM boundary state is
\begin{equation}
 p_{\mathbf s}(E)=\langle B_{\mathbf s}|\Pi_E|B_{\mathbf s}\rangle .
\end{equation}
Euclidean evolution for $\beta/2$ multiplies the amplitude in
this eigenspace by $e^{-\beta E/2}$, since
$\Pi_E e^{-\beta H_{\rm SYK}/2}=e^{-\beta E/2}\Pi_E$.
Taking the squared norm of the projected state in
Eq.~\eqref{eq:km-normalized-preparation} gives
\begin{equation}
 \begin{aligned}
 p_{\mathbf s,\beta}(E)
 &=\|\Pi_E|B_{\mathbf s}(\beta)\rangle\|^2
 =\frac{e^{-\beta E}\|\Pi_E|B_{\mathbf s}\rangle\|^2}
        {Z_{\mathbf s}(\beta)}
 =\frac{e^{-\beta E}p_{\mathbf s}(E)}{Z_{\mathbf s}(\beta)} .
 \end{aligned}
 \label{eq:km-prepared-energy}
\end{equation}
Here $Z_{\mathbf s}(\beta)=\sum_E e^{-\beta E}p_{\mathbf s}(E)$
normalizes the probabilities. Increasing $\beta$ suppresses high
energies relative to low ones, while retaining the dependence on
the initial weights $p_{\mathbf s}(E)$.

The thermal interpretation of this pure state comes from its
correlators. At leading order in large $N$, Kourkoulou and
Maldacena~\cite{Kourkoulou:2017zaj} found thermal behavior at
inverse temperature $\beta$ for diagonal two-point functions.
Measuring Euclidean time from the midpoint of the preparation
and its conjugate, take
$\mathcal O=\gamma_i(\tau_1)\gamma_i(\tau_2)$ with
$-\beta/2<\tau_2<\tau_1<\beta/2$. Then
\begin{equation}
 \langle B_{\mathbf s}(\beta)|\mathcal O|B_{\mathbf s}(\beta)\rangle
 \simeq\frac{1}{Z(\beta)}\Tr\left(e^{-\beta H_{\rm SYK}}\mathcal O\right),
 \label{eq:km-thermal-diagonal}
\end{equation}
where $Z(\beta)=\Tr e^{-\beta H_{\rm SYK}}$. Under the sign-flip
symmetry of the disorder ensemble, the two insertions acquire
the same sign, leaving their product invariant.
Correlators involving the two different Majoranas of a pair
can still detect the label $\mathbf s$.

\begin{figure}
    \centering
    \includegraphics[width=0.8\linewidth]{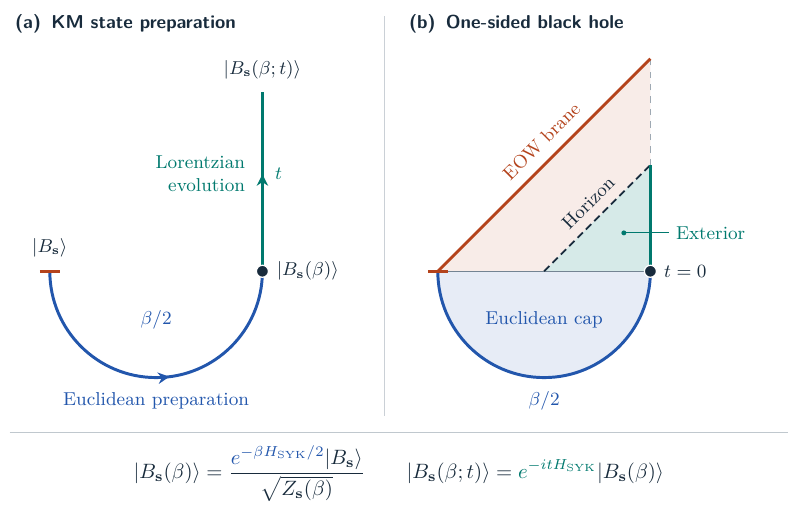}
\caption{Preparation of a one-sided black hole from a KM boundary state.
(a) Euclidean evolution for $\beta/2$ followed by normalization
prepares $|B_{\mathbf s}(\beta)\rangle$, which then evolves in real time.
(b) At low temperatures and large $N$, the dual geometry describes
a one-sided nearly-$\mathrm{AdS}_2$ black hole with an EOW brane
behind the horizon. The Euclidean cap prepares the state on the
$t=0$ slice.}
\label{fig:KM-preparation}
\end{figure}

In the low-temperature, large-$N$ regime, the Euclidean segment
ends on the KM boundary condition. Its Lorentzian continuation
describes a one-sided nearly-$\mathrm{AdS}_2$ black hole
(Fig.~\ref{fig:KM-preparation}).

The thermal behavior of these correlators leaves a microscopic
question unanswered. The projector onto $|B_{\mathbf s}\rangle$
tests all $n$ occupations at once. Its expectation value tells us
how much of the initial state survives the preparation. To infer
magic from this measurement we must also know whether another
stabilizer has a larger overlap.

\section{Magic generation and energy bounds in SYK}
\label{sec:Magic_KM_state}
At short Euclidean times, the original KM boundary state remains the closest
stabilizer to the Euclidean time-evolved state in Eq.~\eqref{eq:km-normalized-preparation}.
Its overlap therefore determines the initial growth of magic.
Garc\'ia-Garc\'ia, Liu, and Zheng~\cite{GarciaGarcia:2026magic}
studied the same states using fermionic anti-flatness, which measures
deviations from fermionic Gaussianity.

\subsection{Which overlap measures magic?}
Fix the Majorana basis and write $|B\rangle=|B_{\mathbf s}\rangle$.
The angle between normalized states is their Fubini--Study
distance~\cite{WoottersDistance},
\[
d_{\rm FS}(\phi,\psi)=\arccos|\langle\phi|\psi\rangle|.
\]
The quantity that enters magic increases monotonically with this angle,
\[
\mathcal D_{\rm FS}(\phi,\psi)=-\log|\langle\phi|\psi\rangle|^2
=-2\log\!\cos d_{\rm FS}(\phi,\psi).
\]
In the K\"ahler geometry of pure states this function of the angle
is known as Calabi's diastasis~\cite{Calabi:1953}. Minimizing it selects
the stabilizer with the smallest angle to $|\psi\rangle$. In particular,
\begin{equation}
\label{eq:KM-stabilizer-bound}
\mathcal M_{\min}(\psi) = \min_{|\phi\rangle\in\STAB}\mathcal D_{\rm FS}(\phi,\psi)
\le \mathcal D_{\rm FS}(B,\psi) = \mathcal M_B(\psi).
\end{equation}
The min-relative entropy of magic thus measures how far
$|\psi\rangle$ lies from the set of stabilizer states. Equality in
\eqref{eq:KM-stabilizer-bound} holds if and only if $|B\rangle$
is among the stabilizer states closest to $|\psi\rangle$.%
\footnote{For example, take $|B\rangle=|00\rangle$ and
$|\psi\rangle=(|00\rangle+|11\rangle)/\sqrt{2}$.
Both are even-parity stabilizer states, yet
$\mathcal M_B(\psi)=\log 2$ and $\mathcal M_{\min}(\psi)=0$.}
The KM trajectory fixes the state $|\psi\rangle$ at each time.
The reference state $|\phi\rangle$ still ranges over all
stabilizer states, including those outside the trajectory.
Appendix~\ref{app:KM-overlap-geometry} explains how the geometry
restricts to the KM trajectory.

\subsection{How energy fluctuations generate magic}

If the KM boundary state $|B\rangle$ were an energy eigenstate,
Euclidean evolution would simply multiply it by a factor that
cancels upon normalization. When $|B\rangle$ contains components
of different energies, these components acquire different weights.
How much magic does this change generate?

For sufficiently short Euclidean times, we can answer this question
using only the overlap with $|B\rangle$. At $\beta=0$, its squared
overlap with itself is one, while its squared overlap with any other
stabilizer state is at most $1/2$~\cite{GarciaStabilizers}.
At fixed finite $N$, there are only finitely many stabilizer states
up to an overall phase. By continuity, $|B\rangle$ therefore remains
the unique closest stabilizer for sufficiently small $\beta$
(Appendix~\ref{app:closest-stabilizer}). Writing
$|B(\beta)\rangle=|B_{\mathbf s}(\beta)\rangle$, we obtain
\begin{equation}
\label{eq:KM-local-equality}
\begin{aligned}
F_{\rm stab}(|B(\beta)\rangle)
 &=|\langle B|B(\beta)\rangle|^2
 =\frac{Z_{\mathbf s}(\beta/2)^2}{Z_{\mathbf s}(\beta)},\\
\mathcal M_{\min}(|B(\beta)\rangle)
 &=\mathcal M_B(|B(\beta)\rangle)
 =\log Z_{\mathbf s}(\beta)-2\log Z_{\mathbf s}(\beta/2).
\end{aligned}
\end{equation}

To see which part of the evolution reduces the overlap, let
$H=H_{\rm SYK}$ and write $\langle O\rangle_B=\langle B|O|B\rangle$.
Expanding the normalized Euclidean time-evolved state gives
\begin{equation}
 |B(\beta)\rangle
 =|B\rangle-\frac{\beta}{2}
 (H-\langle H\rangle_B)|B\rangle+O(\beta^2).
\end{equation}
Here $O(\beta^2)$ bounds the norm of the remainder as
$\beta\to0$ at fixed $N$ and fixed couplings.
Normalization removes the component of $H|B\rangle$ parallel to
$|B\rangle$. The remaining vector is orthogonal to $|B\rangle$,
and its squared norm is the initial energy variance,
\[
 \bigl\|(H-\langle H\rangle_B)|B\rangle\bigr\|^2
 =\langle H^2\rangle_B-\langle H\rangle_B^2
 \equiv(\Delta H)^2_{\mathbf s}.
\]
The loss of squared overlap is precisely the squared norm of the
component orthogonal to $|B\rangle$. Hence
\begin{equation}
 1-|\langle B|B(\beta)\rangle|^2
 =\bigl\|(\Id-|B\rangle\langle B|)|B(\beta)\rangle\bigr\|^2
 =\frac{\beta^2}{4}(\Delta H)^2_{\mathbf s}+O(\beta^3).
\end{equation}
Using $-\log(1-x)=x+O(x^2)$ in Eq.~\eqref{eq:KM-local-equality},
we find
\begin{equation}
 \mathcal M_{\min}(|B(\beta)\rangle)
 =\frac{\beta^2}{4}(\Delta H)^2_{\mathbf s}+O(\beta^3).
 \label{eq:KM-magic-growth}
\end{equation}
Thus any nonzero energy variance generates positive magic for
sufficiently short nonzero Euclidean times. The larger the variance,
the faster the initial growth.

How far can we follow this growth toward the black hole regime?
At fixed interaction order $p$, Appendix~\ref{app:pair-variance} gives
$\overline{(\Delta H)^2_{\mathbf s}}\simeq NJ^2/p$ at large $N$.
The quadratic term in the disorder-averaged magic therefore becomes
of order unity on the scale
\[
 \frac{N}{4p}(\beta J)^2\sim 1 \qquad\Rightarrow
 \qquad \beta J\sim 2\sqrt{\frac{p}{N}} .
\]

\subsection{Can a stabilizer have the energy of a black hole?}
\label{sec:stabilizer-energy}

A short Euclidean evolution takes the KM state away from
$|B\rangle$. Could a longer preparation bring it close to some
\emph{other} stabilizer by the time it describes a black hole?
If so, that stabilizer would also have to reproduce the high
probability of measuring a low energy in the prepared state.
How large can this probability be if we are free to choose the
stabilizer after learning all the couplings?

We work in ordinary SYK at fixed even $p\geq4$ and keep the
Majorana basis fixed. We measure energy from the infinite-temperature
mean, which vanishes because $H$ is traceless. At low temperatures
the thermal energy lies an amount of order $NJ$ below this
mean~\cite{MaldacenaStanford2016}. We therefore ask about energies
$E\leq-\epsilon NJ$, with $\epsilon>0$ fixed as $N$ grows.

\paragraph{Optimization over all stabilizers.}
For any stabilizer chosen in advance, the disorder average of
$\langle\phi|H|\phi\rangle$ vanishes. This tells us little about
the lowest energy we can attain by choosing among the
$\exp[O(N^2)]$ stabilizers for a given Hamiltonian.
Appendix~\ref{app:stabilizer-energy} shows that, with probability
tending to one over the couplings,
\begin{equation}
 \max_{\phi\in\STAB}|\langle\phi|H|\phi\rangle|
 \leq K_p J\sqrt N ,
 \label{eq:stabilizer-energy-bound}
\end{equation}
where $K_p$ is independent of $N$. Even the stabilizer that
minimizes the energy thus has vanishing energy per Majorana
as $N\to\infty$.

Why does the freedom to choose the stabilizer help so little?
In quartic SYK, for example, only $O(N^2)$ of the $O(N^4)$
interaction terms can have nonzero expectation in a given
stabilizer, since all such terms must commute. The mean energy
of a fixed stabilizer is therefore a Gaussian variable of variance
at most $O(J^2/N)$ over the couplings. The probability that its
magnitude exceeds $aJ\sqrt N$ is at most $2e^{-ca^2N^2}$ for
some $c>0$. Choosing a sufficiently large constant $a$ makes
this probability small enough to sum over all stabilizers.

\paragraph{Low-energy spectral weight of stabilizer states.}
A small mean energy could hide large contributions of opposite
signs. The key estimate in Appendix~\ref{app:stabilizer-energy}
also controls the second moment,
$\langle\phi|H^2|\phi\rangle\leq K_p^2 J^2 N$ for every stabilizer.
Let $\Pi_\epsilon$ project onto all eigenstates with
$E\leq-\epsilon NJ$. Each of these levels contributes at least
$(\epsilon NJ)^2$ times its probability to the second moment.
Hence
\begin{equation}
 \max_{\phi\in\STAB}\langle\phi|\Pi_\epsilon|\phi\rangle
 \leq \frac{\max_{\phi\in\STAB}\langle\phi|H^2|\phi\rangle}
             {(\epsilon NJ)^2}
 \leq \frac{K_p^2}{\epsilon^2 N}.
 \label{eq:stabilizer-low-energy-weight}
\end{equation}
The bound applies to the \emph{total} probability of measuring
any energy in this range, however many levels it contains.

This gives a lower bound on the magic of every pure state
in the entire low-energy subspace. Indeed, for any normalized
superposition $|\psi\rangle$ of these levels,
$\Pi_\epsilon|\psi\rangle=|\psi\rangle$, so Cauchy--Schwarz gives
\[
 |\langle\phi|\psi\rangle|^2
 =|\langle \Pi_\epsilon\phi|\psi\rangle|^2
 \leq\langle\phi|\Pi_\epsilon|\phi\rangle .
\]
Maximizing over the reference stabilizer, we obtain
\begin{equation}
 F_{\rm stab}(\psi)\leq\frac{K_p^2}{\epsilon^2 N},
 \qquad
 \mathcal M_{\min}(\psi)\geq\log N-2\log(K_p/\epsilon).
 \label{eq:low-energy-subspace-magic}
\end{equation}
Even if we choose both the superposition and the stabilizer
after seeing the Hamiltonian, their largest possible squared
overlap vanishes as $N$ grows.

\paragraph{Application to the KM preparation.}
Euclidean evolution suppresses high energies continuously,
so $|B(\beta)\rangle$ can retain some weight above the cutoff.
How much does this affect the conclusion? Suppose the preparation
reaches a mean energy
$E_B(\beta)=-\partial_\beta\log Z_B(\beta)\leq-\epsilon NJ$.
For sufficiently large $N$, $\epsilon NJ>K_pJ\sqrt N$, so
Eq.~\eqref{eq:stabilizer-energy-bound} places the prepared state
below every stabilizer in mean energy. This already implies
strictly positive magic.

To bound how small the overlap with every stabilizer becomes,
we also need information about the energy distribution. Suppose
the standard deviation in the \emph{prepared} state is $O(J\sqrt N)$.
This is an additional assumption, since the variance in
Eq.~\eqref{eq:KM-magic-growth} refers to the bare state $B$.
Under this assumption,
we can bound the overlap by splitting the spectrum at
$-\epsilon NJ/2$, halfway between $-\epsilon NJ$ and zero.
Above this threshold the energy differs
from the KM mean by at least $\epsilon NJ/2$, so Chebyshev's
inequality bounds the total KM probability there by $O(1/N)$.
At or below the threshold, Eq.~\eqref{eq:stabilizer-low-energy-weight}
bounds the total probability for every stabilizer by $O(1/N)$.
Splitting the overlap into these two contributions gives
\[
 |\langle\phi|B(\beta)\rangle|
 \leq \|\Pi_{\epsilon/2}|\phi\rangle\|+\|(\Id-\Pi_{\epsilon/2})|B(\beta)\rangle\|
 =O(N^{-1/2}).
\]
Since the estimate holds for every $\phi\in\STAB$, we obtain
\[
 F_{\rm stab}(|B(\beta)\rangle)=O(1/N),
 \qquad \mathcal M_{\min}(|B(\beta)\rangle)\geq\log N-O(1).
\]
More generally, Eq.~\eqref{eq:energy-fidelity-bound} shows that
a standard deviation of $o(NJ)$ already suffices for the fidelity
to vanish, though the rate can be slower.

Real-time evolution preserves the energy distribution, so the
same lower bound holds at all subsequent times. It leaves open
which stabilizer comes closest and how the magic changes with time.
To follow the phases that energy measurements miss, we now change
the large-$N$ limit. We let $p$ grow with $N$ at fixed
$2p^2/N$ and estimate the transition amplitudes directly.
The fixed-$p$ energy bound is independent of this argument.

\section{Computing magic in double-scaled SYK}
\label{sec:ds-high-temperature}

Even a small overlap with the original KM boundary state can determine magic
if every other stabilizer has a smaller overlap. We establish when
this happens in DSSYK and compute magic from the infinite-temperature
limit ($\beta=0$) to the Schwarzian regime of Section~\ref{sec:schwarzian-overlap}.

\subsection{When does the KM overlap determine magic?}
\label{sec:km-overlap-criterion}

Fix a KM label independently of the couplings. Real-time evolution
of the Euclidean time-evolved state $|B(\beta)\rangle$ gives
\begin{equation}
|B(\beta;t)\rangle =e^{-itH}|B(\beta)\rangle =\frac{e^{-(\beta/2+it)H}|B\rangle} {\sqrt{Z_B(\beta)}}.
\end{equation}
Its squared overlap with the original KM boundary state is
\begin{equation}
F_B(t;\beta) =|\langle B|B(\beta;t)\rangle|^2 =\frac{|Z_B(\beta/2+it)|^2}{Z_B(\beta)},
\label{eq:km-return-probability}
\end{equation}
and its negative logarithm is
\begin{equation}
\mathcal M_B(t;\beta) =-\log F_B(t;\beta).
\label{eq:MB_complex_time_again}
\end{equation}
Measuring all occupations in $|B(\beta;t)\rangle$ yields the original
KM pattern $\mathbf s$ with probability $F_B$. For $\beta>0$,
$F_B(0;\beta)$ can already be small because the reference state
$|B\rangle$ precedes the Euclidean preparation.
Writing $\mathcal M_{\min}(t;\beta)$ for the min-relative entropy
of magic of $|B(\beta;t)\rangle$, Eq.~\eqref{eq:KM-stabilizer-bound}
gives $\mathcal M_{\min}(t;\beta)\leq\mathcal M_B(t;\beta)$.
When does equality hold?

At finite $N$, a useful sufficient test follows from the triangle
inequality. Distinct stabilizer states have Fubini--Study distance at
least $\pi/4$ (Appendix~\ref{app:closest-stabilizer}). A state at distance
less than $\pi/8$ from $B$ is therefore closer to $B$ than to any other
stabilizer state. Equivalently,
\begin{equation}
F_B(t;\beta)>\cos^2\frac{\pi}{8} \quad\Longrightarrow\quad \mathcal M_{\min}(|B(\beta;t)\rangle) =\mathcal M_B(t;\beta).
\label{eq:ds-gap-criterion}
\end{equation}
Below this threshold, we must examine how SYK evolution distributes
amplitudes over the occupation basis.

We let the even interaction order $p$ grow with $N$ so that
$2p^2/N\to\lambda$ with $0<\lambda<\infty$. In this double scaling
limit, disorder averaging pairs the interactions in each moment of
$H$. When each pair is drawn as a chord, every crossing contributes a
factor $q=e^{-\lambda}$~\cite{BINT2019}. Summing the pairings gives
the $q$-Hermite density of states~\cite{GarciaVerbaarschot2017,BINT2019}.

We scale the couplings so that the infinite-temperature spectral
variance has a finite limit,
\begin{equation}
 (\Delta H)_\infty^2=\lim_{\rm DS}2^{-N/2}\overline{\Tr H^2},
 \qquad 0<(\Delta H)_\infty<\infty.
 \label{eq:ds-energy-units}
\end{equation}
Here $\mathrm{DS}$ denotes $N,p\to\infty$ with
$2p^2/N\to\lambda\in(0,\infty)$.
The normalized DSSYK density of states $\rho_q(E)$ vanishes outside $[-E_0,E_0]$.
We use the parametrization of Ref.~\cite{Okuyama:2024baby},
\begin{equation}
E(\theta)=-E_0\cos\theta,\qquad E_0=\frac{2(\Delta H)_\infty}{\sqrt{1-q}},\qquad 0\leq\theta\leq\pi .
\label{eq:ds-energy-spectrum}
\end{equation}
$E_0$ is the spectral half-width. Appendix~\ref{app:ds-overlap}
relates these units to the microscopic coupling $J$.

\paragraph{Self-averaging of the KM amplitude.}
How can we use the DSSYK density of states to compute the overlap
with a specific KM boundary state? For a given Hamiltonian,
$H|E_n\rangle=E_n|E_n\rangle$, the amplitude is
\[
 Z_B(z)=Z_{\mathbf s}(z)
 =\langle B_{\mathbf s}|e^{-zH}|B_{\mathbf s}\rangle
 =\sum_n w_n e^{-zE_n},\qquad
 w_n=|\langle E_n|B_{\mathbf s}\rangle|^2 .
\]
The weights $w_n$ depend on the eigenvectors. Two properties of
the disorder ensemble allow us to compute the amplitude from the
DSSYK density of states. First, changing the sign of one Majorana
flips one KM occupation and reverses the signs of the couplings
that involve that Majorana. The Gaussian ensemble is invariant
under these changes, so every KM label has the same
disorder-averaged amplitude. Summing over the complete KM basis gives
\begin{equation}
 \overline{Z_B(z)}=2^{-N/2}\overline{\Tr e^{-zH}}
 \xrightarrow[\mathrm{DS}]{} Z_q(z)
 :=\int_{-E_0}^{E_0}\rho_q(E)e^{-zE}\,dE .
\end{equation}
The equality holds at finite $N$ for any fixed KM label independent
of the couplings. For a single Hamiltonian the individual weights
can still differ from one eigenstate to another.

Second, the fluctuations about this mean vanish in DSSYK.
Appendix~\ref{app:ds-overlap} proves the sign symmetry and shows
that, for every fixed complex time $z$,
\begin{equation}
 \overline{|Z_B(z)-Z_q(z)|^2}
 =\operatorname{Var}_J[Z_B(z)]
  +|\overline{Z_B(z)}-Z_q(z)|^2
 \xrightarrow[\mathrm{DS}]{}0 .
\end{equation}
The quantity on the left is a disorder average. For an individual
sample, the same estimate gives convergence in probability by
Chebyshev's inequality,
\[
 Z_B(z)\xrightarrow[\mathrm{DS}]{\mathbb P_J}Z_q(z),
 \qquad
 \Pr_J\!\left(|Z_B(z)-Z_q(z)|>\epsilon\right)
 \leq\frac{\overline{|Z_B(z)-Z_q(z)|^2}}{\epsilon^2}
 \xrightarrow[\mathrm{DS}]{}0
\]
for every $\epsilon>0$. Thus the probability of an error larger
than any fixed tolerance vanishes as we take the double-scaling limit.

Applying this result
to the numerator and denominator of Eq.~\eqref{eq:km-return-probability}
in the same realization, and using $Z_q(\beta)>0$, gives
\begin{align}
F_B(t;\beta)&\xrightarrow[\mathrm{DS}]{\mathbb P_J} F_q(t;\beta):=\frac{|Z_q(\beta/2+it)|^2}{Z_q(\beta)},& \mathcal M_q(t;\beta)&:=-\log F_q(t;\beta).
\label{eq:ds-diagnostic}
\end{align}
Wherever $F_q>0$, continuity of the logarithm gives
$\mathcal M_B(t;\beta)\xrightarrow[\mathrm{DS}]{\mathbb P_J}\mathcal M_q(t;\beta)$.
To identify this limit with magic we must still compare the KM
overlap with every competing stabilizer overlap.

\paragraph{Why the original boundary state remains closest.}
When $F_B$ is small, the component orthogonal to $|B\rangle$ has
squared norm $1-F_B$ close to one. How large an overlap can any
other stabilizer have with this component? To compare candidates,
we omit the common normalization and project onto the subspace
orthogonal to $B$ with $\Pi_B^\perp=\Id-|B\rangle\langle B|$.
At $z=\beta/2+it$ this gives
\[
 e^{-zH}|B\rangle=Z_B(z)|B\rangle+\Pi_B^\perp e^{-zH}|B\rangle .
\]
For any other stabilizer state $|\phi\rangle$, the first term contributes
at most $|Z_B(z)|/\sqrt{2}$ to the magnitude of the overlap.
To match $|Z_B(z)|$, the remaining amplitude
$|\langle\phi|\Pi_B^\perp e^{-zH}|B\rangle|$ must therefore be at least
$(1-1/\sqrt{2})|Z_B(z)|$.

The central result of Appendix~\ref{app:uniform-km}
is that, in the double-scaling limit,
\begin{equation}
\max_{\phi\in\STAB}
|\langle\phi|\Pi_B^\perp e^{-zH}|B\rangle|
\xrightarrow[\mathrm{DS}]{\mathbb P_J}0 .
\end{equation}
This result holds even when the component orthogonal
to the original boundary state carries most of the
norm of the evolved state. Indeed,
\begin{equation}
\frac{\|\Pi_B^\perp e^{-zH}|B\rangle\|^2}{Z_B(\beta)}
=1-F_B(t;\beta).
\end{equation}
Thus, even when $F_B\ll1$, no stabilizer state
can have an appreciable overlap with this orthogonal
component in the double-scaling limit.

The physical origin of this suppression can be
understood in the Fock basis. The SYK interactions
distribute the amplitude over a large number of
occupation configurations. A stabilizer state that
is a superposition of only a few Fock states captures
only a small fraction of these contributions.
For a stabilizer state containing many Fock states,
the individual coefficients are small, and the
stabilizer conditions constrain which configurations
can appear in the superposition.
Appendix~\ref{app:uniform-km} makes this argument
quantitative for each fixed power of $H$ and
extends it to the full exponential $e^{-zH}$.

\paragraph{Uniform factorization of stabilizer amplitudes.}
The same estimate tells us how the amplitude changes when we vary the
reference state. For any normalized stabilizer $|\phi\rangle$, write
\begin{equation}
 A_{\phi,B}(z):=\langle\phi|e^{-zH}|B\rangle
 =\langle\phi|B\rangle Z_B(z)+\langle\phi|\Pi_B^\perp e^{-zH}|B\rangle .
 \label{eq:stabilizer-transition}
\end{equation}
Fix a compact set $K$ of complex times. Since $|\langle\phi|B\rangle|\leq1$,
replacing $Z_B(z)$ by $Z_q(z)$ changes the first term by at most
$|Z_B(z)-Z_q(z)|$. The \hyperlink{kmproof-series}{self-averaging estimate}
in Appendix~\ref{app:ds-overlap} shows that this error vanishes
in probability uniformly on $K$.
Equation~\eqref{eq:ds-residual-main} in Appendix~\ref{app:uniform-km}
gives the same control of the second term even after maximizing
its magnitude over all stabilizers. Combining the two bounds gives
\begin{equation}
 \sup_{z\in K}\max_{\phi\in\STAB}
 \big|A_{\phi,B}(z)-\langle\phi|B\rangle Z_q(z)\big|
 \xrightarrow[\mathrm{DS}]{\mathbb P_J}0 .
 \label{eq:stabilizer-amplitude-factorization}
\end{equation}
This estimate allows us to choose the best stabilizer after seeing
the Hamiltonian. It also controls the whole trajectory on $K$, even
if the strongest competitor changes with time.

Suppose $Z_q$ has no zeros on $K$. We can then divide
Eq.~\eqref{eq:stabilizer-transition} by $Z_B(z)$ with probability
tending to one. The largest competing amplitude obeys
\begin{equation}
 \max_{\substack{\phi\in\STAB\\ \phi\ne B}}
 \left|\frac{A_{\phi,B}(z)}{Z_B(z)}\right|^2
 \xrightarrow[\mathrm{DS}]{\mathbb P_J}\frac12 .
 \label{eq:next-stabilizer-ratio}
\end{equation}
Distinct stabilizers have squared overlap at most $1/2$.
An equal superposition of $B$ and a KM
basis state with two occupations flipped attains this bound. It is a Bell pair on those
two modes, with the remaining occupations fixed, and has the same parity
as $B$. The convergence in Eq.~\eqref{eq:next-stabilizer-ratio}
is uniform on $K$. With probability tending to one, $B$ is therefore
uniquely closest throughout $K$. At $z=\beta/2+it$ this gives
\begin{equation}
 \mathcal M_{\min}(|B(\beta;t)\rangle)
 \xrightarrow[\mathrm{DS}]{\mathbb P_J}\mathcal M_q(t;\beta)
 =\log Z_q(\beta)-\log|Z_q(\beta/2+it)|^2 .
 \label{eq:ds-local-magic}
\end{equation}

\paragraph{The gap to the next closest stabilizer.}
In the geometry of Section~\ref{sec:Magic_KM_state}, the factorization
has a simple consequence. Write $|\psi\rangle=|B(\beta;t)\rangle$.
For $|\langle\phi|B\rangle|\geq c$ with any fixed $c>0$, taking the
logarithm of the squared amplitude ratio gives
\begin{equation}
 \mathcal D_{\rm FS}(\phi,\psi)
 =\mathcal D_{\rm FS}(\phi,B)+\mathcal D_{\rm FS}(B,\psi)+o_{\mathbb P_J}(1).
 \label{eq:diastasis-additivity}
\end{equation}
Here $o_{\mathbb P_J}(1)$ denotes an error that vanishes in probability.
This additivity of Calabi's diastasis follows from the dynamics of
DSSYK. It is not a general identity for three pure states.
In particular, Eq.~\eqref{eq:next-stabilizer-ratio} gives
\begin{equation}
 \min_{\substack{\phi\in\STAB\\ \phi\ne B}}\mathcal D_{\rm FS}(\phi,\psi)
 -\mathcal M_{\min}(\psi)
 \xrightarrow[\mathrm{DS}]{\mathbb P_J}\log 2 .
 \label{eq:next-stabilizer-gap}
\end{equation}
The gap remains finite even when the overlap with $B$ is very small.
Appendix~\ref{app:uniform-km} gives the uniform estimates. At a zero of
$Z_q$ the largest stabilizer fidelity tends to zero and the magic diverges.
The argument then ceases to identify the closest stabilizer.

\subsection{Magic generation at high temperatures}
At $\beta=0$ the state starts with exactly zero magic. Can the
Hamiltonian generate magic by real-time evolution alone? The overlap
amplitude is then the Fourier transform of $\rho_q$. Its second
moment fixes the leading growth, and the fourth cumulant gives the
first correction (Appendix~\ref{app:high-temp}),
\begin{equation}
\mathcal M_q(t;0)=(\Delta H)_\infty^2 t^2 +\frac{1-q}{12}(\Delta H)_\infty^4 t^4+O((\Delta H)_\infty^6 t^6).
\label{eq:ds-infinite-temperature}
\end{equation}
A short Euclidean preparation changes both the starting value and
the rate of dephasing. Writing $K_q=\log Z_q$ near the origin and
$\mathcal M_q(t;\beta)=\mathcal M_q(0;\beta)+r_q(\beta)t^2+O(t^4)$,
we find
\begin{align}
\mathcal M_q(0;\beta) &=\frac{(\Delta H)_\infty^2 \beta^2}{4} -\frac{7(1-q)}{192}(\Delta H)_\infty^4 \beta^4+O((\Delta H)_\infty^6 \beta^6),
\label{eq:ds-preparation}\\
r_q(\beta)&=K_q''(\beta/2) =(\Delta H)_\infty^2\left[1-\frac{1-q}{8}(\Delta H)_\infty^2 \beta^2 +O((\Delta H)_\infty^4 \beta^4)\right].
\label{eq:ds-highT-rate}
\end{align}
For each fixed $0<q<1$ and sufficiently small positive $\beta$,
the initial magic increases with $\beta$ while the quadratic
coefficient decreases. The warmer preparation starts with less
magic and generates it faster at short times.
\textit{The leading temperature correction to the coefficient of
$t^2$ comes from the non-Gaussianity of the density of states,
through its negative fourth cumulant.} The coefficient remains
finite as $\beta\to0$. These expansions also hold at $q=0$ by
continuity of the spectral measure. The double-scaling limit
at finite $\lambda>0$ has $q=e^{-\lambda}>0$.

How long does magic continue to grow?
The short-time expansion establishes only the
initial growth. In DSSYK, the finite width of
the energy spectrum allows us to establish
monotonic growth over a finite time interval.

The time dependence of the squared overlap arises
from interference between different energy
eigenstates through factors of
$\cos[(E-E')t]$.
Since the spectrum is supported on $[-E_0,E_0]$,
the maximum energy difference is $2E_0$.
For $0<t<\pi/(2E_0)$, all interference terms
with $E\neq E'$ decrease monotonically, leading
to a decrease in the squared overlap and hence
an increase in magic.
As shown in Appendix~\ref{app:high-temp},
\begin{equation}
\partial_t\mathcal M_q(t;\beta)>0,
\qquad 0<t<\frac{\pi}{2E_0},
\label{eq:ds-growth-interval}
\end{equation}
for any fixed $\beta\geq0$.
This bound gives a sufficient condition for
monotonic growth, which may persist beyond
this interval.

The initial growth rates alone cannot tell us whether the warmer
state ever makes up its initial deficit. At every fixed $0<q<1$
and $0<\beta_A<\beta_B$, destructive interference between the
two spectral edges gives a reversal along a sequence of late
times (Appendix~\ref{app:cross-proof}). This proves the existence
of a crossing without locating the first one. The Schwarzian
limit will allow us to determine its time and prove uniqueness.
For both questions we need the overlap beyond its short-time expansion.

\subsection{Magic growth and the spectral form factor}
\label{sec:km-sff}

The initial growth of magic arises from dephasing between energy
eigenstates. The same interference terms $\cos[(E-E')t]$ enter the
spectral form factor (SFF), a standard probe of spectral correlations
in quantum chaotic systems~\cite{CotlerKM2017SFF}. To follow magic
beyond the initial growth, we need to account for how strongly each
energy eigenstate overlaps with the KM boundary state.

For a fixed realization of $H$, compare the trace with the KM amplitude,
\begin{equation}
 Z(z)=\Tr e^{-zH}=\sum_n e^{-zE_n},\qquad
 Z_B(z)=\sum_n w_n e^{-zE_n},\qquad
 w_n=|\langle E_n|B\rangle|^2 .
\end{equation}
The corresponding normalized spectral form factors at inverse
temperature $u$ are
\begin{equation}
 g_{\rm tr}(t;u)=\frac{|Z(u+it)|^2}{Z(u)^2},\qquad
 g_B(t;u)=\frac{|Z_B(u+it)|^2}{Z_B(u)^2}.
 \label{eq:km-sff}
\end{equation}
In $g_B$, each pair of energy levels carries the additional weight
$w_nw_m$. Thus two Hamiltonians with the same spectrum can give
different KM overlaps.

To isolate the effect of real-time evolution, we divide the squared
overlap by its value immediately after Euclidean preparation.
Equation~\eqref{eq:km-return-probability} then gives
\begin{align}
 \frac{F_B(t;\beta)}{F_B(0;\beta)}
 &=\frac{|Z_B(\beta/2+it)|^2}{Z_B(\beta/2)^2}
 =g_B(t;\beta/2), \label{eq:km-relative-return}\\
 \Delta\mathcal M_B(t;\beta)
 &:=\mathcal M_B(t;\beta)-\mathcal M_B(0;\beta)
 =-\log g_B(t;\beta/2). \label{eq:km-sff-growth}
\end{align}
The argument is $\beta/2$ because only the ket in
$\langle B|e^{-itH}|B(\beta)\rangle$ has evolved in Euclidean time.
In the autocorrelation of $|B(\beta)\rangle$, the bra and ket each
contribute $\beta/2$, so
\[
 |\langle B(\beta)|e^{-itH}|B(\beta)\rangle|^2=g_B(t;\beta).
\]
At $\beta=0$ both expressions reduce to the survival probability
of $|B\rangle$.

These identities hold for each realization at finite $N$.
If $|B\rangle$ is a closest stabilizer at both times, the decay of
$g_B$ directly measures the growth of magic,
\[
 \Delta\mathcal M_{\min}(t;\beta)=-\log g_B(t;\beta/2).
\]
At finite $N$, Eq.~\eqref{eq:ds-gap-criterion} gives a sufficient
condition at each time. In DSSYK, fix $\beta$ and $t$ with
$Z_q(\beta/2+it)\ne0$. Since $Z_q(\beta/2)>0$, we can apply
Eq.~\eqref{eq:next-stabilizer-ratio} at both times. With probability
tending to one, $B$ is uniquely closest at both, so the relation
above holds exactly in the same realization.

In the same limit, the KM amplitude becomes self-averaging
(Appendix~\ref{app:ds-overlap}), so
\begin{equation}
 g_B(t;\beta/2)\xrightarrow[\mathrm{DS}]{\mathbb P_J}
 \frac{Z_q(\beta/2+it)Z_q(\beta/2-it)}{Z_q(\beta/2)^2}.
\end{equation}
Each factor in the numerator is the double-scaling limit of a
separately averaged normalized trace. Their product gives the
disconnected contribution to the SFF in this normalization.
It depends only on the smooth density of states.

In the Schwarzian limit, the universal time dependence of this
product comes from two JT disk amplitudes continued to conjugate
complex times. This gives us a way to compute the growth of magic
from gravity. To decide whether
the warmer state overtakes the colder one, we must also restore the
initial magic of each state, which cancels from Eq.~\eqref{eq:km-sff-growth}.

The fixed-time limit leaves open what happens at times that grow
with $N$. Correlations between energy levels give rise to the ramp
of the ensemble-averaged trace SFF. In Section~\ref{sec:late} we
ask whether these correlations can explain when the two curves for
$\mathcal M_B$, averaged over the even KM basis and disorder,
cross again.

\section{Magic in the Schwarzian limit}
\label{sec:schwarzian-overlap}
By Section~\ref{sec:ds-high-temperature}, the original KM state
remains uniquely closest with probability tending to one in DSSYK
on any fixed compact interval where $Z_q(\beta/2+it)$ does not
vanish. At a zero, the argument
leaves the closest stabilizer undetermined. We now show that in
the Schwarzian limit we can exclude zeros on any prescribed finite
interval of $t/\beta$. This lets us compute the growth of magic
from the Schwarzian partition function $Z_{\rm Sch}$.

\subsection{The Schwarzian limit of the KM amplitude}

We start from the exact identity in Eq.~\eqref{eq:km-sff-growth},
\begin{equation}
 \Delta\mathcal M_B(t;\beta)=-\log
 \frac{|Z_B(\beta/2+it)|^2}{Z_B(\beta/2)^2}.
 \label{eq:Delta_MB_complex_time_again}
\end{equation}
Here $Z_B(z)=\langle B|e^{-zH}|B\rangle$ is a matrix element for a
single realization of the couplings. Its relation to a partition
function follows from the self-averaging established in
Section~\ref{sec:ds-high-temperature}. At fixed complex time,
\[
 Z_B(z)\xrightarrow[\mathrm{DS}]{\mathbb P_J}Z_q(z),
 \qquad Z_q(z)=\lim_{\rm DS}2^{-N/2}\overline{\Tr e^{-zH}}
 =\int_{-E_0}^{E_0}\rho_q(E)e^{-zE}\,dE .
\]
The normalized trace still samples the full DSSYK spectrum. We now
derive its low-energy form at the two complex times entering
Eq.~\eqref{eq:Delta_MB_complex_time_again}.

\paragraph{The lower spectral edge.}
The DSSYK spectrum $E(\theta)=-E_0\cos\theta$ has its lower edge
at $\theta=0$. To resolve the low-energy excitations, we set
$\theta=\lambda k$ and take $\lambda\to0$ at fixed $k$
\cite{BINT2019,BerkoozMamroudDS}. The excitation energy is
\[
 E+E_0=E_0(1-\cos\lambda k)
 \simeq \frac{E_0\lambda^2 k^2}{2}=\frac{k^2}{2C_\lambda}.
\]
This identifies the natural time scale $C_\lambda$. We measure the
inverse temperature and real time in these units,
\begin{equation}
 C_\lambda=\frac{1}{E_0\lambda^2},\qquad
 b=\frac{\beta}{C_\lambda}>0,\qquad s=\frac{t}{C_\lambda}.
 \label{eq:ds-schwarzian-scale}
\end{equation}
At fixed spectral variance, Eq.~\eqref{eq:ds-energy-spectrum} gives
$C_\lambda\sim[2(\Delta H)_\infty\lambda^{3/2}]^{-1}$.
In the energy variable of Fig.~\ref{fig:ds-jt-limits}(b),
$x=C_\lambda(E+E_0)$ tends to $k^2/2$. The thermal trace in
Eq.~\eqref{eq:thermal-edge-variables} weights each excitation by
$e^{-bx}$ relative to the edge. In the KM overlap only the ket
evolves in Euclidean time, for a duration $\beta/2$. Including
the phase acquired in real time therefore gives
\[
 e^{-(\beta/2+it)(E+E_0)}
 =e^{-bx/2}e^{-isx}
 \xrightarrow[\lambda\to0]{b,s,k\ \mathrm{fixed}}
 e^{-bk^2/4}e^{-isk^2/2}.
\]

\paragraph{The order of limits.}
Fix $b>0$ and choose any finite $L>0$. The interval
$|t|\leq L\beta$ corresponds to $|s|\leq Lb$. First take
$N,p\to\infty$ with $2p^2/N\to\lambda\in(0,\infty)$ and fixed
$(\Delta H)_\infty$. At this stage $C_\lambda$ is fixed, so the
entire interval fits within the uniform estimate of
Section~\ref{sec:ds-high-temperature}. We then take $\lambda\to0$
with $b$ and $L$ fixed. The key question is whether $Z_q$ stays
nonzero on the interval for all sufficiently small $\lambda$.

\paragraph{The Schwarzian partition function at complex time.}
Near the lower edge, the DSSYK density of states takes the
Schwarzian form
\[
 \rho_q(E)\,dE\simeq A_\lambda\,\frac{k\sinh(2\pi k)}{2\pi}\,dk .
\]
The factor $A_\lambda$ fixes the normalization of the density near
the lower edge (Appendix~\ref{app:complex-edge}). Measuring energies
from this edge, we define the Schwarzian partition function at
complex time $z$ with $\operatorname{Re}z>0$ by
\begin{equation}
 Z_{\rm Sch}(z)
 :=\int_0^\infty \frac{k\sinh(2\pi k)}{2\pi}\,
 e^{-zk^2/(2C)}\,dk
 =\sqrt{\frac{\pi}{2}}\left(\frac{C}{z}\right)^{3/2}
 \exp\left(\frac{2\pi^2 C}{z}\right).
 \label{eq:sch-physical-z}
\end{equation}
Here $C=C_\lambda$ in DSSYK, and the power is real and positive
for positive real $z$. Restoring the lower edge energy $-E_0$ and
the normalization of the spectral density gives
\begin{equation}
 Z_q(z)=A_\lambda e^{E_0 z} Z_{\rm Sch}(z)[1+o(1)]
 \qquad (\lambda\to0,\quad w=z/C_\lambda\ \text{fixed}).
 \label{eq:ds-sch-matching}
\end{equation}
The Schwarzian partition function thus describes the excitations
that contribute to the KM amplitude at low energies.

\paragraph{Persistence of the closest stabilizer.}
The explicit expression in Eq.~\eqref{eq:sch-physical-z} has
no zeros for $\operatorname{Re}z>0$. At $z=C_\lambda(b/2+is)$ it
depends only on $b$ and $s$, so its modulus has a strictly positive
minimum on $|s|\leq Lb$. The relative error in
Eq.~\eqref{eq:ds-sch-matching} vanishes uniformly on this interval
(Appendix~\ref{app:complex-edge}). Hence $Z_q$ is also nonzero
throughout the interval for all sufficiently small $\lambda$.

Even the largest squared overlap among the competing stabilizers
is only half that of $B$ up to a uniformly vanishing error
[Eq.~\eqref{eq:next-stabilizer-ratio}]. Consequently, for any
fixed $L>0$, the following equality holds with probability tending
to one in the ordered limits,
\[
 \mathcal M_{\min}(t;\beta)=\mathcal M_B(t;\beta)
 \qquad\text{for all } |t|\leq L\beta .
\]
For a typical realization, $B$ therefore remains the unique closest
stabilizer for the entire interval, even when its overlap becomes
small. In particular, the first time another stabilizer matches $B$,
measured in units of $\beta$, diverges in probability
(Appendix~\ref{app:complex-edge}). We obtain no estimate for intervals
whose extent in these units grows with $N$ or $1/\lambda$.

\paragraph{The growth of magic from a single overlap.}
To see precisely what the Schwarzian theory computes, set
$\tau=\beta/2$ and $z=\tau+it$. Equation~\eqref{eq:ds-sch-matching} gives
\[
 \frac{Z_q(z)}{Z_q(\tau)}
 =e^{iE_0t}\frac{Z_{\rm Sch}(z)}{Z_{\rm Sch}(\tau)}[1+o(1)] .
\]
The factor $A_\lambda$ cancels, but the complex amplitude still carries
the phase $e^{iE_0t}$. Taking the squared modulus removes this phase.
The ratio entering Eq.~\eqref{eq:Delta_MB_complex_time_again}
therefore satisfies
\begin{equation}
 \begin{aligned}
 \frac{F_B(t;\beta)}{F_B(0;\beta)}
 &=\left|\frac{Z_B(z)}{Z_B(\tau)}\right|^2
 \xrightarrow[\mathrm{DS}]{\mathbb P_J}
 \left|\frac{Z_q(z)}{Z_q(\tau)}\right|^2\\
 &\xrightarrow[\lambda\to0]{}
 \left|\frac{Z_{\rm Sch}(\beta/2+it)}{Z_{\rm Sch}(\beta/2)}\right|^2 .
 \end{aligned}
 \label{eq:edge-ratio}
\end{equation}
The last ratio depends only on $b$ and $s$, since the arguments in
units of $C_\lambda$ are $b/2+is$ and $b/2$. The Schwarzian partition
function therefore suffices to compute the real-time increase in
magic even though the absolute KM amplitude depends on $A_\lambda$.

\subsection{Classical and quantum contributions to magic growth}

Since $B$ remains closest throughout the interval, the negative
logarithm of Eq.~\eqref{eq:edge-ratio} gives the change in magic
$\Delta\mathcal M_{\min}(t;\beta)
:=\mathcal M_{\min}(t;\beta)-\mathcal M_{\min}(0;\beta)$. Thus
\begin{equation}
 \Delta\mathcal M_{\min}(C_\lambda s;C_\lambda b)
 \xrightarrow[\mathrm{DS}\ \mathrm{then}\ \lambda\to0]{\mathbb P_J}
 \underbrace{\frac32\log\left(1+\frac{4s^2}{b^2}\right)}_{\text{Schwarzian fluctuations}}
 +\underbrace{\frac{8\pi^2}{b}\frac{s^2}{(b/2)^2+s^2}}_{\text{classical saddle}} .
 \label{eq:optimized-ds-growth}
\end{equation}
The two limits are taken in the order shown in
Eq.~\eqref{eq:edge-ratio}. At fixed $\lambda$, the increase
converges in probability to the deterministic DSSYK result.
We then take $\lambda\to0$ at fixed $b$ and $s$.

The two factors in $Z_{\rm Sch}(z)$ give qualitatively different
time dependences. The power $(C/z)^{3/2}$ comes from fluctuations
of the Schwarzian boundary mode~\cite{StanfordWittenSch} and gives
logarithmic growth at large $t/\beta$. The exponential
$\exp(2\pi^2 C/z)$ comes from the classical saddle. Its contribution reaches half of its
asymptotic value at $t=\beta/2$ and approaches $8\pi^2 C_\lambda/\beta$
at large $t/\beta$. A warmer state thus acquires a larger classical
increase in magic on a shorter time scale.

The semiclassical regime requires a further hierarchy. After taking
the Schwarzian limit, we consider $b=\beta/C_\lambda\ll1$ at fixed
nonzero $t/\beta=s/b$. The classical term then dominates because it
scales as $1/b$, while the fluctuation term depends only on $t/\beta$.

\subsection{Magic generated by Euclidean preparation}

To decide whether one state overtakes another, we must compare
their initial magic as well as their subsequent growth. The initial
ordering of $\mathcal M_B$ follows directly from Euclidean evolution
for each realization of the couplings. With $K(u)=\log Z_B(u)$,
$K''(u)$ is the energy variance in $|B(u)\rangle$. Hence
\begin{equation}
 \partial_\beta\mathcal M_B(0;\beta)
 =K'(\beta)-K'(\beta/2)=\int_{\beta/2}^{\beta}K''(u)\,du\ge0 .
 \label{eq:km-initial-monotonicity}
\end{equation}
The inequality is strict for $\beta>0$ if $|B\rangle$ has support
at more than one energy. Longer Euclidean evolution therefore reduces
the overlap with the KM boundary state.

In the ordered limits, $B$ remains closest, so the same ordering
holds for $\mathcal M_{\min}$.

\paragraph{The spectral weight near the lower edge.}
To understand the magnitude of the initial magic, consider the
fraction of the normalized spectrum in a fixed interval
$0\leq x\leq X$ of Fig.~\ref{fig:ds-jt-limits}(b). For $X>0$,
the edge density gives
\begin{equation}
 \int_{-E_0}^{-E_0+X/C_\lambda}\rho_q(E)\,dE
 = A_\lambda\left[
 \int_0^X\frac{\sinh(2\pi\sqrt{2x})}{2\pi}\,dx+o(1)\right].
 \label{eq:edge-window-mass}
\end{equation}
For each fixed $\lambda$, this fraction also gives the limiting
probability of measuring an energy in that interval in the bare
KM state. Indeed, the convergence of its characteristic function
$Z_B(it)$ to $Z_q(it)$ implies weak convergence of its spectral
measure in probability, and the limiting density has no atoms at
the endpoints. Thus $A_\lambda$ sets the scale of the probability.
The integral specifies which window we count.

Euclidean evolution weights these energies smoothly. The ket
contributes a factor $e^{-bx/2}$ relative to the edge, while its
squared norm involves $e^{-bx}$. Substituting
Eq.~\eqref{eq:ds-sch-matching} into the initial fidelity gives
\begin{equation}
 F_q(0;\beta)=\frac{Z_q(\beta/2)^2}{Z_q(\beta)}
 = A_\lambda\frac{Z_{\rm Sch}(\beta/2)^2}{Z_{\rm Sch}(\beta)}
 [1+o(1)] .
 \label{eq:edge-preparation-fidelity}
\end{equation}
The edge energy cancels. Two powers of $A_\lambda$ enter the
numerator and one enters the normalization, leaving one power
in the fidelity. At fixed $b$ the remaining ratio is finite and
positive. Since $B$ remains closest, we obtain in the ordered limits
\begin{equation}
 \mathcal M_{\min}(0;\beta)
 =-\log A_\lambda
 +\frac32\log b-\log\!\left(8\sqrt{\pi/2}\right)
 -\frac{6\pi^2}{b}+o_{\mathbb P_J}(1).
 \label{eq:edge-preparation-magic}
\end{equation}
Appendix~\ref{app:complex-edge} shows that
$-\log A_\lambda\sim\pi^2/(2\lambda)$. The leading magic thus
measures how little weight the initial state assigns to the energies
selected by the preparation. The profile of the Euclidean filter
determines the finite temperature dependence.

\paragraph{Temperature dependence and the onset of dephasing.}
The common divergent term cancels when we compare two preparations.
For $0<b_A<b_B$, the colder state
starts with more magic by a finite amount,
\begin{equation}
 \begin{aligned}
 &\mathcal M_{\min}(0;C_\lambda b_B)-\mathcal M_{\min}(0;C_\lambda b_A)\\
 &\qquad \xrightarrow[\mathrm{DS}\ \mathrm{then}\ \lambda\to0]{\mathbb P_J} \frac32\log\frac{b_B}{b_A}
 +6\pi^2\left(\frac1{b_A}-\frac1{b_B}\right).
 \end{aligned}
 \label{eq:initial-magic-lead}
\end{equation}
Appendix~\ref{app:complex-edge} gives the derivation.

The warmer state, however, dephases faster. In the KM amplitude
each energy carries the weight $e^{-\beta E/2}$. The coefficient of
$t^2$ in $\Delta\mathcal M_B$ is therefore the energy variance
$K''(\beta/2)$. For the optimized magic we can read off the
corresponding coefficient directly from the Schwarzian expression
\eqref{eq:optimized-ds-growth}. In physical units, with $C=C_\lambda$,
we find
\begin{equation}
 \Delta\mathcal M_{\min}(t;\beta)
 =r(\beta)t^2+O(t^4),\qquad
 r(\beta)=\frac{6}{\beta^2}+\frac{32\pi^2 C}{\beta^3}.
 \label{eq:sch-km-rate}
\end{equation}
Both terms increase with temperature. In Section~\ref{sec:Mpemba}
we use the full time dependence to show that the warmer state
overtakes the colder one exactly once.

The optimization over all stabilizers has thus reduced to a
single Schwarzian amplitude. How is this simplification realized
in gravity?

\section[Gravitational interpretation of magic]{Gravitational interpretation of magic}
\label{sec:Holographic_magic}

We propose that the bulk geometry determines the time dependence
common to the stabilizer amplitudes, while the choice of reference
stabilizer fixes an internal state of an end-of-the-world (EOW) brane.
In this picture, maximizing the overlap selects the brane state
that matches the KM boundary condition used in the preparation.

We first explain how the microscopic amplitudes motivate this
picture. We then use the JT disk action at complex time to compute
the classical growth of magic and show why its magnitude is set by
the black hole entropy above extremality.

\subsection{Stabilizer optimization and EOW brane states}
\label{sec:eow-stabilizers}

In $A_{\phi,B}(z)=\langle\phi|e^{-zH}|B\rangle$, the preparation
fixes $|B\rangle$ and the optimization varies the reference bra
$\langle\phi|$. Combining Eqs.~\eqref{eq:stabilizer-amplitude-factorization}
and~\eqref{eq:ds-sch-matching} at $z=\beta/2+it=C_\lambda w$ gives
the microscopic factorization below. The labels under the two
factors indicate our proposed gravitational interpretation.
\begin{equation}
 A_{\phi,B}(z)=A_\lambda e^{E_0z}
 \Bigl[\underbrace{\langle\phi|B\rangle}_{\text{EOW brane internal states}}
 +o_{\mathbb P_J}(1)\Bigr]
 \underbrace{Z_{\rm Sch}(z)}_{\text{common bulk geometry}} .
 \label{eq:stabilizer-sch-factor}
\end{equation}
In the ordered limits of Section~\ref{sec:schwarzian-overlap},
the error in brackets vanishes in probability uniformly over all
stabilizers and on compact subsets of $\operatorname{Re}w>0$.
This uniformity allows us to compare all references even when
the common amplitude is small. For $\langle\phi|B\rangle=0$ the
leading term vanishes, and the formula gives no relative estimate
for that particular amplitude.

We propose that the orthonormal KM basis corresponds to
orthonormal internal states of an EOW brane of fixed tension.
A stabilizer $|\phi\rangle=\sum_{\mathbf s'}c_{\mathbf s'}
|B_{\mathbf s'}\rangle$ then specifies the same superposition of
brane states. If the brane preserves each label and propagates them
identically, the internal overlap with the state fixed by the
preparation $B=B_{\mathbf s}$ is $c_{\mathbf s}^*=\langle\phi|B\rangle$.
A similar factorization appears in the disk amplitudes of
Penington et al.~\cite{PSSYbrane}.

The internal overlap fixes which stabilizer maximizes the amplitude.
The time dependence requires a second piece of information, the
weight with which the brane couples to each energy. To see the
distinction, remove the microscopic factor $A_\lambda e^{E_0z}$
from Eq.~\eqref{eq:stabilizer-sch-factor} and denote the leading
term by
\[
 A_{\phi,B}^{\rm disk}(z)
 :=\langle\phi|B\rangle Z_{\rm Sch}(z).
\]
A brane of finite tension $\mu$ can give a different common
function of time. Appendix~\ref{app:clifford-defect-optimization}
shows how its amplitude $A_{\phi,B}^{\mathrm{disk},\mu}(z)$
reproduces the expression above, up to a constant normalization,
when the spectral weight becomes independent of energy over the
relevant range. The microscopic derivation of
Eq.~\eqref{eq:stabilizer-sch-factor} needs no assumption about a brane.

For the universal disk amplitude, the optimization reduces to
\begin{equation}
 \min_{\phi\in\STAB}\bigl[-\log|A_{\phi,B}^{\rm disk}(z)|^2\bigr]
 =-\log|Z_{\rm Sch}(z)|^2
 +\underbrace{\min_{\phi\in\STAB}
 \bigl[-\log|\langle\phi|B\rangle|^2\bigr]}_{=\,0}.
 \label{eq:eow-optimization}
\end{equation}
Since $B$ is itself a stabilizer, the maximum overlap is attained
when the internal states at the two endpoints coincide. In this
picture, the gravitational saddle determines the common bulk
geometry, while stabilizer optimization selects the internal state
of the brane. A microscopic derivation of the proposed identification
of KM labels with brane states remains open.

Restoring the microscopic factor and normalizing the ket adds
$\log Z_{\rm Sch}(\beta)-\log A_\lambda$ to the right-hand side of
Eq.~\eqref{eq:eow-optimization} at leading order
[Eq.~\eqref{eq:shifted-optimized}]. This term cancels between $0$
and $t$ at fixed $\beta$. The real-time growth of magic therefore
depends only on the common disk action and its quantum fluctuations.

\subsection{Magic and the on-shell action of JT gravity}
\label{sec:jt-disk-action}

We now compute the classical growth of the min-relative entropy
of magic from the on-shell JT disk action. The result of
Section~\ref{sec:schwarzian-overlap} lets us follow this growth for
any finite $t/\beta$ using the same reference state $|B\rangle$.
Throughout this calculation the Schwarzian limit follows double
scaling, with $\beta/C_\lambda>0$ fixed.

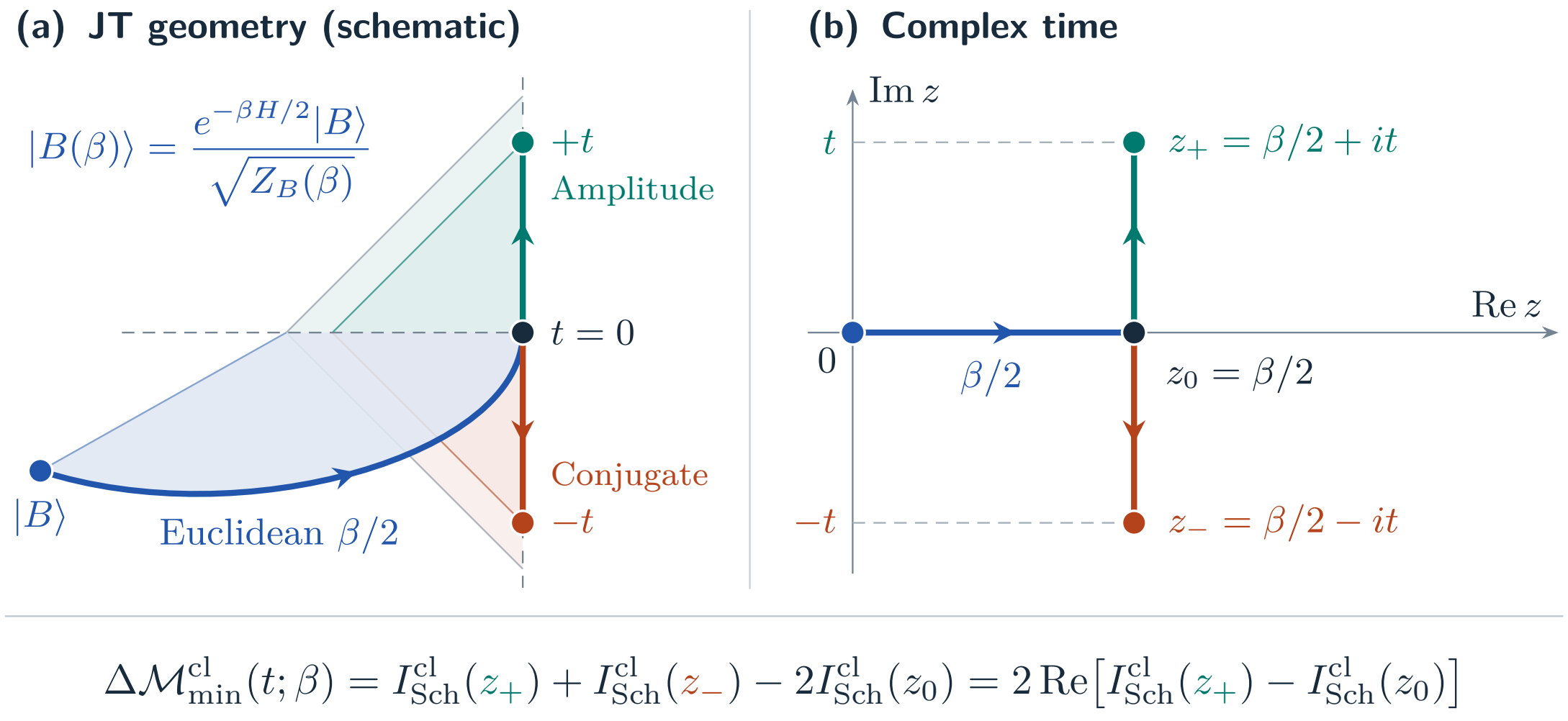
\begin{figure}[tbp]
\centering
\resizebox{.98\linewidth}{!}{\definecolor{ink}{HTML}{182B3C}
\definecolor{eu}{HTML}{2256AC}
\definecolor{plus}{HTML}{00796E}
\definecolor{minus}{HTML}{B4431C}
\definecolor{guide}{HTML}{748493}
\begin{tikzpicture}[font=\fontsize{9}{11}\selectfont,text=ink,draw=ink,
  arr/.style={line width=1.45pt,postaction={decorate},
    decoration={markings,mark=at position .58 with {\arrow{Stealth[length=5.4pt,width=5.4pt]}}}},
  dot/.style={circle,inner sep=0pt,minimum size=5.8pt,fill=#1,draw=white,line width=.6pt},
  axis/.style={guide,thin,-{Stealth[length=4pt]}},
  panel/.style={font=\sffamily\bfseries\fontsize{9}{11}\selectfont,anchor=west}]
\node[panel] at (-.1,2.57) {(a)\enspace JT geometry (schematic)};
\node[panel] at (6.6,2.57) {(b)\enspace Complex time};
\draw[guide!38] (6.25,2.73)--(6.25,-2.17);
\node[anchor=west,text=eu] at (.00,1.52) {$\displaystyle |B(\beta)\rangle=\frac{e^{-\beta H/2}|B\rangle}{\sqrt{Z_B(\beta)}}$};
\coordinate (O) at (4.33,0);
\coordinate (P) at (4.33,1.61);
\coordinate (M) at (4.33,-1.61);
\coordinate (B) at (.25,-1.17);
\coordinate (H) at (2.33,0);
\fill[plus!8] (H)--(4.33,2)--(O)--cycle;
\fill[minus!8] (H)--(4.33,-2)--(O)--cycle;
\fill[plus!12] (2.72,0)--(P)--(O)--cycle;
\fill[minus!11] (2.72,0)--(M)--(O)--cycle;
\draw[guide!60,thin] (4.33,2)--(H)--(4.33,-2);
\draw[plus!68,thin] (2.72,0)--(P);
\draw[minus!65,thin] (2.72,0)--(M);
\fill[eu!14,opacity=.87] (H)--(B) .. controls (1.95,-1.72) and (4.33,-1.04) .. (O)--cycle;
\draw[eu!55,thin] (B)--(H);
\draw[guide,densely dashed] (.94,0)--(O);
\draw[guide,dashed] (4.33,2.16)--(4.33,-2.16);
\draw[eu,arr] (B) .. controls (1.95,-1.72) and (4.33,-1.04) .. (O);
\draw[plus,arr] (O)--(P);
\draw[minus,arr] (O)--(M);
\node[dot=eu] at (B) {};
\node[dot=ink] at (O) {};
\node[dot=plus] at (P) {};
\node[dot=minus] at (M) {};
\node[below,text=eu] at (.25,-1.27) {$|B\rangle$};
\node[text=eu,below] at (2.27,-1.42) {Euclidean $\beta/2$};
\node[right] at (4.43,0) {$t=0$};
\node[plus,right] at (4.43,1.61) {$+t$};
\node[minus,right] at (4.43,-1.61) {$-t$};
\node[plus,anchor=west,font=\fontsize{8}{9.5}\selectfont] at (4.43,1.20) {Amplitude};
\node[minus,anchor=west,font=\fontsize{8}{9.5}\selectfont] at (4.43,-1.22) {Conjugate};
\begin{scope}[shift={(7.12,0)}]
\draw[axis] (-.38,0)--(5.97,0) node[above left,text=ink] {$\operatorname{Re}z$};
\draw[axis] (0,-2.04)--(0,2.06) node[right,text=ink] {$\operatorname{Im}z$};
\foreach \y in {-1.61,1.61}{\draw[guide!65,densely dashed] (0,\y)--(2.38,\y);}
\draw[arr,eu] (0,0)--(2.38,0);
\draw[arr,plus] (2.38,0)--(2.38,1.61);
\draw[arr,minus] (2.38,0)--(2.38,-1.61);
\node[dot=eu] at (0,0) {};
\node[dot=ink] at (2.38,0) {};
\node[dot=plus] at (2.38,1.61) {};
\node[dot=minus] at (2.38,-1.61) {};
\node[below left] at (0,0) {$0$};
\node[below,text=eu] at (1.17,-.09) {$\beta/2$};
\node[left,plus] at (0,1.61) {$t$};
\node[left,minus] at (0,-1.61) {$-t$};
\node[right,plus] at (2.53,1.61) {$z_+=\beta/2+it$};
\node[right,minus] at (2.53,-1.61) {$z_-=\beta/2-it$};
\node[below right] at (2.51,-.06) {$z_0=\beta/2$};
\end{scope}
\draw[guide!45] (-.05,-2.4)--(13.13,-2.4);
\node[font=\fontsize{10}{12}\selectfont] at (6.54,-2.96) {$\displaystyle
\Delta\mathcal M_{\min}^{\rm cl}(t;\beta)
= I_{\rm Sch}^{\rm cl}({\color{plus}z_+})+
 I_{\rm Sch}^{\rm cl}({\color{minus}z_-})-
 2 I_{\rm Sch}^{\rm cl}(z_0)
=2\,{\rm Re}\!\left[I_{\rm Sch}^{\rm cl}({\color{plus}z_+})-I_{\rm Sch}^{\rm cl}(z_0)\right]$};
\end{tikzpicture}}
\caption{\textbf{Magic = Complexified Action:} In the Schwarzian limit of
DSSYK, the classical increase in magic equals twice the real part
of the change in the on-shell JT disk action from $z_0=\beta/2$
to $z_+=\beta/2+it$.
(a) The KM ket evolves for $\beta/2$ in Euclidean time and for $t$
in real time, while the reference bra $\langle B|$ remains fixed.
(b) The squared overlap involves two disk amplitudes at conjugate
complex boundary lengths $z_\pm=\beta/2\pm it$.}
\label{fig:bulkaction}
\end{figure}

Only the ket undergoes Euclidean evolution, so the overlap
involves $z=\tau+it$ with $\tau=\beta/2$ (Fig.~\ref{fig:bulkaction}).
On the event that $B$ remains closest throughout the chosen
interval, dividing the stabilizer fidelity at $t$ by its initial
value cancels the normalization of the ket and gives
\[
 \Delta\mathcal M_{\min}(t;\beta)
 =-\log\left|\frac{Z_B(z)}{Z_B(\tau)}\right|^2
 \simeq-\log\left|\frac{Z_{\rm Sch}(z)}{Z_{\rm Sch}(\tau)}\right|^2 .
\]
The equality is exact on this event, whose probability tends
to one. The Schwarzian approximation follows uniformly on the
interval from Eq.~\eqref{eq:edge-ratio}. The normalization of the spectral density cancels,
and the lower edge energy contributes only a phase.

The standard JT disk computes the universal Schwarzian factor.
This calculation is independent of the proposed identification of
KM labels with brane states. A derivation with an explicit EOW brane
would also have to show that the brane preserves the required spectral
weight over the relevant energies
(Appendix~\ref{app:clifford-defect-optimization}).

\paragraph{From the JT action to the Schwarzian saddle.}
We first take the renormalized boundary length $\tau$ to be real
and positive. In units of the AdS radius, the Euclidean JT action
on a disk $M_\tau$ with a smooth boundary is~\cite{Teitelboim1983,Jackiw1985,MaldacenaStanfordYang2016}
\[
 I_{\rm JT}
 =-S_{\rm top}-\frac{1}{16\pi G_N}\int_{M_\tau}d^2x\,\sqrt g\,\Phi(R+2)
 -\frac{1}{8\pi G_N}\int_{\partial M_\tau}du\,\sqrt h\,\Phi(K-1).
\]
Here $G_N$ is Newton's constant, $h$ is the induced metric on the
cutoff boundary, and $K$ is its extrinsic curvature with respect to
the outward normal. The topological term $I_{\rm top}(M)=-S_{\rm top}\chi(M)$
reduces to $-S_{\rm top}$ on the disk, whose Euler characteristic
is one. Varying the dilaton $\Phi$ sets
$R=-2$, so the bulk integral vanishes on shell.

With $\sqrt h=1/\epsilon$ and $\Phi|_{\partial M_\tau}=\Phi_r/\epsilon$
and constant $\Phi_r$, the boundary curve with Poincar\'e time
$f(u)$ has
$K=1+\epsilon^2\{f,u\}+O(\epsilon^4)$, where
$\{f,u\}=f^{\prime\prime\prime}/f'-\tfrac32(f''/f')^2$ is the Schwarzian derivative.
The counterterm cancels the leading divergence, leaving~\cite[Eqs.~(3.13)--(3.15)]{MaldacenaStanfordYang2016}
\[
 I_{\rm JT}[f]=-S_{\rm top}-C\int_0^\tau du\,\{f,u\},
 \qquad C=\frac{\Phi_r}{8\pi G_N}.
\]
On the thermal saddle $f(u)=\tan(\pi u/\tau)$, the Schwarzian
derivative is constant, $\{f,u\}=2\pi^2/\tau^2$. Thus
$I_{\rm JT}^{\rm os}(M_\tau)=-S_{\rm top}-2\pi^2 C/\tau$.

\paragraph{Continuation to complex time.}
The spectral integral in Eq.~\eqref{eq:sch-physical-z} is
holomorphic for $\operatorname{Re}z>0$. We can therefore continue
the disk partition function from positive $\tau$ to $\tau\pm it$.
For the classical action this gives
\begin{equation}
 I_{\rm JT}^{\rm os}(M_z)=-S_{\rm top}+I_{\rm Sch}^{\rm cl}(z),
 \qquad I_{\rm Sch}^{\rm cl}(z)=-\frac{2\pi^2 C}{z}.
 \label{eq:Sch_action_complex_z}
\end{equation}
Here $M_z$ denotes the analytic continuation of the Euclidean disk
to boundary length $z$. The factor $e^{S_{\rm top}}$ cancels between the
disk amplitudes at $z$ and $\tau$. In our normalization the remaining
Schwarzian partition function is~\cite{StanfordWittenSch}
\[
 Z_{\rm Sch}(z)=\sqrt{\frac{\pi}{2}}\left(\frac{C}{z}\right)^{3/2}
 e^{-I_{\rm Sch}^{\rm cl}(z)} .
\]
We choose the branch of $z^{-3/2}$ that is positive for real
$z>0$. The prefactor gives the one-loop term
$\tfrac32\log(1+4t^2/\beta^2)$ in Eq.~\eqref{eq:optimized-ds-growth}.

The squared modulus pairs the action at $z$ with its complex
conjugate at $\bar z$. Taking the negative logarithm therefore gives
\begin{equation}
 \Delta\mathcal M_{\min}^{\rm cl}(t;\beta)
 =2\,\operatorname{Re}\!\left[
 I_{\rm JT}^{\rm os}(M_{\tau+it})-I_{\rm JT}^{\rm os}(M_\tau)
 \right]_{\rm univ},
 \label{eq:magic_as_complex_JT_action}
\end{equation}
where the subscript denotes the universal Schwarzian contribution.
Using $\operatorname{Re}(1/z)=\tau/(\tau^2+t^2)$ and $\tau=\beta/2$,
we obtain
\begin{equation}
 \Delta\mathcal M_{\min}^{\rm cl}(t;\beta)
 =4\pi^2 C\left(\frac{1}{\tau}-\frac{\tau}{\tau^2+t^2}\right)
 =\frac{8\pi^2 C}{\beta}\frac{t^2}{(\beta/2)^2+t^2}.
 \label{eq:classical_magic_growth_beta}
\end{equation}
As $t/\beta$ grows, $\operatorname{Re}(1/z)$ tends to zero. The
classical increase thus approaches $-2I_{\rm Sch}^{\rm cl}(\tau)$.

Equation~\eqref{eq:classical_magic_growth_beta} reproduces
the classical term in Eq.~\eqref{eq:optimized-ds-growth}. It gives
the leading growth of magic for $C/\beta\gg1$ at fixed nonzero
$t/\beta$.

\paragraph{Comparison with complexity $=$ action in JT gravity.}
\label{sec:jt-ca-comparison}
Equation~\eqref{eq:magic_as_complex_JT_action} resembles the
complexity $=$ action proposal~\cite{Brown:2015bva,Brown:2015lvg}.
In that proposal the change in circuit complexity is given, in
units with $\hbar=1$, by
\[
 \Delta\mathcal C_A(t)
 =\frac{I_{\rm WDW}(t)-I_{\rm WDW}(0)}{\pi},
\]
where $I_{\rm WDW}(t)$ is the Lorentzian action of the
Wheeler--DeWitt (WDW) patch anchored at the chosen boundary times.
Advancing the boundary times changes the region of spacetime over
which the action is evaluated. For the KM overlap, time enters
through the complex boundary length of the disk. The logarithm
of the squared overlap fixes both the real part and the factor of
two in Eq.~\eqref{eq:magic_as_complex_JT_action}.

In conventional JT gravity both classical rates vanish at late
times~\cite{BrownMissingGates,Goto:2018iay}. How they vanish is
instructive. For the two-sided black hole, Goto, Marrochio, Myers,
Queimada, and Yoshida found that the WDW rate generically approaches
zero from below [Eq.~(4.21) of Ref.~\cite{Goto:2018iay}]. Denoting
their boundary time by $t_{\rm WDW}$ and their black hole temperature
by $T_{\rm JT}$, we can compare their result with the derivative
of Eq.~\eqref{eq:classical_magic_growth_beta},
\begin{align}
 \frac{d\mathcal C_A^{\rm JT}}{dt_{\rm WDW}}
 &\sim -\kappa (T_{\rm JT}t_{\rm WDW})e^{-2\pi T_{\rm JT}t_{\rm WDW}}, \nonumber\\
\frac{d\Delta\mathcal M_{\min}^{\rm cl}}{dt}
 &=\frac{64\pi^2 C\beta t}{(\beta^2+4t^2)^2}
 \sim \frac{4\pi^2 C\beta}{t^3}.
 \label{eq:jt-ca-rates}
\end{align}
Here $\kappa>0$ is a constant with units of inverse time.
The WDW complexity approaches its asymptote exponentially from
above, while the classical increase in magic approaches its asymptote
algebraically from below. No constant rescaling of time can relate
these two laws.

\paragraph{Applicability to ordinary SYK.}
At fixed even $p\geq4$, a negative limiting energy density
requires magic (Section~\ref{sec:stabilizer-energy}). Extending the
disk prediction for its growth to this regime requires two checks.
First, the KM amplitude at complex time must reproduce the
Schwarzian prediction for $\Delta\mathcal M_B$ to the desired
accuracy. Second, we must control how much stabilizer optimization
changes this increase. For the leading classical term at fixed
nonzero $t/\beta$, it suffices that the gap
$\mathcal M_B-\mathcal M_{\min}$ change by $o(C/\beta)$ between
$0$ and $t$, where $C\simeq\alpha_S(p)N/J$
[Eq.~\eqref{eq:fixed-gap-change}]. This allows the closest
stabilizer to change. Appendix~\ref{app:sch-km} explains why
both checks remain open in the low-temperature regime of ordinary SYK.

\subsection{Magic and black hole entropy}
\label{sec:jt-entropy}

Euclidean preparation changes the probabilities of the occupied energy levels.
Real-time evolution preserves those probabilities and changes the
relative phases. We can separate these effects in a single expression
for the optimized magic. Set $C=C_\lambda$ and $z=\beta/2+it$.
In the ordered limits, Eqs.~\eqref{eq:edge-preparation-fidelity}
and~\eqref{eq:edge-ratio} give
\begin{equation}
\begin{aligned}
 \mathcal M_{\min}(t;\beta)
 &=
 \underbrace{-\log A_\lambda+
 \log\frac{Z_{\rm Sch}(\beta)}{Z_{\rm Sch}(\beta/2)^2}}
 _{\text{Euclidean preparation}}\\
 &\quad
 \underbrace{-\log\left|
 \frac{Z_{\rm Sch}(z)}{Z_{\rm Sch}(\beta/2)}\right|^2}
 _{\text{real-time increase}}
 +o_{\mathbb P_J}(1).
\end{aligned}
\label{eq:preparation-and-dephasing}
\end{equation}
The preparation term retains the small spectral weight of the edge.
The real-time term compares two overlaps with exactly the same energy
weights. Their common normalization cancels, so the disk can predict
the increase without knowing what fraction of the microscopic
spectrum lies near the edge.

\paragraph{The entropy scale of preparation.}
In a Hilbert space of dimension $d=2^{N/2}$, an energy window
containing a fraction $f$ of the states has a logarithmic state
count $\log d+\log f$. Selecting that window reduces the logarithm
of the number of available states by $-\log f$. By
Eq.~\eqref{eq:edge-window-mass}, this reduction is
$-\log A_\lambda+O(1)$ for any fixed $X>0$. A smooth Euclidean
preparation gives the same leading term in the magic. The KM state
remains pure throughout, so its von Neumann entropy stays zero.

We can compare this reduction in state count with the thermodynamics
of ordinary SYK. Let $S_{\rm th}(\beta)$ denote its thermal entropy.
At fixed $p$, define the residual entropy per Majorana by taking the
thermodynamic limit before the zero-temperature limit,
\begin{equation}
 s_0(p):=\lim_{\beta J\to\infty}\lim_{N\to\infty}
 \frac{S_{\rm th}(\beta)}{N}.
 \label{eq:syk-residual-density}
\end{equation}
Write $S_0=N s_0(p)$ for the extensive residual
entropy and $S_\infty=\log d$ for the infinite-temperature entropy.
At large $p$ we have~\cite[Eq.~(2.33)]{MaldacenaStanford2016}
\begin{equation}
 \frac{S_\infty-S_0}{N}
 =\frac{\log 2}{2}-s_0(p)
 =\frac{\pi^2}{4p^2}+O(p^{-3}).
 \label{eq:residual-deficit}
\end{equation}
Comparing with Eq.~\eqref{eq:edge-weight-leading} gives the
relation announced in Eq.~\eqref{eq:intro-preparation-entropy},
\[
 \underbrace{\mathcal M_{\min}(0;\beta)}_{\text{Schwarzian limit of DSSYK}}
 \sim \frac{\pi^2}{2\lambda}
 =\frac{\pi^2 N}{4p^2}
 \sim \underbrace{S_\infty-S_0}_{\text{large-}p\text{ SYK}} .
\]
This leading-order agreement involves only the microscopic
residual entropy $S_0$. It leaves the subleading edge normalization
and the optimized magic at fixed $p$ undetermined.

Matching the JT disk partition function to the low-temperature
partition function of SYK would identify the extremal black hole
entropy $S_{\rm top}$ with $S_0$ at leading order in $N$.
We keep the symbols distinct because the real-time growth of magic
is independent of this identification.

\paragraph{The entropy scale of dephasing.}
The squared norm of $e^{-\beta H/2}|B\rangle$ is $Z_B(\beta)$.
The bra and ket each supply a Euclidean interval of length $\beta/2$.
The thermal correlators in Eq.~\eqref{eq:km-thermal-diagonal}
identify $\beta$ as the inverse temperature of the black hole.
With energies measured from extremality,
Eq.~\eqref{eq:Sch_action_complex_z} gives
\begin{equation}
 \log Z_{\rm disk}^{\rm cl}(\beta)=S_{\rm top}+\frac{2\pi^2 C}{\beta},
 \qquad
 S_{\rm cl}(\beta)=(1-\beta\partial_\beta)
 \log Z_{\rm disk}^{\rm cl}(\beta)=S_{\rm top}+\frac{4\pi^2 C}{\beta}.
\end{equation}
The overlap with the bare KM state contains just one Euclidean
interval of length $\beta/2$. Consequently, the temperature-dependent
classical contribution to preparation is
\begin{equation}
 \frac{2\pi^2 C}{\beta}-2\frac{2\pi^2 C}{\beta/2}
 =-\frac32\bigl[S_{\rm cl}(\beta)-S_{\rm top}\bigr].
 \label{eq:entropy-preparation-offset}
\end{equation}
A warmer preparation samples more of the spectrum and thus
requires less magic at this order.
It is only one term in the positive total magic.

Continuing the overlap to $\beta/2+it$ changes the real part of
the disk action. Equation~\eqref{eq:classical_magic_growth_beta}
then gives
\begin{equation}
 \Delta\mathcal M_{\min}^{\rm cl}(t;\beta)
 =2\bigl[S_{\rm cl}(\beta)-S_{\rm top}\bigr]\frac{t^2}{(\beta/2)^2+t^2}.
\end{equation}
Taking $t/\beta\to\infty$ in this function after double scaling
and the Schwarzian limit yields
\begin{equation}
 \lim_{t/\beta\to\infty}\Delta\mathcal M_{\min}^{\rm cl}(t;\beta)
 =\frac{8\pi^2 C}{\beta}
 =2\bigl[S_{\rm cl}(\beta)-S_{\rm top}\bigr]
 =S_{\rm cl}(\beta/2)-S_{\rm top} .
 \label{eq:jt-overlap-entropy-limit}
\end{equation}
The last equality follows from the $1/\beta$ dependence of the
entropy above extremality. Only the classical term saturates.
The fluctuation term $\tfrac32\log(1+4t^2/\beta^2)$ continues
to grow in the continuum theory. This limit gives no prediction
for the finite-$N$ plateau.

\paragraph{The information geometry encoded in magic.}
We have used the JT disk to predict the time dependence of magic.
What geometry can we recover by varying the preparation time and
the real time independently? The answer involves the full magic,
since subtracting its initial value removes a function of $\beta$
that contributes to the metric.
On any region where the same stabilizer
stays closest, taking a mixed derivative of the optimized magic
removes the reference overlap and gives the Fubini--Study metric
of the KM states. For $z=\beta/2+it$,
\begin{equation}
 g_{z\bar z}=\partial_z\partial_{\bar z}\mathcal M_{\min}.
\end{equation}
The uniform persistence of $B$ makes this relation applicable along
each fixed finite interval of $t/\beta$ in the ordered limits.
In particular, the divergent preparation constant drops out.
Appendix~\ref{app:KM-overlap-geometry} derives the scalar curvature
of the resulting metric. At classical order,
\begin{equation}
 \mathcal R_{\rm FS}^{\rm cl}(\beta)
 =-\frac{12}{S_{\rm cl}(\beta)-S_{\rm top}},\qquad
 \mathcal R_{\rm FS}^{\rm cl}(\beta)
 \lim_{t/\beta\to\infty}\Delta\mathcal M_{\min}^{\rm cl}(t;\beta)=-24 .
\end{equation}
\textit{Magic determines the local information geometry of the KM
states, while the black hole entropy above extremality fixes both
its classical curvature and the scale of magic growth.}
A warmer black hole has a larger entropy, so its information
curvature is smaller in magnitude and its classical gain in magic
is larger. The curvature here belongs to a family of boundary
states. The JT spacetime itself has constant negative curvature.

The same entropy above extremality thus enters twice. Its coefficient
in the temperature-dependent classical magic starts at $-3/2$.
Dephasing adds $2$ in the large-$t/\beta$ limit, leaving $+1/2$.
A warmer black hole starts with less magic and eventually gains
more than enough to erase that disadvantage. We now determine
when the two curves cross.

\section{The Mpemba effect in magic generation}
\label{sec:Mpemba}
The warmer black hole starts with less magic. Its larger entropy
above extremality also gives it a larger gain from dephasing,
enough to overtake the colder black hole. This reversal is the
nonstabilizerness Mpemba effect~\cite{Xiao:2026mpemba}. It means
that a preparation with less initial magic can reach a common
target sooner under the same Hamiltonian.

At fixed $0<q<1$, interference between the two spectral edges
establishes a reversal in DSSYK (Appendix~\ref{app:cross-proof}).
In the Schwarzian limit the lower edge alone determines the
crossing on the thermal time scale (Fig.~\ref{fig:mpemba-overlap}).
We first establish its uniqueness and compute the classical crossing
time. We then test whether the reversal survives stabilizer
optimization in quartic SYK and whether the initial ordering
returns at late times.

\subsection{The unique crossing in the Schwarzian limit}

The colder state starts with more magic because it has evolved
longer in Euclidean time ~\eqref{eq:initial-magic-lead}.
The warmer state samples a broader range of energies in the overlap
and thus dephases faster ~\eqref{eq:sch-km-rate}.
To see whether this faster growth can overcome the initial gap,
we need the full time dependence of both curves.

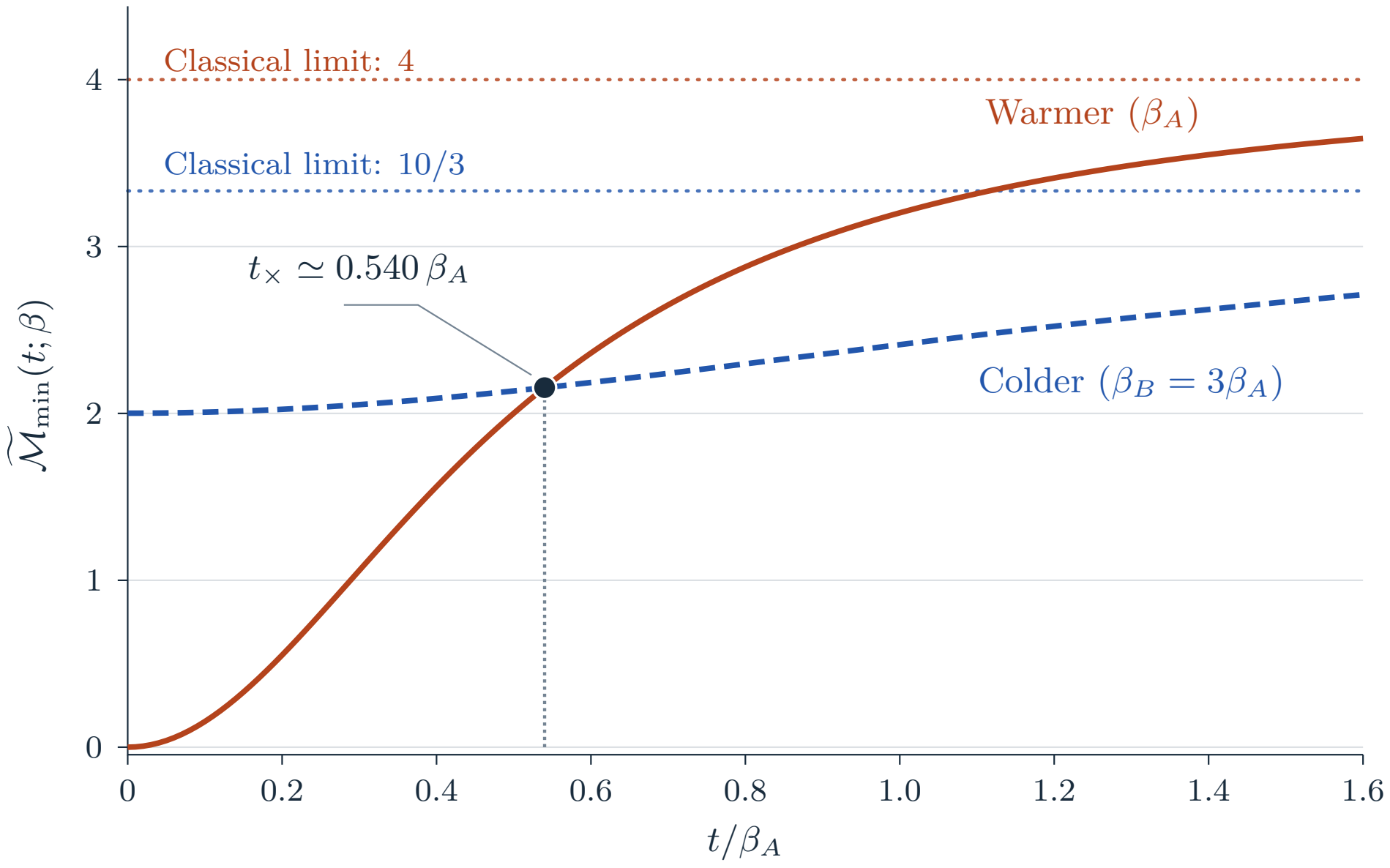
\begin{figure}[tbp]
\centering
\resizebox{.86\linewidth}{!}{\definecolor{ink}{HTML}{182B3C}
\definecolor{cold}{HTML}{2256AC}
\definecolor{warm}{HTML}{B4431C}
\definecolor{guide}{HTML}{748493}
\begin{tikzpicture}[font=\fontsize{9}{11}\selectfont,text=ink,draw=ink,
 warmer/.style={warm,line width=1.4pt},
 colder/.style={cold,line width=1.4pt,dash pattern=on 4pt off 2.25pt},
 markdot/.style={circle,inner sep=0pt,minimum size=5.8pt,fill=ink,draw=white,line width=.6pt}]
\begin{scope}[shift={(1.02,0)},x=6.8cm,y=1.47cm]
\foreach \y in {0,...,3}{
\draw[guide!25,thin] (0,\y)--(1.6,\y);
\draw (0,\y)--++(-2.5pt,0) node[left,font=\fontsize{8}{9.5}\selectfont] {$\y$};}
\draw (0,4)--++(-2.5pt,0) node[left,font=\fontsize{8}{9.5}\selectfont] {$4$};
\foreach \Y/\C/\V in {4/warm/4,3.333333/cold/{10/3}}{
\draw[\C!83,dash pattern=on .45pt off 2.35pt,line cap=round,line width=.85pt] (0,\Y)--(1.6,\Y);
\node[anchor=south west,text=\C,font=\fontsize{8}{9.5}\selectfont,inner sep=2pt] at (.035,\Y) {Classical limit: $\V$};}
\draw (0,4.44)--(0,-.045)--(1.6,-.045);
\foreach \u in {0,0.2,0.4,0.6,0.8,1.0,1.2,1.4,1.6}{
\draw (\u,-.045)--++(0,-2.5pt)node[below,font=\fontsize{8}{9.5}\selectfont] {$\u$};}
\node at (.8,-.57) {$t/\beta_A$};
\node[rotate=90] at (-.126,2.17) {$\widetilde{\mathcal M}_{\min}(t;\beta)$};
\draw[guide,densely dotted,thick] (.539976,0)--(.539976,2.154508);
\draw[warmer] plot coordinates {
(0.000000,0.00000000)
(0.010000,0.00159987)
(0.020000,0.00639180)
(0.030000,0.01435290)
(0.040000,0.02544528)
(0.050000,0.03961656)
(0.060000,0.05680044)
(0.070000,0.07691748)
(0.080000,0.09987601)
(0.090000,0.12557312)
(0.100000,0.15389583)
(0.110000,0.18472220)
(0.120000,0.21792267)
(0.130000,0.25336123)
(0.140000,0.29089678)
(0.150000,0.33038437)
(0.160000,0.37167645)
(0.170000,0.41462403)
(0.180000,0.45907785)
(0.190000,0.50488946)
(0.200000,0.55191211)
(0.210000,0.60000174)
(0.220000,0.64901771)
(0.230000,0.69882349)
(0.240000,0.74928731)
(0.250000,0.80028261)
(0.260000,0.85168851)
(0.270000,0.90339004)
(0.280000,0.95527848)
(0.290000,1.00725143)
(0.300000,1.05921296)
(0.310000,1.11107361)
(0.320000,1.16275035)
(0.330000,1.21416650)
(0.340000,1.26525162)
(0.350000,1.31594130)
(0.360000,1.36617702)
(0.370000,1.41590590)
(0.380000,1.46508045)
(0.390000,1.51365835)
(0.400000,1.56160215)
(0.410000,1.60887901)
(0.420000,1.65546045)
(0.430000,1.70132204)
(0.440000,1.74644316)
(0.450000,1.79080671)
(0.460000,1.83439886)
(0.470000,1.87720882)
(0.480000,1.91922857)
(0.490000,1.96045263)
(0.500000,2.00087788)
(0.510000,2.04050329)
(0.520000,2.07932976)
(0.530000,2.11735993)
(0.540000,2.15459801)
(0.550000,2.19104959)
(0.560000,2.22672151)
(0.570000,2.26162173)
(0.580000,2.29575916)
(0.590000,2.32914357)
(0.600000,2.36178547)
(0.610000,2.39369600)
(0.620000,2.42488684)
(0.630000,2.45537014)
(0.640000,2.48515839)
(0.650000,2.51426442)
(0.660000,2.54270127)
(0.670000,2.57048218)
(0.680000,2.59762048)
(0.690000,2.62412962)
(0.700000,2.65002306)
(0.710000,2.67531424)
(0.720000,2.70001659)
(0.730000,2.72414344)
(0.740000,2.74770806)
(0.750000,2.77072355)
(0.760000,2.79320291)
(0.770000,2.81515895)
(0.780000,2.83660432)
(0.790000,2.85755148)
(0.800000,2.87801266)
(0.810000,2.89799993)
(0.820000,2.91752510)
(0.830000,2.93659976)
(0.840000,2.95523529)
(0.850000,2.97344281)
(0.860000,2.99123322)
(0.870000,3.00861719)
(0.880000,3.02560512)
(0.890000,3.04220718)
(0.900000,3.05843333)
(0.910000,3.07429326)
(0.920000,3.08979644)
(0.930000,3.10495208)
(0.940000,3.11976920)
(0.950000,3.13425656)
(0.960000,3.14842271)
(0.970000,3.16227597)
(0.980000,3.17582444)
(0.990000,3.18907601)
(1.000000,3.20203838)
(1.010000,3.21471900)
(1.020000,3.22712516)
(1.030000,3.23926393)
(1.040000,3.25114220)
(1.050000,3.26276666)
(1.060000,3.27414382)
(1.070000,3.28528002)
(1.080000,3.29618141)
(1.090000,3.30685398)
(1.100000,3.31730355)
(1.110000,3.32753578)
(1.120000,3.33755617)
(1.130000,3.34737006)
(1.140000,3.35698267)
(1.150000,3.36639902)
(1.160000,3.37562405)
(1.170000,3.38466252)
(1.180000,3.39351908)
(1.190000,3.40219823)
(1.200000,3.41070436)
(1.210000,3.41904174)
(1.220000,3.42721450)
(1.230000,3.43522668)
(1.240000,3.44308218)
(1.250000,3.45078483)
(1.260000,3.45833831)
(1.270000,3.46574624)
(1.280000,3.47301210)
(1.290000,3.48013930)
(1.300000,3.48713115)
(1.310000,3.49399086)
(1.320000,3.50072157)
(1.330000,3.50732632)
(1.340000,3.51380807)
(1.350000,3.52016970)
(1.360000,3.52641400)
(1.370000,3.53254371)
(1.380000,3.53856147)
(1.390000,3.54446987)
(1.400000,3.55027141)
(1.410000,3.55596854)
(1.420000,3.56156364)
(1.430000,3.56705901)
(1.440000,3.57245691)
(1.450000,3.57775954)
(1.460000,3.58296902)
(1.470000,3.58808743)
(1.480000,3.59311681)
(1.490000,3.59805911)
(1.500000,3.60291626)
(1.510000,3.60769012)
(1.520000,3.61238252)
(1.530000,3.61699522)
(1.540000,3.62152997)
(1.550000,3.62598842)
(1.560000,3.63037224)
(1.570000,3.63468301)
(1.580000,3.63892229)
(1.590000,3.64309160)
(1.600000,3.64719242)
};
\draw[colder] plot coordinates {
(0.000000,2.00139141)
(0.010000,2.00145072)
(0.020000,2.00162863)
(0.030000,2.00192504)
(0.040000,2.00233978)
(0.050000,2.00287265)
(0.060000,2.00352336)
(0.070000,2.00429156)
(0.080000,2.00517684)
(0.090000,2.00617874)
(0.100000,2.00729673)
(0.110000,2.00853022)
(0.120000,2.00987856)
(0.130000,2.01134104)
(0.140000,2.01291690)
(0.150000,2.01460533)
(0.160000,2.01640544)
(0.170000,2.01831632)
(0.180000,2.02033696)
(0.190000,2.02246635)
(0.200000,2.02470339)
(0.210000,2.02704696)
(0.220000,2.02949587)
(0.230000,2.03204889)
(0.240000,2.03470475)
(0.250000,2.03746215)
(0.260000,2.04031971)
(0.270000,2.04327604)
(0.280000,2.04632971)
(0.290000,2.04947924)
(0.300000,2.05272313)
(0.310000,2.05605984)
(0.320000,2.05948779)
(0.330000,2.06300538)
(0.340000,2.06661099)
(0.350000,2.07030295)
(0.360000,2.07407958)
(0.370000,2.07793919)
(0.380000,2.08188003)
(0.390000,2.08590038)
(0.400000,2.08999847)
(0.410000,2.09417252)
(0.420000,2.09842073)
(0.430000,2.10274131)
(0.440000,2.10713244)
(0.450000,2.11159230)
(0.460000,2.11611905)
(0.470000,2.12071085)
(0.480000,2.12536587)
(0.490000,2.13008226)
(0.500000,2.13485818)
(0.510000,2.13969178)
(0.520000,2.14458122)
(0.530000,2.14952466)
(0.540000,2.15452026)
(0.550000,2.15956619)
(0.560000,2.16466063)
(0.570000,2.16980178)
(0.580000,2.17498782)
(0.590000,2.18021696)
(0.600000,2.18548743)
(0.610000,2.19079745)
(0.620000,2.19614527)
(0.630000,2.20152916)
(0.640000,2.20694739)
(0.650000,2.21239826)
(0.660000,2.21788007)
(0.670000,2.22339117)
(0.680000,2.22892990)
(0.690000,2.23449464)
(0.700000,2.24008377)
(0.710000,2.24569572)
(0.720000,2.25132891)
(0.730000,2.25698181)
(0.740000,2.26265290)
(0.750000,2.26834069)
(0.760000,2.27404370)
(0.770000,2.27976050)
(0.780000,2.28548966)
(0.790000,2.29122978)
(0.800000,2.29697950)
(0.810000,2.30273747)
(0.820000,2.30850239)
(0.830000,2.31427294)
(0.840000,2.32004788)
(0.850000,2.32582596)
(0.860000,2.33160597)
(0.870000,2.33738673)
(0.880000,2.34316707)
(0.890000,2.34894587)
(0.900000,2.35472202)
(0.910000,2.36049444)
(0.920000,2.36626208)
(0.930000,2.37202392)
(0.940000,2.37777895)
(0.950000,2.38352620)
(0.960000,2.38926473)
(0.970000,2.39499361)
(0.980000,2.40071195)
(0.990000,2.40641888)
(1.000000,2.41211355)
(1.010000,2.41779514)
(1.020000,2.42346286)
(1.030000,2.42911594)
(1.040000,2.43475363)
(1.050000,2.44037521)
(1.060000,2.44597998)
(1.070000,2.45156726)
(1.080000,2.45713639)
(1.090000,2.46268676)
(1.100000,2.46821775)
(1.110000,2.47372877)
(1.120000,2.47921926)
(1.130000,2.48468868)
(1.140000,2.49013650)
(1.150000,2.49556222)
(1.160000,2.50096536)
(1.170000,2.50634546)
(1.180000,2.51170207)
(1.190000,2.51703477)
(1.200000,2.52234315)
(1.210000,2.52762683)
(1.220000,2.53288544)
(1.230000,2.53811863)
(1.240000,2.54332605)
(1.250000,2.54850740)
(1.260000,2.55366237)
(1.270000,2.55879068)
(1.280000,2.56389205)
(1.290000,2.56896623)
(1.300000,2.57401299)
(1.310000,2.57903209)
(1.320000,2.58402333)
(1.330000,2.58898650)
(1.340000,2.59392143)
(1.350000,2.59882795)
(1.360000,2.60370589)
(1.370000,2.60855511)
(1.380000,2.61337548)
(1.390000,2.61816687)
(1.400000,2.62292918)
(1.410000,2.62766231)
(1.420000,2.63236616)
(1.430000,2.63704067)
(1.440000,2.64168575)
(1.450000,2.64630137)
(1.460000,2.65088746)
(1.470000,2.65544399)
(1.480000,2.65997093)
(1.490000,2.66446825)
(1.500000,2.66893596)
(1.510000,2.67337403)
(1.520000,2.67778248)
(1.530000,2.68216131)
(1.540000,2.68651055)
(1.550000,2.69083022)
(1.560000,2.69512035)
(1.570000,2.69938098)
(1.580000,2.70361216)
(1.590000,2.70781394)
(1.600000,2.71198637)
};
\node[markdot] at (.539976,2.154508){};
\draw[guide,thin] (.523,2.23)--(.376,2.65)--(.28,2.65);
\node at (.30,2.86) {$t_\times\simeq 0.540\,\beta_A$};
\node[warm] at (1.25,3.79) {Warmer ($\beta_A$)};
\node[cold] at (1.30,2.18) {Colder ($\beta_B=3\beta_A$)};
\end{scope}
\end{tikzpicture}}
\caption{The nonstabilizerness Mpemba effect in the min-relative entropy of magic
in the Schwarzian limit of DSSYK. Both states are prepared from
the same KM boundary state with $\beta_B=3\beta_A$ and
$C/\beta_A=60$. The warmer state (solid orange) overtakes the colder
state (dashed blue) at $t_\times\simeq0.54\,\beta_A$. Both curves
include the logarithmic Schwarzian correction. The dotted lines
show the classical asymptotes $4$ and $10/3$, respectively, in the
units of Eq.~\eqref{eq:mpemba-common-reference}.}
\label{fig:mpemba-overlap}
\end{figure}

We compare the min-relative entropies of magic for
$0<\beta_A<\beta_B$ in the Schwarzian limit of DSSYK.
We keep $\beta_i/C_\lambda$ and $t/C_\lambda$ fixed as in
Section~\ref{sec:schwarzian-overlap}. To preserve the initial gap,
we subtract the warmer state's initial magic from both curves
in Fig.~\ref{fig:mpemba-overlap},
\begin{equation}
 \widetilde{\mathcal M}_{\min}(t;\beta)
 =\frac{\beta_A}{2\pi^2 C}
 \left[\mathcal M_{\min}(t;\beta)-\mathcal M_{\min}(0;\beta_A)\right],
 \qquad \beta\in\{\beta_A,\beta_B\}.
 \label{eq:mpemba-common-reference}
\end{equation}
The common subtraction removes the divergence $-\log A_\lambda$
before taking the limit and leaves the crossing time unchanged.
The unit of magic is the magnitude of the classical Schwarzian
action at inverse temperature $\beta_A$.

\paragraph{The classical crossing time.}
The origin of the reversal is particularly transparent in the
classical limit $C/\beta_A,C/\beta_B\gg 1$. Combining the initial
value with Eq.~\eqref{eq:classical_magic_growth_beta} gives, up to
a common additive constant,
\begin{equation}
 \mathcal M_{\min}^{\rm cl}(t;\beta)
 =\frac{2\pi^2 C}{\beta}\frac{4t^2-3\beta^2}{4t^2+\beta^2}.
\end{equation}
As explained in Section~\ref{sec:jt-entropy}, the change of sign
from $-6\pi^2 C/\beta$ to $+2\pi^2 C/\beta$ reverses the ordering.
The full time dependence determines when the warmer state closes the
initial gap.

Equating the two expressions gives a quadratic equation in $t^2$
with a single positive root (Appendix~\ref{app:cross-proof}),
\begin{equation}
 t_{\times,\mathrm{cl}}^2
 =\frac{1}{8}\left[
 \sqrt{(\beta_A^2+4\beta_A\beta_B+\beta_B^2)^2+12\beta_A^2\beta_B^2}
 -(\beta_A^2+4\beta_A\beta_B+\beta_B^2)\right].
 \label{eq:Mpemba-classical-crossing}
\end{equation}
The black hole entropy above extremality sets the magnitude of
the classical growth, while the two temperatures alone determine
the crossing time. The Schwarzian coupling $C$ cancels.
For widely separated temperatures with $\beta_A\ll\beta_B\ll C$,
\begin{equation}
 t_{\times,\mathrm{cl}}\simeq\frac{\sqrt{3}}{2}\,\beta_A .
\end{equation}
The warmer state's thermal time scale thus controls the reversal
even when the colder state takes much longer to prepare.

\paragraph{Schwarzian fluctuations delay the crossing.}
The logarithmic correction to the difference
$\mathcal M_{\min}(t;\beta_A)-\mathcal M_{\min}(t;\beta_B)$ is
\[
 \frac32\log\!\left[
 \frac{\beta_B(\beta_A^2+4t^2)}{\beta_A(\beta_B^2+4t^2)}
 \right].
\]
It is still negative at the classical crossing and vanishes at
$t=\sqrt{\beta_A\beta_B}/2$. By then the classical difference
has risen to $2\pi^2 C(1/\beta_A-1/\beta_B)>0$.
The full difference increases strictly up to this time and
remains positive thereafter, as shown in Appendix~\ref{app:cross-proof}.
Hence the Schwarzian curves cross exactly once at positive time,
with
\begin{equation}
 t_{\times,\mathrm{cl}}<t_\times<\frac{\sqrt{\beta_A\beta_B}}{2}.
 \label{eq:Mpemba-crossing-bound}
\end{equation}
Fix $0<b_A<b_B$ with $b_i=\beta_i/C_\lambda$ and choose
$L>\sqrt{b_B/b_A}/2$ independent of $N$ and $\lambda$. The interval $0\leq t\leq L\beta_A$
then contains the limiting crossing in its interior.
\emph{With probability tending to one in the ordered limits,
the two microscopic magic curves cross exactly once on this
interval, and $B$ remains uniquely closest for both preparations.}
Appendix~\ref{app:cross-proof} shows how control of the complex
amplitudes fixes the sign of the slope near the crossing.
This result leaves open what happens on intervals that grow
in thermal units with the system size.

For the parameters of Fig.~\ref{fig:mpemba-overlap}, the delay is
too small to resolve on the scale of the plot. Both predictions
give $t_\times\simeq0.54\,\beta_A$ to two significant figures.

\paragraph{Relation to the conventional Mpemba effect.}
In relaxation problems, a system initially farther from equilibrium
can approach it faster~\cite{MpembaOsborne,LuRaz2017,CarolloMpemba}.
A related quantum example is the faster restoration of symmetry
in a subsystem with stronger initial symmetry breaking
\cite{SYKAresSymmetry}. Here the reversal concerns the time
required to generate a given amount of magic under the same
Hamiltonian (Table~\ref{tab:mpemba-comparison}).

\begin{table}[htbp]
\centering
\small
\renewcommand{\arraystretch}{1.23}
\setlength{\tabcolsep}{4pt}
\begin{tabular}{@{}p{.20\linewidth}p{.345\linewidth}p{.38\linewidth}@{}}
\hline
 & \textbf{Mpemba effect in relaxation} & \textbf{Nonstabilizerness Mpemba effect in DSSYK}\\
\hline
Observable & Distance to equilibrium & Min-relative entropy of magic\\
Dynamics & Relaxation toward equilibrium & Unitary evolution under the same Hamiltonian\\
Initial ordering & One state starts farther from equilibrium. & The warmer state starts with less magic.\\
Reversal & The initially more distant state reaches a small distance first. & The warmer state reaches a target above the crossing first.\\
Final state & Both states approach the same equilibrium. & Neither a common final state nor saturation of magic is required.\\
\hline
\end{tabular}
\caption{Comparison between the conventional Mpemba
effect in relaxation and the nonstabilizerness
Mpemba effect in the Schwarzian limit of DSSYK.
In the former, the initially more distant state
approaches equilibrium faster. In the latter,
the state with less initial magic generates magic
faster and overtakes the other state under
unitary evolution.}
\label{tab:mpemba-comparison}
\end{table}

Both curves increase monotonically in the Schwarzian approximation.
The warmer state therefore reaches any common target above the
crossing value first, provided both states reach it within the
regime of validity. Equivalently, the warmer state reaches any
common stabilizer fidelity threshold below the crossing fidelity
first. Writing $F_{\rm stab}(t;\beta)$ for the stabilizer fidelity
of $|B(\beta;t)\rangle$, Eq.~\eqref{eq:mpemba-common-reference} gives
\[
 \frac{F_{\rm stab}(t;\beta)}{F_{\rm stab}(0;\beta_A)}
 =\exp\!\left[-\frac{2\pi^2 C}{\beta_A}\,
 \widetilde{\mathcal M}_{\min}(t;\beta)\right].
\]
The same target thus corresponds to the same relative fidelity for
both preparations. The comparison concerns the real time elapsed
after preparation and requires no common equilibrium state.

\subsection{Numerical evidence in quartic SYK}
\label{sec:finite-mpemba}

Does the warmer state still overtake the colder one when we optimize
over all stabilizers in ordinary SYK? If so, does it retain its lead
at late times? At fixed interaction order, another stabilizer can have
a larger overlap than the original KM boundary state. To answer both
questions we must compare $\mathcal M_{\min}$ for the two preparations.

\begin{figure}[htbp]
\centering
\resizebox{\linewidth}{!}{\input{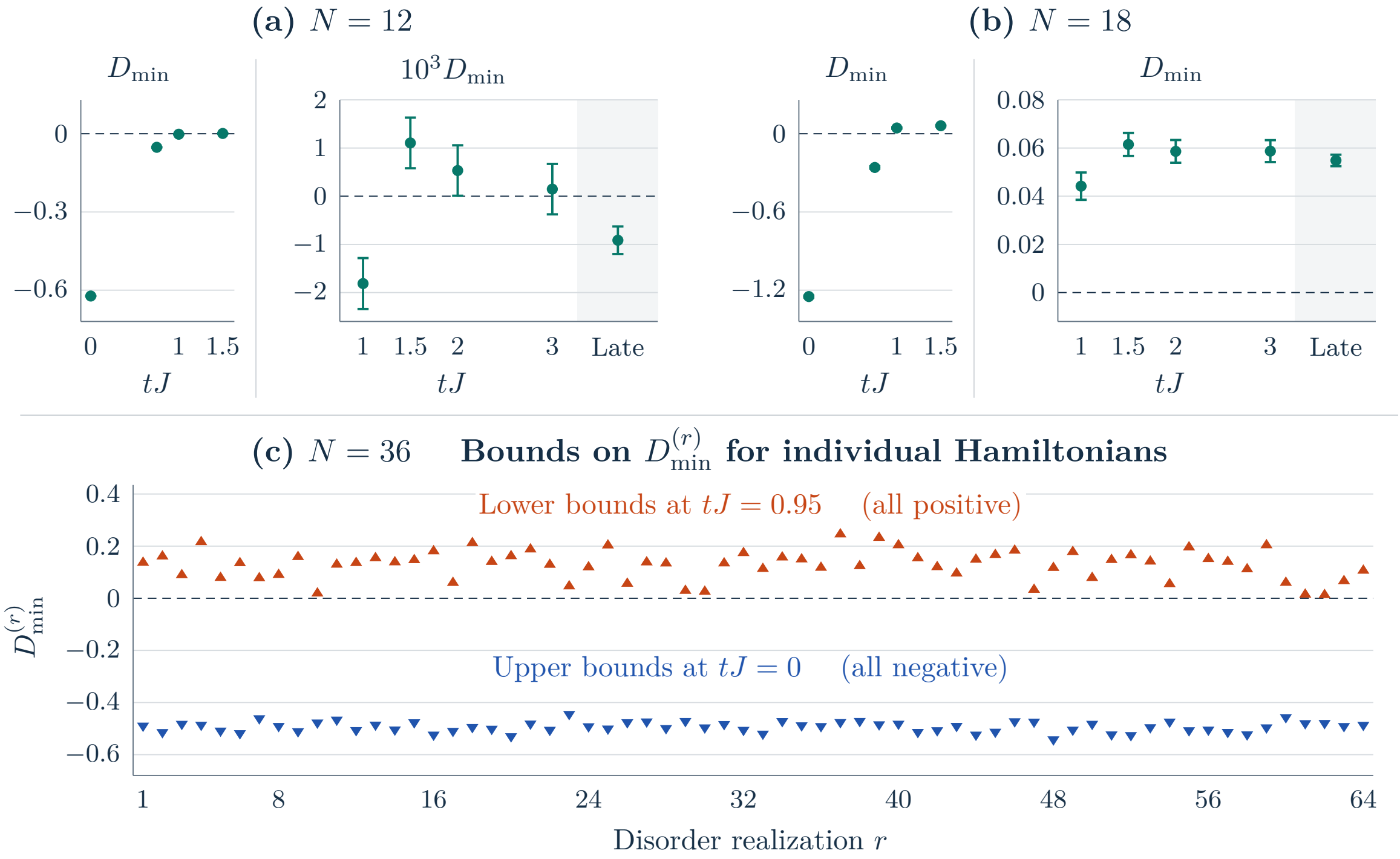}}
\caption{The Mpemba effect survives stabilizer optimization in the
quartic SYK samples shown here. We subtract the magic of the colder
state ($\beta_B J=3$) from that of the warmer state ($\beta_A J=1$).
(a,b) At $N=12$ and $18$, the disorder average $D_{\min}$ changes
from negative to positive. The right plots resolve values near zero
and include $tJ=2,3$. Panel (a) uses $10^3 D_{\min}$ on the right.
The shaded columns average $tJ=100,300,700,1000$ within each realization.
The late-time mean is negative for $N=12$ and positive for $N=18$.
Error bars show twice the standard error over $131{,}072$ and
$1{,}024$ Hamiltonians, respectively. They are smaller than the markers
in the left plots.
(c) At $N=36$, each pair of bounds refers to one Hamiltonian.
The upper bound at $tJ=0$ (blue) and the lower bound at $tJ=0.95$
(orange) certify a reversal in all 64 numerically propagated samples.}
\label{fig:opt-large}
\end{figure}

We test the ordering directly in quartic SYK. For each realization
of the couplings, we prepare two states from the same even-parity
KM boundary state with $\beta_A J=1$ and $\beta_B J=3$ and evolve
them with the same Hamiltonian. We compare
\begin{equation}
 D_{\min}^{(r)}(t)=\mathcal M_{\min}^{(r)}(t;\beta_A)
                 -\mathcal M_{\min}^{(r)}(t;\beta_B),
 \label{eq:finite-magic-difference}
\end{equation}
where $r$ labels the disorder realization. A negative difference
means that the colder state has more magic. A positive difference
means that the warmer state has more. In Fig.~\ref{fig:opt-large}(a,b)
we plot the disorder average $D_{\min}(t)=\overline{D_{\min}^{(r)}(t)}$.
The dashed line marks equal magic.

At both $N=12$ and $N=18$, the mean difference starts below zero
and becomes positive by $tJ=1.5$. For $N=12$ the reversal is small,
of order $10^{-3}$, and is visible in the enlarged view near zero.
We also find a reversal for $N=14,16,20$
(Appendix~\ref{app:opt-large}). The late-time averages in the shaded
columns tell a different story. The initial ordering returns for
$N=12$, whereas the warmer state still has more magic on average
for $N=18$. We return to this distinction in Section~\ref{sec:late}.

\paragraph{Establishing a crossing at larger $N$.}
At finite $N$ the largest stabilizer fidelity is the maximum of
finitely many continuous functions of time. It stays positive
because the KM states form a basis. Thus $D_{\min}^{(r)}(t)$ is
continuous even when the closest stabilizer changes. To establish
a crossing in a given realization, it suffices to bound the
difference from above by a negative number at one time and from
below by a positive number at a later time.

At $N=36$, each pair of triangles in Fig.~\ref{fig:opt-large}(c)
refers to one Hamiltonian. For all 64 realizations, the upper bound
at $t=0$ is negative and the lower bound at $tJ=0.95$ is positive.
The numerically propagated states therefore exhibit at least one
crossing in $0<tJ<0.95$ in every sample.

For one realization at $N=52$, we can also identify the closest
stabilizer at the two measurement times. At both temperatures and
at both $tJ=0$ and $tJ=1$, the squared overlap with $B$ exceeds
our upper bound for every other stabilizer. The optimized difference
changes from about $-2.78$ to $+0.62$. We do not know which
stabilizer is closest at the crossing, whether the crossing is
unique, or how typical this behavior is at $N=52$. At both sizes
the bounds apply to the computed vectors. Appendix~\ref{app:opt-large}
describes the convergence checks on the time evolution.

\paragraph{KM overlaps and optimized magic at late times.}
In a fixed parity sector the $d_{\pm}=2^{N/2-1}$ KM states form an
orthonormal stabilizer basis. For any normalized state in that sector,
at least one basis vector has squared overlap at least $1/d_{\pm}$. Hence
\begin{equation}
 0\leq\mathcal M_{\min}\leq\log d_{\pm}
 =\left(\frac N2-1\right)\log 2 .
 \label{eq:finite-parity-magic-bound}
\end{equation}
By contrast, a KM basis state orthogonal to $|B\rangle$ has
$\mathcal M_B=\infty$ and zero magic. Once the original overlap
becomes small, the two measures can therefore give different
orderings. We examine them separately at late times.

\FloatBarrier
\subsection{Does the reversal persist at late times?}
\label{sec:late}

The Schwarzian curves retain their reversed ordering at every
finite $t/\beta$ beyond the crossing. What happens at times that
grow with $N$? The distinction matters because
$|Z_{\rm Sch}(\beta/2+it)|$ decays as $|t/\beta|^{-3/2}$ at fixed
$\beta/C$. Its modulus has no positive lower bound over the entire
real-time axis. The argument in Section~\ref{sec:schwarzian-overlap}
therefore leaves open whether a competing stabilizer can overtake
$B$ when spectral discreteness becomes important.

In our quartic SYK simulations at $N=18$, the initial ordering
returns for the averaged $\mathcal M_B$. For the averaged
$\mathcal M_{\min}$, the late-time ordering depends on $N$
over the times we sampled.
To understand what the KM overlap can tell us about this difference,
we compare its spectral form factor with the trace SFF.

\begin{figure}[tbp]
\centering
\includegraphics[width=0.98\linewidth]{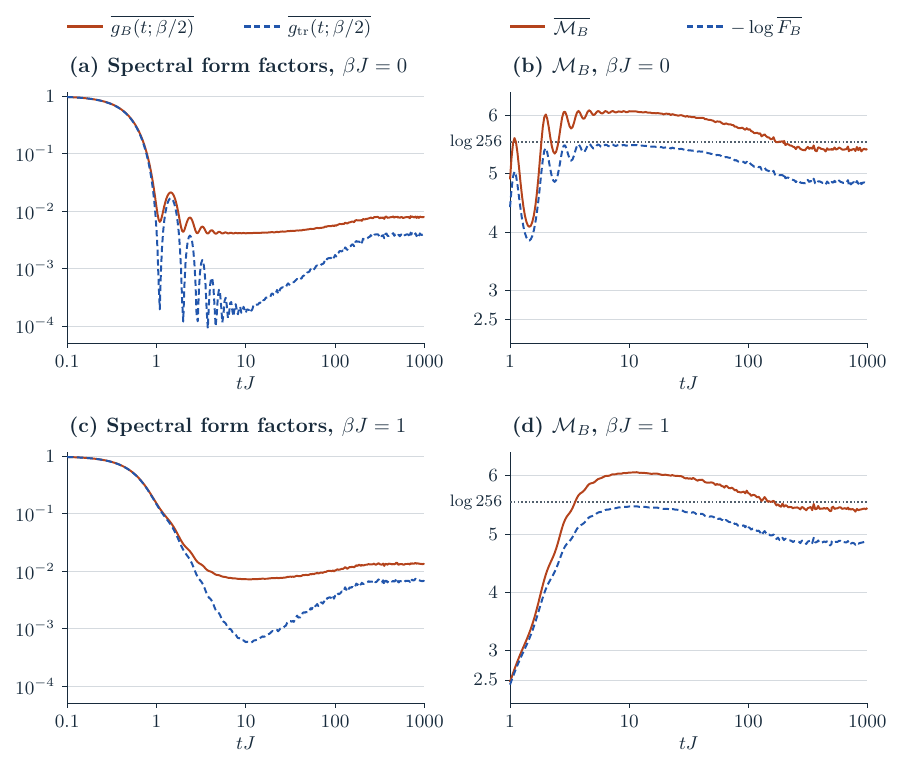}
\caption{Spectral form factors and the growth of $\langle \mathcal M_B\rangle_{\rm KM}$
in quartic SYK at $N=18$. The dip in the KM form factor occurs
near the peak of $\langle \mathcal M_B\rangle_{\rm KM}$, which then falls during
the ramp. The top and bottom rows show $\beta J=0$ and $1$, respectively.
(a,c) KM (solid red) and trace (dashed blue) spectral form factors
at inverse temperature $\beta/2$.
(b,d) $\langle \mathcal M_B\rangle_{\rm KM}$ (solid red) and its lower bound
$-\log\langle F_B\rangle_{\rm KM}$ (dashed blue) for $tJ\geq1$.
The dotted line marks the upper bound $\log d_+$ on $\mathcal M_{\min}$.
The KM curves average over all 256 even labels without time smoothing. Bands show twice the standard error over
512 Hamiltonians (Appendix~\ref{app:numerics}).}
\label{fig:km-late-time}
\end{figure}

\begin{figure}[tbp]
\centering
\includegraphics[width=.96\linewidth]{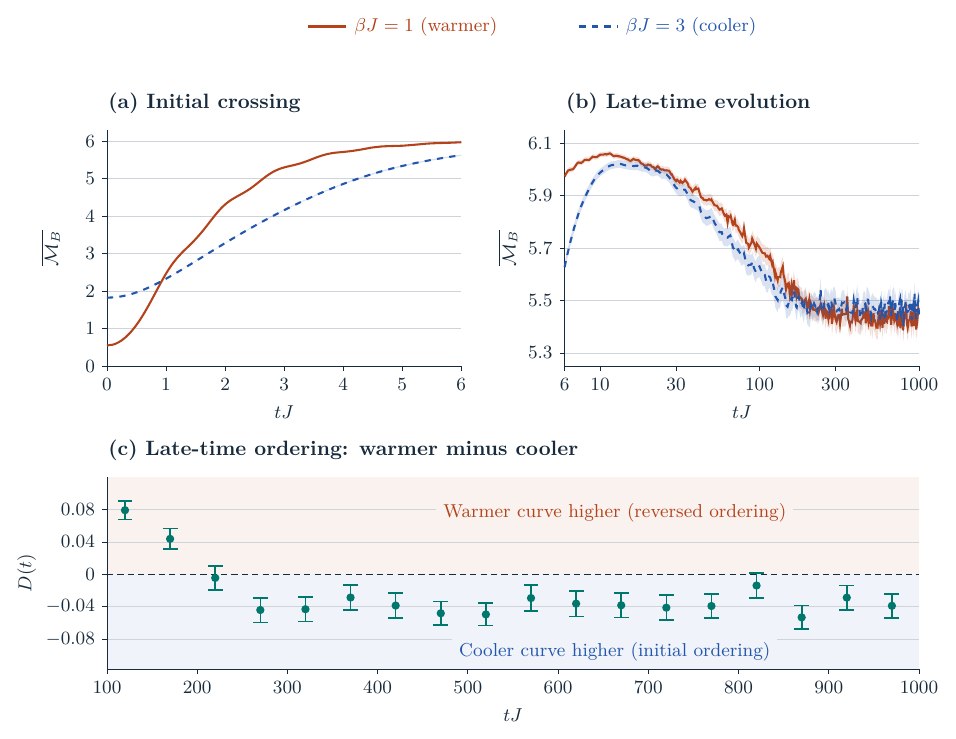}
\caption{Early reversal and late-time recovery of the initial ordering
of $\langle \mathcal M_B\rangle_{\rm KM}$ in quartic SYK at $N=18$.
(a) The warmer preparation ($\beta J=1$) starts below the colder
one ($\beta J=3$) and overtakes it at $tJ\simeq0.93$.
(b) The two curves approach each other again as
$\langle \mathcal M_B\rangle_{\rm KM}$ decreases. Panels (a) and (b) show
unsmoothed means over all 256 even KM labels and disorder.
(c) The difference $D(t)$ (warmer minus colder) changes from positive
to negative, restoring the initial ordering. Each point averages
five times spaced by $10/J$. Bands and error bars show twice the
standard error over the 512 Hamiltonians of Fig.~\ref{fig:km-late-time}.}
\label{fig:km-reversal}
\end{figure}

An overline denotes a disorder average at fixed $B$. For the
$N=18$ KM data in Figs.~\ref{fig:km-late-time}
and~\ref{fig:km-reversal}, we also average over the even KM basis,
\[
 \langle X_B\rangle_{\rm KM}
 :=\frac{1}{d_+}\sum_{B\ {\rm even}}\overline{X_B}.
\]
We average over labels within each Hamiltonian before estimating
errors across Hamiltonians. Sign-flip symmetry gives the same
ensemble expectation for each label, but the finite-sample
uncertainties can differ. The optimized curves in
Fig.~\ref{fig:opt-large}(b) use one fixed label.
For magic we take the logarithm before averaging. Jensen's
inequality gives
\[
 \langle\mathcal M_B\rangle_{\rm KM}
 =-\langle\log F_B\rangle_{\rm KM}
 \geq-\log\langle F_B\rangle_{\rm KM}.
\]

\paragraph{From two disks to a connected cylinder.}
Set $\tau=\beta/2$, $z=\tau+it$ and $Z(z)=\Tr e^{-zH}$.
Before normalization the trace SFF separates exactly into
\begin{equation}
\overline{|Z(z)|^2} =|\overline{Z(z)}|^2+ \overline{|Z(z)-\overline{Z(z)}|^2}.
\label{eq:trace-split}
\end{equation}
The first term depends only on the mean density of states.
The second measures fluctuations about it and contains the
level correlations responsible for the random-matrix ramp
\cite{CotlerKM2017SFF,SSSramp2018}.

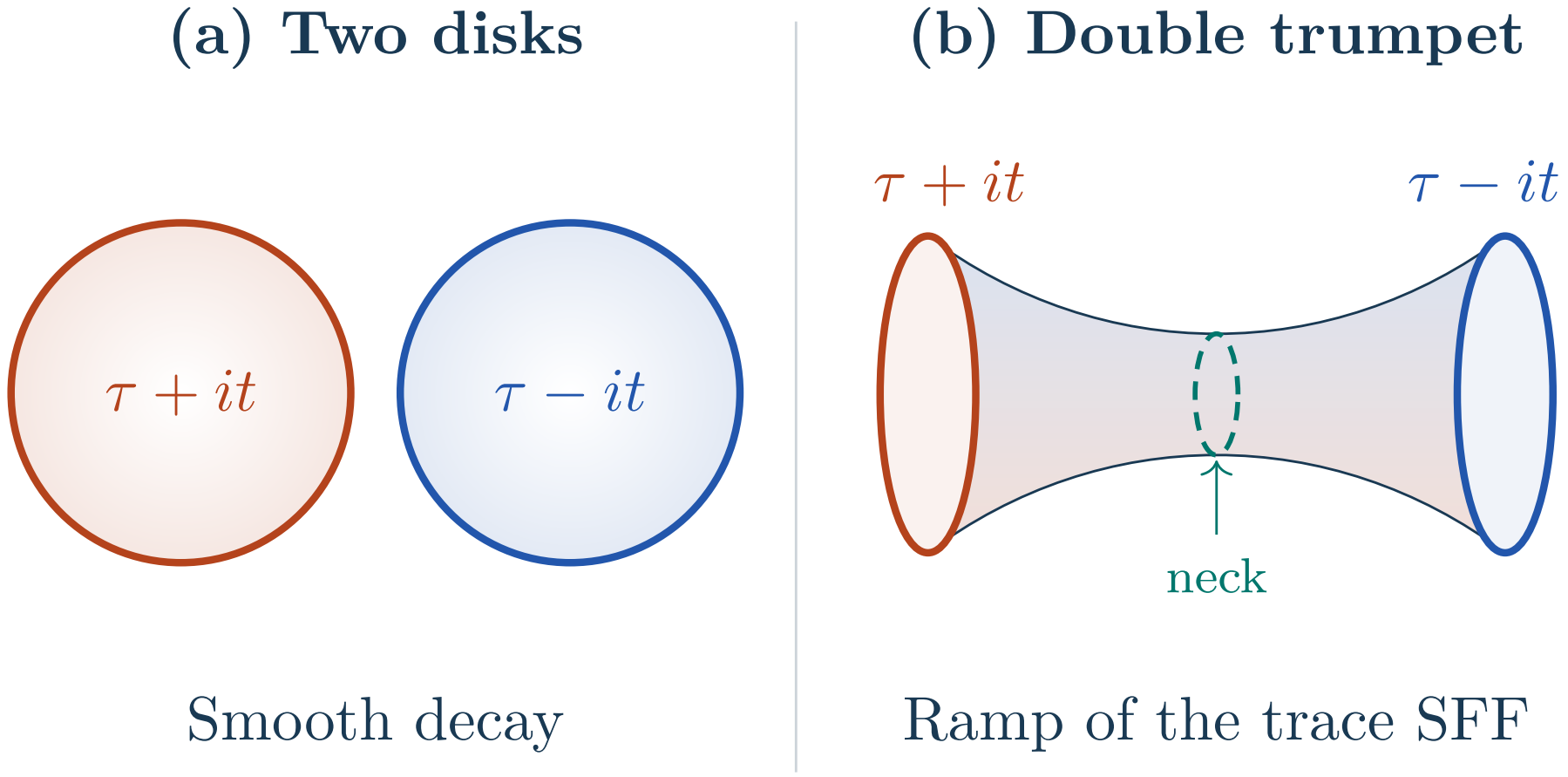
\begin{figure}[tbp]
\centering
\resizebox{.78\linewidth}{!}{\begin{tikzpicture}[x=.94cm,y=.94cm,font=\small]
\definecolor{navy}{HTML}{193953}
\definecolor{hot}{HTML}{B4431C}
\definecolor{blueB}{HTML}{2256AC}
\definecolor{sea}{HTML}{00776D}
\color{navy}
\draw[navy!22] (10,-.45)--(10,4.1);
\foreach \x/\head in {7.45/{(a) Two disks},12.55/{(b) Double trumpet}}
\node[font=\small\bfseries] at (\x,4) {\head};
\foreach \x/\c/\s in {6.27/hot/+,8.63/blueB/-}{
\shade[inner color=white,outer color=\c!13] (\x,1.85) circle(1.03);
\draw[\c,very thick] (\x,1.85) circle(1.03);
\node[\c] at (\x,1.85) {$\tau\s it$};}
\begin{scope}[shift={(12.55,1.84)}]
\shade[top color=blueB!17,middle color=white,bottom color=hot!17]
(-1.75,.96) .. controls (-.7,.17) and (.7,.17) .. (1.75,.96)
--(1.75,-.96) .. controls (.7,-.17) and (-.7,-.17) .. (-1.75,-.96)--cycle;
\foreach \k in {1,-1}
\draw[navy] (-1.75,\k*.96) .. controls (-.7,\k*.17) and (.7,\k*.17) .. (1.75,\k*.96);
\draw[sea,densely dashed,thick] (0,0) ellipse (.13 and .3675);
\draw[hot,very thick,fill=hot!7] (-1.75,0) ellipse (.29 and .96);
\draw[blueB,very thick,fill=blueB!7] (1.75,0) ellipse (.29 and .96);
\node[hot] at (-1.62,1.28) {$\tau+it$};
\node[blueB] at (1.62,1.28) {$\tau-it$};
\draw[sea,<-] (0,-.4)--(0,-.85) node[below,font=\scriptsize] {neck};
\end{scope}
\node at (7.45,-.16) {Smooth decay};
\node at (12.55,-.16) {Ramp of the trace SFF};
\end{tikzpicture}}
\caption{JT contributions to the ensemble-averaged trace SFF.
(a) Two disconnected disks give the smooth decay. The same disk
ratio governs the KM overlap in the Schwarzian limit.
(b) The double trumpet gives the leading connected contribution
to the ramp. Its analogue for the KM boundary state remains to be calculated.}
\label{fig:sff-geometries}
\end{figure}

At leading order in the JT topology expansion the first term
comes from two disconnected disks (Fig.~\ref{fig:sff-geometries}(a)).
With normalization by the squared disk amplitude at real $\tau$,
their contribution is
\begin{equation}
g_{\rm disc}^{\rm JT}(t;\tau) =\frac{|Z_{\rm disk}(\tau+it)|^2}{Z_{\rm disk}(\tau)^2} =\left(1+\frac{t^2}{\tau^2}\right)^{-3/2} \exp\!\left[-\frac{4\pi^2 C}{\tau} \frac{t^2}{\tau^2+t^2}\right].
\label{eq:two-disks}
\end{equation}
At $\tau=\beta/2$, the negative logarithm of this expression
reproduces both terms in Eq.~\eqref{eq:optimized-ds-growth} for
$\Delta\mathcal M_{\min}$ in the ordered limits of DSSYK.
In ordinary SYK the same disk ratio describes the initial decay of
$F_B(t;\beta)/F_B(0;\beta)$ under the assumptions of
Appendix~\ref{app:sch-km}.

In orientable JT gravity, gluing two trumpets along their common
boundary gives the leading connected term~\cite{SSSKMJT2019}
(Fig.~\ref{fig:sff-geometries}(b)). Before the
same normalization its value is
\begin{equation}
Z_{\rm DT}(z,z^*)= \frac{\sqrt{zz^*}}{2\pi(z+z^*)} =\frac{\sqrt{\tau^2+t^2}}{4\pi\tau}.
\label{eq:dt-trace}
\end{equation}
It grows linearly for $t\gg\tau$. To compare it with
Eq.~\eqref{eq:two-disks}, we divide $Z_{\rm DT}(z,z^*)$ by
$Z_{\rm disk}(\tau)^2$. The dip of the trace SFF arises as the
falling disk contribution competes with this rising term.
The crossover concerns the relative weights of two
topologies in the path integral. It does not describe a change
of topology along a Lorentzian history. The cylinder alone
does not account for the plateau~\cite{SaadPlateau}.

\paragraph{Late-time dynamics in SYK at finite $N$.}
\label{sec:ed}

The trace weights all energy eigenstates equally before the Boltzmann
factor is applied. The KM amplitude also includes the spectral weights
$w_n=|\langle E_n|B\rangle|^2$. We diagonalize
quartic SYK at $N=18$ and compare the two form factors on the same
samples at $\beta J=0$ and $1$ (Appendix~\ref{app:numerics}).
Figure~\ref{fig:km-late-time} shows the two spectral form factors
in the left column and compares $\langle \mathcal M_B\rangle_{\rm KM}$ with
its lower bound $-\log\langle F_B\rangle_{\rm KM}$ in the right column.

Figure~\ref{fig:km-late-time} shows that the dip is shallower
in the KM form factor than in the trace form factor. Compare the
solid red curves in panels (c) and (d). For $\beta J=1$, the KM
form factor decreases as $\langle \mathcal M_B\rangle_{\rm KM}$ increases.
Around $tJ\sim 10$, the form factor reaches its minimum and
$\langle \mathcal M_B\rangle_{\rm KM}$ peaks. During the subsequent ramp,
the form factor rises and $\langle \mathcal M_B\rangle_{\rm KM}$ falls.
The same trend is visible at $\beta J=0$, although the early-time
oscillations are more pronounced. For each realization,
$\Delta\mathcal M_B=-\log g_B$
[Eq.~\eqref{eq:km-sff-growth}]. Averaging the logarithm and
taking the logarithm of the average give different results, so
the peak of $\langle \mathcal M_B\rangle_{\rm KM}$ need not coincide exactly
with the minimum of $\langle g_B\rangle_{\rm KM}$.

Table~\ref{tab:sff-geometries} compares the KM data with the JT contributions to the trace SFF in Fig.~\ref{fig:sff-geometries}.

\begin{table}[!htbp]
\centering
\small
\setlength{\tabcolsep}{6pt}
\renewcommand{\arraystretch}{1.28}
\begin{tabular}{@{}lccl@{}}
\hline
\textbf{Stage} & \textbf{KM SFF} $\langle g_B\rangle_{\rm KM}$ &
$\langle \mathcal M_B\rangle_{\rm KM}$ & \textbf{JT gravity (trace SFF)} \\
\hline
Slope   & Decreases & Increases & Two disconnected disks \\
Dip     & Minimum   & Near maximum & Disks and cylinder compete \\
Ramp    & Increases & Decreases & Double trumpet (cylinder) \\
Plateau & Levels off & Nearly constant & Spectral discreteness \\
\hline
\end{tabular}
\caption{Comparison of finite-$N$ KM dynamics with the gravitational
description of the trace SFF. The middle columns summarize the
numerical results in Fig.~\ref{fig:km-late-time}. The last column
gives the corresponding interpretation for the trace SFF.
The disconnected disks also reproduce the Schwarzian growth of magic
in DSSYK. The connected contribution to the KM form factor remains
to be computed.}
\label{tab:sff-geometries}
\end{table}

Near its peak the sample mean of $\mathcal M_B$ exceeds
$\log d_+$, the upper bound on $\mathcal M_{\min}$ for every state
in this sector. Thus in at least some of these finite-$N$ samples
another stabilizer has a larger overlap than $B$. The turnover in
$\langle \mathcal M_B\rangle_{\rm KM}$ alone cannot establish a corresponding
turnover in $\overline{\mathcal M_{\min}}$.

\paragraph{Recovery of the initial ordering of KM overlaps.}
Once $\langle \mathcal M_B\rangle_{\rm KM}$ begins to fall, does the warmer
state retain its lead?
For $\beta_A J=1$ and $\beta_B J=3$, the warmer preparation
starts with a smaller $\mathcal M_B$ and overtakes the cooler
one at $tJ\sim1$ (Fig.~\ref{fig:km-reversal}(a)).
After both curves turn over, they nearly coincide in panel (b).

Panel (c) resolves their ordering by plotting the difference
for the same Hamiltonian and initial state, averaged over the
even-parity KM basis and disorder,
\begin{equation}
D(t)=\big\langle\mathcal M_B(t;\beta_A)-\mathcal M_B(t;\beta_B)\big\rangle_{\rm KM} .
\end{equation}
The difference changes from positive to negative on a time scale
of a few hundred $J^{-1}$. Thus the warmer curve falls below the
cooler one again on average. The data do not establish a unique
recrossing time or an infinite-time ordering.

\paragraph{Late-time ordering after stabilizer optimization.}
At $N=18$, the KM-basis average in Fig.~\ref{fig:km-reversal}(c)
returns to negative values, whereas the four-time average after
optimization in Fig.~\ref{fig:opt-large}(b) is positive.
The two figures use different time windows and different
averages over KM states. When we use the same Hamiltonians,
initial state and four times for both observables, optimization
increases the mean difference, but the sign of the mean before
optimization is unresolved (Appendix~\ref{app:opt-large}).

For $N=12$ the optimized mean returns to negative values, but
for $N=14,16$ it remains positive over the sampled late times
(Appendix~\ref{app:opt-large}). The recovery of the initial ordering
in the KM overlap alone therefore does not settle the late-time
ordering of magic at large $N$.

\paragraph{The independent-phase test.}
\label{sec:phases}
Figure~\ref{fig:km-reversal}(c) shows that the warmer state
again has a smaller $\mathcal M_B$ on average at late times.
How can the overlap retain a memory of the preparation temperature
after the energy components have dephased?

Euclidean evolution changes the relative magnitudes of the energy
components, while real-time evolution changes only their phases.
Both enter the squared overlap with the original KM state,
\[
 F_B(t;\beta)=
 \frac{\left|\sum_n w_n e^{-\beta E_n/2}e^{-itE_n}\right|^2}
 {\sum_n w_n e^{-\beta E_n}},\qquad w_n=|\langle E_n|B\rangle|^2 .
\]
To test whether the late-time ordering survives when the relative
phases are random, we replace $e^{-itE_n}$ by $e^{i\theta_n}$,
with independent angles drawn uniformly from $[0,2\pi)$.
We keep the same Hamiltonian, KM state and set of angles for
both temperatures. Denote the resulting fidelity by $F_B^{\rm ph}(\beta)$.

Since $\mathbb E_\theta[e^{i(\theta_n-\theta_m)}]=\delta_{nm}$,
the interference terms drop out of the phase average,
\[
 \mathbb E_\theta F_B^{\rm ph}(\beta)
 =\frac{\sum_n w_n^2 e^{-\beta E_n}}{\sum_n w_n e^{-\beta E_n}} .
\]
This is a weighted average of $w_n$, with weights proportional
to $w_n e^{-\beta E_n}$. The colder preparation gives more weight
to low energies. Since $w_n$ varies from level to level, the mean
fidelity can retain a temperature dependence even after dephasing.

The mean fidelity alone does not determine the sign of $D(t)$.
To compare with Fig.~\ref{fig:km-reversal}(c), we compute
$-\log F_B^{\rm ph}$ at each temperature for every draw and then
average the difference between the warmer and colder preparations.
For $N=18$, $\beta_A J=1$ and $\beta_B J=3$, random phases give
$-0.038$, while the mean of $D(t)$ over $300\leq tJ\leq 1000$
is $-0.037$. The two values agree within statistical errors
[Eq.~\eqref{eq:phase-control} in Appendix~\ref{app:numerics}].

\textit{Independent phases reproduce both the sign and the magnitude
of the late-time difference in $\mathcal M_B$, but they cannot tell
us when the initial ordering returns.} The test retains the actual
energy levels and their correlations in the preparation weights.
It removes the time dependence of the relative phases
$-t(E_n-E_m)$. The return time therefore provides a way to probe
the role of spectral correlations beyond what we learn from the
late-time average alone.

\FloatBarrier
\section[Summary and discussion]{Summary and discussion --{\normalsize\itshape Magic Gives SYK Its Spacetime}--}
\label{sec:summary_discussion}

\subsection{Summary}

Can a black hole in SYK be described by a stabilizer state? If not, how much magic does it possess, and what determines its growth?
The KM construction lets us follow the preparation from a state
with exactly zero magic. The original boundary state $|B\rangle$
is a Majorana stabilizer. At short Euclidean times the min-relative
entropy of magic grows quadratically in the preparation time
$\beta/2$. The coefficient is the initial energy variance, whose
disorder average grows linearly with $N$ at fixed interaction order.

At low temperatures a different argument applies. In ordinary
SYK at fixed even $p\geq4$, all stabilizers have energies within
$O(J\sqrt N)$ of the infinite-temperature mean with high probability.
The low-temperature black hole lies an energy of order $NJ$ below
that mean. No stabilizer in the chosen Majorana basis can reproduce
this energy. For pure states with energy fluctuations of order
$J\sqrt N$ or smaller, the maximum stabilizer fidelity in this
energy range vanishes at least as fast as $1/N$
(Section~\ref{sec:stabilizer-energy}).

To compute the magic itself, we need the value of the largest
squared stabilizer overlap. In double-scaled SYK the amplitude
to any stabilizer $\phi$ differs from
$\langle\phi|B\rangle Z_q(\beta/2+it)$ by an additive error that
vanishes in probability uniformly over all stabilizers on compact
time intervals. Wherever the common factor stays bounded away
from zero on such an interval, $B$ is uniquely closest throughout
the interval with high probability.
Taking the Schwarzian limit next at fixed $\beta/C_\lambda>0$,
we find with probability tending to one that $B$ remains uniquely
closest throughout any prescribed finite interval of $t/\beta$.
Even the closest competitor has only half the squared overlap
of $B$ in these limits.

Three relations connect the magic of these states to entropy.
Euclidean preparation selects an energy window that carries a
vanishing fraction of the bare KM state's spectral weight.
Real-time evolution preserves this distribution and changes
the relative phases. The classical increase in magic equals
twice the real part of the change in the on-shell JT disk action
as its boundary length continues from $\beta/2$ to $\beta/2+it$.
Varying both times in the total magic also gives the local
information metric of the KM family. The three results are
\[
 \begin{aligned}
 \text{Preparation}\qquad
 \mathcal M_{\min}(0;\beta)&\sim S_\infty-S_0,\\[3pt]
 \text{Classical growth}\qquad
 \lim_{t/\beta\to\infty}\Delta\mathcal M_{\min}^{\rm cl}(t;\beta)
 &=2[S_{\rm cl}(\beta)-S_{\rm top}],\\[3pt]
 \text{Information curvature}\qquad
 \mathcal R_{\rm FS}^{\rm cl}(\beta)
 &=-\frac{12}{S_{\rm cl}(\beta)-S_{\rm top}} .
 \end{aligned}
\]
The first line compares leading terms in two expansions. At fixed
$b=\beta/C_\lambda>0$ the Schwarzian preparation magic and the
large-$p$ entropy deficit of ordinary SYK both have leading term
$\pi^2/(2\lambda)$ upon setting $\lambda=2p^2/N$. The deficit
measures the reduction in the number of accessible states on a
logarithmic scale. The prepared state remains pure.

The last two lines concern the classical Schwarzian contribution.
The common edge factor $A_\lambda$ cancels from the growth
and drops out of the metric. The entropy above extremality then
sets the scale of growth and the inverse magnitude of the curvature
of the state manifold. We take $t/\beta\to\infty$ last in the
classical growth function. Schwarzian fluctuations continue to
give logarithmic growth.

A warmer black hole starts with less magic but gains more through
dephasing. This competition produces the Mpemba reversal.
At every fixed $0<q<1$ we establish at least one crossing in
DSSYK. The limiting Schwarzian curves cross exactly once at
positive time. For fixed $0<b_A<b_B$, choose any fixed interval
$0\leq t/\beta_A\leq L$ containing this crossing in its interior.
In the ordered limits the microscopic curves also cross exactly
once on this interval with probability tending to one. This
last statement gives no bound on later crossings at times that
grow in thermal units.

In quartic SYK, bounds on the fidelities of the numerically
propagated states establish an early reversal of the optimized
magic in all 64 samples at $N=36$ and in one realization at $N=52$.
At $N=18$, the initial ordering returns at late times for
$\mathcal M_B$ averaged over the even KM basis and disorder.
The late-time averages of $\mathcal M_{\min}$ use a fixed KM label
and a different set of times. Their ordering varies with $N$
in the samples we studied.

\subsection{Discussion}

Our results raise three broader questions. What does magic measure
in the gravitational description? How far does the correspondence
extend beyond the Schwarzian regime? Which aspects of the relation
between magic and gravity survive in higher dimensions?

\subsubsection*{I. What does magic measure in gravity?}

\paragraph{Stabilizer optimization and bulk geometry.}
The JT calculation determines how the overlap changes with time.
What changes in the bulk when we vary the reference stabilizer?
In the picture of Section~\ref{sec:eow-stabilizers}, varying
$\phi$ changes the internal brane overlap $\langle\phi|B\rangle$.
The optimal reference matches the internal state selected by the
KM preparation. The next closest stabilizer provides a quantitative
test. Its squared overlap approaches half the optimal value, giving
the same time dependence and an additive gap of $\log 2$
[Eq.~\eqref{eq:next-stabilizer-gap}]. A bulk derivation must
reproduce this gap, the KM spectral weight and the uniform control
over reference states. The disk calculation of the growth itself
is independent of the proposed brane interpretation.

\paragraph{Magic and the gravitational phase space.}
In holography, entanglement entropy measures the area of an extremal
surface in the bulk at leading order. Could magic measure an area
in the \emph{phase space} of gravitational solutions?

The information geometry of the KM states suggests how to pose this
question. Varying the Euclidean preparation time $\beta/2$ and the
real time $t$ independently gives a two-dimensional family of states.
A K\"ahler potential on this family determines both the Fubini--Study
metric, which measures how distinguishable nearby states are, and a
symplectic form, which tells us which variations are canonically paired.
Wherever the same stabilizer remains closest, the full magic
$\mathcal M_{\min}$ serves as such a potential.
Appendix~\ref{app:KM-overlap-geometry} shows that for $z=\beta/2+it$
the Berry curvature is
\[
 \Omega=-i\partial\bar\partial\mathcal M_{\min}
 =d\langle H\rangle\wedge dt
 =-\operatorname{Var}_{B(\beta)}(H)\,d\beta\wedge dt .
\]
Changing the preparation time varies the mean energy, while real-time
evolution preserves it. The form $d\langle H\rangle\wedge dt$ pairs
these two variations just as $dp\wedge dq$ pairs momentum and position.
\emph{Although magic depends only on the magnitude of an overlap,
its dependence on the two times determines the Berry curvature.}
Each reference with nonzero overlap gives the same local curvature.
Optimization selects the potential that represents magic and can
produce a kink where the closest stabilizer changes.

Belin, Lewkowycz and S\'arosi~\cite{BelinLewkowyczSarosi2019}
showed that the K\"ahler form on a space of Euclidean sources
reproduces the bulk symplectic form. Their result suggests a concrete
test for the one-sided KM black hole. At classical order the energy
above extremality is $2\pi^2 C/\beta^2$. Differentiating with respect
to $\beta$ gives the boundary prediction
\[
 \Omega^{\rm cl}
 =-\frac{4\pi^2 C}{\beta^3}\,d\beta\wedge dt
 =-\frac{S_{\rm cl}(\beta)-S_{\rm top}}{\beta^2}\,d\beta\wedge dt .
\]
Does the gravitational symplectic form evaluated on variations of
the preparation length and the Lorentzian boundary time reproduce
this expression? A direct calculation must match the normalization
and orientation of Eq.~\eqref{eq:km-berry-form} and account for
possible contributions from the EOW brane and its corners.

The area question requires more than this local comparison.
Whenever $B$ is closest at the end of the preparation, we have
the exact finite-$N$ identity of Eq.~\eqref{eq:km-magic-area},
\[
 \mathcal M_{\min}(0;\beta)=-\int_{\mathcal D_\beta}\Omega .
\]
The diamond $\mathcal D_\beta$ in Fig.~\ref{fig:km-kahler-area}
extends from the bare KM state to the prepared black hole state.
If the bulk correspondence holds throughout this diamond,
\emph{the magic required to prepare the black hole measures a
symplectic area in gravitational phase space.} The diamond reaches
zero preparation time, however, where the Schwarzian approximation
breaks down. A local match in JT gravity would therefore leave the
bulk interpretation of the full preparation magic open.

\paragraph{Black hole entropy and the time scale of magic growth.}
The black hole entropy stays constant while magic grows.
Euclidean preparation fixes the energy distribution and hence
the thermodynamic entropy associated with the black hole.
Real-time evolution preserves every energy probability, but the
relative phases of the energy components change. As these components
dephase, the overlap with the original KM state decreases.
As long as this state remains closest, the decrease translates
directly into an increase in magic.

Goto, Nosaka, and Nozaki~\cite{Goto:2021wfs} observed the growth of
mana and robustness of magic in a chaotic spin chain and proposed
an entropy bound on mana for a holographic thermofield double.
For a one-sided black hole, our result for the min-relative entropy
of magic lets us ask both how much magic dephasing generates and
how long it takes to generate it.

Let $t_{1/2}$ be the time at which the classical increase in magic
reaches half its asymptotic value. Equation~\eqref{eq:intro-entropy-profile}
gives
\[
 \Delta\mathcal M_{\min}^{\rm cl}(\infty;\beta)
 =2\bigl[S_{\rm cl}(\beta)-S_{\rm top}\bigr],
 \qquad t_{1/2}=\frac{\beta}{2}.
\]
Here we take $t/\beta\to\infty$ after the ordered limits and retain
only the classical contribution. The Schwarzian fluctuations continue
to give logarithmic growth. \emph{The entropy above extremality sets
the magnitude of the classical increase, and the time to reach half
of it equals the duration of the Euclidean preparation.}

The appearance of the thermal time scale invites a comparison with
quantum chaos. In the maximally chaotic regime of SYK, the thermal
Lyapunov exponent is $\lambda_L=2\pi/\beta$ to leading
order~\cite{MaldacenaStanford2016}. Using
$S_{\rm cl}(\beta)-S_{\rm top}=4\pi^2 C/\beta$, we can  write
\[
 \Delta\mathcal M_{\min}^{\rm cl}(\infty;\beta)=4\pi C\lambda_L,
 \qquad t_{1/2}=\frac{\pi}{\lambda_L}.
\]
Thus half of the classical increase occurs in $\pi$ Lyapunov times.
This is much shorter than the scrambling time in ordinary large-$N$
SYK, which grows as $\lambda_L^{-1}\log N$ at fixed strong coupling.

The distinction is already visible at early times. The Lyapunov
exponent characterizes exponential growth in an out-of-time-order
correlator, whereas the initial increase in magic is quadratic in
$t$. Its coefficient follows from the energy variance in
$|B(\beta/2)\rangle$ alone [Eq.~\eqref{eq:sch-km-rate}], because the
return amplitude weights each energy by $e^{-\beta E/2}$.
The two time scales share a temperature dependence, but this alone
does not establish that scrambling drives the growth of magic.

\paragraph{Magic, complexity, and the missing gates problem.}
The classical contribution to magic approaches a finite limit at late
times, even though the circuit complexity of a black hole state
is expected to keep growing long after thermalization. A similar
saturation led to the \emph{missing gates problem} in the
complexity $=$ action proposal. In conventional JT gravity, the
late-time growth rate of the Wheeler--DeWitt patch action vanishes.
Where, then, are the gates responsible for the continued growth of
complexity? Brown et al.~\cite{BrownMissingGates} recovered the
expected growth by accounting for a boundary term in the dimensional
reduction of a charged black hole. More generally, the action growth
rate is sensitive to boundary terms and cutoff prescriptions
\cite{Goto:2018iay,AlishahihaJT}.

For magic, a simple example explains why a vanishing growth rate
poses no such puzzle. A Clifford unitary $U$ permutes the stabilizer
states, so
\[
 \max_{\phi\in\STAB}|\langle\phi|U|\psi\rangle|^2
 =\max_{\phi\in\STAB}|\langle\phi|\psi\rangle|^2 .
\]
For example, a Hadamard gate followed by a controlled-NOT gate
takes $|00\rangle$ to $(|00\rangle+|11\rangle)/\sqrt{2}$.
Preparing the Bell pair from the product state requires an
entangling gate, yet both states have zero magic.
\emph{Circuit complexity can therefore grow without any increase
in magic.} This observation requires no assumption that late-time
SYK evolution is Clifford.

In our calculation, the microscopic KM overlap fixes the action
difference on the analytically continued Euclidean disk
[Eq.~\eqref{eq:magic_as_complex_JT_action}]. Its classical growth
rate falls as $t^{-3}$, whereas the conventional JT result for the
Wheeler--DeWitt patch decays exponentially [Eq.~\eqref{eq:jt-ca-rates}].
The disk thus describes how dephasing changes the overlap with the
closest stabilizer. Its saturation at classical order places no
upper bound on the subsequent growth of circuit complexity.

The Bell pair example also illustrates why the magic generated
during Euclidean preparation tells us only part of what it costs
to prepare a black hole. For the KM state, we compute the magic of
the normalized output of $e^{-\beta H/2}$ acting on $|B\rangle$.
The cost of implementing this nonunitary evolution depends on the
algorithm. In particular, the output magic alone does not determine
the resources required by
imaginary-time algorithms~\cite{Motta:2019yya,Leadbeater:2023kal}
or methods based on block encoding~\cite{Gilyen:2018qsvt}.
These resources can include gates and measurements, as well as repeated
runs when a probabilistic protocol relies on postselection.

\subsubsection*{II. Beyond the Schwarzian disk}

\paragraph{Can gravity predict magic without identifying the closest stabilizer?}
In the Schwarzian limit of double-scaled SYK, a single overlap
determines magic because the original KM boundary state remains
closest. In ordinary SYK, another stabilizer may have a larger
overlap. Using the KM state alone would then overestimate the magic,
but even a large overestimate cancels from the growth if it is the
same at both times [Eq.~\eqref{eq:fixed-gap-change}].

Suppose the JT disk captures the leading change in the KM overlap
diagnostic, an open question discussed in Appendix~\ref{app:sch-km}.
The key numerical test in quartic SYK is then whether the change in
the overestimate from preparation to a fixed $t/\beta$ becomes
negligible compared with the classical growth scale $C/\beta$ as
$N$ increases. \emph{Gravity may predict the leading growth of magic
even when the closest stabilizer changes.}

\paragraph{Can wormholes explain the return of the initial magic ordering?}
In the Schwarzian limit, the warmer state starts with less magic
and overtakes the colder one exactly once. In quartic SYK at $N=18$,
we see a further reversal in the KM overlap diagnostic $\mathcal M_B$.
Averaged over the even KM basis and disorder, the warmer curve
rises above the colder one near $tJ=1$ and falls below it again
on the scale of a few hundred $J^{-1}$
(Fig.~\ref{fig:km-reversal}). What sets the time of this return?

A clue comes from Fig.~\ref{fig:km-late-time}. The mean of
$\mathcal M_B$ peaks near the dip of the KM spectral form factor
and falls during the ramp. In JT gravity a connected wormhole,
the double trumpet, accounts for the ramp of the averaged
\emph{trace} spectral form factor~\cite{SSSKMJT2019}.
It is natural to ask whether a similar contribution to the KM
overlaps could explain why the two curves cross again.

Our independent-phase test sharpens this question. Keeping the
actual energy levels and KM weights but replacing the dynamical
phases by independent random phases reproduces both the sign and
the magnitude of the late-time difference within statistical errors
(Appendix~\ref{app:numerics}). This replacement removes the time
dependence that would tell us when the difference changes sign.
\emph{The timing of the return may therefore reveal more about
spectral correlations than the late-time ordering alone.}
One could test this by replacing the spectrum with uncorrelated
levels drawn from the same smooth density, keeping the KM weights
fixed, and comparing how the timing changes with $N$ and the two
temperatures.

A common multiplicative correction to both fidelities cancels in
their log ratio. A wormhole explanation must therefore predict
how the correction differs between temperatures as a function of
time. One possible route is a replica calculation with KM boundary
conditions, normalizing each realization before averaging the
logarithm over disorder and the even KM basis. Even if this
explains the return for $\mathcal M_B$, whether it survives
stabilizer optimization remains a separate question.

\subsubsection*{III. Magic and gravity beyond SYK}

\paragraph{Can the KM construction be extended to higher dimensions?}

Can Euclidean evolution prepare a higher-dimensional AdS black hole
from a state with exactly zero magic? A direct analogue of the KM
construction would start with a microscopic stabilizer state that
realizes a conformal boundary condition at long distances. In a
holographic CFT, we would then need to identify an EOW brane dual
to that boundary condition and establish when a one-sided black hole
saddle dominates the preparation. Even then, computing the magic
of the resulting state would require understanding how the bulk
description changes as we vary the reference stabilizer.

The first step can be studied directly in field theory. For a CFT
on a spatial manifold $\Sigma$, the amplitude
\begin{equation}
 Z_{B_2,B_1}(u)
 =\langle B_2|e^{-uH}|B_1\rangle
\end{equation}
is a path integral on $\Sigma\times[0,u]$. The wave functionals of
the preparation state $B_1$ and the reference state $B_2$ specify
the boundary data at Euclidean times $\tau=0$ and $\tau=u$,
respectively. Setting $B_1=B_2=B$ gives the analogue of the KM
amplitude $Z_B(u)$. A continuum conformal boundary state generally
has divergent norm, and the boundary condition alone does not specify
a Pauli group. We therefore ask whether, for a fixed microscopic
regularization and Pauli group, a stabilizer state can impose the
desired boundary condition in the long-distance limit.

The three-dimensional Ising CFT provides a concrete example.
In the fuzzy-sphere regularization, Zhou and Zou
\cite{ZhouZouIsingSurface}
considered the two polarized states
\begin{equation}
 |\hat z\rangle
 =\prod_m c^\dagger_{m,\uparrow}|\mathrm{vac}\rangle,
 \qquad
 |\hat x\rangle
 =\prod_m
 \frac{c^\dagger_{m,\uparrow}+c^\dagger_{m,\downarrow}}
 {\sqrt2}|\mathrm{vac}\rangle,
\end{equation}
where $m$ labels the orbitals on the fuzzy sphere.
When imposed at the Euclidean time boundary,
the $z$-polarized state explicitly breaks the Ising
$\mathbb Z_2$ symmetry and realizes the normal boundary
condition, while the $x$-polarized state preserves
the symmetry and realizes the ordinary boundary condition.

We observe that both states are exact stabilizer states.
Ordering the two spin modes of each orbital consecutively
and using the occupation-number basis, we obtain
\begin{equation}
 |\hat z\rangle=\bigotimes_m |10\rangle_m,
 \qquad
 |\hat x\rangle=\bigotimes_m
 \frac{|10\rangle_m+|01\rangle_m}{\sqrt2}.
\end{equation}
The former is a computational basis state and the latter
is a tensor product of Bell pairs.
Both therefore have exactly zero magic.

The Ising example shows that a microscopic stabilizer can realize a
conformal boundary condition. It also illustrates why optimizing the
overlap may be harder in higher dimensions. Keep the preparation state $B_1$ fixed and
change the reference $B_2$ from $|\hat z\rangle$ to $|\hat x\rangle$.
Both references have zero magic, yet the boundary condition at
$\tau=u$ changes from normal to ordinary. The two amplitudes can
therefore differ in their dependence on $u$, even after an overall
normalization is removed.

In DSSYK, by contrast, the common time dependence of the amplitudes
suggests that different stabilizers label internal states of an EOW
brane in a single geometry. If different conformal boundary conditions
in a holographic CFT correspond to branes of different tensions,
changing the reference could change the dominant bulk saddle itself.
\emph{Optimizing over stabilizers might then require comparing
different bulk geometries.} It remains open whether this occurs when a holographic CFT evolves
from a microscopic stabilizer state into a state dual to a black hole.

\paragraph{How much magic does the entanglement spectrum require?}
Even if we cannot identify the closest stabilizer, we can bound
the magic of a pure state $|\psi\rangle$ using a single spatial
region $A$. In a regulated CFT, take $A$ to be a subset of the
qubits. For any stabilizer state, the reduced density matrix on
$A$ is proportional to a projector of rank $2^k$
(Appendix~\ref{app:closest-stabilizer}). Its nonzero eigenvalues
are therefore all equal. Since unitaries $U_A\otimes U_{\bar A}$
preserve these eigenvalues, a nonflat spectrum certifies magic
that no choice of basis on either side of the cut can remove
\cite{Cao:2024gby}.

In a semiclassical Einstein gravity dual, the backreaction of a
cosmic brane can reveal this nonflatness. A flat spectrum gives
the same refined R\'enyi entropy for every R\'enyi index. A change
in the brane area with the index therefore certifies magic if the
change exceeds the uncertainty of the bulk calculation for the
same regulated region~\cite{DongGravityRenyi,Cao:2024gby}.

Knowing the full spectrum lets us quantify how much magic survives
all such basis changes. Let $p_1\geq p_2\geq\cdots$ be the eigenvalues
of $\rho_A=\Tr_{\bar A}|\psi\rangle\langle\psi|$. The minimum of
$\mathcal M_{\min}$ over $U_A\otimes U_{\bar A}$ defines the nonlocal
magic $\mathcal M_{\min}^{\rm NL}$ across this cut. Combining
Sierant's exact result~\cite[Theorem~1]{Sierant2026NonlocalMagic}
with the overlap of $|\psi\rangle$ with any reference stabilizer
$B$ gives, in our natural logarithm convention,
\begin{equation}
 \underbrace{-\log\!\left[
 \max_{0\leq k\leq \nu}
 \frac{1}{2^k}\left(\sum_{i=1}^{2^k}\sqrt{p_i}\right)^2
 \right]}_{\mathcal M_{\min}^{\rm NL}(\psi)}
 \leq \mathcal M_{\min}(\psi)
 \leq \mathcal M_B(\psi),
 \label{eq:cft-flat-bound}
\end{equation}
where $\nu$ is the number of qubits on the smaller side.
The lower bound follows because we can leave both bases unchanged.
The upper bound follows because the closest stabilizer has at least
as much overlap as $B$. Thus the entanglement spectrum and a single
boundary overlap constrain magic from opposite sides.

\paragraph{Black hole heat capacity as a witness of magic.}
For a one-sided black hole, finding a microscopic stabilizer that
realizes the desired conformal boundary condition remains a challenge.
With two copies of a regulated CFT, we have a natural starting point
in any dimension. In conjugate qubit bases the infinite-temperature
thermofield double (TFD) is a product of Bell pairs and has zero
magic. Euclidean evolution for $\beta/2$ on one copy prepares the
TFD at inverse temperature $\beta$, dual in the black hole phase
to a two-sided geometry~\cite{HartmanMaldacenaInteriors}.

To see whether this preparation generates magic, we need only
measure fluctuations of the modular Hamiltonian $K_L=-\log\rho_L$.
For a flat spectrum of rank $r$, $K_L$ equals $\log r$ on the
support of $\rho_L$, so its variance, the capacity of entanglement
$C_E$, vanishes. For the TFD, tracing out the right copy gives
\[
 \rho_L=\frac{e^{-\beta H}}{Z(\beta)},\qquad
 K_L=\beta H+\log Z(\beta).
\]
The additive constant drops out of the variance. By the canonical
fluctuation formula, the remaining term is precisely the heat
capacity $C_V$ of one copy,
\begin{equation}
 C_E=\operatorname{Var}_{\rho_L}(K_L)
 =\beta^2\operatorname{Var}_{\rho_L}(H)=C_V .
\end{equation}
A positive heat capacity therefore rules out a flat spectrum and
certifies nonzero nonlocal magic across the two copies. When a
thermodynamically stable black hole dominates the canonical ensemble,
its heat capacity gives the leading contribution to $C_V$.
\emph{In ordinary SYK, the energy of a low-temperature black hole
certifies magic. In a holographic TFD, a positive black hole heat
capacity does.}

Real-time evolution acting separately on the two copies preserves
the Schmidt coefficients. The spectral lower bound therefore stays
fixed even when magic in the chosen basis changes. To follow that
change, we return to the time-dependent boundary overlap in the
one-sided construction.

\paragraph{Black hole entropy and the dimensional dependence of magic growth.}
Our Schwarzian result has two striking features. The classical
growth of magic is monotonic, and its magnitude is fixed by the
black hole entropy above extremality. Are both properties universal
in holographic theories?

To separate these questions, consider a $d$-dimensional holographic
CFT in which Euclidean evolution from a conformal boundary state
prepares a one-sided asymptotically AdS black hole with an EOW
brane~\cite{CooperBlackHoleMicrostate}. Suppose a microscopic
stabilizer $|B\rangle$ realizes this boundary condition. We first
keep $B$ fixed as the reference, so the quantity we can compute is
$\Delta\mathcal M_B$. As in the KM construction, let $\tau=\beta/2$
be the Euclidean preparation time. Its relation to the black hole
temperature depends on the boundary condition.

Taking the ratio of the squared overlaps at times $t$ and zero
cancels the normalization of the prepared state. In terms of
$Z_B(u)=\langle B|e^{-uH}|B\rangle$, this gives
\begin{equation}
 \Delta\mathcal M_B(t;\beta)
 =2\left[\log Z_B(\tau)
 -\operatorname{Re}\log Z_B(\tau+it)\right],
 \label{eq:higher-d-return}
\end{equation}
Cardy obtained the same partition-function ratio for the return
amplitude after a CFT quench~\cite[Eqs.~(4) and~(5)]{CardyHigherRevivals}.
There the bra and ket each supply a Euclidean segment of length
$\beta/4$. Here the ket supplies the entire segment of length
$\beta/2$, since the reference bra remains fixed.

On a flat spatial torus $\Sigma$ of volume $V=L^{d-1}$, $Z_B(u)$
is the partition function on the slab $\Sigma\times[0,u]$ with the
same boundary condition at both ends. With a UV cutoff $a$ and
$a\ll u\ll L$, we expect
\begin{equation}
 \log Z_B(u)
 =
 \underbrace{c_{\rm bulk}\frac{Vu}{a^d}}
 _{\text{bulk UV divergence}}
 +
 \underbrace{2c_{\rm bdy}\frac{V}{a^{d-1}}}
 _{\text{boundary UV divergences}}
 +
 \underbrace{\kappa_B\frac{V}{u^{d-1}}}
 _{\text{Casimir contribution}}
 +\cdots .
 \label{eq:higher-d-casimir}
\end{equation}
The first two terms measure the spacetime volume and the total
boundary area. Both cancel in Eq.~\eqref{eq:higher-d-return} because
$\operatorname{Re}(\tau+it)=\tau$. What survives at leading order is
the Casimir interaction between the boundaries. Once the local UV
terms have been removed, the separation $u$ is the only length
scale controlling this interaction per unit spatial volume in the
large-volume limit. Conformal invariance thus fixes the power of
$u$, leaving a dimensionless coefficient $\kappa_B$ that depends
on the boundary condition~\cite{CardyHigherRevivals}.

If the saddle responsible for this term remains dominant upon
continuation to $u=\tau+it$, its classical prediction is
\begin{equation}
 \Delta\mathcal M_B^{\rm cl}(t;\beta)
 \simeq\frac{2\kappa_B V}{\tau^{d-1}}
 \left[1-\operatorname{Re}
 \left(1+i\frac{t}{\tau}\right)^{-(d-1)}\right].
 \label{eq:higher-d-scaling}
\end{equation}
The power $d-1$ determines how the phase of the continued Casimir
term changes with time. In $\mathrm{AdS}_3/\mathrm{CFT}_2$ the
bracket reduces to $t^2/[(\beta/2)^2+t^2]$, precisely the monotonic
profile found in JT gravity. The two theories arrive at this result
for different reasons. In the two-dimensional CFT, conformal
invariance gives a Casimir term proportional to $V/u$. In SYK,
explicit breaking of the emergent reparametrization symmetry
introduces the dimensionful coupling $C$
\cite{MaldacenaStanford2016,KitaevSuh2018}, giving
$\log Z_{\rm Sch}^{\rm cl}(u)=2\pi^2C/u$. It is this shared $1/u$
dependence that explains the agreement. Simply setting $d=1$ in
Eq.~\eqref{eq:higher-d-scaling} would miss the Schwarzian dynamics.

\emph{In $\mathrm{AdS}_4$ and higher dimensions, a single classical
saddle can already predict a rise and subsequent fall in
$\mathcal M_B$.} For $d\geq3$ and $\kappa_B>0$, the derivative of
the bracket in Eq.~\eqref{eq:higher-d-scaling} with respect to
$y=t/\tau$ is $(d-1)(1+y^2)^{-d/2}\sin(d\arctan y)$. It first
changes sign from positive to negative at
\begin{equation}
 t_{\rm peak}
 =\frac{\beta}{2}\tan\left(\frac{\pi}{d}\right).
 \label{eq:higher-d-peak}
\end{equation}
For $d=3$, the bracket reaches $9/8$ at $t=\sqrt3\,\beta/2$
before decreasing toward its formal asymptote of unity. This
maximum concerns a single preparation. It is distinct from the
reversal of the ordering of two temperatures in finite-$N$ SYK.
No connected wormhole is needed to produce the maximum in this
saddle's contribution. Whether it appears in the full overlap
depends on saddle dominance. The real part of the continued Casimir
term changes sign already at $t=\tau\tan[\pi/(2(d-1))]<t_{\rm peak}$,
so a competing saddle could take over before the peak.

While the time dependence varies with dimension, the overall scale
can still have a thermodynamic interpretation. Consider a tensionless
EOW brane that bisects a Euclidean planar AdS black hole. Reflection
across the brane doubles the slab width $u$ into a thermal circle
of circumference $2u$. In the absence of additional brane
contributions, the finite classical action is half that of the
thermal geometry, so
\[
 \log Z_B^{\rm cl}(u)=\frac12\log Z_{\rm th}^{\rm cl}(2u).
\]
Since $\log Z_{\rm th}^{\rm cl}(\beta)\propto V/\beta^{d-1}$,
applying $1-\beta\partial_\beta$ gives
$S_{\rm BH}(\beta)=d\log Z_{\rm th}^{\rm cl}(\beta)$. At
$u=\tau=\beta/2$, the prefactor in Eq.~\eqref{eq:higher-d-scaling}
is therefore $2\log Z_B^{\rm cl}(\tau)=S_{\rm BH}(\beta)/d$, and
\begin{equation}
 \Delta\mathcal M_B^{\rm cl}(t;\beta)
 \simeq
 \frac{S_{\rm BH}(\beta)}{d}
 \left[
 1-\operatorname{Re}
 \left(1+\frac{2it}{\beta}\right)^{-(d-1)}
 \right].
 \label{eq:higher-d-slab}
\end{equation}
The entropy here belongs to the thermal geometry obtained by
doubling the overlap amplitude $Z_B(\beta/2)$. Doubling the
squared norm $Z_B(\beta)$ of the unnormalized ket would instead
give a thermal circle of circumference $2\beta$.

\emph{For this saddle, black hole entropy sets the scale of the
increase in $\mathcal M_B$, while the spacetime dimension of the
CFT determines its time dependence.} Whether a maximum survives
optimization over stabilizers remains open. Equation~\eqref{eq:cft-flat-bound}
suggests a way to test this without finding the closest stabilizer.
If the lower bound from the entanglement spectrum at the predicted
peak exceeds the upper bound from the boundary overlap at a later
time, the optimized magic must also decrease between those times.

\medskip
\noindent
We began by asking what role magic plays in the emergence of
spacetime. Highly entangled stabilizer states capture important
features of holographic geometry. Yet in ordinary SYK at fixed
even $p\geq4$, the energy of a low-temperature black hole lies
beyond the reach of every stabilizer in the chosen Majorana basis
with high probability at large $N$.

The Schwarzian limit of double-scaled SYK allows us to go further.
Euclidean evolution prepares a black hole from a KM boundary state
with exactly zero magic. Remarkably, the overlap with this boundary
state tends to zero, yet it remains the unique closest stabilizer
with high probability throughout any fixed finite interval of
$t/\beta$. This persistence lets us compute the growth of magic
from a single overlap in the gravitational path integral.

Two geometries meet in this result. As a function of preparation
time and real time, magic is a local K\"ahler potential for the
information geometry of the quantum states. Its classical growth
is determined by the on-shell action of the JT disk continued to
complex time. The same black hole entropy above extremality that
sets the scale of this growth also fixes the classical scalar
curvature of the space of states.

\emph{These results suggest that magic may be a necessary ingredient
in the emergence of gravitational dynamics from entanglement.}

\FloatBarrier
\section*{Acknowledgments}

The work of K.G. was supported by JSPS KAKENHI Grant Nos.~24K17048 and 22J00663.
The work of H.F. was supported by a Grant-in-Aid for JSPS fellows (Grant No.~24KJ1637). We used OpenAI's ChatGPT to assist with analytical calculations,
numerical evaluations, and manuscript editing. The authors take full
responsibility for the content of the manuscript.
\appendix

\section{Stabilizer overlaps and entanglement spectra}
\label{app:closest-stabilizer}

\paragraph{The gap between distinct stabilizers.}
To determine how far a state can move away from $B$ while $B$
is guaranteed to remain closest, we first bound the overlap between
two distinct stabilizer states. Let $g_1,\ldots,g_n$ generate the
stabilizer group $\mathcal S_\phi$ of $|\phi\rangle$ on $n=N/2$
qubits. Each factor $(\Id+g_j)/2$ projects onto the $+1$ eigenspace
of $g_j$. Expanding their product gives each group element once,
\[
 \Pi_\phi=|\phi\rangle\langle\phi|
 =\prod_{j=1}^n\frac{\Id+g_j}{2}
 =2^{-n}\sum_{g\in\mathcal S_\phi}g .
\]
For a second stabilizer state $|\chi\rangle$, we thus obtain
\[
 |\langle\phi|\chi\rangle|^2
 =\Tr(\Pi_\phi \Pi_\chi)
 =2^{-2n}\sum_{g\in\mathcal S_\phi}
           \sum_{h\in\mathcal S_\chi}\Tr(gh).
\]
If $g\in\mathcal S_\phi$ and $-g\in\mathcal S_\chi$, the two states
have opposite eigenvalues of $g$ and are orthogonal. Otherwise,
the only nonzero traces come from $g=h$, since the product of two
different Pauli strings is traceless unless they differ only by a
sign. Each common element contributes $\Tr(g^2)=2^n$.
If the intersection has $m$ independent generators, their $2^m$
distinct products exhaust the intersection. Hence
\begin{equation}
 |\langle\phi|\chi\rangle|^2
 =2^{-n}|\mathcal S_\phi\cap\mathcal S_\chi|
 =2^{m-n}.
 \label{eq:stabilizer_overlap_power}
\end{equation}
Sharing $n$ independent generators would fix the same state up to
phase. Thus distinct stabilizers have squared overlap at most $1/2$
and Fubini--Study distance at least $\arccos(1/\sqrt2)=\pi/4$.

Now let $\delta=d_{\rm FS}(B,\psi)$. For every stabilizer
$\phi\ne B$, the triangle inequality gives
\[
 d_{\rm FS}(\phi,\psi)
 \geq d_{\rm FS}(\phi,B)-\delta
 \geq \frac{\pi}{4}-\delta .
\]
For $\delta<\pi/8$ this lower bound exceeds $\delta$, so $B$ is
uniquely closest to $\psi$. Equivalently, it suffices that
$|\langle B|\psi\rangle|^2>\cos^2(\pi/8)$, as stated in
Eq.~\eqref{eq:ds-gap-criterion}.

\paragraph{How long is the original KM state uniquely closest?}
As we increase the Euclidean preparation time $\beta/2$, how much
can we infer about the closest stabilizer from the overlap with
the original KM state alone? Recall from Eq.~\eqref{eq:km-return-probability} that
\[
 F_B(0;\beta)=|\langle B|B(\beta)\rangle|^2
 =\frac{Z_B(\beta/2)^2}{Z_B(\beta)}.
\]
At $\beta=0$, $F_B(0;0)=1$ and $B$ is uniquely closest. Let $\beta_c$
denote the first inverse temperature at which another stabilizer
matches or exceeds this squared overlap,
\[
 \beta_c:=\inf\left\{\beta>0:
 \max_{\substack{\phi\in\STAB\\ \phi\ne B}}
 |\langle\phi|B(\beta)\rangle|^2\geq F_B(0;\beta)\right\}.
\]
We set $\inf\varnothing=\infty$. For $0\leq\beta<\beta_c$,
the magic is therefore $\mathcal M_{\min}(0;\beta)=-\log F_B(0;\beta)$.
A tie ends uniqueness but still allows $B$ to be optimal.

We can bound $\beta_c$ from both sides without performing the
maximization. By Eq.~\eqref{eq:km-initial-monotonicity}, $F_B(0;\beta)$ decreases
continuously from one whenever $B$ has support at more than one
energy. The distance bound above guarantees that $B$ remains
uniquely closest as long as $F_B(0;\beta)>\cos^2(\pi/8)$. The first
time $F_B(0;\beta)$ reaches this threshold thus gives a lower bound
on $\beta_c$. At equality the triangle inequality still makes
$B$ a closest stabilizer, but allows a tie.

For the upper bound, recall that Euclidean evolution preserves
fermion parity. The $d_{\pm}=2^{n-1}$ KM states in the parity sector of
$B$ form an orthonormal basis, so
\[
 \sum_{\mathbf s'}|\langle B_{\mathbf s'}|B(\beta)\rangle|^2=1,
 \qquad
 \max_{\mathbf s'}|\langle B_{\mathbf s'}|B(\beta)\rangle|^2
 \geq\frac{1}{d_{\pm}},
\]
where both expressions are restricted to this sector. If
$F_B(0;\beta)<1/d_{\pm}$, some other KM state must have a larger squared
overlap than $B$. For $d_{\pm}>1$, we can also rule out $B$ at
equality. Unless another basis state already does better, all
$d_{\pm}$ basis states must have squared overlap $1/d_{\pm}$.
Choose any other basis state $|B'\rangle$ in the sector. The state
$(|B\rangle+i^j|B'\rangle)/\sqrt2$ is a stabilizer for
$j=0,1,2,3$, since its support is an affine line and the relative
phase is a power of $i$~\cite{DDM03}. We can choose $j$ so that
the two terms in the overlap differ in phase by at most $\pi/4$.
Their coherent sum gives a squared overlap of at least
$(1+1/\sqrt2)/d_{\pm}$, strictly larger than that of $B$.
Combining the two bounds for $d_{\pm}>1$ gives
\begin{equation}
 \inf\{\beta>0:F_B(0;\beta)\leq\cos^2(\pi/8)\}
 \ \leq\ \beta_c\ \leq\
 \inf\{\beta>0:F_B(0;\beta)\leq1/d_{\pm}\}.
 \label{eq:euclidean-change-bounds}
\end{equation}
If $F_B(0;\beta)$ stays above $1/d_{\pm}$, the upper bound is infinite.
Restricting to one parity sector doubles the threshold $2^{-n}$
obtained by averaging all stabilizer projectors in the full Hilbert
space~\cite{KuengGrossDesign}.

For $1/d_{\pm}<F_B(0;\beta)<\cos^2(\pi/8)$, neither test decides
whether $B$ remains closest. This interval widens as $N$ grows
because $1/d_{\pm}$ tends to zero while the geometric threshold stays
fixed. In the ordered limits of Section~\ref{sec:schwarzian-overlap},
$d_{\pm}$ diverges in the double-scaling limit and $F_B(0;\beta)$ tends to zero in
the subsequent Schwarzian limit. Yet $B$ remains uniquely closest
with probability tending to one. Establishing this requires the
uniform bound on competing overlaps derived in
Appendix~\ref{app:uniform-km}.

\paragraph{Why stabilizers have a flat entanglement spectrum.}
The projector expansion also explains the powers of two in
Eq.~\eqref{eq:cft-flat-bound}~\cite{FattalStabilizerEntanglement}.
Let $A$ contain $n_A$ qubits. Tracing $\Pi_\phi$ over $\bar A$
removes every Pauli string that acts nontrivially on $\bar A$.
If the surviving subgroup on $A$ has independent generators
$h_1,\ldots,h_\ell$, then
\[
 \rho_A^\phi
 =2^{-n_A}\sum_{g_A\otimes\Id_{\bar A}\in\mathcal S_\phi}g_A
 =2^{\ell-n_A}\underbrace{\prod_{j=1}^{\ell}
 \frac{\Id_A+h_j}{2}}_{\Pi_A}.
\]
The factors commute, so $\Pi_A$ projects onto their common
$+1$ eigenspace. Since $\Tr\rho_A^\phi=1$, this space has
dimension $r=2^{n_A-\ell}$ and each nonzero eigenvalue is $1/r$.
These eigenvalues are the squares of the Schmidt coefficients.
Thus a stabilizer state of Schmidt rank $r$ has $r$ equal
Schmidt coefficients $1/\sqrt r$.
Sierant's theorem~\cite[Theorem~1]{Sierant2026NonlocalMagic}
then gives the optimized overlap at each allowed rank by aligning
these coefficients with the $r$ largest Schmidt coefficients
of the target.

\section{Clifford and Gaussian transformations in the Majorana representation}
\label{app:majorana-clifford}
\paragraph{Testing SYK evolution.}
A Clifford unitary maps each Hermitian string $\Gamma_B$ to a
single string $\pm\Gamma_{B'}$. For even $p$, SYK evolution gives
\begin{equation}
e^{-itH_{\rm SYK}}\Gamma_B e^{itH_{\rm SYK}} = \Gamma_B-it[H_{\rm SYK},\Gamma_B]+O(t^2).
\end{equation}
If $\Gamma_A$ anticommutes with $\Gamma_B$, then
\begin{equation}
[\Gamma_A,\Gamma_B] = 2\Gamma_A\Gamma_B.
\end{equation}
Consequently,
\begin{equation}
[H_{\rm SYK},\Gamma_B] = 2\sum_{A:\{\Gamma_A,\Gamma_B\}=0} J_A\Gamma_A\Gamma_B.
\end{equation}
For example, choose $\Gamma_B=\gamma_i$. For even $p$, precisely
the interaction terms containing $i$ anticommute with $\gamma_i$.
Each such term produces a distinct string of degree $p-1$ on
the remaining indices. If any of these couplings is nonzero,
a new string appears at order $t$ while the coefficient of
$\gamma_i$ remains close to unity. Thus for generic couplings
and sufficiently small nonzero $t$,
\begin{equation}
e^{-itH_{\rm SYK}}\notin\Cliff_n,\qquad n=N/2.
\end{equation}
Special times can be exceptions. For a single interaction
$H=J\Gamma_A$, the rotation is Clifford whenever
$Jt\in(\pi/4)\mathbb Z$.

\paragraph{Clifford gates and parity.}
In the Jordan--Wigner convention of Section~\ref{sec:syk-majorana-clifford},
a gate preserves both parity sectors if it commutes with $\prod_k Z_k$.
A single Hadamard exchanges $X_k$ and $Z_k$, and a controlled-NOT
maps the target $Z_j$ to $Z_iZ_j$. Both change the parity operator.
Two parity-preserving examples illustrate the distinction between
Clifford and Gaussian gates. The phase gate
\[
 P_k=\operatorname{diag}(1,i)
 =e^{i\pi/4}\exp\!\left(-\frac{\pi}{4}\gamma_{2k-1}\gamma_{2k}\right)
\]
acts by a signed permutation,
$(\gamma_{2k-1},\gamma_{2k})\mapsto(\gamma_{2k},-\gamma_{2k-1})$.
For $i\ne j$, controlled-$Z$ instead sends $X_i$ to $X_iZ_j$
and $Y_i$ to $Y_iZ_j$ while leaving the Jordan--Wigner prefix
unchanged. Thus, for $a=0,1$,
\[
 CZ_{ij}\gamma_{2i-a}CZ_{ij}^\dagger
 =\gamma_{2i-a}Z_j
 =-i\gamma_{2i-a}\gamma_{2j-1}\gamma_{2j}.
\]
This Clifford gate maps a Majorana to a cubic string, which excludes
a Gaussian realization.

\paragraph{Which Gaussian rotations are Clifford?}
\label{app:gaussian-clifford}

A parity-preserving Gaussian unitary $U_O$ generated by a
quadratic Hamiltonian acts as~\cite{BravyiFLO}
\begin{equation}
U_O\gamma_i U_O^\dagger=\sum_j O_{ij}\gamma_j, \qquad O\in SO(N).
\end{equation}
If $U_O$ is also Clifford, this sum must be a single signed
Majorana string. Since strings of different supports are
orthogonal under the trace inner product, the only possibilities
are $\pm\gamma_j$. Orthogonality of $O$ then forces each row
and each column to have exactly one nonzero entry, equal to
$+1$ or $-1$. Conversely, such a signed permutation maps every
product of Majoranas to a single string up to phase.
Thus the intersection consists, up to overall phases, of the
Gaussian unitaries implementing determinant-one signed permutations.

For example, let $i\ne j$ and set
$U_{ij}(\theta)=\exp[-\theta\gamma_i\gamma_j/2]$.
The Majorana anticommutation relations give
\begin{align}
U_{ij}(\theta)\gamma_i U_{ij}(\theta)^\dagger &=\gamma_i\cos\theta+\gamma_j\sin\theta,\\
U_{ij}(\theta)\gamma_j U_{ij}(\theta)^\dagger &=\gamma_j\cos\theta-\gamma_i\sin\theta .
\end{align}
All other Majoranas are fixed. This rotation is Clifford precisely
when $\theta\in(\pi/2)\mathbb Z$. The phase gate above realizes
$\theta=\pi/2$ on a paired set of Majoranas.

Halving this rotation angle gives the $T$ gate, with $T_k^2=P_k$.
Using $\hat n_k=(\Id+i\gamma_{2k-1}\gamma_{2k})/2$, we obtain
\[
 T_k=\operatorname{diag}(1,e^{i\pi/4})
 =\exp\!\left(i\frac{\pi}{4}\hat n_k\right)
 =e^{i\pi/8}\exp\!\left(-\frac{\pi}{8}\gamma_{2k-1}\gamma_{2k}\right).
\]
The quadratic generator makes $T_k$ Gaussian. At $\theta=\pi/4$,
however, each Majorana becomes a superposition of two Majoranas,
\[
 T_k\gamma_{2k-1}T_k^\dagger
 =\frac{\gamma_{2k-1}+\gamma_{2k}}{\sqrt2},
 \qquad
 T_k\gamma_{2k}T_k^\dagger
 =\frac{\gamma_{2k}-\gamma_{2k-1}}{\sqrt2}.
\]
Thus $T_k$ is non-Clifford. Yet every KM boundary state has a
definite occupation of mode $k$, so $T_k$ acts on it by a phase
and generates no magic.

A single quartic SYK interaction illustrates how the choice of
Majoranas changes this conclusion. Take $A=\{1,3,5,7\}$ and
$U=\exp(-i\pi\Gamma_A/8)$. The four Majoranas belong to distinct
pairs, so $\Gamma_A$ flips four occupations. Since $\Gamma_A^2=\Id$,
\[
 U|B_{\mathbf s}\rangle
 =\cos(\pi/8)|B_{\mathbf s}\rangle
 -i\sin(\pi/8)\Gamma_A|B_{\mathbf s}\rangle .
\]
The two terms have opposite eigenvalues of $S_1$. Consequently,
\[
 \langle B_{\mathbf s}|U^\dagger S_1 U|B_{\mathbf s}\rangle
 =s_1\bigl[\cos^2(\pi/8)-\sin^2(\pi/8)\bigr]
 =s_1/\sqrt2 .
\]
A Hermitian Pauli string has expectation value $0$ or $\pm1$ in
any stabilizer state, as follows from the stabilizer projector.
Thus this quartic rotation generates magic from every KM state
in the chosen pairing and is non-Clifford. It is also non-Gaussian,
since $U\gamma_1 U^\dagger=(\gamma_1-i\Gamma_A\gamma_1)/\sqrt2$
contains a cubic term.

\begin{center}
\small
\renewcommand{\arraystretch}{1.25}
\begin{tabular}{@{}lcc@{}}
\hline
Parity-preserving gate & Fermionic Gaussian & Clifford \\
\hline
Phase $P_k$ & Yes & Yes \\
$T_k$ & Yes & No \\
Controlled-$Z$ & No & Yes \\
Quartic rotation $\exp(-i\pi\Gamma_{\{1,3,5,7\}}/8)$ & No & No \\
\hline
\end{tabular}
\end{center}

\section{Magic and the information geometry of KM states}
\label{app:KM-overlap-geometry}

How well can we distinguish two KM states prepared for slightly
different Euclidean times or evolved for slightly different real
times? The Fubini--Study metric measures this local distinguishability.
For pure states it equals one quarter of the quantum Fisher information
matrix~\cite{Liu2020QFIM}. We show how the same K\"ahler potential
determines both this metric and the overlap between states at finite
separation. This explains why the initial growth of $\mathcal M_B$
and the decay of the autocorrelation probe the metric at different
points in the family of KM states.

We then reverse the question and reconstruct the metric from magic.
The DSSYK spectrum lets us track the curvature of this metric
as Euclidean preparation selects progressively lower energies.

\subsection{The Fubini--Study metric and Calabi's diastasis}

\paragraph{The metric on the KM family.}
The unnormalized vectors $|\Psi(z)\rangle=e^{-zH}|B\rangle$
define a holomorphic curve of rays in $\mathbb P(\mathcal H)$.
Its kernel $\langle\Psi(z_1)|\Psi(z_2)\rangle=Z_B(z_2+\bar z_1)$ gives
the pullback of the Fubini--Study K\"ahler potential. Writing
$K(a)=\log Z_B(a)$ for real $a$, we have
\begin{align}
 \mathcal K(z,\bar z)&=\log\langle\Psi(z)|\Psi(z)\rangle
 =K(z+\bar z),\\
 g_{z\bar z}&=\partial_z\partial_{\bar z}\mathcal K
 =K''(z+\bar z).
\end{align}
For $z=\beta/2+it$, differentiation gives
$K''(\beta)=\operatorname{Var}_{B(\beta)}(H)$. Hence
\begin{equation}
 ds_{\rm FS}^2=g_{z\bar z}\,dz\,d\bar z
 =\operatorname{Var}_{B(\beta)}(H)
 \left(\frac{d\beta^2}{4}+dt^2\right).
 \label{eq:km-information-metric}
\end{equation}
The factor $1/4$ comes from the Euclidean duration $\beta/2$.
At fixed $\beta$, the squared Fubini--Study speed is the energy
variance~\cite{AnandanAharonov}, and the quantum Fisher information
for estimating real time is $\mathcal I_{tt}(\beta)=4K''(\beta)$.

\paragraph{Calabi's diastasis and the KM overlap.}
For two points at finite separation we use Calabi's
diastasis~\cite{Calabi:1953,Bachas:2013nxa,Goto:2018jcs,Goto:2018akg,Goto:2020vad}.
Continuing the two arguments of the potential independently gives
$\mathcal K(z_2,\bar z_1)=\log Z_B(z_2+\bar z_1)$ locally away from zeros.
With conjugate branches for the two mixed terms, the restriction
of $\mathcal D_{\rm FS}$ in Eq.~\eqref{eq:KM-stabilizer-bound} to this family is
\begin{equation}
\mathcal D(z_1,z_2) = \mathcal K(z_2,\bar z_2)+\mathcal K(z_1,\bar z_1) -\mathcal K(z_2,\bar z_1)-\mathcal K(z_1,\bar z_2).
\label{eq:Calabi_diastasis_general}
\end{equation}
For the present family of states, this gives
\begin{equation}
\mathcal D(z_1,z_2) = K(z_2+\bar z_2)+K(z_1+\bar z_1)-\log|Z_B(z_2+\bar z_1)|^2.
\label{eq:Calabi_diastasis_K}
\end{equation}
Equivalently, using the inner product, the same quantity can be written as
\begin{equation}
\mathcal D(z_1,z_2) = -\log \frac{ |\langle \Psi(z_1)|\Psi(z_2)\rangle|^2 }{ \langle \Psi(z_2)|\Psi(z_2)\rangle \langle \Psi(z_1)|\Psi(z_1)\rangle }.
\label{eq:Calabi_diastasis_overlap}
\end{equation}
The normalization in Eq.~\eqref{eq:Calabi_diastasis_overlap} removes
the choice of representative of each ray.

\paragraph{Which point on the curve sets the initial growth?}
The overlap with the bare state compares the points $0$ and
$\beta/2+it$. By Eqs.~\eqref{eq:km-return-probability}
and~\eqref{eq:Calabi_diastasis_K},
\begin{align}
 \mathcal M_B(t;\beta)&=\mathcal D(0,\beta/2+it),\label{eq:MB_equals_diastasis}\\
 \Delta\mathcal M_B(t;\beta)
 &=\mathcal D(\beta/4,\beta/4+it)
 =-\log\frac{|Z_B(\beta/2+it)|^2}{Z_B(\beta/2)^2}.
 \label{eq:diastasis-growth}
\end{align}
The second identity holds because both squared norms at the
shifted points equal $Z_B(\beta/2)$. These points coincide
at $t=0$, so the metric there determines the quadratic term,
\begin{equation}
 \Delta\mathcal M_B(t;\beta)
 =K''(\beta/2)t^2+O(t^4)
 =\tfrac14\mathcal I_{tt}(\beta/2)t^2+O(t^4).
 \label{eq:variance-magic-finite-beta-curvature}
\end{equation}
Thus the relative loss of overlap with $B$ measures the local
distinguishability of states prepared for Euclidean time $\beta/4$.
The survival probability of $|B(\beta)\rangle$ probes the metric at
$\beta/2$ and has quadratic loss $K''(\beta)t^2$. The two
coefficients coincide at $\beta=0$.

The minimization in Eq.~\eqref{eq:KM-stabilizer-bound} also includes
stabilizers outside this curve. When $B$ is closest at both
endpoints, Eq.~\eqref{eq:diastasis-growth} gives the change in
$\mathcal M_{\min}$. In particular, for a fixed finite system at
$\beta=0$, Appendix~\ref{app:closest-stabilizer} guarantees this
equality for sufficiently small $|t|$. The same metric at the
origin gives the Euclidean coefficient in Eq.~\eqref{eq:KM-magic-growth}.

\subsection{Magic as a K\"ahler potential}
The metric determines the initial loss of overlap. Conversely,
the dependence of optimized magic on preparation time and real
time determines the metric. To see this, fix any reference
stabilizer $\phi$. Where its overlap is nonzero, the negative
logarithm of its squared overlap with the normalized state is
\[
 \mathcal M_\phi(z,\bar z)
 =\mathcal K(z,\bar z)-\log|\langle\phi|\Psi(z)\rangle|^2 .
\]
To see which part of this expression depends on the reference,
compare two stabilizers on a neighborhood where both amplitudes
are nonzero. The normalization of the prepared state cancels,
leaving
\[
 \mathcal M_\phi-\mathcal M_{\phi'}
 =-\log\left|
 \frac{\langle\phi|\Psi(z)\rangle}{\langle\phi'|\Psi(z)\rangle}
 \right|^2 .
\]
The ratio is holomorphic and locally admits a holomorphic logarithm.
Writing $f$ for the negative of this logarithm gives
\[
 \mathcal M_\phi-\mathcal M_{\phi'}=f(z)+\overline{f(z)},
 \qquad
 \partial_z\partial_{\bar z}(\mathcal M_\phi-\mathcal M_{\phi'})=0 .
\]
This is a K\"ahler transformation. By the same argument the
logarithm in $\mathcal M_\phi$ drops out of its mixed derivative.
Thus every fixed reference gives the same local metric, even
though the overlaps can differ by many orders of magnitude.

The optimized magic is the lower envelope of these potentials.
On any open region where the same stabilizer attains the minimum,
\begin{equation}
 \partial_z\partial_{\bar z}\mathcal M_{\min}
 =\left(\partial_\beta^2+\tfrac14\partial_t^2\right)
 \mathcal M_{\min}
 =g_{z\bar z}=\operatorname{Var}_{B(\beta)}(H).
 \label{eq:magic-kahler-potential}
\end{equation}
This holds even when the closest stabilizer differs from $B$.
At a change of minimizer the envelope can develop a kink although
the metric stays smooth. At finite $N$ a unique minimizer persists
in a neighborhood by continuity and finiteness of the stabilizer set.
\textit{The uniform uniqueness result of Appendix~\ref{app:ds-to-mpemba}
thus selects a single smooth K\"ahler potential along the entire
trajectory $|t|\leq L\beta$}, with probability tending to one in
the ordered limits at fixed $L$ and $b=\beta/C_\lambda>0$.
The divergent constant $-\log A_\lambda$ drops out of the metric.

It matters here that we use the \emph{total} magic. Subtracting
the initial value at each temperature removes a function of
$\beta$, which generally contributes to the metric. Wherever
both terms are smooth on their respective branches,
\[
 \partial_z\partial_{\bar z}\Delta\mathcal M_{\min}(t;\beta)
 =g_{z\bar z}-\partial_\beta^2\mathcal M_{\min}(0;\beta).
\]
Thus measuring the real-time increase alone leaves out the
curvature of the initial magic as a function of preparation time.

The same derivative determines the K\"ahler form. In our convention,
\[
 \omega_{\rm FS}
 =\frac{i}{2}\partial_z\partial_{\bar z}\mathcal M_{\min}
 \,dz\wedge d\bar z
 =\frac12 K''(\beta)\,d\beta\wedge dt
 =\frac12 dt\wedge d\langle H\rangle_{B(\beta)} .
\]
The last equality follows from $\langle H\rangle_{B(\beta)}=-K'(\beta)$.
Thus mean energy and real time form a conjugate pair up to the
normalization of the symplectic form.

\paragraph{Euclidean and Lorentzian evolution as K\"ahler partners.}
Euclidean preparation changes the magnitudes of energy components,
whereas real-time evolution changes their phases. The complex
structure of the KM family relates these two motions. Write
$x=\beta/2$, $z=x+it$ and let $|\psi\rangle$ be the normalized
representative $|\Psi(z)\rangle/\sqrt{Z_B(2x)}$. Projecting out the
component along the ray gives the tangent vectors
\[
 D_\mu|\psi\rangle=(\Id-|\psi\rangle\langle\psi|)\partial_\mu|\psi\rangle,
 \qquad \mu=x,t .
\]
Differentiating the state and its normalization gives
\[
 D_x|\psi\rangle=-(H-\langle H\rangle)|\psi\rangle,\qquad
 D_t|\psi\rangle=-i(H-\langle H\rangle)|\psi\rangle
 =iD_x|\psi\rangle .
\]
Thus the two velocities are orthogonal in the real metric and
have equal norm. In the coordinates $(x,t)$ the quantum geometric
tensor is
\[
 Q_{\mu\nu}=\langle D_\mu\psi|D_\nu\psi\rangle
 =K''(2x)\begin{pmatrix}1&i\\-i&1\end{pmatrix}.
\]
Its real part gives the metric. With the convention
$\mathcal A=i\langle\psi|d\psi\rangle$, the Berry curvature has
components $\Omega_{\mu\nu}=-2\operatorname{Im}Q_{\mu\nu}$.
In particular, $\det Q=0$ gives $\det g=\Omega_{xt}^2/4$ for
the real metric $g$. In the chosen gauge,
\begin{equation}
 \mathcal A=\langle H\rangle\,dt,\qquad
 \Omega=d\mathcal A=-K''(\beta)\,d\beta\wedge dt=-2\omega_{\rm FS}.
 \label{eq:km-berry-form}
\end{equation}
On each smooth branch of the optimization this gives
$\Omega=-i\partial\bar\partial\mathcal M_{\min}$.
\textit{Although magic uses only the magnitude of an overlap, its
dependence on the two times determines the Berry curvature once
the complex structure is fixed.}

\begin{figure}[htbp]
\centering
\definecolor{kmnavy}{HTML}{183C56}
\definecolor{kmteal}{HTML}{076552}
\begin{tikzpicture}[x=1.12cm,y=1.12cm,font=\small,
 axis/.style={kmnavy,thin,-{Stealth[length=4pt]}},
 point/.style={circle,fill=kmnavy,inner sep=1.65pt}]
 \fill[kmteal!9] (0,0)--(2,2)--(4,0)--(2,-2)--cycle;
 \draw[axis] (-1.2,0)--(5.6,0) node[right] {$\operatorname{Re}z=u/2$};
 \draw[axis] (0,-2.15)--(0,2.3) node[above] {$t$};
 \draw[kmnavy!55,dashed] (2,-2)--(2,2);
 \draw[kmteal,line width=1pt] (0,0)--(2,2)--(4,0)--(2,-2)--cycle;
 \draw[kmteal,line width=.9pt,{Stealth[length=4pt]}-{Stealth[length=4pt]}]
 (1.15,-1.15)--(1.15,1.15) node[pos=.72,left] {$u$};
 \node[point,label=below left:{$0$}] at (0,0) {};
 \node[point,label=below right:{$\beta/2$}] at (4,0) {};
 \node[above left,kmnavy] at (0,0) {$|B\rangle$};
 \node[above right,kmnavy] at (4,0) {$|B(\beta)\rangle$};
 \node[above] at (2,2) {$\beta/4+i\beta/4$};
 \node[below] at (2,-2) {$\beta/4-i\beta/4$};
 \node[kmteal] at (2.65,.48) {$\mathcal D_\beta$};
\end{tikzpicture}
\caption{Preparation magic as an area in the complex time plane.
The vertical slice has length $u$ in the left half and $\beta-u$
in the right half. Weighting the shaded region by the Fubini--Study
area density gives half the preparation magic whenever $B$ is
closest at the right endpoint.}
\label{fig:km-kahler-area}
\end{figure}
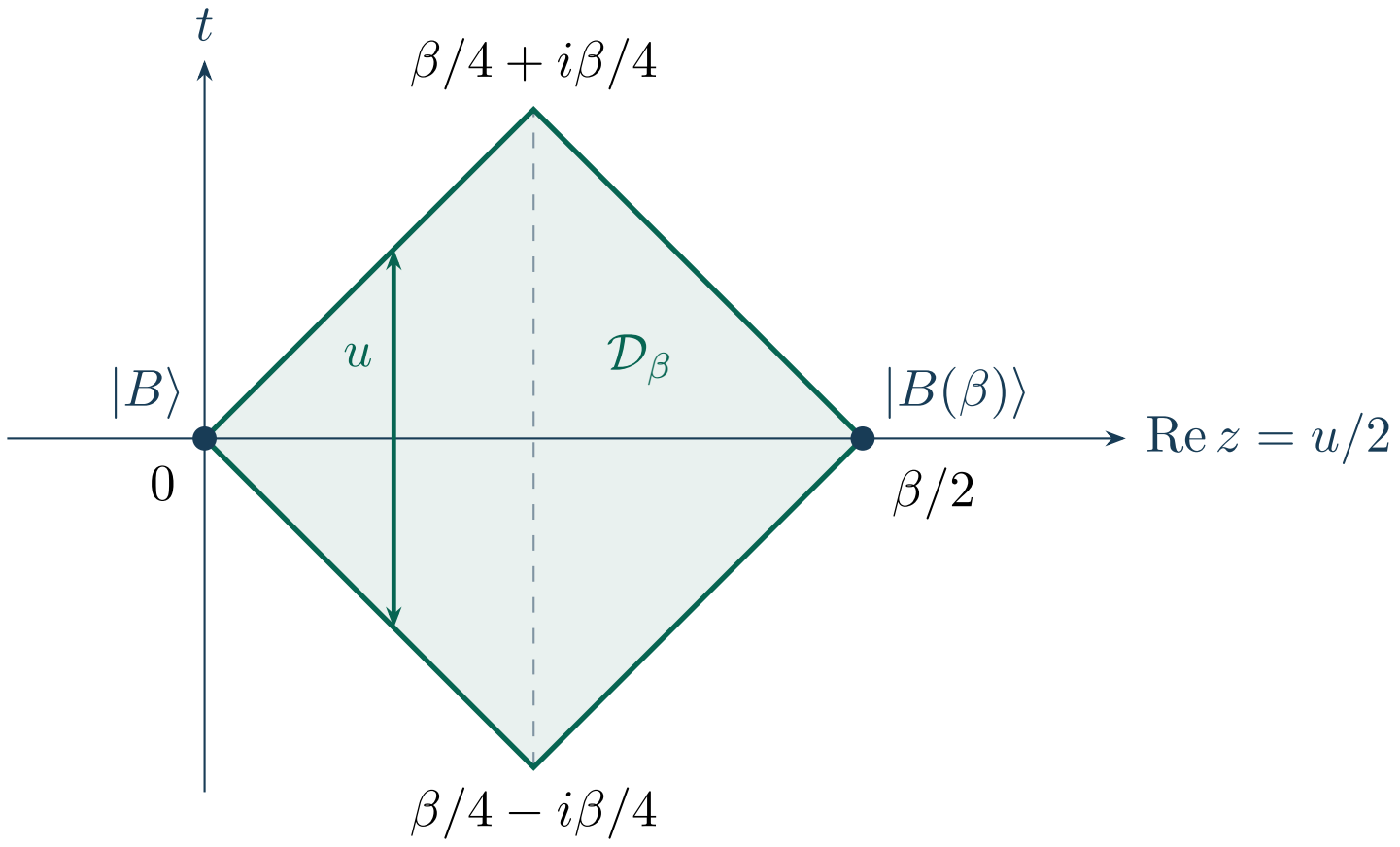

\paragraph{Preparation magic as a K\"ahler area.}
The local relation has a finite counterpart. At $t=0$ the logarithm
of the KM fidelity compares the potential at three Euclidean times.
Integrating $K''$ twice on the two halves of the interval gives
\begin{align}
 \mathcal M_B(0;\beta)
 &=K(\beta)-2K(\beta/2)+K(0)\nonumber\\
 &=\int_0^{\beta/2}uK''(u)\,du+
   \int_{\beta/2}^{\beta}(\beta-u)K''(u)\,du .
 \label{eq:km-triangular-weight}
\end{align}
Indeed, integration by parts cancels the two terms proportional
to $K'(\beta/2)$. The remaining weight $\min(u,\beta-u)$ is the
vertical width of the diamond in Fig.~\ref{fig:km-kahler-area}.
In the complex time plane $z=u/2+it$ define
\[
 \mathcal D_\beta=\{\,u/2+it\mid 0\leq u\leq\beta,\quad
  |t|\leq\tfrac12\min(u,\beta-u)\,\}.
\]
The horizontal diagonal joins the bare state to the prepared state.
Since the area density is independent of $t$, integrating first
along each vertical slice gives
\[
 \int_{\mathcal D_\beta}\omega_{\rm FS}
 =\frac12\int_0^\beta \min(u,\beta-u)\,K''(u)\,du
 =\frac12\mathcal M_B(0;\beta).
\]

With the orientation $du\wedge dt$, Eq.~\eqref{eq:km-berry-form}
and Stokes' theorem therefore give, whenever $B$ is closest to
$|B(\beta)\rangle$,
\begin{equation}
 \mathcal M_{\min}(0;\beta)
 =2\,\operatorname{Area}_{\rm FS}(\mathcal D_\beta)
 =-\int_{\mathcal D_\beta}\Omega
 =-\oint_{\partial\mathcal D_\beta}\mathcal A .
 \label{eq:km-magic-area}
\end{equation}
The flux is a real number, while the geometric phase determines
the line integral only modulo $2\pi$.
\textit{Only the final state needs to have $B$ as a closest
stabilizer.} The area uses the smooth metric of the whole family,
even if the optimizer changes inside the diamond. This identity
holds at finite $N$. The diamond is specified by the complex time
coordinate, and the area counts the pullback metric with multiplicity.
In particular it extends to the bare state at $u=0$, so the
low-energy Schwarzian metric alone cannot compute the full area.

\subsection{The information curvature of double-scaled SYK}
For Eq.~\eqref{eq:km-information-metric}, the scalar curvature is
\begin{equation}
 \mathcal R_{\rm FS}(\beta)
 =-\frac{4}{K''(\beta)}\partial_\beta^2\log K''(\beta)
 =4\frac{[K'''(\beta)]^2-K''(\beta)K''''(\beta)}{[K''(\beta)]^3}.
 \label{eq:km-information-curvature}
\end{equation}
The factor of four comes from differentiating with respect to
$\operatorname{Re}z=\beta/2$. In DSSYK we can set $K=\log Z_q$.
Indeed, uniform convergence in probability of $Z_B$ on compact
complex neighborhoods gives convergence of its first four derivatives
by Cauchy's integral formula. On the real axis $Z_q>0$ and the
tilted energy variance is positive, so the ratios are well defined.

At $\beta=0$ symmetry gives $K'''(0)=0$. The fourth cumulant
$K''''(0)=(q-1)(\Delta H)_\infty^4$ that controls the temperature
correction in Eq.~\eqref{eq:ds-highT-rate} also fixes the curvature,
\[
 \mathcal R_{\rm FS}(0)=4(1-q).
\]
For fixed $0<q<1$ the curvature is therefore positive at the
origin. At large $\beta$ the square-root edge derived in
Appendix~\ref{app:cross-proof} gives
\[
 e^{-\beta E_0}Z_q(\beta)
 \sim c_q\Gamma(3/2)\beta^{-3/2}.
\]
The curvature involves four derivatives, so we also need control
of the differentiated integrals. Write $\epsilon=E+E_0$. Each
application of $-\partial_\beta$ to the shifted partition function
inserts one power of $\epsilon$. For $j=0,\ldots,4$ the dominant
energies have $\epsilon=O(1/\beta)$, where the density is
$c_q\sqrt{\epsilon}\,[1+O(\epsilon)]$. Rescaling by $u=\beta\epsilon$
gives
\[
 (-\partial_\beta)^j[e^{-\beta E_0}Z_q(\beta)]
 \sim \frac{c_q}{\beta^{j+3/2}}
 \int_0^\infty u^{j+1/2}e^{-u}\,du
 =\frac{c_q\Gamma(j+3/2)}{\beta^{j+3/2}} .
\]
For example, the variance is the second moment of $\epsilon$
minus the square of its mean. Dividing the $j=2$ and $j=1$
integrals by the $j=0$ integral gives
\[
 K''\sim\frac{15/4-(3/2)^2}{\beta^2}
 =\frac{3}{2\beta^2},\qquad
 K'''\sim-\frac{3}{\beta^3},\qquad
 K''''\sim\frac{9}{\beta^4},
\]
where the last two expressions follow from the third and fourth
logarithmic derivatives. Substituting in
Eq.~\eqref{eq:km-information-curvature} and setting $x=\beta/2$ gives
\begin{equation}
 ds_{\rm FS}^2\simeq\frac38\,\frac{dx^2+dt^2}{x^2},
 \qquad
 \mathcal R_{\rm FS}\xrightarrow[\beta\to\infty]{}-\frac{16}{3}.
 \label{eq:km-hyperbolic-edge}
\end{equation}
\textit{The KM information metric approaches the Poincar\'e metric
of Euclidean $\mathrm{AdS}_2$.} Its scalar curvature must change sign
at least once as the preparation time increases. This statement
takes double scaling before the low-temperature limit.

\textit{The edge exponent fixes the limiting information curvature.}
More generally, if a continuous density behaves as
$c(E-E_{\min})^\alpha$ at its lower edge, with $\alpha>-1$ and
no atom there, the same integral gives $K''\sim(\alpha+1)/\beta^2$.
The limiting geometry then obeys
\[
 ds_{\rm FS}^2\simeq\frac{\alpha+1}{4}\frac{dx^2+dt^2}{x^2},
 \qquad
 \mathcal R_{\rm FS}\xrightarrow[\beta\to\infty]{}-\frac{8}{\alpha+1}.
\]
The DSSYK value follows from $\alpha=1/2$.

Miyaji et al.~\cite{MiyajiSurfaceState2015} obtained a hyperbolic
information metric by varying the position of a local excitation
on a spatial slice of $\mathrm{AdS}_3$. Here the coordinates are
Euclidean preparation time and real time, as in the construction
of state manifolds from time evolution by Kriel et al.~\cite{KrielStateManifolds2015}.
The square-root edge alone suffices for Eq.~\eqref{eq:km-hyperbolic-edge}.
The hyperbolic metric by itself therefore does not establish a
gravitational dual.

\subsection{Black hole entropy and the curvature of the KM state manifold}
In Eq.~\eqref{eq:ds-sch-matching} the constant $\log A_\lambda$
and linear term $\beta E_0$ disappear upon taking two derivatives.
Uniform convergence on compact sets of the rescaled edge amplitude
allows differentiation in $\beta/C$ by the same Cauchy argument.
Equation~\eqref{eq:sch-physical-z} then gives
\[
 g_{z\bar z}^{\rm Sch}
 =\underbrace{\frac{4\pi^2 C}{\beta^3}}_{\text{classical disk}}
 +\underbrace{\frac{3}{2\beta^2}}_{\text{one-loop fluctuations}} .
\]
\textit{The hyperbolic metric in Eq.~\eqref{eq:km-hyperbolic-edge}
emerges when quantum fluctuations dominate, $\beta/C\gg1$.}
In the classical regime $\beta/C\ll1$, the disk term gives a
temperature-dependent curvature,
\[
 \mathcal R_{\rm FS}^{\rm cl}
 =-\frac{3\beta}{\pi^2 C}
 =-\frac{12}{S_{\rm cl}(\beta)-S_{\rm top}} .
\]
\textit{The magnitude of the classical information curvature is
inversely proportional to the black hole entropy above extremality.}
Combining this with Eq.~\eqref{eq:jt-overlap-entropy-limit} yields
\[
 \mathcal R_{\rm FS}^{\rm cl}(\beta)
 \lim_{t/\beta\to\infty}\Delta\mathcal M_{\min}^{\rm cl}(t;\beta)
 =-24 .
\]
The coefficient uses the normalization in Eq.~\eqref{eq:km-information-metric}.
The limit applies to the classical contribution after the ordered
limits. The full Schwarzian growth also contains the logarithmic
one-loop term.

\section{Energy bounds and the necessity of magic in ordinary SYK}
\label{app:pair-variance}

Energy enters the preparation of a KM state in two ways.
At the start of Euclidean evolution, the energy variance of the
bare state determines how rapidly magic grows. Once the
mean energy reaches a fixed negative value per Majorana, it
alone certifies magic with high probability at fixed even $p\geq4$. The first statement concerns one fixed
boundary state. The second requires a bound that holds for every
stabilizer of the same Hamiltonian.

\subsection{Energy variance of a KM boundary state}

By Eq.~\eqref{eq:KM-magic-growth}, the coefficient of $\beta^2$
is one quarter of the variance of $H$ in $|B\rangle=|B_{\mathbf s}\rangle$.
We compute this variance in each sample before averaging over
the couplings. Although $\overline{\langle H\rangle_B}=0$, the
mean energy in an individual sample need not vanish. We must
therefore retain its square when subtracting it from
$\langle H^2\rangle_B$.

Fix $B$ independently of the couplings. Expanding
$\langle H\rangle_B^2$ gives products $J_AJ_{A'}$. Independence
and zero mean remove all terms with $A\ne A'$, leaving
\begin{equation}
\overline{\langle H\rangle_B^2} = \frac{(p-1)!J^2}{N^{p-1}}\sum_{|A|=p}|\langle \Gamma_A\rangle_B|^2 .
\label{eq:mean_energy_squared_disorder}
\end{equation}

Likewise, since $\Gamma_A^2=\Id$ and there are $\binom Np$
interaction terms,
\begin{equation}
\overline{\langle H^2\rangle_B} = \frac{(p-1)!J^2}{N^{p-1}}\binom{N}{p}.
\label{eq:H2_disorder}
\end{equation}

Combining equations \eqref{eq:mean_energy_squared_disorder} and
\eqref{eq:H2_disorder}, we obtain
\begin{equation}
\overline{(\Delta H)^2_{\mathbf s}} = \frac{(p-1)!J^2}{N^{p-1}}\sum_{|A|=p}\left(1-|\langle \Gamma_A\rangle_B|^2\right).
\label{eq:variance_string_sum}
\end{equation}

The stabilizer group of $B$ is
$\mathcal S_{\mathbf s}=\langle s_1S_1,\ldots,s_nS_n\rangle$.
A string $\Gamma_A$ has expectation $\pm1$ if it belongs to
$\mathcal S_{\mathbf s}$ up to sign. Otherwise it contains exactly
one Majorana from at least one pair and anticommutes with the
corresponding $S_k=i\gamma_{2k-1}\gamma_{2k}$, so its expectation
vanishes.

To first order in Euclidean time, normalization removes the
component of $H|B\rangle$ parallel to $|B\rangle$. A string
that preserves every occupation contributes only to this component,
whereas a string that flips even one occupation takes $|B\rangle$
to an orthogonal KM state.
\textit{Only interactions that change the occupation pattern of the
KM boundary state contribute to the initial quadratic growth of magic.}

Each complete pair contributes two indices. Choosing $p/2$ of the
$N/2$ pairs therefore counts exactly the interactions that leave
the occupations unchanged. Removing these terms from
Eq.~\eqref{eq:variance_string_sum} gives
\begin{equation}
\overline{(\Delta H)^2_{\mathbf s}} = \frac{(p-1)!J^2}{N^{p-1}}\left[\binom{N}{p}-\binom{N/2}{p/2}\right].
\label{eq:variance_pairing_stabilizer_even_p}
\end{equation}

At fixed even $p>2$, the subtraction grows as $N^{p/2}$,
whereas $\binom Np\sim N^p/p!$. Hence
\begin{equation}
\overline{(\Delta H)^2_{\mathbf s}} \simeq \frac{J^2}{p}N.
\label{eq:variance_large_N_pairing_stabilizer}
\end{equation}
The disorder-averaged coefficient of $\beta^2$ in the initial
growth of magic thus scales as $NJ^2/(4p)$. This estimate alone
does not fix the range of $\beta$ over which the expansion applies.

\subsection{A uniform bound on stabilizer energies and fidelities}
\label{app:stabilizer-energy}

For nonzero initial variance, Euclidean evolution takes the state away from $B$.
The short-time expansion leaves open whether the state
approaches a different stabilizer as its energy falls. We begin with a
necessary condition for an exact match. Could any stabilizer,
chosen with full knowledge of the couplings, reproduce the mean
energy of a low-temperature black hole?

We consider ordinary SYK with $N=2n$ Majoranas
and fixed even $p\geq4$. We keep the Majorana basis fixed and use
the normalization of Section~\ref{sec:Review_SYK_Clifford},
\[
 H=\sum_{|A|=p}J_A\Gamma_A,\qquad
 \overline{J_A}=0,\qquad
 \overline{J_AJ_{A'}}=\frac{(p-1)!J^2}{N^{p-1}}\delta_{AA'} .
\]
The couplings are independent real Gaussians. We measure energy
relative to its infinite-temperature mean. At infinite temperature
all $d=2^n$ states in an energy eigenbasis are equally probable, so
\[
 \rho_\infty=\Id/d,\qquad E_\infty=\Tr(\rho_\infty H)=0 .
\]
This holds for each realization. Indeed, for $a\in A$ and even $p$,
$\gamma_a\Gamma_A\gamma_a=-\Gamma_A$, so cyclicity of the trace
gives $\Tr\Gamma_A=0$.

At fixed large $\beta J$, the thermal energy in the black hole
regime is $-e_\beta NJ+o(NJ)$ with $e_\beta>0$
\cite{MaldacenaStanford2016}. We show that even the lowest-energy
stabilizer falls short of this energy reduction. With probability
tending to one over the couplings,
\[
\displaystyle
 \max_{\phi\in\STAB}|\langle\phi|H|\phi\rangle|
 \leq K_pJ\sqrt N 
\]
for a constant $K_p$ independent of $N$. The separation is clearest
in the energy per Majorana.

\begin{center}
\small
\renewcommand{\arraystretch}{1.25}
\begin{tabular}{@{}lcc@{}}
\hline
State & Mean energy $E$ & $\displaystyle\lim_{N\to\infty}E/(NJ)$ \\
\hline
Any stabilizer & $|E|\leq K_pJ\sqrt N$ & $0$ \\
Low-temperature black hole & $-e_\beta NJ+o(NJ)$ & $-e_\beta<0$ \\
\hline
\end{tabular}
\end{center}

For a pure state $|\psi\rangle$ with mean energy
$E_\psi\leq-\epsilon NJ$ at fixed $\epsilon>0$, this separation
already implies $\mathcal M_{\min}(\psi)>0$ for sufficiently large
$N$. How small can its overlap with every stabilizer be?
We will show that if the energy standard deviation also satisfies
$\Delta_\psi H=O(J\sqrt N)$, then
\[
 F_{\rm stab}(\psi)=O(1/N),\qquad
 \mathcal M_{\min}(\psi)\geq\log N-O(1).
\]
The distinction matters because a state can have an extensive
negative mean energy while retaining a finite overlap with a
stabilizer.

\begin{figure}[htbp]
\centering
\definecolor{kmnavy}{HTML}{183C56}
\definecolor{kmteal}{HTML}{076552}
\begin{tikzpicture}[
 x=\linewidth,y=1pt,
 proofstage/.style={draw=kmnavy!75,fill=kmnavy!4,text=kmnavy,
 rounded corners=3pt,align=center,text width=.84\linewidth,
 font=\small,inner sep=4pt,minimum height=35pt},
 result/.style={proofstage,draw=kmteal,fill=kmteal!5,text=kmteal,
 text width=.44\linewidth,minimum height=46pt},
 link/.style={draw=kmnavy,line width=.8pt,-{Stealth[length=4pt]}}]
\node[proofstage] (count) at (0,0)
 {\textbf{Stabilizer algebra}\\
 At most $O(N^{p/2})$ terms add along one real direction in $H|\phi\rangle$.};
\node[proofstage] (tail) at (0,-53)
 {\textbf{Gaussian concentration for fixed $\phi$}\\
 A fluctuation of order $J\sqrt N$ has probability at most
 $2\exp(-cN^{p/2})$.};
\node[proofstage] (all) at (0,-106)
 {\textbf{Union bound over $\exp[O(N^2)]$ stabilizers}\\
 With high probability, $\max_{\phi\in\STAB}\langle\phi|H^2|\phi\rangle
 \leq K_p^2J^2N$.};
\node[result] (mean) at (-.25,-174)
 {\textbf{Mean energy alone}\\
 $E_\psi\leq-\epsilon NJ$\\
 $\mathcal M_{\min}(\psi)>0$};
\node[result] (width) at (.25,-174)
 {\textbf{Same mean bound and}\\
 $\Delta_\psi H=O(J\sqrt N)$\\
 $\mathcal M_{\min}(\psi)\geq\log N-O(1)$};
\draw[link] (count.south)--(tail.north);
\draw[link] (tail.south)--(all.north);
\draw[link] (all.south -| mean.north)--(mean.north);
\draw[link] (all.south -| width.north)--(width.north);
\end{tikzpicture}
\caption{Proof of the magic bounds in ordinary SYK at fixed even
$p\geq4$. The same estimate controls the mean energy of every
stabilizer and its total weight in the low-energy sector.
For $p=4$ we choose the fluctuation threshold so that the tail
probability beats the number of stabilizers.}
\label{fig:energy-proof-flow}
\end{figure}
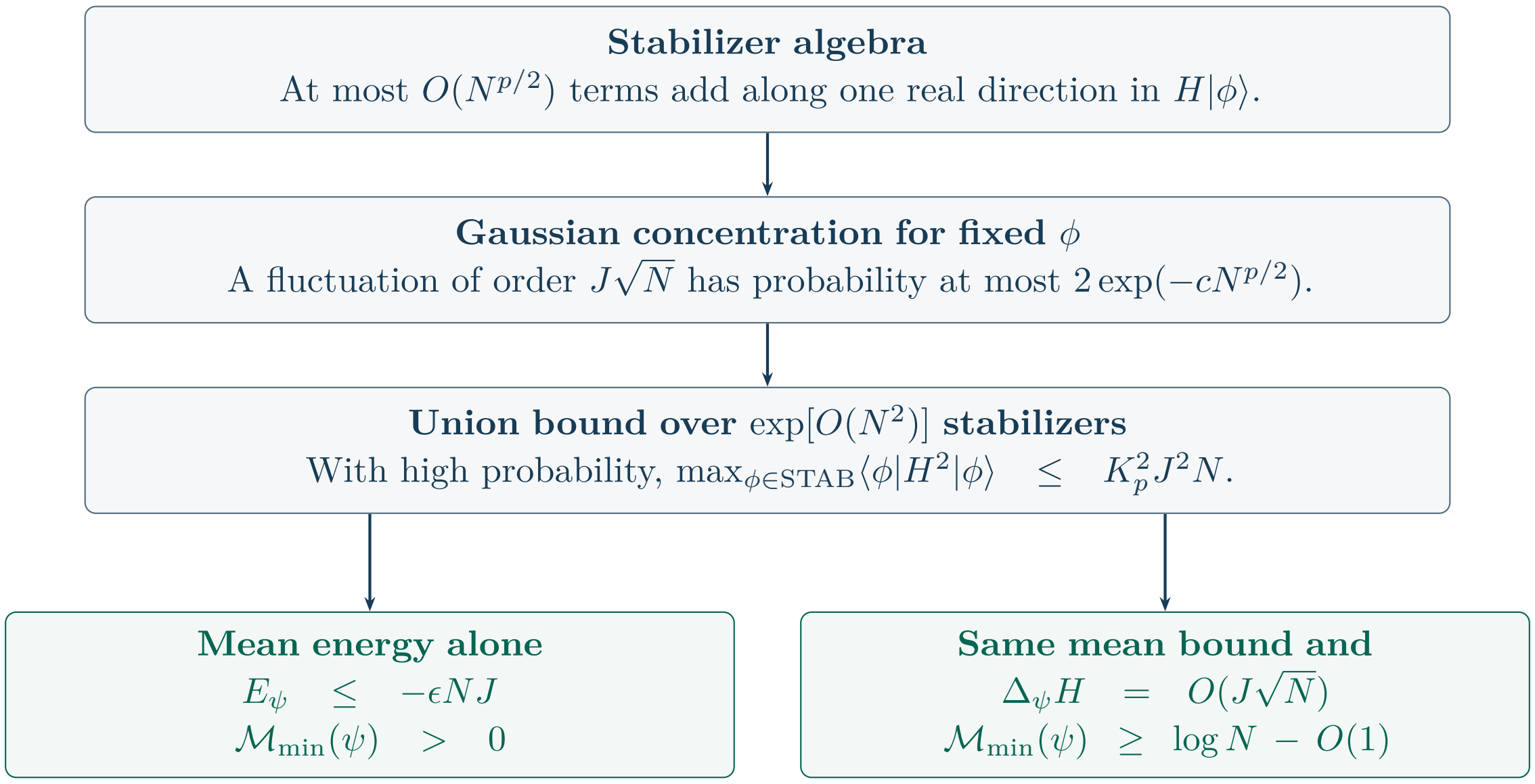

Both conclusions follow from one bound on the second moment
of $H$ in all stabilizer states. Figure~\ref{fig:energy-proof-flow}
outlines the argument. We first use the stabilizer algebra to
limit how strongly the contributions to $H|\phi\rangle$ can add.
This makes large fluctuations of its norm sufficiently rare to
control even a stabilizer chosen after observing the couplings.

\paragraph{Why the second moment controls both energy and fidelity.}
For any stabilizer chosen in advance, the disorder average of its
energy vanishes. The difficulty is that the minimizing stabilizer
can change with the couplings. To see how many opportunities there
are for an unusually low energy, we count the elements of
$\STAB_n$. Each state has $2^n-1$ nonidentity
stabilizers. Conversely, each of the $2(4^n-1)$ signed nonidentity
Hermitian Pauli operators fixes $|\STAB_{n-1}|$ stabilizer states, since
a Clifford transformation maps it to $Z_1$ and fixes the first
qubit to $|0\rangle$ in its $+1$ eigenspace. Counting these pairs
in both orders gives $|\STAB_n|(2^n-1)=2(4^n-1)|\STAB_{n-1}|$. With $|\STAB_0|=1$,
\[
 |\STAB_n|=2^n\prod_{k=1}^n(2^k+1),\qquad
 \log |\STAB_n|=\frac{\log 2}{8}N^2+O(N).
\]
For example, even a bound of $e^{-N}$ on the probability of an
exceptionally low energy for each fixed state would give a sum
larger than one over all candidates. For this argument to work,
the suppression must outweigh the growth of $|\STAB_n|$.

We start with Cauchy--Schwarz,
\[
 |\langle\phi|H|\phi\rangle|
 \leq \|H|\phi\rangle\|
 =\sqrt{\langle\phi|H^2|\phi\rangle}.
\]
Bounding the right-hand side serves two purposes. It bounds the
mean energy and also limits the probability of measuring a very
low energy. Positive and negative energies can cancel in the mean,
whereas their squares add. This second observation will allow us
to bound the stabilizer fidelity of a low-energy state. Our target
is therefore the stronger estimate
\begin{equation}
 \Pr_J\!\left(\max_{\phi\in\STAB}\|H|\phi\rangle\|>K_pJ\sqrt N\right)
 \leq e^{-c_pN^2}
 \label{eq:uniform-stabilizer-second-moment}
\end{equation}
for some $c_p>0$ and all sufficiently large $N$.

To see how this estimate controls fidelity, let $\Pi_\epsilon$
project onto $E\leq-\epsilon NJ$. Every energy in this sector
contributes at least $(\epsilon NJ)^2$ times its probability
to the second moment. On the high-probability event above,
\[
 (\epsilon NJ)^2\|\Pi_\epsilon|\phi\rangle\|^2
 \leq \langle\phi|H^2|\phi\rangle\leq K_p^2J^2N .
\]
Thus every stabilizer has at most $K_p^2/(\epsilon^2 N)$ of its
weight in the entire sector. This is why a state concentrated
there has small overlap with every stabilizer. We now prove
Eq.~\eqref{eq:uniform-stabilizer-second-moment}.

\paragraph{How many interactions can add coherently?}
Fix $\phi$ independently of the couplings and set
$|v_A\rangle=\Gamma_A|\phi\rangle$. Each vector has unit norm.
If two of them coincide, their joint contribution to the squared
norm of $H|\phi\rangle$ is $(J_A+J_{A'})^2$ when considered alone.
If they are orthogonal, it is $J_A^2+J_{A'}^2$. Thus the sensitivity
of the norm to changes in the couplings depends on how many terms
can add along one direction.

Since the couplings are real, the cross terms involve only
the real part of the inner product,
\[
 \|H|\phi\rangle\|^2
 =\sum_A J_A^2+2\sum_{A<A'}J_AJ_{A'}
 \operatorname{Re}\langle v_A|v_{A'}\rangle ,
\]
where we order the supports arbitrarily. The product
$\Gamma_A\Gamma_{A'}$ is a Pauli string up to phase. Its expectation
in a stabilizer state belongs to $\{0,\pm1,\pm i\}$. Thus, with
the real inner product $\operatorname{Re}\langle u|v\rangle$,
the vectors are either orthogonal or equal up to sign.

Group vectors equal up to sign and write
$|v_A\rangle=s_A|u_G\rangle$ for $A\in G$, with $s_A=\pm1$
and $|u_G\rangle$ a unit vector. Orthogonality between groups gives
\[
 \|H|\phi\rangle\|^2
 =\sum_G\left(\sum_{A\in G}s_AJ_A\right)^2 .
\]
Within a group, $\langle\phi|\Gamma_A\Gamma_{A'}|\phi\rangle=\pm1$.
If the strings anticommuted, their product would be anti-Hermitian
and its expectation purely imaginary. Hence all strings in a group
commute. We can now bound the size of a group by counting mutually
commuting strings~\cite{BonetMonroig2020}.

\textit{Bounding the number of commuting strings by the polynomial method.}
The KM state gives a useful benchmark. At $p=4$, every choice of
two complete Majorana pairs gives a string that maps $|B\rangle$
to $\pm|B\rangle$. Thus $\binom{N/2}{2}$ interactions already
contribute along the same direction. Could a different stabilizer
bring parametrically more of the $\binom N4$ terms into one group?
We will show that the KM example already attains the largest
possible power of $N$.

The only property of $G$ we need is pairwise commutation.
Exchanging two strings gives the sign $(-1)^{p^2-|A\cap A'|}$,
since each pair of distinct Majoranas contributes a minus sign.
For even $p$, commuting strings therefore share an even number of
indices. At $p=4$, this leaves just two possibilities for distinct
supports in $G$,
\[
 |A\cap A'|\in\{0,2\}\quad(A\ne A'),\qquad |A\cap A|=4 .
\]
We can distinguish a support from all its neighbors in $G$ by
a polynomial that vanishes at the two allowed off-diagonal values
and stays nonzero at four. The simplest choice is
\[
 P(r)=r(r-2),\qquad P(0)=P(2)=0,\qquad P(4)=8 .
\]
For example, take three strings made of complete KM pairs,
\[
 A_1=\{1,2,3,4\},\qquad A_2=\{1,2,5,6\},\qquad A_3=\{5,6,7,8\}.
\]
Applying $P$ to each entry of their intersection matrix gives
\[
 \underbrace{\begin{pmatrix}4&2&0\\2&4&2\\0&2&4\end{pmatrix}}
             _{\bigl(|A_i\cap A_j|\bigr)_{ij}}
 \quad\xrightarrow{\text{entrywise }P}\quad
 \underbrace{\begin{pmatrix}8&0&0\\0&8&0\\0&0&8\end{pmatrix}}
             _{\bigl(P(|A_i\cap A_j|)\bigr)_{ij}} .
\]
The rows on the right are linearly independent. To turn this
observation into a bound on the number of rows, we now express
each row as the values of a quadratic function of the same $N$
binary variables. There are only $O(N^2)$ independent functions
of this form.

Represent a support $A'$ by its indicator vector $x^{A'}$, whose
$i$th entry is one if $i\in A'$ and zero otherwise. For each
$A\in G$ define the real-valued functions on $\{0,1\}^N$
\[
 r_A(x)=\sum_{i\in A}x_i,\qquad P_A(x)=P\bigl(r_A(x)\bigr).
\]
For instance, the first eight entries of $x^{A_2}$ are
$(1,1,0,0,1,1,0,0)$, so $r_{A_1}(x^{A_2})=1+1+0+0=2$.
In general $r_A(x^{A'})$ counts the indices common to $A$ and
$A'$. The diagonal pattern in the example therefore holds for
every group $G$,
\[
 P_A(x^{A'})=8\delta_{AA'}\qquad(A,A'\in G).
\]
If a linear combination $\sum_{A\in G} b_AP_A(x)$ vanishes on
the binary cube, evaluating it at $x^{A'}$ isolates one coefficient,
\[
 0=\sum_{A\in G}b_AP_A(x^{A'})=8b_{A'} .
\]
Since $A'$ was arbitrary, all coefficients vanish. We have obtained
one linearly independent function for each interaction in $G$.

The low degree of $P$ is now crucial. Expanding and using $x_i^2=x_i$
on the binary cube gives
\[
 \begin{aligned}
 P_A(x)
 &=\sum_{i\in A}x_i^2
   +2\sum_{\substack{i,j\in A\\i<j}}x_ix_j-2\sum_{i\in A}x_i\\
 &=-\sum_{i\in A}x_i+2\sum_{\substack{i,j\in A\\i<j}}x_ix_j .
 \end{aligned}
\]
Every $P_A$ thus lies in the same space of functions of degree at
most two. Counting the available monomials, including the constant
for convenience, gives
\[
 \underbrace{|G|}_{\text{independent functions}}
 \leq
 \underbrace{1}_{\text{constant}}
 +\underbrace{N}_{x_i}
 +\underbrace{\binom N2}_{x_ix_j,\ i<j}.
\]
Thus even a stabilizer with no preferred Majorana pairing can
collect at most $O(N^2)$ quartic interactions along one real
direction, the same scaling as in the KM example.

For general even $p$, distinct commuting supports can share
$0,2,\ldots,p-2$ indices. Each allowed value supplies one root,
so a polynomial of degree $p/2$ suffices. Explicitly,
\[
 P_A(x)=\prod_{j=0}^{p/2-1}\bigl(r_A(x)-2j\bigr),\qquad
 P_A(x^{A'})=2^{p/2}(p/2)!\,\delta_{AA'} .
\]
The diagonal value is the product $p(p-2)\cdots 2$. The same
evaluation argument proves independence. Since repeated powers
of any binary variable reduce to that variable, a monomial of
degree $j$ after reduction is specified by choosing $j$ distinct
indices out of $N$. Hence
\[
 |G|\leq D_p:=\sum_{j=0}^{p/2}\binom Nj
 =\frac{N^{p/2}}{(p/2)!}+O(N^{p/2-1})
 =O(N^{p/2})
\]
at fixed $p$. Choosing $p/2$ complete KM pairs again realizes
this power of $N$.
The table compares the total number of interactions with the
upper bound on the number that can add along a single direction
for a fixed stabilizer.

\begin{center}
\small
\renewcommand{\arraystretch}{1.2}
\begin{tabular}{@{}ccc@{}}
\hline
Order $p$ & Total number of terms $\binom Np$ & Bound per direction $D_p$ \\
\hline
$4$ & $O(N^4)$ & $O(N^2)$ \\
$6$ & $O(N^6)$ & $O(N^3)$ \\
$8$ & $O(N^8)$ & $O(N^4)$ \\
\hline
\end{tabular}
\end{center}

\paragraph{From one stabilizer to all stabilizers.}
The groups depend on the stabilizer, but their size bound $D_p$
does not. A change in the couplings can therefore add coherently
over at most $D_p$ terms in each direction. We use this restriction
to bound the sensitivity of the norm and obtain a single probability
estimate valid for every fixed candidate.
Write $J_A=v_{N,p}g_A$, where $v_{N,p}^2=(p-1)!J^2/N^{p-1}$ and the $g_A$
are independent standard real Gaussians. For fixed $\phi$, define
$f_\phi(g)=\|H|\phi\rangle\|$.

We first estimate the typical magnitude of $f_\phi$ before
examining the probability of a large fluctuation.
Independence of the couplings and $\Gamma_A^2=\Id$ give
\begin{align}
 \mathbb E_J f_\phi^2
 &=\sum_{A,A'}\overline{J_AJ_{A'}}
 \langle\phi|\Gamma_A\Gamma_{A'}|\phi\rangle \nonumber\\
 &=v_{N,p}^2\binom Np \nonumber\\
 &=\frac{NJ^2}{p}
 \prod_{k=0}^{p-1}\left(1-\frac{k}{N}\right)
 \leq\frac{NJ^2}{p}.
\end{align}
By the Cauchy--Schwarz inequality, the mean cannot
exceed the root mean square. Hence
\[
 \mathbb E_J f_\phi
 \leq\sqrt{\mathbb E_J f_\phi^2}
 \leq J\sqrt{\frac Np}.
\]
To estimate the probability of exceeding this scale, we use
Gaussian concentration. Its input is a Lipschitz constant $L$,
which bounds the change in $f_\phi$ under any displacement $h$
of the Gaussian variables by $L\|h\|_2$. The reverse triangle
inequality and the grouping above give
\[
 \begin{aligned}
 |f_\phi(g+h)-f_\phi(g)|^2
 &\leq v_{N,p}^2\sum_G\left(\sum_{A\in G}s_Ah_A\right)^2\\
 &\leq v_{N,p}^2\sum_G |G|\sum_{A\in G}h_A^2
 \leq v_{N,p}^2D_p\|h\|_2^2 .
 \end{aligned}
\]
The second line uses Cauchy--Schwarz within each group. We may
therefore take $L=v_{N,p}\sqrt{D_p}$. In quartic SYK, for example,
$D_4\leq N^2$ gives $L^2\leq6J^2/N$. A fluctuation of order
$J\sqrt N$ is thus of order $N$ in units of $L$.

Gaussian concentration for Lipschitz functions
\cite{Anschuetz2025SYK} gives, for $u>0$,
\[
 \Pr_J\!\left(f_\phi>J\sqrt{N/p}+u\right)
 \leq 2\exp\!\left[-\frac{u^2}{2v_{N,p}^2D_p}\right].
\]
We now allow the choice of $\phi$ to depend on the couplings.
If the maximum exceeds a threshold, at least one of the $|\STAB_n|$
states exceeds it. Summing the individual probabilities with
$u=aJ\sqrt N$ gives
\[
 \Pr_J\!\left(\max_{\phi\in\STAB}f_\phi>
 (p^{-1/2}+a)J\sqrt N\right)
 \leq 2|\STAB_n|\exp\!\left[-\frac{a^2N^p}{2(p-1)!D_p}\right].
\]
This union bound requires no independence between stabilizers.
For fixed $a>0$ and $p>4$, the magnitude of the negative exponent
grows at least as $N^{p/2}$, faster than $\log |\STAB_n|$.

For quartic SYK, both exponents scale as $N^2$. Using $D_4\leq N^2$
and retaining the threshold parameter $a$ makes the competition
explicit,
\[
 \begin{aligned}
 &\Pr_J\!\left(\max_{\phi\in\STAB}f_\phi>
      \left(\tfrac12+a\right)J\sqrt N\right)\\
 &\quad\leq
 \underbrace{\exp\!\left[\tfrac{\log 2}{8}N^2+O(N)\right]}
             _{\text{number of stabilizers}}
 \ \underbrace{2\exp\!\left[-\tfrac{a^2}{12}N^2\right]}
             _{\text{tail bound for one stabilizer}} .
 \end{aligned}
\]
Raising the threshold strengthens the suppression for each
candidate without changing their number. Taking $a=3$ gives
\[
 \frac{a^2}{12}=\frac34>\frac{\log 2}{8}\simeq0.0866 .
\]
Thus even a search over all stabilizers has exponentially small
probability of finding one with $\|H|\phi\rangle\|>\tfrac72J\sqrt N$.
This proves Eq.~\eqref{eq:uniform-stabilizer-second-moment} and
hence the mean energy bound in Eq.~\eqref{eq:stabilizer-energy-bound}.

\paragraph{Magic of low-energy states.}
Outside the exceptional event in Eq.~\eqref{eq:uniform-stabilizer-second-moment}, a pure state of mean energy at most
$-\epsilon NJ$ cannot be a stabilizer once $\epsilon\sqrt N>K_p$.
To say how close it can come to one, we need to know how its
weight is distributed over energies.

An energy eigenstate is the simplest case. For $E\leq-\epsilon NJ$
with fixed $\epsilon>0$, the eigenvalue equation turns the
overlap into a matrix element of $H$. Hermiticity lets us apply
$H$ to the stabilizer, whose norm after this operation we have
just bounded. Thus
\[
 \epsilon NJ\,|\langle\phi|E\rangle|
 \leq |\langle\phi|H|E\rangle|
 \leq \|H|\phi\rangle\|\leq K_pJ\sqrt N .
\]
Squaring and maximizing over $\phi$ yields
\[
 F_{\rm stab}(|E\rangle)\leq\frac{K_p^2}{\epsilon^2N},
 \qquad
 \mathcal M_{\min}(|E\rangle)\geq\log N-2\log(K_p/\epsilon).
\]

A Euclidean KM preparation generally has support at several
energies. To extend the argument, decompose the action of $H$ on
a normalized pure state $|\psi\rangle$ into components parallel
and orthogonal to it,
\[
 H|\psi\rangle=E_\psi|\psi\rangle+|\delta\psi\rangle,\qquad
 E_\psi=\langle\psi|H|\psi\rangle,\qquad
 \langle\psi|\delta\psi\rangle=0.
\]
The extra term has norm equal to the energy standard deviation,
$\|\delta\psi\|=\sqrt{\langle\psi|H^2|\psi\rangle-E_\psi^2}
=\Delta_\psi H$. Taking the overlap with $\phi$ gives
\[
 |E_\psi|\,|\langle\phi|\psi\rangle|
 \leq |\langle\phi|H|\psi\rangle|
       +|\langle\phi|\delta\psi\rangle|
 \leq K_pJ\sqrt N+\Delta_\psi H .
\]
Thus for $|E_\psi|\geq\epsilon NJ$,
\begin{equation}
 F_{\rm stab}(\psi)\leq
 \frac{(K_pJ\sqrt N+\Delta_\psi H)^2}{\epsilon^2N^2J^2}.
 \label{eq:energy-fidelity-bound}
\end{equation}

For a pure state with $E_\psi\leq-\epsilon NJ$, the mean energy
alone excludes every stabilizer once $\epsilon NJ>K_pJ\sqrt N$.
If $\Delta_\psi H=o(NJ)$, Eq.~\eqref{eq:energy-fidelity-bound}
also implies that $F_{\rm stab}(\psi)$ vanishes as $N$ grows.
In particular, if $\Delta_\psi H\leq cJ\sqrt N$ with $c$
independent of $N$, then
\[
\displaystyle
 \mathcal M_{\min}(\psi)\geq
 \log N-2\log\!\left(\frac{K_p+c}{\epsilon}\right).
\]
This bound holds simultaneously for all pure states satisfying
the two energy conditions.

A separate route to the same logarithmic bound is available when
the state has no support above $-\epsilon NJ$. Let $\Pi_\epsilon$
project onto energies at or below this threshold. For any
normalized superposition in its range,
\[
 |\langle\phi|\psi\rangle|^2
 \leq\|\Pi_\epsilon|\phi\rangle\|^2
 \leq\frac{\langle\phi|H^2|\phi\rangle}{(\epsilon NJ)^2}
 \leq\frac{K_p^2}{\epsilon^2N}.
\]
The first inequality uses $\Pi_\epsilon|\psi\rangle=|\psi\rangle$,
and the second uses $E^2\geq(\epsilon NJ)^2$ throughout this
subspace. Thus Eq.~\eqref{eq:low-energy-subspace-magic} applies
even to superpositions with a large energy spread. An energy
eigenstate below the threshold is a special case.

The table summarizes what follows for pure states with
$E_\psi\leq-\epsilon NJ$ at fixed $\epsilon>0$ on this same event.
\begin{center}
\small
\renewcommand{\arraystretch}{1.35}
\begin{tabular}{@{}lcc@{}}
\hline
Additional assumption & Stabilizer fidelity & Min-relative entropy of magic\\
\hline
None & $F_{\rm stab}<1$ & $\mathcal M_{\min}>0$\\
$\Delta_\psi H=o(NJ)$ & $F_{\rm stab}\xrightarrow[N\to\infty]{}0$
 & $\mathcal M_{\min}\xrightarrow[N\to\infty]{}\infty$\\
$\Delta_\psi H\leq cJ\sqrt N$ & $F_{\rm stab}\leq(K_p+c)^2/(\epsilon^2N)$
 & $\mathcal M_{\min}\geq\log N-O(1)$\\
$\Pi_\epsilon|\psi\rangle=|\psi\rangle$ & $F_{\rm stab}\leq K_p^2/(\epsilon^2N)$
 & $\mathcal M_{\min}\geq\log N-O(1)$\\
\hline
\end{tabular}
\end{center}

\paragraph{What the mean energy alone cannot determine.}
A finite weight on a low-energy eigenstate can lower the mean
by order $NJ$ while leaving a finite overlap with a stabilizer.
To construct such a state, suppose $H$ has an eigenstate $|E\rangle$ with $E=-eNJ$ for some
fixed $e>0$. For any stabilizer $|\phi\rangle$ we have
$c_E=\langle E|\phi\rangle=O(N^{-1/2})$ by the eigenstate bound.
Remove this component and form the superposition
\[
 |u\rangle=\frac{|\phi\rangle-c_E|E\rangle}{\sqrt{1-|c_E|^2}},
 \qquad
 |\psi\rangle=\sqrt a\,|E\rangle+\sqrt{1-a}\,|u\rangle,
 \qquad 0<a<1 .
\]
Since $\langle E|H|u\rangle=0$ and
$\langle u|H|u\rangle=(\langle\phi|H|\phi\rangle-|c_E|^2E)/
(1-|c_E|^2)=O(J\sqrt N)$, at fixed $a$ we obtain
\[
 E_\psi=-aeNJ+O(J\sqrt N),\qquad
 |\langle\phi|\psi\rangle|^2\xrightarrow[N\to\infty]{}1-a .
\]
This state has a negative limiting energy density, yet its magic
is bounded above by $-\log(1-a)+o(1)$.

\paragraph{Application to Euclidean KM preparations.}
The counterexample retains a finite weight outside the low-energy
sector. For a Euclidean KM preparation we can sometimes bound
this weight directly, even without estimating the variance.
Let $\Pi_\epsilon$ project onto $E\leq-\epsilon NJ$ as
in Section~\ref{sec:stabilizer-energy}. The weight above this
threshold is small if $Z_B(\beta)$ grows faster than the largest Boltzmann factor above the threshold.

Specifically, at fixed $\beta J>0$, suppose that
$\log Z_B(\beta)\geq cN$ for some $c>0$ in the realization
under consideration. For $0<\epsilon<c/(\beta J)$,
Eq.~\eqref{eq:km-prepared-energy} gives
\[
 \|(\Id-\Pi_\epsilon)|B(\beta)\rangle\|^2
 =\sum_{E>-\epsilon NJ}p_{\mathbf s,\beta}(E)
 \leq \frac{e^{\beta\epsilon NJ}}{Z_B(\beta)}
 \leq e^{-N(c-\beta\epsilon J)} .
\]
The two parts of the overlap are now small for different reasons.
Below the threshold, Eq.~\eqref{eq:stabilizer-low-energy-weight}
bounds the norm of the projected stabilizer. Above it, the
preceding estimate bounds the norm of the projected KM state.
Cauchy--Schwarz on each part gives
\[
 \begin{aligned}
 |\langle\phi|B(\beta)\rangle|
 &\leq \|\Pi_\epsilon|\phi\rangle\|
       +\|(\Id-\Pi_\epsilon)|B(\beta)\rangle\|\\
 &\leq \frac{K_p}{\epsilon\sqrt N}
       +e^{-N(c-\beta\epsilon J)/2}.
 \end{aligned}
\]
Squaring and maximizing gives $F_{\rm stab}=O(1/N)$.
This is a sufficient condition
on an individual realization. The identity for the disorder average
of $Z_B$ in Eq.~\eqref{eq:km-fixed-disorder-trace} alone does
not establish it for typical realizations.

\emph{In ordinary SYK, a pure state must have magic to reach the
energy regime of a low-temperature black hole.}
For fixed even $p\geq4$ in the chosen Majorana basis, a mean energy
$E_\psi\leq-\epsilon NJ$ alone guarantees positive magic with high
probability for sufficiently large $N$. If the energy spread is
also $O(J\sqrt N)$, the lower bound grows as $\log N-O(1)$.
The KM estimate above gives the same logarithmic bound under
a separate sufficient condition on $Z_B(\beta)$.

Neither conclusion assumes a gravitational dual. Real-time
evolution under $H$ preserves the energy distribution, so the
bounds apply at every time even if the closest stabilizer changes.
They leave open whether $\mathcal M_{\min}$ is extensive in $N$.

The energy distribution is insensitive to the relative phases
that develop in real time. To follow magic as these phases
change, Appendix~\ref{app:ds-to-mpemba} compares the evolving
overlaps themselves in double-scaled SYK.

\section{Stabilizer optimization and magic in double-scaled SYK}
\label{app:ds-to-mpemba}

Fix the initial KM state $B$ independently of the couplings.
Its return probability $F_B$ gives a lower bound on the stabilizer
fidelity. To prove equality, we must compare $B$ with the strongest
competitor, which can depend on both the Hamiltonian and the time.
We will show that in DSSYK, on any fixed compact set $K$ of complex
times where $Z_q$ has no zeros, $B$ is uniquely closest throughout
$K$ with probability tending to one.

Since normalization affects all overlaps equally, we can compare
them using the unnormalized ket,
\[
 e^{-zH}|B\rangle=Z_B(z)|B\rangle+\Pi_B^\perp e^{-zH}|B\rangle,
 \qquad z=\beta/2+it .
\]
Here $\Pi_B^\perp=\Id-|B\rangle\langle B|$. The first term gives
$B$ an amplitude of magnitude $|Z_B(z)|$ and every other stabilizer
at most $|Z_B(z)|/\sqrt2$. A competitor can close this gap only
through its overlap with the second term.

The two branches of Fig.~\ref{fig:km-proof-flow} quantify this
comparison in the same sample. On the left, Appendix~\ref{app:ds-overlap}
determines $F_B$ by showing that $Z_B$ approaches the transform
$Z_q$ of the DSSYK density of states. On the right,
Appendix~\ref{app:uniform-km} shows that even
the largest stabilizer overlap with the orthogonal component
vanishes. The gap therefore survives wherever $|Z_q|$ has a
positive lower bound. We then establish this lower bound on fixed
finite intervals of $t/\beta$ in the Schwarzian regime and use the
resulting formula for magic to compare two preparation temperatures.

\definecolor{kmproofblue}{HTML}{155B98}
\newcommand{\KMproofTitle}[1]{\csname KMtitle#1\endcsname}
\newcommand{\KMproofStart}[1]{%
 \paragraph*{\raisebox{1.4\baselineskip}[0pt][0pt]{\hypertarget{kmproof-#1}{}}%
 \textcolor{kmproofblue}{\textbf{\KMproofTitle{#1}.}}}}
\newcommand{\KMtitlescale}{The role of double scaling}
\newcommand{\KMtitlesym}{Disorder average}
\newcommand{\KMtitleflips}{Maximum flip-pattern probability}
\newcommand{\KMtitlemean}{Spectral moments}
\newcommand{\KMtitlevar}{Variance at fixed $k$}
\newcommand{\KMtitlefour}{Fourth moment}
\newcommand{\KMtitleaffine}{Affine support bound}
\newcommand{\KMtitleerror}{Mean-square error at fixed $k$}
\newcommand{\KMtitlefixed}{Combining both bounds at fixed $k$}
\newcommand{\KMtitlewick}{From moments to time evolution}
\newcommand{\KMtitleseries}{Self-averaging of the KM amplitude}
\newcommand{\KMtitlepositive}{Zero-free region}
\newcommand{\KMtitledenom}{KM amplitude bounded away from zero}
\newcommand{\KMtitleuniform}{Uniform bound over all stabilizers}
\newcommand{\KMtitlegap}{Stabilizer overlap gap}
\newcommand{\KMtitlerelative}{Uniform error in the amplitude ratio}
\newcommand{\KMtitleratio}{Largest competing amplitude ratio}
\newcommand{\KMtitleunique}{Uniqueness of the closest stabilizer}
\newcommand{\KMtitlemagic}{Magic from the KM overlap}

\begin{figure}[!htbp]
\centering
\begingroup
\definecolor{kmnavy}{HTML}{183C56}
\definecolor{kmteal}{HTML}{076552}
\definecolor{kmshared}{HTML}{606972}
\definecolor{kmred}{HTML}{A63232}
\newcommand{\KMjump}[1]{\hyperlink{kmproof-#1}{\textcolor{kmproofblue}{\textbf{\KMproofTitle{#1}}}}}
\setlength{\linewidth}{1.25\linewidth}
\begin{tikzpicture}[scale=.80,transform shape,
 x=\linewidth,y=1pt,
 box/.style={draw=kmshared!80,fill=black!4,rounded corners=3pt,
 line width=.7pt,text=kmnavy,align=center,inner sep=4pt,
 outer sep=0pt,font=\small},
 kmleft/.style={draw=kmnavy!85,fill=kmproofblue!9,text=kmnavy},
 kmright/.style={draw=kmteal!85,fill=kmteal!10,text=kmteal},
 kmmerged/.style={draw=kmred!90,fill=kmred!8,text=kmred},
 moment/.style={box,minimum height=55pt},
 bound/.style={box,minimum height=62pt},
 wide/.style={box,text width=\dimexpr\linewidth-9pt\relax},
 route/.style={draw=kmnavy,line width=.85pt,-{Stealth[length=4.5pt,width=4.5pt]}}]
\node[align=center,text=kmteal,font=\small] at (.73,59)
 {\hyperref[app:uniform-km]{\textcolor{kmteal}{\bfseries Appendix~\ref*{app:uniform-km}}}\\[2pt]
 \textbf{Rule out a larger stabilizer overlap}};
\node[align=center,text=kmnavy,font=\small] at (.22,59)
 {\hyperref[app:ds-overlap]{\textcolor{kmnavy}{\bfseries Appendix~\ref*{app:ds-overlap}}}\\[2pt]
 \textbf{Compute the KM overlap from $Z_q$}};
\draw[kmnavy,line width=1.2pt] (0,41) -- (.44,41);
\draw[kmteal,line width=1.2pt] (.46,41) -- (1,41);
\node[wide,minimum height=39pt] (flip) at (.5,14)
 {\KMjump{flips}\qquad
 $\displaystyle P_{\rm flip}^{\max}:=\max_{\mathbf x}\Pr_A[\mathbf f(A)=\mathbf x]
 \leq\left(2\sqrt{\frac pN}\right)^p\xrightarrow[N\to\infty,\ p=o(N)]{}0$};
\node[box,kmleft,minimum height=80pt,font=\footnotesize,text width=\dimexpr.23\linewidth-9pt\relax] (sym) at (.115,-67)
 {\KMjump{sym}\\[3pt]
 $\overline{Z_B(z)}=\frac1d\,\overline{\Tr e^{-zH}}$\\[3pt]
 \KMjump{mean}\\[3pt]
 $\overline{\langle H^k\rangle_B}=\frac1d\,\overline{\Tr H^k}$\\[2pt]
 $\xrightarrow[\mathrm{DS}]{}\langle E^k\rangle_q$};
\node[moment,kmleft,text width=\dimexpr.19\linewidth-9pt\relax] (var) at (.345,-67)
 {\KMjump{var}\\[4pt]
 $\displaystyle\frac{\operatorname{Var}_J(\langle H^k\rangle_B)}{(\Delta H)_{\infty,N}^{2k}}$\\[2pt]
 $=O(P_{\rm flip}^{\max})$};
\node[moment,kmright,text width=\dimexpr.26\linewidth-9pt\relax,font=\footnotesize] (four) at (.59,-57)
 {\KMjump{four}\\[4pt]
 $\displaystyle\frac{\mathbb E_J\max_{\mathbf x\ne\mathbf 0}|\langle\mathbf x|H^k|B\rangle|^4}{(\Delta H)_{\infty,N}^{4k}}$\\[2pt]
 $=O(P_{\rm flip}^{\max})$};
\node[moment,kmright,text width=\dimexpr.25\linewidth-9pt\relax,font=\footnotesize] (aff) at (.875,-57)
 {\KMjump{affine}\\[3pt]
 $\max_{\phi\in\STAB}|\langle\phi|\Pi_B^\perp H^k|B\rangle|$\\[3pt]
 $\leq (1+\sqrt2)^{kp}$\\[2pt]
 $\times\max_{\mathbf x\ne\mathbf 0}|\langle\mathbf x|H^k|B\rangle|$};

\node[box,kmleft,minimum height=48pt,text width=\dimexpr.44\linewidth-9pt\relax] (ret) at (.22,-151)
 {\KMjump{error}\\[4pt]
 $\displaystyle\overline{|\langle H^k\rangle_B-\langle E^k\rangle_q|^2}
 \xrightarrow[\mathrm{DS}]{}0$};
\node[bound,kmright,minimum height=72pt,text width=\dimexpr.54\linewidth-9pt\relax,font=\small] (fixed) at (.73,-139)
 {\KMjump{fixed}\\[4pt]
 $\displaystyle\frac{\mathbb E_J\max_{\phi\in\STAB}|\langle\phi|\Pi_B^\perp H^k|B\rangle|}{(\Delta H)_{\infty,N}^k}$\\[2pt]
 $\displaystyle=O\!\Big(
 \underbrace{\vphantom{(1+\sqrt2)^{kp}}(P_{\rm flip}^{\max})^{1/4}}_{\text{fourth moment}}
 \,\cdot\,
 \underbrace{(1+\sqrt2)^{kp}}_{\text{affine support}}\Big)
 \xrightarrow[N\to\infty,\ p=o(N)]{}0$};

\node[wide,minimum height=49pt] (wick) at (.5,-215)
 {\KMjump{wick}\quad
 $e^{-zH}=\sum_{k=0}^\infty\frac{(-z)^k}{k!}H^k$
 \quad Both tails vanish uniformly in $N$.\\[4pt]
 \hyperref[app:role-double-scaling]{\textcolor{kmproofblue}{\textbf{\KMproofTitle{scale}}}}%
 \quad $|z|(\Delta H)_{\infty,N}$ stays bounded on $K$ at fixed $\lambda$.};
\node[box,kmleft,minimum height=106pt,text width=\dimexpr.49\linewidth-9pt\relax] (series) at (.245,-311)
 {\KMjump{series}\\[5pt]
 $\displaystyle\sup_{z\in K}|Z_B(z)-Z_q(z)|
 \xrightarrow[\mathrm{DS}]{\mathbb P_J}0$\\[3pt]
 $F_B(t;\beta)\xrightarrow[\mathrm{DS}]{\mathbb P_J}
 \dfrac{|Z_q(\beta/2+it)|^2}{Z_q(\beta)}$\\[4pt]
 \hyperlink{kmproof-positive}{\textcolor{kmproofblue}{If $Z_q$ has no zeros on $K$, then}}\\[4pt]
 \hyperlink{kmproof-denom}{\textcolor{kmproofblue}{%
 $\displaystyle\inf_{z\in K}|Z_B(z)|
 \xrightarrow[\mathrm{DS}]{\mathbb P_J}\min_{z\in K}|Z_q(z)|>0$.}}};
\node[box,kmright,minimum height=106pt,text width=\dimexpr.49\linewidth-9pt\relax] (res) at (.755,-311)
 {\KMjump{uniform}\\[10pt]
 $\displaystyle\sup_{z\in K}\max_{\phi\in\STAB}
 |\langle\phi|\Pi_B^\perp e^{-zH}|B\rangle|
 \xrightarrow[\mathrm{DS}]{\mathbb P_J}0$\\[10pt]
 Even the best stabilizer captures vanishing
 amplitude from the component orthogonal to $B$.};

\node[wide,kmmerged,minimum height=39pt] (relative) at (.5,-399)
 {\KMjump{relative}\qquad
 $\displaystyle\sup_{z\in K}\max_{\phi\in\STAB}
 \left|\frac{\langle\phi|e^{-zH}|B\rangle}{Z_B(z)}-\langle\phi|B\rangle\right|
 \xrightarrow[\mathrm{DS}]{\mathbb P_J}0$};
\node[wide,kmmerged,minimum height=57pt] (unique) at (.5,-475)
 {\KMjump{unique}\qquad
 \hyperlink{kmproof-ratio}{\textcolor{kmproofblue}{%
 $\displaystyle\sup_{z\in K}\max_{\substack{\phi\in\STAB\\\phi\ne B}}
 \frac{|\langle\phi|e^{-zH}|B\rangle|}{|Z_B(z)|}
 \leq\frac1{\sqrt2}+o_{\mathbb P_J}(1)$}}\\[5pt]
 Since $1/\sqrt2<1$, $B$ remains uniquely closest throughout $K$ with probability tending to one.};
\node[wide,kmmerged,minimum height=30pt] (magic) at (.5,-538)
 {\KMjump{magic}\qquad
 $\mathcal M_{\min}(t;\beta)=\mathcal M_B(t;\beta)
 =\log Z_B(\beta)-\log|Z_B(\beta/2+it)|^2$};
\draw[route] (flip.south -| var.north) -- (var.north);
\draw[route] (flip.south -| four.north) -- (four.north);
\coordinate (converge) at ([yshift=10pt]ret.north);
\draw[draw=kmnavy,line width=.85pt] (sym.south) |- (converge) -| (var.south);
\fill[kmnavy] (converge) circle (1.6pt);
\draw[route] (converge) -- (ret.north);
\coordinate (combine) at ([yshift=9pt]fixed.north);
\draw[draw=kmnavy,line width=.85pt] (four.south) |- (combine) -| (aff.south);
\fill[kmnavy] (combine) circle (1.6pt);
\draw[route] (combine) -- (fixed.north);
\draw[route] (ret.south) -- (wick.north -| ret.south);
\draw[route] (fixed.south) -- (wick.north -| fixed.south);
\draw[route] (wick.south -| series.north) -- (series.north);
\draw[route] (wick.south -| res.north) -- (res.north);
\draw[route] (series.south) -- (relative.north -| series.south);
\draw[route] (res.south) -- (relative.north -| res.south);
\draw[route] (relative.south) --
 node[midway,left=5pt,font=\small] {\KMjump{gap}}
 node[midway,right=5pt,font=\small,text=kmnavy]
 {$|\langle\phi|B\rangle|\leq 1/\sqrt2$ for $\phi\ne B$}
 (unique.north);
\draw[route] (unique.south) -- (magic.north);
\end{tikzpicture}
\endgroup
\caption[Proof flowchart for stabilizer optimization in DSSYK]{%
Flowchart of the proof that the KM overlap determines magic in DSSYK.
The blue boxes on the left (Appendix~\ref{app:ds-overlap}) compute the
overlap with the original KM state $B$ from the DSSYK spectrum.
The green boxes on the right (Appendix~\ref{app:uniform-km}) bound how much
any competitor can gain from the component orthogonal to $B$.
Gray boxes show estimates used in both branches.
The red boxes combine the two branches with the stabilizer overlap
gap to show that $B$ is uniquely closest with probability tending to one.
Blue text and equations link to the corresponding proofs.}
\label{fig:km-proof-flow}
\end{figure}
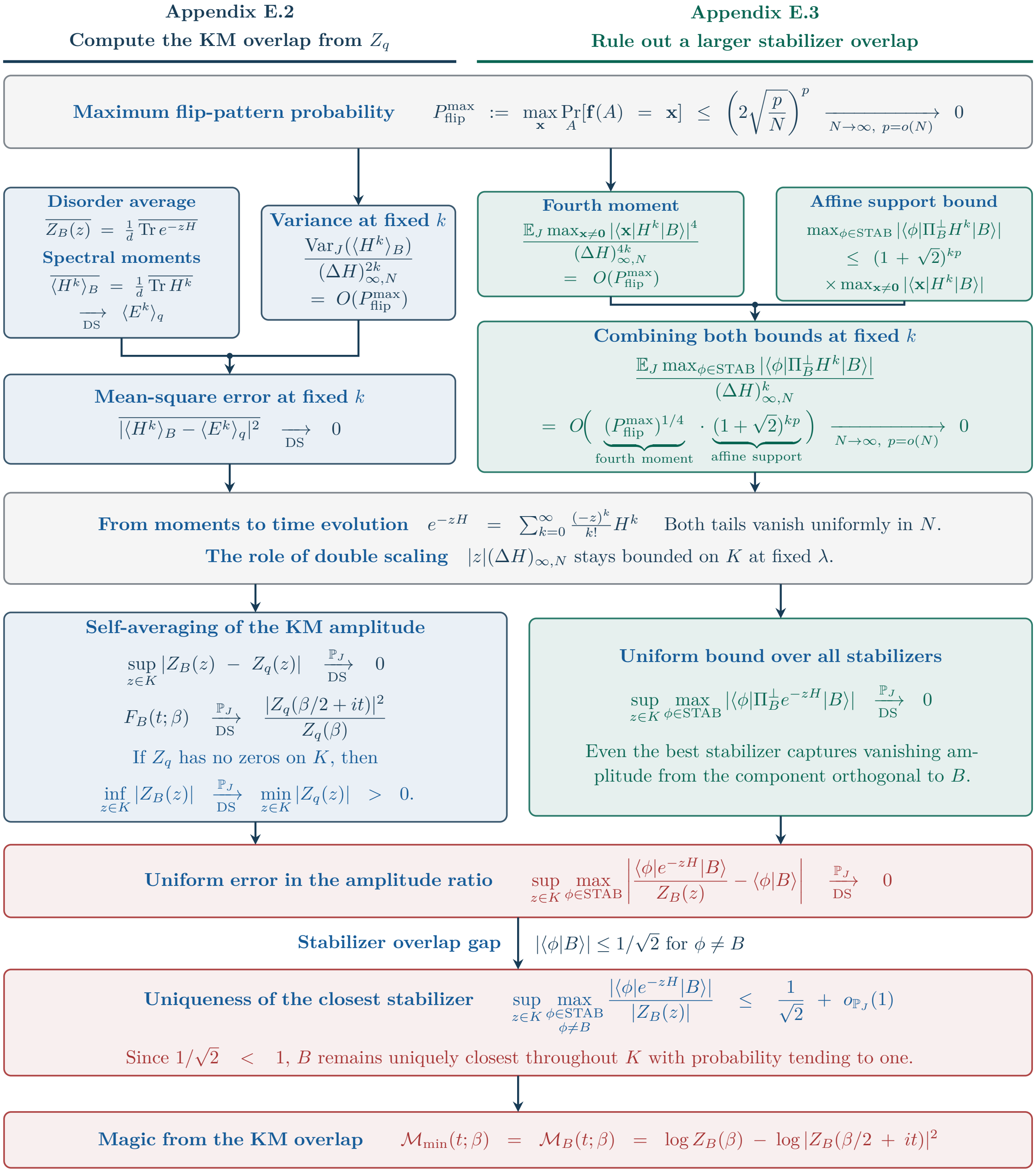

\subsection{Majorana strings and occupation flips}
\label{app:majorana-string-products}

Both branches start with the action of $H^k$ on
$|B\rangle=|B_{\mathbf s}\rangle$. For the KM amplitude we need
the coefficient of $B$ itself. For the competing overlaps we need
the coefficients of all other occupation states. We label each
state $|\mathbf x\rangle$ by the modes flipped relative to $B$,
so $|\mathbf 0\rangle=|B\rangle$. Consider first the moments
in the Taylor expansion of $Z_B(z)$,
\[
 \langle H^k\rangle_B:=\langle B|H^k|B\rangle
 =\sum_{A_1,\ldots,A_k} J_{A_1}\cdots J_{A_k}
 \langle B|\Gamma_{A_1}\cdots\Gamma_{A_k}|B\rangle ,
\]
where each $A_i$ is a $p$-element subset of $\{1,\ldots,N\}$.

Two different cancellations enter the calculation. Repeated
Majorana indices cancel in pairs in the operator product up to a phase.
The remaining indices can still come in complete pairs, in
which case the product leaves the occupations unchanged.
Both statements hold at finite $N$, before the disorder average.

\paragraph{Products of Majorana strings.}

Recall that for an ordered index set
$A=\{a_1<\cdots<a_{|A|}\}$, we define
\[
 \Gamma_A
 =i^{|A|(|A|-1)/2}
 \gamma_{a_1}\cdots\gamma_{a_{|A|}}.
\]
The Majorana anticommutation relations imply
\[
 \gamma_i^2=\Id,\qquad
 \gamma_i\gamma_j=-\gamma_j\gamma_i
 \quad(i\ne j).
\]
Whenever the same Majorana appears twice in a
product, we can bring the two occurrences together
by exchanging neighboring operators.
Each exchange of distinct Majoranas introduces
a minus sign. Once the two identical Majoranas
are adjacent, they cancel because $\gamma_i^2=\Id$.

For example, consider the two index sets
\[
 A_1=\{1,2,3,4\},\qquad
 A_2=\{3,4,5,6\}.
\]
With our phase convention,
\[
 \begin{aligned}
 \Gamma_{A_1}\Gamma_{A_2}
 &=
 \gamma_1\gamma_2
 \underbrace{
 \gamma_3\gamma_4\gamma_3\gamma_4
 }_{-\gamma_3^2\gamma_4^2=-\Id}
 \gamma_5\gamma_6\\
 &=-\gamma_1\gamma_2\gamma_5\gamma_6\\
 &=\Gamma_{\{1,2,5,6\}}.
 \end{aligned}
\]
The indices 3 and 4 occur in both strings and
therefore disappear from the product.
The remaining indices are precisely those that
belong to only one of the two sets.

This operation on index sets is called the
\emph{symmetric difference},
\[
 A_1\triangle A_2
 :=(A_1\cup A_2)\setminus(A_1\cap A_2).
\]
Here $A_1\triangle A_2=\{1,2,5,6\}$.
For arbitrary index sets, we therefore obtain
\begin{equation}
 \Gamma_{A_1}\Gamma_{A_2}
 =e^{i\theta(A_1,A_2)}
 \Gamma_{A_1\triangle A_2},
 \qquad
 e^{i\theta(A_1,A_2)}\in\{1,-1,i,-i\}.
 \label{eq:majorana-symmetric-difference}
\end{equation}
The phase accounts for the signs acquired when
reordering the Majoranas and the phases in the
definition of each string.

The same argument applies to a product of any
number of Majorana strings. Every Majorana that
occurs an even number of times cancels, while
one copy of each Majorana that occurs an odd
number of times remains. Thus
\begin{equation}
 \Gamma_{A_1}\cdots\Gamma_{A_r}
 \propto\Gamma_{A_1\triangle\cdots\triangle A_r},
 \label{eq:majorana-product-general}
\end{equation}
where the proportionality factor has unit modulus.
We use the convention $\Gamma_{\varnothing}=\Id$.

The phase matters when we add amplitudes. To decide whether an
individual matrix element vanishes, it suffices to study the single
string on the right-hand side of Eq.~\eqref{eq:majorana-product-general}.

\paragraph{Action on KM boundary states.}

Group the $N=2n$ Majoranas into $n$ consecutive pairs.
The KM boundary states are simultaneous
eigenstates of the commuting bilinears
\[
 S_k=i\gamma_{2k-1}\gamma_{2k},
 \qquad
 S_k|B_{\mathbf s}\rangle
 =s_k|B_{\mathbf s}\rangle,
 \qquad s_k=\pm1.
\]
Since the occupation of mode $k$ is
$n_k=(1+s_k)/2$, reversing $s_k$ flips
the corresponding occupation.

To determine how a Majorana string changes
these occupations, consider first a single
Majorana $\gamma_j$. If $j$ belongs to the
$k$th pair, $\gamma_j$ anticommutes with $S_k$.
Otherwise, moving $\gamma_j$ through the two
Majoranas in $S_k$ produces two minus signs,
so $\gamma_j$ commutes with $S_k$.
It follows that
\[
 S_k\gamma_j=
 \begin{cases}
 -\gamma_j S_k,&j\in\{2k-1,2k\},\\
 \phantom{-}\gamma_j S_k,&j\notin\{2k-1,2k\}.
 \end{cases}
\]
Applying this relation to every Majorana in
$\Gamma_A$ gives
\begin{equation}
 S_k\Gamma_A
 =
 (-1)^{|A\cap\{2k-1,2k\}|}
 \Gamma_A S_k.
 \label{eq:majorana-pair-commutation}
\end{equation}
Acting on a KM boundary state, we obtain
\[
 S_k\Gamma_A|B_{\mathbf s}\rangle
 =
 (-1)^{|A\cap\{2k-1,2k\}|}
 s_k\Gamma_A|B_{\mathbf s}\rangle.
\]
Thus the occupation of mode $k$ changes precisely
when $A$ contains exactly one Majorana from
the $k$th pair. If $A$ contains neither or
both members of the pair, the occupation
remains unchanged.

We record these changes by a binary vector
$\mathbf f(A)\in\mathbb F_2^n$. Here $\mathbb F_2=\{0,1\}$ is
the field with addition and multiplication modulo two, and
$\mathbb F_2^n$ is the vector space of all $n$-bit strings.
We add these strings componentwise modulo two. For example,
\[
 (1,0,1)+(0,1,1)=(1,1,0).
\]
This addition describes successive occupation flips. In the
example, both strings flip the third occupation, so the second
flip restores its original value. For a Majorana string
$\Gamma_A$, the $k$th component of the \emph{flip pattern} $\mathbf f(A)$ is
\begin{equation}
 f_k(A)
 :=|A\cap\{2k-1,2k\}|\pmod 2
 =
 \begin{cases}
 1,&\text{if mode $k$ is flipped},\\
 0,&\text{otherwise}.
 \end{cases}
 \label{eq:majorana-flip-pattern}
\end{equation}
In occupation coordinates relative to $B$ this reads
$\Gamma_A|B\rangle\propto|\mathbf f(A)\rangle$.

Since the $n$ eigenvalues of the $S_k$ uniquely
specify a KM boundary state up to a phase,
$\Gamma_A$ maps each KM boundary state to a
single member of the same basis,
\[
 \Gamma_A|B_{\mathbf s}\rangle
 \propto |B_{\mathbf s'}\rangle,
 \qquad
 s'_k=(-1)^{f_k(A)}s_k.
\]
In particular, the resulting state is orthogonal
to the original state whenever at least one
occupation has changed.

For example, consider $p=4$ and the first four
Majorana pairs
\[
 (1,2),\qquad(3,4),\qquad
 (5,6),\qquad(7,8).
\]
The string $\Gamma_{\{1,2,3,4\}}=S_1S_2$
acts on $|B_{\mathbf s}\rangle$ by the sign
$s_1s_2$, whereas $\Gamma_{\{1,3,5,7\}}$
flips all four occupations.
The following table illustrates several
possibilities, with $B=B_{\mathbf s}$.

\begin{center}
\small
\renewcommand{\arraystretch}{1.35}
\begin{tabular}{@{}cccc@{}}
\hline
$A$ & $\mathbf f(A)$ & Modes flipped &
$|\langle B|\Gamma_A|B\rangle|^2$\\
\hline
$\{1,2,3,4\}$ & $(0,0,0,0)$ & None & $1$\\
$\{1,2,5,6\}$ & $(0,0,0,0)$ & None & $1$\\
$\{1,2,3,5\}$ & $(0,1,1,0)$ & $2,3$ & $0$\\
$\{1,2,4,6\}$ & $(0,1,1,0)$ & $2,3$ & $0$\\
$\{1,3,5,7\}$ & $(1,1,1,1)$ & $1,2,3,4$ & $0$\\
\hline
\end{tabular}
\end{center}

Only the first four components of $\mathbf f(A)$ are
shown. All remaining components vanish.

More generally, $\mathbf f(A)=\mathbf 0$ precisely when every
Majorana in $A$ appears together with its partner.
We therefore have
\begin{equation}
 |\langle B|\Gamma_A|B\rangle|^2
 =
 \begin{cases}
 1,&\text{if $A$ consists of complete Majorana pairs},\\
 0,&\text{otherwise}.
 \end{cases}
 \label{eq:km-complete-pair-condition}
\end{equation}
This is the origin of the complete-pair condition
that enters the energy variance of a KM boundary
state in Eq.~\eqref{eq:variance_pairing_stabilizer_even_p}.

\paragraph{When successive strings restore the initial occupations.}
The third and fourth rows of the table illustrate how two different
strings can restore the initial state. Each flips modes 2 and 3, so
each flip occurs twice. The same cancellation is visible in the
Majorana indices,
\[
 \{1,2,3,5\}\triangle\{1,2,4,6\}
 =\{3,4\}\cup\{5,6\}.
\]
The product is proportional to $S_2S_3$ and hence acts on $B$ by a phase.

In general, an index common to $A_1$ and $A_2$ contributes twice
to the count for its mode. Removing it from both sets leaves the
parity of that count unchanged. Thus
\begin{equation}
 \mathbf f(A_1\triangle A_2)
 =\mathbf f(A_1)+\mathbf f(A_2)\pmod 2.
 \label{eq:flip-symmetric-difference}
\end{equation}
Thus two strings restore the original
occupations precisely when their flip
patterns coincide,
\begin{equation}
 |\langle B|
 \Gamma_{A_1}\Gamma_{A_2}
 |B\rangle|^2
 =
 \begin{cases}
 1,&\mathbf f(A_1)=\mathbf f(A_2),\\
 0,&\mathbf f(A_1)\ne \mathbf f(A_2).
 \end{cases}
 \label{eq:km-two-string-return}
\end{equation}
In particular, the two index sets need not
be identical.

For a product of $r$ strings, each occupation returns to its initial
value precisely when it flips an even number of times.
By Eq.~\eqref{eq:flip-symmetric-difference}, the net flip vector is
the sum of the individual vectors over $\mathbb F_2$. Since distinct
occupation states are orthogonal, we obtain
\begin{equation}
 |\langle B|
 \Gamma_{A_1}\cdots\Gamma_{A_r}
 |B\rangle|^2
 =
 \begin{cases}
 1,&\mathbf f(A_1)+\cdots+\mathbf f(A_r)=\mathbf 0\pmod 2,\\
 0,&\text{otherwise}.
 \end{cases}
 \label{eq:km-string-product-expectation}
\end{equation}
Equivalently, the Majorana indices that occur an odd number of
times must form complete pairs. This includes the identity operator
when no indices remain.

We can now decide whether a specified product returns to $B$.
In the disorder average we will need to count how often this
happens as the interaction labels vary. Once all but one string
are fixed, the remaining string must produce a specific pattern
of flips to undo the others. The same reasoning applies if we
prescribe any other final occupation state.

\subsection{Self-averaging of the KM amplitude}
\label{app:ds-overlap}

We keep $B$ fixed independently of the couplings. For a given Hamiltonian, the
probability of measuring the original occupation pattern after
Euclidean preparation and real-time evolution is
\[
 F_B(t;\beta)=\frac{|Z_B(\beta/2+it)|^2}{Z_B(\beta)},
 \qquad Z_B(z)=\langle B|e^{-zH}|B\rangle .
\]
Our goal is to replace both amplitudes by $Z_q$ in the same
realization. We first identify the disorder mean, then show that
the fluctuations about it vanish. We will control the error over
an entire interval so that a single sample suffices for the
subsequent comparison of stabilizers.

\KMproofStart{sym}%
To relate $F_B$ to the density of states, we first compare
the KM amplitude with the normalized trace.
In an energy eigenbasis $H|E_j\rangle=E_j|E_j\rangle$, we have
\[
 Z_{\mathbf s}(z)=\sum_j|\langle E_j|B_{\mathbf s}\rangle|^2e^{-zE_j},
 \qquad \frac1d\Tr e^{-zH}=\frac1d\sum_j e^{-zE_j},
 \qquad d=2^{N/2}.
\]
The trace assigns equal weight to every eigenstate, whereas the
KM amplitude weights each eigenstate by its squared overlap with
the chosen occupation pattern. These weights depend on the
eigenvectors and can vary with $\mathbf s$ even at fixed spectrum.

Averaging over occupation patterns removes this dependence
because the KM states form a complete orthonormal
basis. Summing their diagonal matrix elements therefore gives
\[
 \frac1d\sum_{\mathbf s'}Z_{\mathbf s'}(z)=\frac1d\Tr e^{-zH}.
\]
This average runs over all occupation patterns in the full Hilbert
space. In our problem we keep a single pattern $\mathbf s$ and
average only over the couplings. To use the trace identity we
must show that every pattern gives the same disorder average.

It suffices to compare two labels $\mathbf s$ and $\mathbf s'$
that differ only at mode $k$. Since $S_k=i\gamma_{2k-1}\gamma_{2k}$, reversing the
sign of $\gamma_{2k-1}$ alone reverses $S_k$ and leaves every other
$S_j$ unchanged. To implement this transformation, set $a=2k-1$
and take $U_k$ to be the product of all Majoranas except
$\gamma_a$, with the phase chosen as in $\Gamma_A$.
The omitted Majorana anticommutes with all $N-1$ factors.
Each included Majorana anticommutes with the other $N-2$ factors.
Since $N$ is even,
\[
 U_k\gamma_iU_k^\dagger=
 \begin{cases}
 -\gamma_i,&i=a,\\
 \phantom{-}\gamma_i,&i\ne a .
 \end{cases}
\]
Thus $U_k|B_{\mathbf s}\rangle$ is $|B_{\mathbf s'}\rangle$
up to a phase. This operation exchanges the two parity sectors,
which is why we use the full Hilbert space here.

The same operation changes the sign of every interaction
containing $\gamma_a$. Writing $H(\mathbf J)$ for the Hamiltonian with
couplings $\mathbf J=\{J_A\}$, we have
\[
 U_k H(\mathbf J)U_k^\dagger=H(\mathbf J'),\qquad
 J'_A=\begin{cases}
 -J_A,&a\in A,\\
 \phantom{-}J_A,&a\notin A .
 \end{cases}
\]
Transforming the state and the Hamiltonian together preserves
the matrix element,
\[
 \langle B_{\mathbf s'}|e^{-zH(\mathbf J')}|B_{\mathbf s'}\rangle
 =\langle B_{\mathbf s}|e^{-zH(\mathbf J)}|B_{\mathbf s}\rangle .
\]
The two sides still involve different couplings. To turn this
relation into an equality of disorder averages, we use the
invariance of the joint probability measure under the sign
changes $\mathbf J\mapsto\mathbf J'$.

The couplings are independent centered Gaussians with
$\overline{J_A^2}=(p-1)!\,J^2/N^{p-1}$. Their joint measure is
\[
 dP(\mathbf J)=\prod_{|A|=p}
 \frac{\exp[-J_A^2/(2\overline{J_A^2})]}{\sqrt{2\pi\overline{J_A^2}}}\,dJ_A .
\]
Each density depends only on $J_A^2$, and the absolute Jacobian
of the sign changes is one. We can therefore change variables
from $\mathbf J'$ to $\mathbf J$ in the disorder integral,
\[
 \begin{aligned}
 \overline{Z_{\mathbf s'}(z)}
 &=\int dP(\mathbf J')\,\langle B_{\mathbf s'}|e^{-zH(\mathbf J')}|B_{\mathbf s'}\rangle\\
 &=\int dP(\mathbf J)\,\langle B_{\mathbf s}|e^{-zH(\mathbf J)}|B_{\mathbf s}\rangle
 =\overline{Z_{\mathbf s}(z)} .
 \end{aligned}
\]
Any two occupation patterns are related by a sequence of such
flips. All $d$ disorder averages are therefore equal, so we can
replace any one of them by their arithmetic mean and use completeness,
\begin{equation}
 \overline{Z_{\mathbf s}(z)}
 =\frac1d\sum_{\mathbf s'}\overline{Z_{\mathbf s'}(z)}
 =\frac1d\overline{\Tr e^{-zH}} .
 \label{eq:km-fixed-disorder-trace}
\end{equation}
The first equality uses a symmetry of the ensemble. The second
uses completeness, which holds for each Hamiltonian.

Equation~\eqref{eq:km-fixed-disorder-trace} determines the mean
amplitude for a return to the original occupation pattern.
In the stabilizer optimization the preparation still fixes
$B=B_{\mathbf s}$, but the reference state can be a superposition
$|\phi\rangle=\sum_{\mathbf s'}c_{\mathbf s'}|B_{\mathbf s'}\rangle$.
Its transition amplitude therefore contains both the return
amplitude and transitions to other occupation patterns,
\[
 \langle\phi|e^{-zH}|B_{\mathbf s}\rangle
 =c_{\mathbf s}^{*}Z_{\mathbf s}(z)
 +\sum_{\mathbf s'\ne\mathbf s}c_{\mathbf s'}^{*}
 \langle B_{\mathbf s'}|e^{-zH}|B_{\mathbf s}\rangle .
\]
The same sign symmetry determines the disorder average of
each term in the sum. For any $\mathbf s'\ne\mathbf s$, choose
a mode $j$ at which they differ. Conjugation by $S_j$ changes
only coupling signs, so the same measure argument gives
$S_j\overline{e^{-zH}}S_j=\overline{e^{-zH}}$. Consequently,
\[
 \overline{\langle B_{\mathbf s'}|e^{-zH}|B_{\mathbf s}\rangle}
 =s'_js_j\,
 \overline{\langle B_{\mathbf s'}|e^{-zH}|B_{\mathbf s}\rangle}
 =0 \qquad(\mathbf s'\ne\mathbf s),
\]
because $s'_js_j=-1$. The averaged matrix element must equal
its own negative. In a single realization the off-diagonal
matrix element can still be nonzero for states of the same parity.
Thus only the term proportional to
$c_{\mathbf s}^{*}=\langle\phi|B\rangle$ survives the average
for a fixed reference. Equivalently, the averaged operator
has equal diagonal entries and vanishing off-diagonal entries
in the KM basis,
\[
 \overline{e^{-zH}}=\frac1d\overline{\Tr e^{-zH}}\,\Id .
\]
Taking the matrix element between $B$ and any normalized
reference $|\phi\rangle$ fixed independently of the couplings gives
\begin{equation}
 \overline{\langle\phi|e^{-zH}|B\rangle}
 =\langle\phi|B\rangle\,\frac1d\overline{\Tr e^{-zH}} .
 \label{eq:averaged-amplitude-factorization}
\end{equation}
Both identities hold for every complex $z$ at finite $N$.
Only the couplings have been averaged. Other observables can
retain information about the KM label~\cite{RajgadiaXuDS}.

Since Eq.~\eqref{eq:averaged-amplitude-factorization} also holds
in ordinary SYK, a low-energy approximation to the averaged
trace would immediately give the corresponding approximation
to the mean transition amplitude. Computing magic for a typical
Hamiltonian requires two further steps.

First, the numerator and denominator of $F_B$ refer to the same Hamiltonian. A small
$\overline{Z_B(z)}$ could result from phase cancellations
between samples even when $|Z_B(z)|$ is large in each.
We need to control fluctuations of $Z_B$ itself.

Second, the closest stabilizer can be chosen after inspecting
the couplings. Even concentration for each fixed $\phi$ could
miss an exceptional competitor among the $\exp[O(N^2)]$
stabilizers. Appendix~\ref{app:uniform-km} controls all of
them simultaneously.

\paragraph{Energy normalization.}
We begin with the fluctuations of $Z_B$. Each power of $H$ in
the Taylor series comes with the same power of $z$, so the
spectral width sets the natural unit for complex time. To compare ordinary SYK
with DSSYK, we first express that width in terms of $N,p$ and $J$.
Let $(\Delta H)_{\infty,N}$ be the square root of the
disorder-averaged spectral variance at infinite temperature.
The subscript $\infty$ refers to temperature and $N$ to the
number of Majoranas. Each interaction is traceless, so the
infinite-temperature mean energy vanishes in every sample.
In the expansion of $\overline{\Tr H^2}$, independence and zero
mean leave only terms with identical interaction labels. Each
contributes $\overline{J_A^2}\Tr\Gamma_A^2=d\,\overline{J_A^2}$.
Summing over the $\binom{N}{p}$ interactions with the conventions of
Section~\ref{sec:Review_SYK_Clifford}, we obtain
\begin{equation}
 (\Delta H)_{\infty,N}^2=\frac1d\overline{\Tr H^2}
 =\binom{N}{p}\frac{(p-1)!\,J^2}{N^{p-1}}
 =\frac{NJ^2}{p}\prod_{j=0}^{p-1}\left(1-\frac jN\right).
 \label{eq:ds-spectrum-variance}
\end{equation}
At fixed $p$ the product tends to one. In the double-scaling
limit $2p^2/N\to\lambda>0$ we instead find
\[
 \sum_{j=0}^{p-1}\log(1-j/N)
 =-\frac{p(p-1)}{2N}+O(p^3/N^2)\xrightarrow[\mathrm{DS}]{}-\frac\lambda4 .
\]
Thus $(\Delta H)_{\infty,N}^2\sim (NJ^2/p)e^{-\lambda/4}$ would diverge
at fixed microscopic $J$. We adopt the conventional DSSYK
normalization~\cite{BINT2019}, keeping the spectral width finite,
\[
 (\Delta H)_{\infty,N}\xrightarrow[\mathrm{DS}]{}(\Delta H)_\infty\in(0,\infty),
 \qquad J\sim(\Delta H)_\infty\sqrt{p/N}\,e^{\lambda/8}.
\]

The Taylor estimates below hold for $|z|(\Delta H)_{\infty,N}\leq R$
with $R$ independent of $N$. Appendix~\ref{app:role-double-scaling}
explains how this restriction affects the low-temperature limit.

\KMproofStart{mean}%
With the energy scale fixed, we can identify the limiting mean
amplitude. We work moment by moment so that we can later compare
the mean and the fluctuations at each order.
Comparing Taylor coefficients in Eq.~\eqref{eq:km-fixed-disorder-trace}
gives an exact identity for the mean of each moment. The known
DSSYK trace moments~\cite{FTW1801,BINT2019} then give
\[
 \overline{\langle H^k\rangle_B}=\frac1d\overline{\Tr H^k}
 \xrightarrow[\mathrm{DS}]{}\langle E^k\rangle_q
 :=\int E^k\rho_q(E)\,dE .
\]
In the conventions of Ref.~\cite{FTW1801}, $p^2/N\to\lambda/2$.
In a trace moment each crossing of two chords contributes
$q=e^{-\lambda}$ in the double-scaling limit.
Summing the chord diagrams gives the normalized spectral
measure~\cite{BINT2019,BerkoozMamroudDS}. With
$E(\theta)=-E_0\cos\theta$ and $E_0=2(\Delta H)_\infty/\sqrt{1-q}$, we have
\begin{align}
 Z_q(z)&:=\lim_{\rm DS}\overline{Z_B(z)}
 =\int_0^\pi e^{zE_0\cos\theta}\,d\mu_q(\theta),
 \label{eq:DSSYK_Z_exact}\\
 d\mu_q(\theta)&=\frac{(q;q)_\infty}{2\pi}
 \left|(e^{2i\theta};q)_\infty\right|^2\,d\theta,
 \qquad (u;q)_\infty=\prod_{j=0}^\infty(1-uq^j).
\end{align}
The normalization gives $Z_q(0)=1$ and
$\int E(\theta)^2\,d\mu_q(\theta)=(\Delta H)_\infty^2$.
As $q\downarrow0$, the density approaches the semicircle law
and the integral tends to $I_1(2z(\Delta H)_\infty)/(z(\Delta H)_\infty)$,
with the value at $z=0$ defined by continuity.
We justify passing from trace moments to the exponential below.

\paragraph{Energy fluctuations within and between samples.}
Equation~\eqref{eq:DSSYK_Z_exact} gives the mean KM amplitude.
To use it for a single Hamiltonian we must show that
\[
 \operatorname{Var}_J[Z_B(z)]
 =\overline{|Z_B(z)-\overline{Z_B(z)}|^2}
 \xrightarrow[\mathrm{DS}]{}0 .
\]
We first study the real coefficients $\langle H^k\rangle_B$ in
\[
 Z_B(z)=\sum_{k=0}^\infty\frac{(-z)^k}{k!}\langle H^k\rangle_B .
\]
We will bound the variance of each fixed moment and then control
the tail of the series uniformly in $N$.

The first moment $\langle H\rangle_B$ is the mean energy of $B$ in a given
sample. Its fluctuations between samples are distinct from the
quantum fluctuations of energy within $B$ at fixed couplings.
Indeed,
\[
 \langle H\rangle_B=\sum_{|A|=p}J_A\langle B|\Gamma_A|B\rangle,
 \qquad \overline{\langle H\rangle_B}=0 .
\]
Independence and the vanishing mean of the couplings
remove all cross terms in $\overline{\langle H\rangle_B^2}$.
Only strings made of complete Majorana pairs have
nonzero expectation in $B$, and each such expectation
is $\pm1$. Hence
\[
 \operatorname{Var}_J(\langle H\rangle_B)
 =\overline{J_A^2}\sum_{|A|=p}
 |\langle B|\Gamma_A|B\rangle|^2
 =\overline{J_A^2}\binom{N/2}{p/2}.
\]
Using Eq.~\eqref{eq:ds-spectrum-variance}, we can
rewrite this result in a form that makes its physical
meaning transparent,
\begin{equation}
 \underbrace{\operatorname{Var}_J(\langle H\rangle_B)}_{
 \substack{\text{Disorder fluctuations}\\
 \text{of the KM mean energy}}}
 =
 \underbrace{(\Delta H)_{\infty,N}^2}_{
 \substack{\text{Spectral}\\
 \text{variance}}}
 \times
 \underbrace{\binom{N/2}{p/2}\binom{N}{p}^{-1}}_{
 \substack{\text{Fraction of interactions}\\
 \text{that preserve the KM state}}}
 \xrightarrow[\mathrm{DS}]{}0 .
\end{equation}
To bound the fraction on the left, choose a uniform $p$-subset
and mark one of its members uniformly. A union of complete pairs
must contain the marked Majorana's partner. Only $p-1$ of the
remaining $N-1$ indices belong to the subset, so
\[
 0\leq\binom{N/2}{p/2}\binom{N}{p}^{-1}
 \leq\frac{p-1}{N-1}\xrightarrow[\mathrm{DS}]{}0 .
\]

This vanishing sample variance is consistent with the growth
of magic in Appendix~\ref{app:pair-variance}. The latter depends
on the spread of energies measured within a single state.
The same fraction enters that quantum variance with the opposite
sign. In each sample $(\Delta H)^2_{\mathbf s}=\langle H^2\rangle_B-\langle H\rangle_B^2$.
Since $\overline{\langle H^2\rangle_B}=(\Delta H)_{\infty,N}^2$ and $\overline{\langle H\rangle_B}=0$, we have
the exact decomposition
\[
 (\Delta H)_{\infty,N}^2
 =\overline{(\Delta H)^2_{\mathbf s}}+\operatorname{Var}_J(\langle H\rangle_B).
\]
Consequently, in agreement with Eq.~\eqref{eq:variance_pairing_stabilizer_even_p},
\begin{equation}
 \frac{\overline{(\Delta H)^2_{\mathbf s}}}{(\Delta H)_{\infty,N}^2}
 =1-\binom{N/2}{p/2}\binom{N}{p}^{-1}
 \xrightarrow[\mathrm{DS}]{}1 .
 \label{eq:ds-km-variance}
\end{equation}
Thus the mean energy concentrates around zero across samples,
while the disorder-averaged quantum variance approaches the full
spectral variance.

\KMproofStart{flips}%
The first moment required only the probability of zero flips.
Higher moments involve successive interactions.
Almost every interaction changes the occupations of $B$. This
still allows many different interactions to take $B$ to the
\emph{same} configuration. Two such interactions in succession
would restore the original occupations. To estimate how often
this happens, we need a bound for every possible destination.

Let $\Pr_A$ denote probability under uniform sampling of the
interaction label $A$, and set $n=N/2$. For a fixed vector
${\mathbf x}\in\mathbb F_2^n$ of Hamming weight $h=\operatorname{wt}(\mathbf x)=\sum_{j=1}^n x_j$, the condition $\mathbf f(A)=\mathbf x$
requires choosing one Majorana in each of the $h$ specified modes.
There are $2^h$ choices and no factor of $\binom nh$, since ${\mathbf x}$
already specifies the modes. The remaining $p-h$ indices must form
complete pairs among the other $n-h$ modes. Maximizing over all
target patterns, including the zero vector, gives the maximum
flip-pattern probability for even $p\leq n$,
\begin{equation}
 \begin{aligned}
 P_{\rm flip}^{\max}(N,p):=\max_{\mathbf x}\Pr_A[\mathbf f(A)=\mathbf x]
 &=\max_{\substack{0\le h\le p\\h\ {\rm even}}}
 2^h\binom{n-h}{(p-h)/2}\binom{2n}{p}^{-1}\\
 &\leq2^p\binom{n}{p/2}^{-1}
 \leq\left(2\sqrt{p/N}\right)^p .
 \end{aligned}
 \label{eq:km-flip-probability}
\end{equation}
For the first bound, choosing $p/2$ indices from each of two
halves gives $\binom{2n}p\geq\binom n{p/2}^2$.
Also $\binom{n-h}{(p-h)/2}\leq\binom n{p/2}$, since we can
adjoin a fixed $h/2$ of the excluded modes to each choice.
The last bound uses $\binom n{p/2}\geq(N/p)^{p/2}$.
We suppress the arguments $N,p$ below. This probability refers
to the choice of one interaction label, independently of its coupling.
It bounds the fraction of strings leading to any prescribed pattern,
including a return to $B$. This same bound controls the variance of
the KM moments here and the fourth moments of the amplitudes to
other occupation states in Appendix~\ref{app:uniform-km}.
For $p\geq2$ with $p=o(N)$ it tends to zero.

\paragraph{The second moment and Wick contractions.}
For the first moment, a single string had to preserve $B$.
In $\langle H^2\rangle_B$, two strings can each change the state
and still return it to $B$. To estimate the sample variance,
we must determine which returns survive the subtraction of
$(\overline{\langle H^2\rangle_B})^2$. This example also shows
how the Gaussian average leads to the uniform sampling of
interaction labels used in the flip bound.

Write $G_{ij}=\langle B|\Gamma_{A_i}\Gamma_{A_j}|B\rangle$
for this calculation. Then
\[
 \begin{aligned}
 \langle H^2\rangle_B&=\sum_{A_1,A_2}J_{A_1}J_{A_2}G_{12},\\
 \overline{\langle H^2\rangle_B^2}&=\sum_{A_1,\ldots,A_4}
 G_{12}G_{34}\,\overline{J_{A_1}J_{A_2}J_{A_3}J_{A_4}}.
 \end{aligned}
\]
The factors $G_{12}$ and $G_{34}$ come from the two copies of
$\langle H^2\rangle_B$ in $\langle H^2\rangle_B^2$. Both copies use the same random couplings,
so the disorder average can pair a coupling in the first copy
with one in the second. Wick's rule gives three pairings,
\[
 \overline{J_{A_1}J_{A_2}J_{A_3}J_{A_4}}
 =\underbrace{\overline{J_{A_1}J_{A_2}}\,\overline{J_{A_3}J_{A_4}}}_
 {\text{within each copy}}
 +\underbrace{\overline{J_{A_1}J_{A_3}}\,\overline{J_{A_2}J_{A_4}}
 +\overline{J_{A_1}J_{A_4}}\,\overline{J_{A_2}J_{A_3}}}_
 {\text{between copies}} .
\]
The diagrams below show the pairings in the same order.
Each line identifies the two interaction labels it joins.
\begin{center}
\begin{tikzpicture}[x=.092\linewidth,y=1cm,font=\small,
 vertex/.style={circle,fill=black,inner sep=1.6pt}]
 \foreach \x in {0,3.45,6.9}{
  \begin{scope}[shift={(\x,0)}]
   \node at (0,0.56) {Copy 1};
   \node at (1.65,0.56) {Copy 2};
   \foreach \y/\i/\j in {0/1/3,-.78/2/4}{
    \node[vertex,label=left:{$A_{\i}$}] at (0,\y) {};
    \node[vertex,label=right:{$A_{\j}$}] at (1.65,\y) {};
   }
  \end{scope}
 }
 \begin{scope}[line width=.85pt]
  \draw (0,0)--(0,-.78) (1.65,0)--(1.65,-.78);
  \draw (3.45,0)--(5.1,0) (3.45,-.78)--(5.1,-.78);
  \draw (6.9,0)--(8.55,-.78);
  \draw[preaction={draw=white,line width=3pt},shorten >=1pt,shorten <=1pt]
    (6.9,-.78)--(8.55,0);
 \end{scope}
 \node at (.825,-1.35) {$(1,2)(3,4)$};
 \node at (4.275,-1.35) {$(1,3)(2,4)$};
 \node at (7.725,-1.35) {$(1,4)(2,3)$};
\end{tikzpicture}
\end{center}
The first pairing, $(1,2)(3,4)$, contracts the two
couplings within each copy. The sums over $(A_1,A_2)$
and $(A_3,A_4)$ then factorize, giving
$(\overline{\langle H^2\rangle_B})^2$, which cancels in the variance.

In the other two pairings, each contraction connects
the two copies. Recall that the Gaussian couplings satisfy
\[
 \overline{J_{A_i}J_{A_j}}=(\Delta H)_{\infty,N}^2\binom{N}{p}^{-1}\delta_{A_i,A_j}.
\]
Thus each contraction identifies the Majorana index sets
of the two interaction terms that it connects. Explicitly,
\[
 \begin{aligned}
 (1,3)(2,4):\quad
 \overline{J_{A_1}J_{A_3}}\,\overline{J_{A_2}J_{A_4}}
 &=(\Delta H)_{\infty,N}^4\binom{N}{p}^{-2}\delta_{A_1,A_3}\delta_{A_2,A_4},\\
 (1,4)(2,3):\quad
 \overline{J_{A_1}J_{A_4}}\,\overline{J_{A_2}J_{A_3}}
 &=(\Delta H)_{\infty,N}^4\binom{N}{p}^{-2}\delta_{A_1,A_4}\delta_{A_2,A_3}.
 \end{aligned}
\]
The first of these identifies $(A_3,A_4)$ with
$(A_1,A_2)$, so the two copies contain the same
Majorana strings in the same order. The second
identifies $(A_3,A_4)$ with $(A_2,A_1)$, reversing
their order in the second copy. Since each $\Gamma_A$
is Hermitian, we have
\[
 G_{21}
 =\langle B|\Gamma_{A_2}\Gamma_{A_1}|B\rangle
 =G_{12}^*.
\]
The two surviving pairings therefore give
\[
 \begin{aligned}
 \operatorname{Var}_J(\langle H^2\rangle_B)
 &=(\Delta H)_{\infty,N}^4\binom{N}{p}^{-2}\sum_{A_1,A_2}
 \left(G_{12}^2+G_{12}G_{21}\right)\\
 &=(\Delta H)_{\infty,N}^4\binom{N}{p}^{-2}\sum_{A_1,A_2}
 \left(G_{12}^2+|G_{12}|^2\right)\\
 &\leq 2(\Delta H)_{\infty,N}^4\binom{N}{p}^{-2}\sum_{A_1,A_2}|G_{12}|^2,
 \end{aligned}
\]
where the last line follows from the triangle inequality.

By Eq.~\eqref{eq:km-two-string-return}, $|G_{12}|^2$ is one
when $\mathbf f(A_1)=\mathbf f(A_2)$ and zero otherwise. The Kronecker deltas
in either pairing fix $A_3,A_4$ once $A_1,A_2$ are chosen.
There are therefore $\binom{N}{p}^2$ ordered pairs of free labels,
including those with $A_1=A_2$.

Each contraction supplies one factor of $\binom{N}{p}^{-1}$ in
addition to the spectral variance. Together the two factors give
each ordered pair the same weight, so the sum in the bound above
is a uniform average,
\[
 \underbrace{\binom{N}{p}^{-2}\sum_{A_1,A_2}|G_{12}|^2}_{
 \substack{\text{Fraction of ordered pairs}\\
 \text{with identical flip patterns}}}
 =\Pr_A[\mathbf f(A_1)=\mathbf f(A_2)] .
\]
To evaluate this fraction, draw $A_1,A_2$ independently and
uniformly, allowing the two labels to coincide. For fixed $A_1$,
the second draw must produce the prescribed pattern $\mathbf f(A_1)$.
Averaging the resulting conditional probability gives
\[
 \begin{aligned}
 \Pr_A[\mathbf f(A_1)=\mathbf f(A_2)]
 &=\binom{N}{p}^{-1}\sum_{A_1}\Pr_{A_2}[\mathbf f(A_2)=\mathbf f(A_1)]\\
 &\leq P_{\rm flip}^{\max}.
 \end{aligned}
\]
The average over labels counts terms in the Wick sum. The average
over Gaussian couplings has already been taken. We conclude that
\[
 \operatorname{Var}_J(\langle H^2\rangle_B)
 \leq 2(\Delta H)_{\infty,N}^4\,P_{\rm flip}^{\max}
 \xrightarrow[\mathrm{DS}]{}0 .
\]

\KMproofStart{var}%
For $\langle H^2\rangle_B$ both surviving pairings connect the
two copies twice. At higher orders a pairing may also contain
contractions within either copy. We will show that only the
contractions joining the copies affect the final occupations.
Even one such contraction suffices to impose a prescribed flip
pattern once the other labels are fixed.

Expanding both copies of $\langle H^k\rangle_B$ in powers of the
random couplings gives
\begin{equation}
 \begin{aligned}
 \overline{\langle H^k\rangle_B^2}
 &=
 \sum_{A_1,\ldots,A_{2k}}
 \overline{J_{A_1}\cdots J_{A_{2k}}}\\
 &\quad\times
 \underbrace{
 \langle B|\Gamma_{A_1}\cdots\Gamma_{A_k}|B\rangle
 }_{\text{First copy}}
 \underbrace{
 \langle B|\Gamma_{A_{k+1}}\cdots
 \Gamma_{A_{2k}}|B\rangle
 }_{\text{Second copy}}.
 \end{aligned}
\end{equation}
Each index set $A_i$ contains $p$ Majorana indices
and can be chosen in $\binom{N}{p}$ different ways.

Since the couplings are Gaussian, Wick's theorem
expresses the disorder average as a sum over
all pairings of the $2k$ couplings,
\[
 \overline{J_{A_1}\cdots J_{A_{2k}}}
 =
 \sum_{\mathcal P}
 \prod_{(i,j)\in\mathcal P}
 \left[(\Delta H)_{\infty,N}^2\binom{N}{p}^{-1}\delta_{A_i,A_j}\right],
\]
where $\mathcal P$ denotes a pairing and $(i,j)$
denotes a pair of contracted couplings.
Each pairing contains exactly $k$ contractions,
and the total number of pairings is $(2k-1)!!$.

As in the calculation of $\langle H^2\rangle_B$, we distinguish
contractions within a single copy from contractions
connecting the two copies.
If every contraction lies within one of the copies,
the two sums over interaction labels factorize.
Summing all such pairings gives precisely
$(\overline{\langle H^k\rangle_B})^2$, which cancels in the variance.
We therefore need to consider only pairings with
at least one contraction connecting the two copies.

Fix a remaining pairing and let $r\geq1$ count the contractions
joining the copies. A contraction within one copy inserts two
identical strings there. Moving them next to each other can
change a sign, but their product is $\Id$. A contraction joining
the copies inserts only one string in each matrix element.

For example, consider $k=4$ and a pairing with
two contractions connecting the copies,
\[
 (1,2)(3,5)(4,6)(7,8).
\]
The Kronecker deltas impose
\[
 A_1=A_2,\qquad A_3=A_5,\qquad
 A_4=A_6,\qquad A_7=A_8.
\]
Writing the four independent interaction labels
as $A,B',C,D$, the two products of strings become
\[
 \begin{aligned}
 \text{First copy:}\quad
 &\underbrace{\Gamma_A\Gamma_A}_{\Id}
 \Gamma_{B'}\Gamma_C
 =\Gamma_{B'}\Gamma_C,\\
 \text{Second copy:}\quad
 &\Gamma_{B'}\Gamma_C
 \underbrace{\Gamma_D\Gamma_D}_{\Id}
 =\Gamma_{B'}\Gamma_C.
 \end{aligned}
\]
Label the $r$ contractions joining the two copies by $A_1,\ldots,A_r$.
Each contributes one flip vector to each copy. The order of the
strings can affect the phase, but both copies have the same net
flip vector. By Eq.~\eqref{eq:km-string-product-expectation},
the modulus of the product of the two matrix elements is therefore
\[
 |\langle B|\Gamma_{A_1}\cdots\Gamma_{A_r}|B\rangle|^2
 =
 \begin{cases}
 1,&\sum_{i=1}^r\mathbf f(A_i)=\mathbf 0\pmod 2,\\
 0,&\text{otherwise}.
 \end{cases}
\]

\paragraph{From the Wick sum to a return probability.}
We have identified the flips required for a nonzero matrix
element. To use $P_{\rm flip}^{\max}$ we still need to check
the weight of each choice of labels in the Wick sum.
Each of the $k$ contractions identifies two labels and leaves one
free sum over $\binom{N}{p}$ interactions. Distinct contractions may
carry identical labels. Taking absolute values term by term removes
the phases, so the $k-r$ labels paired within individual copies no
longer affect the matrix elements. Each of their sums then gives
a factor of $\binom{N}{p}$. These sums cancel $k-r$ of the $k$
inverse factors from the covariances,
\[
 \binom{N}{p}^{-k}\binom{N}{p}^{k-r}=\binom{N}{p}^{-r}.
\]
The absolute contribution of this pairing
is thus bounded by
\begin{equation}
\begin{aligned}
 &(\Delta H)_{\infty,N}^{2k}\binom{N}{p}^{-k}
 \sum_{A_1,\ldots,A_k}
 |\langle B|\Gamma_{A_1}\cdots\Gamma_{A_r}|B\rangle|^2\\
 &=(\Delta H)_{\infty,N}^{2k}\binom{N}{p}^{-r}
 \sum_{A_1,\ldots,A_r}
 |\langle B|\Gamma_{A_1}\cdots\Gamma_{A_r}|B\rangle|^2\\
 &=(\Delta H)_{\infty,N}^{2k}
 \Pr_A\!\left[\sum_{i=1}^r\mathbf f(A_i)=\mathbf 0\pmod 2\right].
\end{aligned}
\label{eq:wick-pairing-return-bound}
\end{equation}
The normalized sum counts the fraction of the $\binom{N}{p}^r$ ordered
choices that restore every occupation. Thus $\Pr_A$ here refers to
$r$ independent uniform draws of interaction labels.
To bound this probability, fix $A_1,\ldots,A_{r-1}$. By
Eq.~\eqref{eq:km-string-product-expectation}, the last interaction
must undo precisely the flips left by the preceding ones,
\[
 \mathbf f(A_r)=\sum_{i=1}^{r-1}\mathbf f(A_i)\pmod 2 .
\]
For $r=1$ the required pattern is zero. In every case the right-hand
side is fixed before we draw $A_r$, so the conditional probability
is at most $P_{\rm flip}^{\max}$. Averaging over the other labels preserves
this bound. Summing Eq.~\eqref{eq:wick-pairing-return-bound} over at
most $(2k-1)!!$ pairings yields the finite-$N$ estimate
\begin{equation}
 \operatorname{Var}_J(\langle H^k\rangle_B)
 \leq (2k-1)!!\,(\Delta H)_{\infty,N}^{2k}P_{\rm flip}^{\max}.
 \label{eq:km-moment-variance-bound}
\end{equation}
For each fixed $k$, the spectral width stays bounded in DSSYK and
$P_{\rm flip}^{\max}$ vanishes by Eq.~\eqref{eq:km-flip-probability}. Hence
\begin{equation}
 \operatorname{Var}_J(\langle H^k\rangle_B)\xrightarrow[\mathrm{DS}]{}0 .
 \label{eq:km-moment-self-averaging}
\end{equation}

\KMproofStart{error}%
The trace calculation determines the limit of $\overline{\langle H^k\rangle_B}$.
Equation~\eqref{eq:km-moment-variance-bound} controls fluctuations
about this mean. To compare a single sample directly with $\langle E^k\rangle_q$,
write
\[
 \langle H^k\rangle_B-\langle E^k\rangle_q=(\overline{\langle H^k\rangle_B}-\langle E^k\rangle_q)+(\langle H^k\rangle_B-\overline{\langle H^k\rangle_B}).
\]
The second term has zero mean, so the cross term vanishes upon
averaging. With $\|Y\|_2^2=\overline{|Y|^2}$ we obtain
\[
 \|\langle H^k\rangle_B-\langle E^k\rangle_q\|_2^2
 =\underbrace{|\overline{\langle H^k\rangle_B}-\langle E^k\rangle_q|^2}_{\text{squared bias}}
 +\underbrace{\operatorname{Var}_J(\langle H^k\rangle_B)}_{\text{disorder variance}}
 \xrightarrow[\mathrm{DS}]{}0 .
\]

\KMproofStart{wick}%
We now pass from fixed moments to the KM amplitude. For a
polynomial of fixed degree, the mean-square estimate above
controls every term. For the exponential, the number of terms
needed for a given accuracy could in principle grow with $N$.
We show that a single truncation order suffices throughout any
fixed compact set of complex times in DSSYK. The same tail bound
will allow us to sum the estimates for the orthogonal component
in Appendix~\ref{app:uniform-km}.

Cauchy--Schwarz and Wick's rule give
\begin{equation}
 \overline{|\langle H^k\rangle_B|^2}
 \leq \mathbb E_J\|H^k|B\rangle\|^2
 =\overline{\langle B|H^{2k}|B\rangle}
 \leq (2k-1)!!\,(\Delta H)_{\infty,N}^{2k}.
 \label{eq:km-wick-bound}
\end{equation}
There are $(2k-1)!!$ pairings. For each pairing, summing the
coupling variances over the $k$ free labels gives
$(\Delta H)_{\infty,N}^{2k}$, and every product of Majorana
strings has operator norm one.

Taking the square root and including the Taylor coefficient gives,
whenever $|z|(\Delta H)_{\infty,N}\leq R$,
\[
 \frac{|z|^k}{k!}\bigl(\mathbb E_J\|H^k|B\rangle\|^2\bigr)^{1/2}
 \leq \frac{R^k}{k!}\sqrt{(2k-1)!!}.
\]
The factorial in the denominator outweighs the growth in the
number of pairings. Indeed, the ratio of successive terms on the
right is $R\sqrt{2k+1}/(k+1)\xrightarrow[k\to\infty]{}0$, so
\begin{equation}
 \sum_{k\geq1}\frac{R^k\sqrt{(2k-1)!!}}{k!}<\infty
 \qquad\text{for every fixed }R>0.
 \label{eq:wick-taylor-summability}
\end{equation}
Thus a single cutoff makes the tail small for every $N$ and
every complex time in this range.

\KMproofStart{series}%
We now show that a single Hamiltonian reproduces the spectral
prediction $Z_q(z)$ throughout any fixed compact set $K$ of
complex times, with an error that vanishes in probability.
Expanding the matrix element and the spectral integral in
Eq.~\eqref{eq:DSSYK_Z_exact} gives
\[
 Z_B(z)-Z_q(z)
 =\sum_{k\geq1}\frac{(-z)^k}{k!}
 \bigl(\langle H^k\rangle_B-\langle E^k\rangle_q\bigr).
\]
The constant terms cancel because both spectral measures have
unit mass. The expansion of the integral is valid since the
limiting spectrum has bounded support at fixed $\lambda>0$.

Choose $L$ so that $|z|\leq L$ throughout $K$. For each realization,
the triangle inequality gives
\[
 \sup_{z\in K}|Z_B(z)-Z_q(z)|
 \leq\sum_{k\geq1}\frac{L^k}{k!}
 |\langle H^k\rangle_B-\langle E^k\rangle_q|.
\]
To control the tail of this sum uniformly in $N$, we bound
both moments in each difference. Taking the square root of
Eq.~\eqref{eq:km-wick-bound} gives the disorder $L^2$ norm
bound at finite $N$,
\[
 \|\langle H^k\rangle_B\|_2
 =\sqrt{\overline{|\langle H^k\rangle_B|^2}}
 \leq(\Delta H)_{\infty,N}^k\sqrt{(2k-1)!!}.
\]
The same bound carries over to the limiting spectral moments.
For each fixed $k$, Cauchy--Schwarz bounds the absolute value
of the disorder mean by the $L^2$ norm. Using the convergence
of the mean and $(\Delta H)_{\infty,N}\xrightarrow[\mathrm{DS}]{}
(\Delta H)_\infty$, we obtain
\[
 \begin{aligned}
 |\langle E^k\rangle_q|
 &=\lim_{\rm DS}|\overline{\langle H^k\rangle_B}|\\
 &\leq\limsup_{\rm DS}\|\langle H^k\rangle_B\|_2\\
 &\leq\lim_{\rm DS}(\Delta H)_{\infty,N}^k\sqrt{(2k-1)!!}\\
 &=(\Delta H)_\infty^k\sqrt{(2k-1)!!}.
 \end{aligned}
\]
For sufficiently large $N$, $(\Delta H)_{\infty,N}\leq2(\Delta H)_\infty$.
Setting $R=2L(\Delta H)_\infty$ and applying the triangle
inequality to the difference of the two moments gives
\[
 \frac{L^k}{k!}\|\langle H^k\rangle_B-\langle E^k\rangle_q\|_2
 \leq\frac{L^k}{k!}
 \bigl(\|\langle H^k\rangle_B\|_2+|\langle E^k\rangle_q|\bigr)
 \leq 2\frac{R^k\sqrt{(2k-1)!!}}{k!}.
\]
This summable bound lets us apply the $L^2$ triangle inequality
first to finite sums and then pass to the full series.
Choose any positive integer $m$. We split the series after
order $m$ so that we can use the convergence of each fixed
moment for the first $m$ terms and the uniform bound for the rest.
This gives
\[
 \begin{aligned}
 &\left\|\sup_{z\in K}|Z_B(z)-Z_q(z)|\right\|_2\\
 &\quad\leq
 \underbrace{\sum_{k=1}^{m}\frac{L^k}{k!}
 \|\langle H^k\rangle_B-\langle E^k\rangle_q\|_2}
 _{\text{fixed moments}}
 +\underbrace{2\sum_{k>m}\frac{R^k\sqrt{(2k-1)!!}}{k!}}
 _{\text{uniform tail bound}} .
 \end{aligned}
\]
Hold $m$ fixed as we take the double-scaling limit. The first
term vanishes because it is a finite sum of moment errors, each
of which tends to zero in $L^2$. The second term is independent
of $N$ and $p$ at fixed $\lambda$, so it remains unchanged.
Thus, for every positive integer $m$,
\[
 0\leq\limsup_{\mathrm{DS}}
 \left\|\sup_{z\in K}|Z_B(z)-Z_q(z)|\right\|_2
 \leq 2\sum_{k>m}\frac{R^k\sqrt{(2k-1)!!}}{k!}.
\]
The quantity bounded here is independent of $m$. We can therefore
let $m$ tend to infinity on the right. Since the series in
Eq.~\eqref{eq:wick-taylor-summability} converges, its tail satisfies
\[
 2\sum_{k>m}\frac{R^k\sqrt{(2k-1)!!}}{k!}
 \xrightarrow[m\to\infty]{}0 .
\]
It follows that the $L^2$ norm tends to zero in the double-scaling
limit. Squaring this norm gives
\[
 \mathbb E_J\!\left[\sup_{z\in K}|Z_B(z)-Z_q(z)|^2\right]
 \xrightarrow[\mathrm{DS}]{}0 .
\]
In particular, for each $z\in K$,
\[
 \overline{|Z_B(z)-Z_q(z)|^2}
 =\operatorname{Var}_J[Z_B(z)]
 +|\overline{Z_B(z)}-Z_q(z)|^2 .
\]
Both terms vanish. This proves self-averaging and justifies the
limit of the disorder mean in Eq.~\eqref{eq:DSSYK_Z_exact}.

For the real-time evolution we want a single Hamiltonian to
reproduce the spectral prediction throughout a time interval.
An estimate at each fixed time could miss a large error whose
location varies from sample to sample. This is why we took the
supremum \emph{before} averaging over the couplings. In each
sample we first find the largest error anywhere in $K$.

If the error exceeds $\delta>0$ even once, its squared supremum
exceeds $\delta^2$. Such samples therefore contribute at least
$\delta^2$ times their probability to the expectation above.
Equivalently, Markov's inequality gives
\[
 \Pr_J\!\left(\sup_{z\in K}|Z_B(z)-Z_q(z)|>\delta\right)
 \leq\frac{\mathbb E_J[\sup_{z\in K}|Z_B(z)-Z_q(z)|^2]}{\delta^2}
 \xrightarrow[\mathrm{DS}]{}0 .
\]
Thus, with probability tending to one, the error is at most
$\delta$ simultaneously at every $z\in K$.

To apply this result to the normalized state, fix $\beta\geq0$
and $0<T<\infty$. The return probability involves two evaluations
of the same random function,
\[
 F_B(t;\beta)=\frac{|Z_B(\beta/2+it)|^2}{Z_B(\beta)} .
\]
The numerator samples a line segment in the complex time plane
as $t$ varies. The denominator normalizes the prepared state
and samples the real point $\beta$. We therefore choose
\[
 K=\{\beta\}\cup
 \left\{\frac{\beta}{2}+it\,\middle|\, |t|\leq T\right\}.
\]
The same error bound now controls the entire numerator and the
normalization in a single realization. Since the spectral density
is nonnegative and has unit mass, $Z_q(\beta)>0$. Choosing
$\delta<Z_q(\beta)/2$ ensures that $Z_B(\beta)>Z_q(\beta)/2$
on the event above. Moreover, $Z_q$ is bounded on the segment,
so squaring the modulus preserves uniform convergence. Taking
the ratio gives the uniform version of Eq.~\eqref{eq:ds-diagnostic},
\[
 \sup_{|t|\leq T}|F_B(t;\beta)-F_q(t;\beta)|
 \xrightarrow[\mathrm{DS}]{\mathbb P_J}0,\qquad
 F_q(t;\beta)=\frac{|Z_q(\beta/2+it)|^2}{Z_q(\beta)} .
\]

This conclusion for the fidelity allows zeros of the numerator.
Taking the logarithm requires more care because a small absolute
error in a very small fidelity can produce a large error in its
logarithm. If $Z_q(\beta/2+it)$ has no zeros on the segment,
continuity gives $\min_{|t|\leq T}F_q(t;\beta)>0$. With probability
tending to one, $F_B$ then stays above half this minimum throughout
the interval. On that range $-\log x$ has bounded derivative, so
\[
 \sup_{|t|\leq T}|\mathcal M_B(t;\beta)-\mathcal M_q(t;\beta)|
 \xrightarrow[\mathrm{DS}]{\mathbb P_J}0,\qquad
 \mathcal M_q(t;\beta)=-\log F_q(t;\beta).
\]
We took the logarithm of the fidelity in each realization.
No interchange of the logarithm and the disorder average is
involved. Convergence in probability alone does not establish
convergence of $\overline{\mathcal M_B}$, since rare samples with
very small fidelity can contribute appreciably to that average.
The interval is fixed before taking the double-scaling limit.
The estimate gives no rate for intervals growing with $N$.

\subsection{Uniform bounds and the closest stabilizer}
\label{app:uniform-km}

We have determined the return probability for a typical
Hamiltonian. It still gives only a lower bound on $F_{\rm stab}$
and hence an upper bound on $\mathcal M_{\min}$. To prove equality
throughout the interval, we must rule out a larger overlap even
when the competing stabilizer is chosen after seeing both the
couplings and the time. Decompose the unnormalized ket as
\[
 e^{-zH}|B\rangle=Z_B(z)|B\rangle+\Pi_B^\perp e^{-zH}|B\rangle,
 \qquad \Pi_B^\perp =\Id-|B\rangle\langle B|.
\]
Every other stabilizer captures at most $|Z_B(z)|/\sqrt2$
in amplitude from the first term
(Appendix~\ref{app:closest-stabilizer}). To match the amplitude of $B$,
a competitor must make up the difference through the second
term. Even when this term carries most of the norm, the
quantity that matters is its largest projection onto a stabilizer.

The triangle inequality gives, for every $\phi\ne B$,
\[
 |\langle\phi|e^{-zH}|B\rangle|\leq
 \frac{|Z_B(z)|}{\sqrt2}+|\langle\phi|\Pi_B^\perp e^{-zH}|B\rangle|.
\]
The normalization of the ket is the same for all references.
Since $\langle B|e^{-zH}|B\rangle=Z_B(z)$, a sufficient condition for $B$ to
be uniquely closest is therefore
\[
 \max_{\phi\in\STAB}|\langle\phi|\Pi_B^\perp e^{-zH}|B\rangle|
 <(1-1/\sqrt2)|Z_B(z)|.
\]
This comparison separates the two tasks. Appendix~\ref{app:ds-overlap}
controls the right-hand side. We now bound the left-hand side
simultaneously for all $z$ with $|z|(\Delta H)_{\infty,N}\leq R$.
We use the same Hamiltonian as in Appendix~\ref{app:ds-overlap},
\[
 H=\sum_{|A|=p}J_A\Gamma_A,\qquad
 \overline{J_A^2}=(\Delta H)_{\infty,N}^2\binom{N}{p}^{-1}.
\]
For any even
$p\geq2$ with $p=o(N)$ and each fixed $R<\infty$, we will prove
\begin{equation}
 \mathbb E_J\!\left[\sup_{|z|(\Delta H)_{\infty,N}\leq R}\max_{\phi\in\STAB}|\langle\phi|\Pi_B^\perp e^{-zH}|B\rangle|\right]
 \xrightarrow[N\to\infty,\ p=o(N)]{}0 .
 \label{eq:uniform-km-residual}
\end{equation}
Here $\mathbb E_J$ averages the couplings. The maximum is taken
inside the expectation, so the reference may depend on both
the sample and the time. We include the full Fock space, which
also bounds the optimization in either parity sector.

For each fixed power $H^k$, we need two estimates. The first
uses the coupling distribution to bound the largest amplitude
in the KM basis outside $B$. The second holds for arbitrary
couplings and bounds how much a stabilizer can gain by combining
these amplitudes. We derive them independently and then compare
the two factors.

\KMproofStart{four}%
We first restrict the competitors to individual occupation
states $|\mathbf x\rangle$ with $\mathbf x\ne\mathbf 0$.
The return calculation fixed the destination to be $B$. Here the
destination with the largest amplitude can depend on the couplings,
so a bound for one prescribed $\mathbf x$ would leave the
maximization unresolved.

Fix $k\geq1$. Summing the squared amplitudes over all possible
destinations other than $B$ gives
\[
 \sum_{\mathbf x\ne\mathbf 0}|\langle\mathbf x|H^k|B\rangle|^2
 =\|\Pi_B^\perp H^k|B\rangle\|^2 .
\]
This tells us how much weight lies outside $B$. We need to know
how much of that weight any \emph{one} destination can carry.

For example, consider a normalized vector $|\psi\rangle$ in the
occupation basis. The sum of fourth powers of its amplitudes is
the inverse participation ratio (IPR) in this basis. Compare a
single occupation state with a superposition of equal modulus
on $D$ distinct occupation states. In the latter case each
nonzero amplitude has modulus $1/\sqrt D$, so the $D$ terms
contribute $D(1/\sqrt D)^4=1/D$ to the IPR.
\begin{center}
\small
\renewcommand{\arraystretch}{1.6}
\begin{tabular}{@{}lccc@{}}
\hline
$|\psi\rangle$ &
$\sum_{\mathbf x}|\langle\mathbf x|\psi\rangle|^2$ &
$\sum_{\mathbf x}|\langle\mathbf x|\psi\rangle|^4$ &
$\max_{\mathbf x}|\langle\mathbf x|\psi\rangle|$\\
\hline
One occupation state & $1$ & $1$ & $1$\\
Equal modulus on $D$ states & $1$ & $1/D$ & $1/\sqrt D$\\
\hline
\end{tabular}
\end{center}
The two vectors have the same norm, yet their largest amplitudes
can differ by an arbitrarily large factor. The fourth powers
distinguish the two cases. More generally, the largest fourth
power cannot exceed the sum of all fourth powers. This inequality
also applies to the unnormalized vector $\Pi_B^\perp H^k|B\rangle$
and holds in each sample, before we average over the couplings.
We will prove
\begin{equation}
 \begin{aligned}
 \mathbb E_J\max_{\mathbf x\ne\mathbf 0}|\langle\mathbf x|H^k|B\rangle|^4
 &\leq\sum_{\mathbf x\ne\mathbf 0}\mathbb E_J|\langle\mathbf x|H^k|B\rangle|^4\\
 &\leq(4k-1)!!\,(\Delta H)_{\infty,N}^{4k}P_{\rm flip}^{\max}.
 \end{aligned}
 \label{eq:fourword}
\end{equation}

Expand $|\langle\mathbf x|H^k|B\rangle|^4$ as four matrix elements and apply Wick's rule.
As in Appendix~\ref{app:ds-overlap}, each Wick pair carries an
independent uniform interaction label. Summing over that label
gives a factor $\binom{N}{p}\overline{J_A^2}=(\Delta H)_{\infty,N}^2$
times the uniform average. The $2k$ pairs therefore give the
factor $(\Delta H)_{\infty,N}^{4k}$ in Eq.~\eqref{eq:fourword}. Complex conjugation changes
only phases. For a given assignment of labels, each of the four
products of strings sends $B$ to a single occupation pattern.
All four copies must reach the same nonzero pattern $\mathbf x$.
There are $2^{N/2}-1$ possible nonzero patterns in the full
occupation basis. Applying the same upper bound separately to
each destination and then summing could introduce this large
factor. We instead perform the sum over destinations while the
interaction labels are still fixed.

If all contractions lie within individual copies, every pattern
is zero and the pairing contributes nothing. Otherwise, choose
one contraction joining distinct copies, which we call 1 and 2.
Let $A$ be its label and fix all other labels. Write ${\mathbf x}_i$ for
the net flip vector in copy $i$ with the selected contraction
omitted. The four final patterns are then
\[
 {\mathbf x}_1+\mathbf f(A),\quad {\mathbf x}_2+\mathbf f(A),\quad {\mathbf x}_3,\quad {\mathbf x}_4
 \qquad\text{in }\mathbb F_2^n .
\]
With only two copies, equating the first two patterns would
give $\mathbf x_1=\mathbf x_2$. The two occurrences of
$\mathbf f(A)$ cancel, leaving the selected label $A$ unrestricted.
With four copies, the selected contraction leaves copy 3
untouched. Once the other labels are fixed, copy 3 alone fixes
the only possible common destination, $\mathbf x=\mathbf x_3$,
even as we vary $A$. If $\mathbf x_3=\mathbf 0$, the sum vanishes.
Otherwise, the term at $\mathbf x_3$ can contribute only if
copy 1 reaches it as well.

Taking absolute values removes the phases. Dropping the matching
conditions from copies 2 and 4 then gives an upper bound on the
sum of absolute values. Here $\delta$ denotes the
Kronecker delta on occupation patterns. For $\mathbf x_3\ne\mathbf 0$,
\[
 \sum_{\mathbf x\ne\mathbf 0}
 \delta_{\mathbf x,\,\mathbf x_1+\mathbf f(A)}
 \delta_{\mathbf x,\,\mathbf x_3}
 =\delta_{\mathbf x_1+\mathbf f(A),\,\mathbf x_3}
 =\delta_{\mathbf f(A),\,\mathbf x_1+\mathbf x_3}.
\]
The last equality uses addition modulo two. Averaging over the
remaining uniform label $A$ now gives
\[
 \Pr_A\!\left[\mathbf f(A)=\mathbf x_1+\mathbf x_3\right]
 \leq P_{\rm flip}^{\max}.
\]
Requiring copies 2 and 4 to reach $\mathbf x_3$ as well can only
reduce the probability or leave it unchanged. Thus a single
factor of $P_{\rm flip}^{\max}$ bounds the contribution summed
over \emph{all} destinations, independently of the other labels.
Averaging over those labels and restoring the common factor
$(\Delta H)_{\infty,N}^{4k}$ gives the bound for one pairing.
Summing over the $(4k-1)!!$ Wick pairings proves
Eq.~\eqref{eq:fourword}.

\KMproofStart{affine}%
For each fixed $k$, Eq.~\eqref{eq:fourword} controls the largest
amplitude of $H^k|B\rangle$ outside the original occupation pattern.
Our goal is to control the overlap with every stabilizer. In DSSYK
the distinction is between the two statements
\[
 \begin{aligned}
 \max_{\mathbf x\ne\mathbf 0}|\langle\mathbf x|H^k|B\rangle|
 &\xrightarrow[\mathrm{DS}]{\mathbb P_J}0,\\
 \max_{\phi\in\STAB}|\langle\phi|\Pi_B^\perp H^k|B\rangle|
 &\xrightarrow[\mathrm{DS}]{\mathbb P_J}0.
 \end{aligned}
\]
The first follows from the fourth-moment estimate by Markov's
inequality. The second requires us to account for the many
occupation amplitudes that can add coherently in a single overlap.

To see how large this effect can be, consider
\[
 |\psi\rangle=|+\rangle^{\otimes n}
 =2^{-n/2}\sum_{\mathbf x\in\mathbb F_2^n}|\mathbf x\rangle,
 \qquad |+\rangle=\frac{|0\rangle+|1\rangle}{\sqrt2}.
\]
All $2^n$ occupation amplitudes have the same modulus. Both the
largest amplitude and the inverse participation ratio decay
exponentially,
\[
 \begin{aligned}
 \max_{\mathbf x}|\langle\mathbf x|\psi\rangle|
 &=2^{-n/2}\xrightarrow[n\to\infty]{}0,\\
 \sum_{\mathbf x}|\langle\mathbf x|\psi\rangle|^4
 &=2^n\bigl(2^{-n/2}\bigr)^4
 =2^{-n}\xrightarrow[n\to\infty]{}0.
 \end{aligned}
\]
Yet $|\psi\rangle$ is stabilized by $X_1,\ldots,X_n$, so the
optimization includes the choice $|\phi\rangle=|\psi\rangle$.
All $2^n$ terms then add in phase, giving
\[
 \max_{\phi\in\STAB}|\langle\phi|\psi\rangle|
 =\sum_{\mathbf x}2^{-n/2}2^{-n/2}=1,
 \qquad \mathcal M_{\min}(\psi)=0 .
\]
Removing the component along $|B\rangle=|\mathbf 0\rangle$
eliminates just one term. The same stabilizer still has nearly
unit overlap with the unnormalized projected vector,
\[
 \langle\psi|\Pi_B^\perp|\psi\rangle
 =1-|\langle B|\psi\rangle|^2
 =1-2^{-n}\xrightarrow[n\to\infty]{}1 .
\]

To quantify the same effect for $H^k|B\rangle$, suppose that
$|\phi\rangle$ is an equal-weight superposition of $L$ occupation
states with arbitrary phases. Denote the set of their patterns
by $S$. Each coefficient has modulus $1/\sqrt L$, so
\[
 \begin{aligned}
 |\langle\phi|\Pi_B^\perp H^k|B\rangle|
 &\leq \frac{1}{\sqrt L}
 \sum_{\substack{\mathbf x\in S\\\mathbf x\ne\mathbf 0}}
 |\langle\mathbf x|H^k|B\rangle|\\
 &\leq \sqrt L\,\max_{\mathbf x\ne\mathbf 0}
 |\langle\mathbf x|H^k|B\rangle|.
 \end{aligned}
\]
The second line counts up to $L$ terms, each as large as the
largest individual amplitude. As the example above illustrates,
$L$ can reach $2^n$. The resulting factor $2^{n/2}$ is too large
for the fourth-moment estimate to establish convergence.

We can sharpen the count by asking which patterns can actually
contribute to the sum. A pattern must be reachable from $B$ by
$k$ interactions and must also belong to the support $S$ of the
same stabilizer. We examine these two restrictions in turn.

The $p$-body structure of $H$ limits which occupation patterns
can appear in $H^k|B\rangle$. Recall that $x_j=1$ if mode $j$
has a different occupation from that in $B$, and $x_j=0$ otherwise.
The number of modes that differ is the Hamming weight
\[
 \operatorname{wt}(\mathbf x)=\sum_{j=1}^{n}x_j .
\]
A string $\Gamma_A$ flips mode $j$ only if $A$ contains exactly
one member of the corresponding Majorana pair. Since $|A|=p$,
one interaction flips at most $p$ modes. A second interaction
can flip at most $p$ additional modes, and flipping a mode twice
restores its original occupation. Thus
\[
 \begin{aligned}
 \langle\mathbf x|H|B\rangle&=0
 &&\text{if }\operatorname{wt}(\mathbf x)>p,\\
 \langle\mathbf x|H^2|B\rangle&=0
 &&\text{if }\operatorname{wt}(\mathbf x)>2p.
 \end{aligned}
\]
More generally, every product of $k$ strings in the expansion
of $H^k$ changes at most $kp$ occupations. Summing the products
cannot generate an amplitude where every term vanishes. Hence
\[
 \langle\mathbf x|H^k|B\rangle=0
 \qquad\text{if }\operatorname{wt}(\mathbf x)>kp .
\]
This restriction holds for every realization. To use it in the
overlap, we need to know how many patterns of weight at most $kp$
can occur together in $S$. If we could choose $S$ freely, we
could fill it with low-weight patterns until we ran out of them.
The stabilizer conditions constrain this choice through the
geometry of $S$ in $\mathbb F_2^n$.

In the occupation basis, any $n$-qubit stabilizer state can be
written as~\cite{DDM03}
\[
 |\phi\rangle
 =2^{-r/2}\sum_{\mathbf x\in S}
 e^{i\theta_{\mathbf x}}|\mathbf x\rangle,
 \qquad
 S=\{\mathbf x\in\mathbb F_2^n:\langle\mathbf x|\phi\rangle\ne0\}.
\]
We use two properties of this expansion. First, the support $S$
is an affine subspace of dimension $r$. This means that we can
obtain $S$ by translating an $r$-dimensional linear subspace by
a fixed occupation pattern $\mathbf x_0$. Explicitly,
\[
 S=\left\{\mathbf x_0+\sum_{j=1}^r a_j\mathbf v_j
 \;\middle|\; a_1,\ldots,a_r\in\mathbb F_2\right\},
\]
where $\mathbf v_1,\ldots,\mathbf v_r$ are linearly independent
flip patterns and addition is componentwise modulo two.

For example, the vector $110$ generates the one-dimensional
linear subspace $\{000,110\}$. Translating it by $001$ gives
\[
 001+\{000,110\}=\{001,111\}.
\]
Thus an affine subspace need not contain the zero vector.
In general, linear independence ensures that the $2^r$ choices
of the binary coefficients give distinct patterns. Translating
them by $\mathbf x_0$ preserves this count.

Second, all nonzero amplitudes have the same modulus. Since
there are $2^r$ of them, normalization fixes it to be $2^{-r/2}$.
The stabilizer conditions also constrain the phases
$\theta_{\mathbf x}$, but the bound below allows all terms in
the overlap to add in phase.

To see how these two properties arise, choose independent
stabilizer generators so that the diagonal ones generate the
entire diagonal subgroup. They impose binary linear equations
on the occupations, whose solutions form an affine subspace.
The remaining generators translate any solution into any other
by successive bit flips, preserving the modulus of the amplitude
at each step.

The following three-qubit examples show how the support and the
individual amplitudes change with $r$.
\begin{center}
\small
\renewcommand{\arraystretch}{1.5}
\begin{tabular}{@{}lccc@{}}
\hline
Stabilizer state $|\phi\rangle$ & Support $S$ & $r$ &
$|\langle\mathbf x|\phi\rangle|$ for $\mathbf x\in S$\\
\hline
$|000\rangle$ & $\{000\}$ & 0 & $1$\\
$(|000\rangle+|110\rangle)/\sqrt2$ & $\{000,110\}$ & 1 & $1/\sqrt2$\\
$|{+}{+}0\rangle$ & $\{000,010,100,110\}$ & 2 & $1/2$\\
$|{+}{+}{+}\rangle$ & $\mathbb F_2^3$ (all eight patterns) & 3 & $1/\sqrt8$\\
\hline
\end{tabular}
\end{center}
A stabilizer cannot freely select the patterns with the largest
amplitudes in $H^k|B\rangle$. For example, if its support contains
$000$, $010$ and $100$, it must also contain $110$. Since the
support contains zero, it is a linear subspace and hence contains
the sum $010+100=110$ modulo two.

We can now compare the two restrictions on the occupation patterns
that enter the overlap.
\begin{center}
\small
\renewcommand{\arraystretch}{1.4}
\begin{tabular}{@{}ll@{}}
\hline
Vector & Restriction on its support in the occupation basis\\
\hline
$H^k|B\rangle$ & Every pattern satisfies $\operatorname{wt}(\mathbf x)\leq kp$.\\
Stabilizer $|\phi\rangle$ & The support $S$ is an $r$-dimensional affine subspace.\\
\hline
\end{tabular}
\end{center}
Only patterns in the intersection of the two supports can
contribute to the overlap. Since $\Pi_B^\perp$ also removes the
original pattern, it suffices to count the patterns in $S$ with
$0<\operatorname{wt}(\mathbf x)\leq kp$.

The affine structure lets us count these patterns using just
$r$ of the $n$ coordinates. For example, consider the plane
\[
 S=\{(a,b,a+b):a,b\in\mathbb F_2\}=\{000,011,101,110\}.
\]
The first two bits $(a,b)$ determine the third, $a+b$ modulo two.
The table compares the weights before and after we discard
the third bit.
\begin{center}
\small
\renewcommand{\arraystretch}{1.3}
\begin{tabular}{@{}cccc@{}}
\hline
Pattern $\mathbf x$ & Selected bits $(a,b)$ &
$\operatorname{wt}(\mathbf x)$ & $\operatorname{wt}((a,b))$\\
\hline
$000$ & $00$ & 0 & 0\\
$011$ & $01$ & 2 & 1\\
$101$ & $10$ & 2 & 1\\
$110$ & $11$ & 2 & 2\\
\hline
\end{tabular}
\end{center}
Two facts make the count work. Distinct patterns remain distinct,
and deleting coordinates never increases the weight. Thus every
original pattern below a weight threshold gives a distinct
two-bit string below the same threshold. The converse can fail.
For example, at weight at most one, only $000$ qualifies in the
original plane, whereas $00$, $01$ and $10$ all qualify after
projection. This is why counting the shorter strings gives an
upper bound.

For a general affine support $S$ of dimension $r$, write $S$ as
a fixed vector plus the row space of an $r\times n$ binary matrix
of rank $r$. Choose $r$ linearly independent columns. After
subtracting the fixed shift on those coordinates, the resulting
$r\times r$ invertible matrix lets us recover the coefficients
of the row combination. The selected bits therefore determine
the entire pattern, just as $(a,b)$ did in the example.

Every pattern in $S$ of weight at most $kp$ now gives a distinct
$r$-bit string of weight at most $kp$. There are $\binom rj$
ways to place $j$ ones among the selected bits, so
\[
 \#\{\mathbf x\in S:\operatorname{wt}(\mathbf x)\leq kp\}
 \leq\sum_{j=0}^{\min(r,kp)}\binom rj .
\]
Including the zero pattern in the count can only enlarge the
upper bound. We now expand the overlap, apply the triangle
inequality and bound each occupation amplitude by the largest
one outside the original KM state. This gives
\[
 \begin{aligned}
 &|\langle\phi|\Pi_B^\perp H^k|B\rangle|\\
 &\quad=\left|2^{-r/2}
 \sum_{\substack{\mathbf x\in S\\0<\operatorname{wt}(\mathbf x)\leq kp}}
 e^{-i\theta_{\mathbf x}}\langle\mathbf x|H^k|B\rangle\right|\\
 &\quad\leq 2^{-r/2}
 \sum_{\substack{\mathbf x\in S\\0<\operatorname{wt}(\mathbf x)\leq kp}}
 |\langle\mathbf x|H^k|B\rangle|\\
 &\quad\leq
 \underbrace{2^{-r/2}}_{\substack{\text{modulus of each}\\\text{stabilizer coefficient}}}
 \;\underbrace{\left(\sum_{j=0}^{\min(r,kp)}\binom rj\right)}
 _{\substack{\text{upper bound on}\\\text{the number of terms}}}
 \;\underbrace{\max_{\mathbf x\ne\mathbf 0}|\langle\mathbf x|H^k|B\rangle|}
 _{\substack{\text{largest occupation amplitude}\\\text{controlled by the fourth moment}}}.
 \end{aligned}
\]
The triangle inequality allows for the worst case in which all
terms have the same phase and interfere constructively. We therefore
need no assumption about phase cancellations. The first two factors
bound how much a stabilizer can amplify the largest individual
amplitude, whose fourth moment we bounded in Eq.~\eqref{eq:fourword}.

Counting all $L=2^r$ patterns would give the factor
$\sqrt L=2^{r/2}$. Counting only patterns of weight at most $kp$
replaces it by
\[
 2^{-r/2}\sum_{j=0}^{\min(r,kp)}\binom rj .
\]
For $r\leq kp$ the sum is still $2^r$. For $r>kp$ the sum
stops at $kp$, while the normalization continues to decrease
with $r$. We can exploit this competition to obtain a single
bound valid for every support dimension.

To do so, introduce $0<u<1$. For $j\leq kp$ we have
$u^j\geq u^{kp}$. Inserting $u^j/u^{kp}\geq1$ in each summand
and then extending the sum to $r$ gives
\[
 \begin{aligned}
 2^{-r/2}\sum_{j=0}^{\min(r,kp)}\binom rj
 &\leq 2^{-r/2}u^{-kp}
       \sum_{j=0}^{\min(r,kp)}\binom rj u^j\\
 &\leq 2^{-r/2}u^{-kp}\sum_{j=0}^r\binom rj u^j\\
 &=u^{-kp}\left(\frac{1+u}{\sqrt2}\right)^r .
 \end{aligned}
\]
The last line shows how to eliminate the unknown support dimension.
Setting $1+u=\sqrt2$ makes the factor raised to $r$ equal to one.
Then $u=\sqrt2-1$ and $u^{-kp}=(1+\sqrt2)^{kp}$.
We have thus shown that
\[
 2^{-r/2}\sum_{j=0}^{\min(r,kp)}\binom rj
 \leq (1+\sqrt2)^{kp}
 \qquad (0\leq r\leq n).
\]
The right-hand side is independent of $r$. Even if we choose
the support, its dimension and the phases after seeing the
couplings, the same bound applies. We can therefore maximize
over all stabilizers in each realization before averaging,
\[
 \max_{\phi\in\STAB}|\langle\phi|\Pi_B^\perp H^k|B\rangle|
 \leq (1+\sqrt2)^{kp}\max_{\mathbf x\ne\mathbf 0}|\langle\mathbf x|H^k|B\rangle|.
\]

\KMproofStart{fixed}%
The affine support bound allows a gain of $(1+\sqrt2)^{kp}$.
To see whether this can compensate for the suppression of individual
amplitudes, we now use the fourth-moment estimate.
Taking the expectation after maximizing over stabilizers, we bound
the mean of the largest occupation amplitude by its fourth moment,
\[
 \mathbb E_J\max_{\mathbf x\ne\mathbf 0}|\langle\mathbf x|H^k|B\rangle|
 \leq\left(\mathbb E_J\max_{\mathbf x\ne\mathbf 0}|\langle\mathbf x|H^k|B\rangle|^4\right)^{1/4}.
\]
Combining this with Eqs.~\eqref{eq:km-flip-probability} and~\eqref{eq:fourword} gives
\begin{align}
 \frac{\mathbb E_J\max_{\phi\in\STAB}|\langle\phi|\Pi_B^\perp H^k|B\rangle|}{(\Delta H)_{\infty,N}^k}
 &\leq (1+\sqrt2)^{kp}\big[(4k-1)!!\,P_{\rm flip}^{\max}\big]^{1/4}\\
 &\leq [(4k-1)!!]^{1/4}
 \left[(1+\sqrt2)^k\,2^{1/4}(p/N)^{1/8}\right]^p
 \xrightarrow[N\to\infty,\ p=o(N)]{}0 .
\end{align}
The two factors in the first line have different origins.
The first is the largest coherent enhancement allowed by the
support bound. The second bounds the disorder mean of the largest
occupation amplitude in units of $(\Delta H)_{\infty,N}^k$.
In DSSYK the enhancement grows exponentially in $p$, so it is
essential to keep the rate at which $P_{\rm flip}^{\max}$ vanishes.

The second line compares the two rates directly. At fixed $k$,
the base of the $p$th power contains a constant enhancement
$(1+\sqrt2)^k$ multiplied by $2^{1/4}(p/N)^{1/8}$, which tends
to zero. Thus even
perfect phase alignment cannot compensate for the suppression.
This conclusion uses no independence between occupation amplitudes
or between the maximizing stabilizer and the couplings.
The estimate deteriorates as $k$ grows, so we still need a
separate bound to sum the Taylor series.

\KMproofStart{uniform}%
For each fixed $k$ we have bounded the largest stabilizer overlap
with $\Pi_B^\perp H^k|B\rangle$. The stabilizer that maximizes this
overlap may change with $k$. To bound the overlap with the full
state, expand its orthogonal component $\Pi_B^\perp e^{-zH}|B\rangle$. Since
$\Pi_B^\perp|B\rangle=0$, the series starts at $k=1$,
\[
 \langle\phi|\Pi_B^\perp e^{-zH}|B\rangle
 =\sum_{k\geq1}\frac{(-z)^k}{k!}
 \langle\phi|\Pi_B^\perp H^k|B\rangle .
\]
The triangle inequality allows us to choose a different maximizing
stabilizer in each term. This can only increase the upper bound,
\[
 \max_{\phi\in\STAB}|\langle\phi|\Pi_B^\perp e^{-zH}|B\rangle|
 \leq\sum_{k\geq1}\frac{|z|^k}{k!}
 \max_{\phi\in\STAB}|\langle\phi|\Pi_B^\perp H^k|B\rangle|.
\]
We take the
supremum in time and then average over the couplings. All terms
on the right are nonnegative, so we can average term by term,
\[
 \mathbb E_J\!\left[\sup_{|z|(\Delta H)_{\infty,N}\leq R}\max_{\phi\in\STAB}|\langle\phi|\Pi_B^\perp e^{-zH}|B\rangle|\right]
 \leq\sum_{k\geq1}\frac{R^k}{k!}\,
 \frac{\mathbb E_J\max_{\phi\in\STAB}|\langle\phi|\Pi_B^\perp H^k|B\rangle|}{(\Delta H)_{\infty,N}^k}.
\]
Each summand tends to zero at fixed $k$. The factor
$(1+\sqrt2)^{kp}$ in the affine support bound grows with $k$,
so we still need to control the tail uniformly in $N$.

The same Wick bound that controls the KM amplitude in
Appendix~\ref{app:ds-overlap} supplies this second estimate.
Every stabilizer is normalized and projection cannot increase
the norm. Thus Cauchy--Schwarz and Eq.~\eqref{eq:km-wick-bound} give
\[
 \mathbb E_J\max_{\phi\in\STAB}|\langle\phi|\Pi_B^\perp H^k|B\rangle|
 \leq \mathbb E_J\|H^k|B\rangle\|
 \leq\left(\mathbb E_J\|H^k|B\rangle\|^2\right)^{1/2}
 \leq(\Delta H)_{\infty,N}^k\sqrt{(2k-1)!!}.
\]
Consequently, the tail beyond any order $L$ is bounded by
\[
 \sum_{k>L}\frac{R^k}{k!}
 \frac{\mathbb E_J\max_{\phi\in\STAB}|\langle\phi|\Pi_B^\perp H^k|B\rangle|}{(\Delta H)_{\infty,N}^k}
 \leq \sum_{k>L}\frac{R^k}{k!}\sqrt{(2k-1)!!}
 \xrightarrow[L\to\infty]{}0 .
\]
By Eq.~\eqref{eq:wick-taylor-summability}, we can choose $L$
independently of $N$ to make this tail arbitrarily small. At that
fixed $L$, the first $L$ terms vanish as $N\to\infty$ with $p=o(N)$.
This is dominated convergence for the Taylor sum and proves
Eq.~\eqref{eq:uniform-km-residual}.

In DSSYK $(\Delta H)_{\infty,N}$ stays bounded. For any fixed compact
set $K$ we can thus choose $R$ independently of $N$ so that
$|z|(\Delta H)_{\infty,N}\leq R$ throughout $K$. It follows that
\[
 \mathbb E_J\sup_{z\in K}\max_{\phi\in\STAB}
 |\langle\phi|\Pi_B^\perp e^{-zH}|B\rangle|\xrightarrow[\mathrm{DS}]{}0 .
\]

A single exceptional time and stabilizer would already make this
maximum large in that sample. Applying Markov's inequality to the
maximum itself, for any fixed $\delta>0$ we obtain
\[
 \Pr_J\!\left(\sup_{z\in K}\max_{\phi\in\STAB}
 |\langle\phi|\Pi_B^\perp e^{-zH}|B\rangle|>\delta\right)
 \leq\frac{1}{\delta}\,
 \mathbb E_J\sup_{z\in K}\max_{\phi\in\STAB}
 |\langle\phi|\Pi_B^\perp e^{-zH}|B\rangle|\xrightarrow[\mathrm{DS}]{}0 .
\]
This gives simultaneous control of all reference states and times
in a single realization,
\begin{equation}
 \sup_{z\in K}\max_{\phi\in\STAB}
 |\langle\phi|\Pi_B^\perp e^{-zH}|B\rangle|
 \xrightarrow[\mathrm{DS}]{\mathbb P_J}0 .
 \label{eq:ds-residual-main}
\end{equation}
This completes the right branch of Fig.~\ref{fig:km-proof-flow}.
No estimate of the norm of the orthogonal component was needed.
Even a large norm is compatible with small projections onto
every stabilizer.

We now combine the two branches of Fig.~\ref{fig:km-proof-flow}.
The left branch tells us how accurately $Z_q(z)$ describes the
amplitude for returning to $B$. The right branch bounds how much
the component orthogonal to $B$ can contribute to the overlap
with any stabilizer. To see how both estimates enter the same
amplitude, insert $\Id=|B\rangle\langle B|+\Pi_B^\perp$ as in
Eq.~\eqref{eq:stabilizer-transition}. For each realization at
finite $N$ we have
\[
 \begin{aligned}
 \langle\phi|e^{-zH}|B\rangle
 &=\langle\phi|\bigl(|B\rangle\langle B|+\Pi_B^\perp\bigr)
   e^{-zH}|B\rangle\\
 &=\langle\phi|B\rangle
   \underbrace{\langle B|e^{-zH}|B\rangle}_{Z_B(z)}
   +\langle\phi|\Pi_B^\perp e^{-zH}|B\rangle .
 \end{aligned}
\]
Subtracting the factorized amplitude separates the error into
the two contributions we have just bounded,
\[
 \begin{aligned}
 &\langle\phi|e^{-zH}|B\rangle-\langle\phi|B\rangle Z_q(z)\\
 &\quad=
 \langle\phi|B\rangle
 \underbrace{\bigl[Z_B(z)-Z_q(z)\bigr]}
 _{\text{KM amplitude error (Appendix~\ref{app:ds-overlap})}}
 +\underbrace{\langle\phi|\Pi_B^\perp e^{-zH}|B\rangle}
 _{\text{orthogonal contribution (Appendix~\ref{app:uniform-km})}} .
 \end{aligned}
\]
By the triangle inequality and $|\langle\phi|B\rangle|\leq 1$,
\[
 \begin{aligned}
 &\bigl|\langle\phi|e^{-zH}|B\rangle-\langle\phi|B\rangle Z_q(z)\bigr|\\
 &\quad\leq |Z_B(z)-Z_q(z)|
 +|\langle\phi|\Pi_B^\perp e^{-zH}|B\rangle| .
 \end{aligned}
\]
The first term is independent of $\phi$. We can therefore
maximize over stabilizers and bound each term separately by
its supremum on $K$, even if the two maxima occur at different times.
This gives
\[
 \begin{aligned}
 &\sup_{z\in K}\max_{\phi\in\STAB}
 \bigl|\langle\phi|e^{-zH}|B\rangle-\langle\phi|B\rangle Z_q(z)\bigr|\\
 &\quad\leq\sup_{z\in K}|Z_B(z)-Z_q(z)|
 +\sup_{z\in K}\max_{\phi\in\STAB}
 |\langle\phi|\Pi_B^\perp e^{-zH}|B\rangle|
 \xrightarrow[\mathrm{DS}]{\mathbb P_J}0 .
 \end{aligned}
\]
Indeed, for the sum to exceed any fixed $\delta>0$, at least one
term must exceed $\delta/2$. Both probabilities tend to zero, so
the two estimates need not be independent. Thus all stabilizer
amplitudes share the same time dependence $Z_q(z)$ up to a
uniformly vanishing additive error. The reference state enters
the leading term only through $\langle\phi|B\rangle$.

This is an absolute error bound. At a zero of $Z_q$, even the
largest stabilizer amplitude vanishes in the limit. For
$z=\beta/2+it$, the squared norm of the ket converges to
$Z_q(\beta)>0$, so the largest normalized fidelity also tends to
zero there. At such a zero the estimate leaves the closest stabilizer undetermined.

\KMproofStart{denom}%
To identify the winner we now need a relative comparison.
Even a small absolute error could reverse the ordering if the
KM amplitude were equally small. Self-averaging lets us obtain
a lower bound on $|Z_B|$ from the limiting spectrum.
Suppose that $Z_q$ has no zeros on the compact set $K$.
Continuity then gives $\min_{z\in K}|Z_q(z)|>0$. To transfer this
lower bound to a typical realization, we use the uniform
convergence proved in Appendix~\ref{app:ds-overlap},
\[
 \sup_{z\in K}|Z_B(z)-Z_q(z)|
 \xrightarrow[\mathrm{DS}]{\mathbb P_J}0 .
\]
For each $z\in K$, the reverse triangle inequality gives
\[
 \begin{aligned}
 |Z_B(z)|
 &\geq |Z_q(z)|-|Z_B(z)-Z_q(z)|\\
 &\geq \min_{w\in K}|Z_q(w)|
      -\sup_{w\in K}|Z_B(w)-Z_q(w)|.
 \end{aligned}
\]
The last line is independent of $z$, so it also bounds the
smallest modulus in the same realization,
\[
 \min_{z\in K}|Z_B(z)|
 \geq
 \underbrace{\min_{z\in K}|Z_q(z)|}_{\text{fixed positive number}}
 -
 \underbrace{\sup_{z\in K}|Z_B(z)-Z_q(z)|}
 _{\text{converges to zero in probability}} .
\]
This bound holds even if the point where $|Z_B|$ attains its
minimum varies from sample to sample.

Half the limiting minimum is a fixed positive
threshold. The probability that the uniform error lies below
this threshold tends to one. On that event $|Z_B|$ stays above
the same threshold throughout $K$, so
\[
 \Pr_J\!\left(
 \min_{z\in K}|Z_B(z)|>\tfrac12\min_{z\in K}|Z_q(z)|
 \right)\xrightarrow[\mathrm{DS}]{}1 .
\]
We choose one half for convenience. Any fixed fraction strictly
between zero and one would suffice.

The distinction between a positive minimum at fixed $\lambda$
and a lower bound uniform in $\lambda$ matters when we approach
the spectral edge. For example, at Schwarzian times we take
\[
 K=\{C_\lambda(b/2+is): |s|\leq L\}
\]
with $b>0$ and $L<\infty$ fixed. We verify that $Z_q$ has no
zeros on this interval for all sufficiently small $\lambda>0$
in \hyperlink{kmproof-positive}{\textcolor{kmproofblue}{\KMproofTitle{positive}}}
below. Yet the amplitude can be very small in units where the
lower spectral edge has energy zero. In these units,
Eq.~\eqref{eq:ds-sch-matching} gives
\[
 e^{-E_0z}Z_q(z)
 = A_\lambda Z_{\rm Sch}(z)\,[1+o(1)],
 \qquad A_\lambda\xrightarrow[\lambda\to0]{}0 .
\]
The factor $e^{-E_0z}$ shifts the energy origin and cancels
from the amplitude ratios below. Thus the vanishing of $A_\lambda$
suppresses the shifted amplitude without implying that the
unshifted $Z_q(z)$ tends to zero.

The order of limits lets us compare amplitudes even on this
small scale. At each fixed $\lambda$, the interval $K$ is fixed
and the limiting minimum is a positive number independent of $N$.
By Eq.~\eqref{eq:ds-residual-main}, the orthogonal contribution
then falls below any prescribed fraction of that minimum with
probability tending to one. The size of $N$ needed to achieve
this accuracy may depend on $\lambda$. We therefore establish
the relative error bound at fixed $\lambda$ first and only then
take $\lambda\to0$ at fixed $b$ and $s$.

\KMproofStart{relative}%
We can now compare each transition amplitude with the KM amplitude
in the same sample. Whenever $Z_B(z)\ne0$, projecting the decomposition
of $e^{-zH}|B\rangle$ onto $\langle\phi|$ gives the exact identity
\[
 \frac{\langle\phi|e^{-zH}|B\rangle}{Z_B(z)}
 =\langle\phi|B\rangle+\frac{\langle\phi|\Pi_B^\perp e^{-zH}|B\rangle}{Z_B(z)} .
\]
On the event above, the denominator is bounded away from zero
throughout $K$. Equation~\eqref{eq:ds-residual-main}
controls the numerator of the correction on the same set. Together
they give
\begin{equation}
 \begin{aligned}
 &\sup_{z\in K}\max_{\phi\in\STAB}
 \left|\frac{\langle\phi|e^{-zH}|B\rangle}{Z_B(z)}-\langle\phi|B\rangle\right|\\
 &\quad\leq\frac{\sup_{z\in K}\max_{\phi\in\STAB}
 |\langle\phi|\Pi_B^\perp e^{-zH}|B\rangle|}{\inf_{z\in K}|Z_B(z)|}
 \xrightarrow[\mathrm{DS}]{\mathbb P_J}0 .
 \end{aligned}
 \label{eq:uniform-amplitude-ratio}
\end{equation}
The event itself has probability tending to one.

\KMproofStart{gap}%
The ratio for $B$ is exactly one. To rule out a tie, we need to
know how close $|\langle\phi|B\rangle|$ can come to one as the
number of competitors grows. Appendix~\ref{app:closest-stabilizer}
gives a bound independent of $N$,
\[
 |\langle\phi|B\rangle|^2\leq\tfrac12
 \quad\Longrightarrow\quad
 |\langle\phi|B\rangle|\leq 1/\sqrt2
 \qquad(\phi\in\STAB,\ \phi\ne B).
\]
Thus the amplitude gap is at least $1-1/\sqrt2$. This geometric statement holds for any couplings.

\KMproofStart{ratio}%
Taking absolute values in the amplitude identity and using the
triangle inequality gives
\[
 \begin{aligned}
 \sup_{z\in K}\max_{\substack{\phi\in\STAB\\\phi\ne B}}
 \frac{|\langle\phi|e^{-zH}|B\rangle|}{|Z_B(z)|}
 &\leq \frac{1}{\sqrt2}
 +\frac{\sup_{z\in K}\max_{\phi\in\STAB}|\langle\phi|\Pi_B^\perp e^{-zH}|B\rangle|}
 {\inf_{z\in K}|Z_B(z)|}\\
 &=\frac{1}{\sqrt2}+o_{\mathbb P_J}(1).
 \end{aligned}
\]
The first term is the geometric bound. The second tends to zero
in probability by the two estimates entering
Eq.~\eqref{eq:uniform-amplitude-ratio}.

\KMproofStart{unique}%
The ratio for $B$ is one. To exclude a tie, we must keep the
correction strictly below the gap $1-1/\sqrt2$ throughout $K$.
We already know that, with probability tending to one,
\[
 \inf_{z\in K}|Z_B(z)|>\tfrac12\min_{z\in K}|Z_q(z)|.
\]
It therefore suffices to keep the numerator of the correction
below the gap multiplied by this lower bound on the denominator.
Accordingly, choose
\[
 \epsilon=\left(1-\frac{1}{\sqrt2}\right)
           \frac12\min_{z\in K}|Z_q(z)|.
\]
For fixed $\lambda$ and $K$ this is a positive number independent
of $N$. Equation~\eqref{eq:ds-residual-main} then gives
\[
 \Pr_J\!\left(
 \sup_{z\in K}\max_{\phi\in\STAB}
 |\langle\phi|\Pi_B^\perp e^{-zH}|B\rangle|<\epsilon
 \right)\xrightarrow[\mathrm{DS}]{}1 .
\]
By the union bound, the probability that either inequality fails
is at most the sum of the two failure probabilities. Both tend
to zero, so the inequalities hold together with probability
tending to one, even though the numerator and denominator depend
on the same couplings. Whenever both hold, the correction is
strictly smaller than
\[
 \frac{\epsilon}{\tfrac12\min_{z\in K}|Z_q(z)|}
 =1-\frac{1}{\sqrt2}.
\]
Hence
\[
 \Pr_J\!\left(
 \frac{\sup_{z\in K}\max_{\phi\in\STAB}|\langle\phi|\Pi_B^\perp e^{-zH}|B\rangle|}
 {\inf_{z\in K}|Z_B(z)|}
 <1-\frac{1}{\sqrt2}\right)
 \xrightarrow[\mathrm{DS}]{}1 .
\]
On this event the largest competing ratio satisfies
\[
 \sup_{z\in K}\max_{\substack{\phi\in\STAB\\\phi\ne B}}
 \frac{|\langle\phi|e^{-zH}|B\rangle|}{|Z_B(z)|}
 <\frac{1}{\sqrt2}+\left(1-\frac{1}{\sqrt2}\right)=1 .
\]
Consequently,
\[
 \Pr_J\!\left(
 \sup_{z\in K}\max_{\substack{\phi\in\STAB\\\phi\ne B}}
 \frac{|\langle\phi|e^{-zH}|B\rangle|}{|Z_B(z)|}<1
 \right)\xrightarrow[\mathrm{DS}]{}1 .
\]
In both probability statements we exclude samples for which
$Z_B$ vanishes anywhere on $K$.
Normalizing the ket divides all amplitudes by the same positive
factor. Thus $B$ is the unique closest stabilizer throughout $K$
with probability tending to one.

\KMproofStart{magic}%
On this event, substituting $B$ into the definition of the
stabilizer fidelity at $z=\beta/2+it\in K$ gives
\[
 F_{\rm stab}=\frac{|Z_B(\beta/2+it)|^2}{Z_B(\beta)},\qquad
 \mathcal M_{\min}(t;\beta)=\mathcal M_B(t;\beta)
 =\log Z_B(\beta)-\log|Z_B(\beta/2+it)|^2 .
\]

\paragraph{The gap to the next closest stabilizer.}
The strict inequality settles the optimization. To determine
how close the best competitor comes to the upper bound, we
exhibit a stabilizer that saturates it in the limit.
For $N\geq4$ an equal superposition of $B$ and a KM state differing
in two occupations attains the overlap $1/\sqrt2$ with $B$ even
within the same parity sector. Applying the reverse triangle
inequality to this competitor gives the matching lower bound,
so Eq.~\eqref{eq:uniform-amplitude-ratio} implies
\[
 \sup_{z\in K}\left|
 \max_{\substack{\phi\in\STAB\\\phi\ne B}}
 \left|\frac{\langle\phi|e^{-zH}|B\rangle}{Z_B(z)}\right|
 -\frac1{\sqrt2}\right|
 \xrightarrow[\mathrm{DS}]{\mathbb P_J}0 .
\]
Squaring gives a limiting fidelity ratio of $1/2$, hence the gap
$\log 2$ in Eqs.~\eqref{eq:next-stabilizer-ratio}
and~\eqref{eq:next-stabilizer-gap}.

More generally, for any fixed $c>0$ and
$|\langle\phi|B\rangle|\geq c$, the amplitude ratio has modulus
at least $c/2$ whenever the uniform error in
Eq.~\eqref{eq:uniform-amplitude-ratio} is below $c/2$. We can then take the
negative logarithm of its squared modulus uniformly to obtain
Eq.~\eqref{eq:diastasis-additivity}. In particular, a squared
overlap $|\langle\phi|B\rangle|^2=2^{-j}$ with fixed $j$ gives
an offset $j\log2$ in the limit. No uniform relative estimate
follows for references whose overlap with $B$ tends to zero.

\subsection[The role of double scaling]{\textcolor{kmproofblue}{\KMproofTitle{scale}}}
\label{app:role-double-scaling}

We have identified the closest stabilizer on fixed intervals
where the limiting amplitude stays away from zero. To apply this
result to a black hole preparation, we must check that the proof
covers Euclidean times long enough to select low energies.
This is where ordinary SYK and DSSYK differ. We first express
the time range of the overlap estimates in units set by the
spectral width, then locate the low-energy states in the same
energy units.

\paragraph{What holds for general interaction order.}
The sign symmetry of the disorder fixes the mean KM amplitude
at finite $N$. The geometric gap between distinct stabilizers
is also independent of the large-$N$ limit. For the fluctuations,
the two Wick estimates in Fig.~\ref{fig:km-proof-flow} involve the
same probability $P_{\rm flip}^{\max}$ that bounds the chance of any
prescribed occupation flip pattern. At fixed $k$, dividing out
the spectral width gives
\begin{align*}
 \frac{\operatorname{Var}_J(\langle H^k\rangle_B)}{(\Delta H)_{\infty,N}^{2k}}
 &\leq (2k-1)!!\,P_{\rm flip}^{\max},\\
 \frac{\mathbb E_J\max_{\mathbf x\ne\mathbf 0}|\langle\mathbf x|H^k|B\rangle|^4}
 {(\Delta H)_{\infty,N}^{4k}}
 &\leq (4k-1)!!\,P_{\rm flip}^{\max}.
\end{align*}
For even $p\geq2$ with $p=o(N)$, both bounds vanish.
Moreover, $(P_{\rm flip}^{\max})^{1/4}$ decays fast enough to overcome
the factor $(1+\sqrt2)^{kp}$ from affine support. This is what
allows the maximizing stabilizer to depend on the couplings.

To sum over $k$, we bound the Taylor tail by
$\sum_{k>L} R^k\sqrt{(2k-1)!!}/k!$. We can choose the truncation
order $L$ independently of $N$ provided
\[
 |z|(\Delta H)_{\infty,N}\leq R,\qquad z=\beta/2+it,
\]
with $R$ fixed. On this disk the KM amplitude concentrates about
its disorder mean, and the largest stabilizer projection of $\Pi_B^\perp e^{-zH}|B\rangle$
vanishes in probability. Identifying the mean and showing that it
stays away from zero require information about the spectrum.

\paragraph{The time scale in ordinary SYK.}
At fixed even $p\geq4$ and fixed $J$, Eq.~\eqref{eq:ds-spectrum-variance}
gives $(\Delta H)_{\infty,N}\sim J\sqrt{N/p}$. The disk therefore
covers only
\begin{equation}
 J\sqrt{\beta^2/4+t^2}
 \leq \frac{RJ}{(\Delta H)_{\infty,N}}
 \sim R\sqrt{\frac pN}.
 \label{eq:uniform-bound-rescaled-time}
\end{equation}
Even at $t=0$ this requires $\beta J=O(N^{-1/2})$, far from
the black hole regime $\beta J\gg1$. Whether $B$ remains closest
there is an open question.

We can see why these scales separate by measuring energies from
the infinite-temperature mean in units of the spectral standard
deviation. At fixed $p$, the ground state energy has magnitude
of order $NJ$~\cite{MaldacenaStanford2016}, whereas the standard
deviation grows only as $J\sqrt{N/p}$. The ground state thus lies
of order $\sqrt N$ standard deviations below the center.
Rescaling $H$ multiplies the ground-state energy and the
spectral width by the same factor, so it cannot change this
distance in standard deviations.
The limiting Gaussian density~\cite{FTW1801} describes the bulk
of the spectrum and does not resolve this receding edge.

\paragraph{The spectral edge in double-scaled SYK.}
At fixed $\lambda>0$, the limiting $q$-Hermite density has a
lower edge at $-E_0$~\cite{BINT2019}. In the same units, its
distance from the center is
\[
 \frac{E_0}{(\Delta H)_\infty}
 =\frac{2}{\sqrt{1-e^{-\lambda}}}.
\]
In ordinary SYK, the low energies relevant to black hole physics
move arbitrarily far from the center of the spectrum as $N$ grows.
In DSSYK, the lower edge of the limiting density remains a finite
number of standard deviations from the center for every fixed
$\lambda>0$. This statement concerns the limiting density and
requires no estimate of the lowest eigenvalue in each sample.

\textit{Double scaling changes the position of the low-energy
regime relative to the width of the spectrum.} Changing energy
units alone cannot do this. Multiplying $H$ by a positive constant
rescales the distance to the edge and the standard deviation by
the same factor.

For the proof of uniqueness, we must also check how long it takes
to resolve excitations near this edge. The overlap bound controls
times in units of the inverse spectral standard deviation.
The relevant excitations have energies of order $E_0\lambda^2$
above the edge~\cite{BINT2019}, so we need to control times of order
$C_\lambda=1/(E_0\lambda^2)$.

For $\beta=bC_\lambda$ and $t=sC_\lambda$, the dimensionless
time that must stay below $R$ is
\[
 \begin{aligned}
 |z|(\Delta H)_{\infty,N}
 &\xrightarrow[\mathrm{DS}]{}
 \sqrt{b^2/4+s^2}\,
 \frac{\sqrt{1-e^{-\lambda}}}{2\lambda^2}\\
 &\sim \frac{\sqrt{b^2/4+s^2}}{2\lambda^{3/2}}
 \qquad(\lambda\downarrow0).
 \end{aligned}
\]
For fixed $b>0$ and bounded $s$ we can choose a finite $R$ at
each fixed $\lambda$. The same choice cannot cover arbitrarily
small $\lambda$. This is why the order of limits matters.

\paragraph{From the overlap bound to classical gravity.}
Fix $b>0$ and a finite interval $|t|\leq L\beta$.
At each fixed $\lambda$ we first take $N,p\to\infty$ with
$2p^2/N\to\lambda$. The interval then lies inside a disk of
fixed radius in the units of our proof. On the corresponding
segment $K$ of complex times, the only remaining condition for
uniqueness is $\min_K|Z_q|>0$.

Appendix~\ref{app:complex-edge} verifies this condition for all
sufficiently small $\lambda$ by proving uniform convergence of the
rescaled edge amplitude to the zero-free Schwarzian partition
function. Neither $R$ nor $1/\min_{z\in K}|Z_q(z)|$ needs to remain bounded as
$\lambda$ decreases. In particular,
\[
 \lim_{\lambda\downarrow0}\liminf_{\mathrm{DS}(\lambda)}
 \Pr_J\!\left(
 \begin{gathered}
 B\text{ is the unique closest stabilizer to }|B(\beta;t)\rangle\\
 \text{for every } |t|\leq L\beta
 \end{gathered}\right)=1 .
\]
Only after this Schwarzian limit do we take $b\ll1$ at fixed
$t/\beta$ to isolate the classical JT disk contribution.
Double scaling thus lets us control the optimization over all
stabilizers on the very time scale that probes the low-energy
spectrum. The proof does not establish a simultaneous limit with
$\lambda$ tending to zero as $N$ grows.

The table summarizes where each assumption enters the proof.
\begin{center}
\small
\renewcommand{\arraystretch}{1.23}
\begin{tabular}{@{}p{.34\linewidth}p{.61\linewidth}@{}}
\hline
Regime & What follows in this regime\\
\hline
Finite $N$ & Sign symmetry fixes the mean. The overlap gap and
the affine support bound hold for every sample.\\
$N\to\infty$, $p=o(N)$ &
For $|z|(\Delta H)_{\infty,N}\leq R$ with fixed $R$, both the KM
fluctuations and the largest residual projection vanish.\\
Double scaling at fixed $\lambda>0$ &
The $q$-Hermite density determines the mean. A fixed disk can
cover a finite interval in Schwarzian units.\\
$\lambda\downarrow0$ at fixed $b>0$ &
Uniform edge matching verifies $\min_{z\in K}|Z_q(z)|>0$ for small $\lambda$,
so the KM overlap determines magic on the chosen interval.\\
$b\ll1$ at fixed nonzero $t/\beta$ &
The classical JT disk dominates the real-time increase in magic.\\
\hline
\end{tabular}
\end{center}

\subsection{High-temperature expansion and Schwarzian limit}
\label{app:high-temp}
\label{app:complex-edge}
Since $Z_q(0)=1$, continuity guarantees that $Z_q$ has no zeros
in a neighborhood of the origin. There the result of
Appendix~\ref{app:uniform-km} lets us compute magic from the KM
overlap. We first expand this overlap at short times and then
use the full spectral width to show that magic increases for
$0<t<\pi/(2E_0)$. \textit{In the Schwarzian limit, the interval guaranteed
by the full spectral width becomes negligibly short compared
with the thermal time scale $\beta$ of the black hole.} Indeed,
at fixed $b=\beta/C_\lambda>0$, we have $E_0 C_\lambda=1/\lambda^2$
and hence
\[
 \frac{\pi/(2E_0)}{\beta}
 =\frac{\pi\lambda^2}{2b}
 \xrightarrow[\lambda\to0]{}0 .
\]
This limits what the bandwidth argument can establish. To follow
the state for times of order $\beta$, we use the fact that
Euclidean preparation gives much greater weight to energies
near the lower edge of the spectrum.

The key result of the edge calculation below is the factorization
\[
 Z_q(z)=
 \underbrace{A_\lambda}_{\text{edge weight}}
 \underbrace{e^{E_0z}}_{\text{energy shift}}
 \underbrace{Z_{\rm Sch}(z)}_{\text{Schwarzian partition function}}
 \,[1+o(1)] .
\]
After double scaling, this approximation holds as $\lambda\to0$
uniformly for $z=\beta/2+it$ on any fixed compact interval of
$t/\beta$ at fixed $b>0$, and also at $z=\beta$. The same
factorization enters the three comparisons below, where $z=\beta/2+it$.

\begin{center}
\small
\renewcommand{\arraystretch}{1.65}
\begin{tabular}{@{}lll@{}}
\hline
Question & Quantity compared & Net factor of $A_\lambda$\\
\hline
Which stabilizer is closest? &
$\langle\phi|e^{-zH}|B\rangle/Z_B(z)$ & $1$\\
How large is the fidelity? &
$F_q(t;\beta)=|Z_q(z)|^2/Z_q(\beta)$ & $A_\lambda$\\
How much does magic grow? &
$F_q(t;\beta)/F_q(0;\beta)$ & $1$\\
\hline
\end{tabular}
\end{center}

To compare stabilizers, we divide two amplitudes at the same
complex time. The common factor $A_\lambda e^{E_0z}$ cancels,
provided the denominator is nonzero. We therefore study
$e^{-E_0z}Z_q(z)/A_\lambda$. Its uniform convergence to the
nonvanishing Schwarzian partition function rules out zeros of
$Z_q$ on the entire interval for sufficiently small $\lambda$.
This supplies the condition needed in Appendix~\ref{app:uniform-km}
to establish that $B$ remains uniquely closest.

To compute the fidelity, we square the amplitude at $z$ and
divide by the squared norm of the unnormalized ket
$e^{-zH}|B\rangle$. Since
$2\operatorname{Re}z=\beta$, the energy shift cancels exactly,
while the numerator contains two factors of $A_\lambda$ and
the denominator contains only one,
\[
 F_q(t;\beta)
 =\frac{A_\lambda^2 e^{E_0\beta}|Z_{\rm Sch}(z)|^2}
        {A_\lambda e^{E_0\beta}Z_{\rm Sch}(\beta)}[1+o(1)]
 =A_\lambda\frac{|Z_{\rm Sch}(z)|^2}{Z_{\rm Sch}(\beta)}[1+o(1)] .
\]
The surviving factor contributes $-\log A_\lambda$ to the initial
magic, which diverges as $\lambda\to0$. In the ratio of the
fidelity at time $t$ to its initial value, this factor cancels,
\[
 -\log\frac{F_q(t;\beta)}{F_q(0;\beta)}
 =-2\log\left|\frac{Z_{\rm Sch}(\beta/2+it)}
                       {Z_{\rm Sch}(\beta/2)}\right|+o(1).
\]
The increase in magic therefore remains finite at fixed $b$ and
$t/\beta$ even as the initial magic diverges.

These two results reflect different physical mechanisms.
\textit{Euclidean preparation generates a large amount of magic
by concentrating the state near the lower spectral edge, where
the original KM state carries a vanishing fraction of its spectral
weight.} \textit{Real-time evolution preserves the energy distribution.
Magic grows further as the energy components acquire different
phases and their contributions to the KM overlap interfere
destructively.}

\paragraph{High-temperature expansion.}
We want to understand why a warmer preparation starts with less
magic yet generates it faster at short times. Near the origin,
choose the branch of $K_q(z)=\log Z_q(z)$ with $K_q(0)=0$. Then
\[
 \mathcal M_q(t;\beta)
 =K_q(\beta)-2\operatorname{Re}K_q(\beta/2+it).
\]
The quadratic term in $K_q$ alone gives a contribution proportional
to $\beta^2/4+t^2$. To see how the preparation affects the subsequent
growth, we must go one order further and isolate the mixed term
proportional to $\beta^2t^2$.

Since $\rho_q(E)$ is even, all odd moments vanish. Expanding
$e^{-zE}$ under the spectral integral gives
\[
 Z_q(z)=1+\frac{z^2}{2}\langle E^2\rangle_q
          +\frac{z^4}{24}\langle E^4\rangle_q+O(z^6).
\]
The second moment fixes the spectral variance. For the fourth
moment, label the four Hamiltonian insertions in order from
$1$ to $4$. In the chord representation each pair contributes
$(\Delta H)_\infty^2$ and each crossing contributes an additional
factor $q$~\cite{BerkoozMamroudDS}. The pairings $(1,2)(3,4)$
and $(1,4)(2,3)$ have no crossings, while $(1,3)(2,4)$ has one.
Thus
\begin{equation}
 \langle E^2\rangle_q=(\Delta H)_\infty^2,\qquad
 \langle E^4\rangle_q=(2+q)(\Delta H)_\infty^4.
\end{equation}

Taking the logarithm mixes the second and fourth moments.
Since $Z_q(z)-1$ starts at order $z^2$, the term
$-\tfrac12[Z_q(z)-1]^2$ already contributes at order $z^4$,
\[
 \begin{aligned}
 K_q(z)
 &=\frac{z^2}{2}\langle E^2\rangle_q
   +\frac{z^4}{24}\langle E^4\rangle_q
   -\frac12\left(\frac{z^2}{2}\langle E^2\rangle_q\right)^2
   +O(z^6)\\
 &=\frac{z^2}{2}\langle E^2\rangle_q
   +\frac{z^4}{24}
   \underbrace{\bigl(\langle E^4\rangle_q-3\langle E^2\rangle_q^2\bigr)}
   _{\text{fourth cumulant}}+O(z^6).
 \end{aligned}
\]
For a Gaussian density the three pairings have equal weight
and the fourth cumulant vanishes. In DSSYK the crossing reduces
one weight from $1$ to $q$, leaving $(2+q-3)(\Delta H)_\infty^4$.
Hence
\begin{equation}
 K_q(z)=\frac{(\Delta H)_\infty^2 z^2}{2}
 -\frac{1-q}{24}(\Delta H)_\infty^4 z^4
 +O((\Delta H)_\infty^6 z^6).
 \label{eq:ds-cumulants}
\end{equation}
At $\beta=0$, substituting $z=it$ into
$-2\operatorname{Re}K_q(it)$ gives Eq.~\eqref{eq:ds-infinite-temperature},
since $(it)^2=-t^2$ and $(it)^4=t^4$.

For a short Euclidean preparation, we first set $t=0$. Each
power $z^j$ in $K_q$ contributes a factor $1-2^{1-j}$ when we
combine the two Euclidean lengths. In particular,
\[
 \begin{aligned}
 \mathcal M_q(0;\beta)
 &=K_q(\beta)-2K_q(\beta/2)\\
 &=\frac{(\Delta H)_\infty^2\beta^2}{2}
   \left(1-\frac{2}{2^2}\right)
 -\frac{(1-q)(\Delta H)_\infty^4\beta^4}{24}
   \left(1-\frac{2}{2^4}\right)+O(\beta^6).
 \end{aligned}
\]
This gives the coefficients $1/4$ and $-7(1-q)/192$ in
Eq.~\eqref{eq:ds-preparation}.

To follow the subsequent evolution, hold $\beta$ fixed and expand
around the Euclidean length $\beta/2$ of the overlap amplitude,
\[
 \begin{aligned}
 K_q(\beta/2+it)
 &=K_q(\beta/2)+itK_q'(\beta/2)-\frac{t^2}{2}K_q''(\beta/2)\\
 &\quad-\frac{it^3}{6}K_q'''(\beta/2)+O(t^4).
 \end{aligned}
\]
All derivatives here are real, so the odd powers of $t$ drop
out of the real part. The factor $-2$ in the magic then gives
\[
 \mathcal M_q(t;\beta)-\mathcal M_q(0;\beta)
 =K_q''(\beta/2)t^2+O(t^4).
\]
Differentiating Eq.~\eqref{eq:ds-cumulants} twice yields
\[
 \begin{aligned}
 r_q(\beta)=K_q''(\beta/2)
 &=(\Delta H)_\infty^2
 -\frac{1-q}{2}(\Delta H)_\infty^4
   \left(\frac{\beta}{2}\right)^2+O(\beta^4)\\
 &=(\Delta H)_\infty^2
 -\frac{1-q}{8}(\Delta H)_\infty^4\beta^2+O(\beta^4),
 \end{aligned}
\]
as in Eq.~\eqref{eq:ds-highT-rate}.

\textit{The leading temperature dependence of the initial growth
of magic comes from the non-Gaussianity of the density of states.}
Specifically, the negative fourth cumulant reduces the coefficient
of $t^2$ as $\beta$ increases. Thus at high temperatures the warmer
state starts with less magic but has the larger quadratic growth
coefficient. Whether the curves cross requires information beyond
this short-time expansion.

The Gaussian limit makes the role of the fourth cumulant explicit.
Take $q\to1$ at fixed spectral variance and fixed $\beta,t$.
Every chord pairing then has unit weight, so the even moments
approach $(2j-1)!!\,(\Delta H)_\infty^{2j}$. Summing the series
using $(2j-1)!!/(2j)!=1/(2^j j!)$ gives
\[
 Z_q(z)\xrightarrow[q\to1]{}\exp\!\left(\frac{(\Delta H)_\infty^2z^2}{2}\right),
 \qquad
 \mathcal M_q(t;\beta)\xrightarrow[q\to1]{}
 (\Delta H)_\infty^2\left(\frac{\beta^2}{4}+t^2\right).
\]
The Gaussian moments bound the series term by term for $0<q<1$,
justifying the limit at fixed $z$. In this limit the two curves
differ by a constant and never cross. The Schwarzian limit below
also sends $q$ to one, but scales $\beta$ and $t$ with $C_\lambda$
to probe the lower edge of the spectrum.

\paragraph{An interval of monotonic growth at any temperature.}
The expansion determines the curvature at $t=0$ but gives no
interval on which the derivative keeps its sign. To obtain such
an interval, we bound the relative phase of every pair of
energies in the spectrum. Their weights follow from the
normalized density
\[
 P_{\beta/2}(E)
 :=\frac{e^{-\beta E/2}\rho_q(E)}{Z_q(\beta/2)}.
\]
The factor $\beta/2$ comes from the Euclidean duration of the
amplitude in Eq.~\eqref{eq:ds-diagnostic}. Dividing the squared
overlap by its initial value gives
\begin{equation}
\frac{F_q(t;\beta)}{F_q(0;\beta)} =\left|\int dE\,P_{\beta/2}(E)e^{-iEt}\right|^2 =\int dE\,dE'\,P_{\beta/2}(E)P_{\beta/2}(E') \cos[(E-E')t].
\label{eq:ds-pair-dephasing}
\end{equation}
The two energies arise from the amplitude and its complex conjugate.
The imaginary part cancels under $E\leftrightarrow E'$.
Writing $\mathbb E_{\beta/2}$ for the average over two independent
draws from $P_{\beta/2}$, we obtain
\[
 \frac{\partial_t F_q(t;\beta)}{F_q(0;\beta)}
 =-\mathbb E_{\beta/2}\!\left[(E-E')\sin[(E-E')t]\right].
\]

By Eq.~\eqref{eq:ds-energy-spectrum}, the spectrum lies in $[-E_0,E_0]$.
The largest possible energy difference is
$2E_0$. Thus, for $0<t<\pi/(2E_0)$, every relative phase obeys
$|(E-E')t|<\pi$. In this range $\sin[(E-E')t]$ has the same sign
as $E-E'$ for $E\ne E'$, and hence $\partial_t F_q(t;\beta)<0$.

Since $F_q$ is nonnegative and strictly decreasing, it cannot
vanish in the interior of this interval. Hence
$Z_q(\beta/2+it)\ne0$ there, and Appendix~\ref{app:uniform-km}
identifies $-\log F_q$ with the double-scaling limit of the
optimized magic. Differentiating this limiting function gives
\[
 \partial_t\mathcal M_q(t;\beta)
 =-\frac{\partial_t F_q(t;\beta)}{F_q(t;\beta)}>0,
 \qquad 0<t<\frac{\pi}{2E_0}.
\]
This proves Eq.~\eqref{eq:ds-growth-interval} for every fixed
$\beta\geq0$.

Beyond this interval, the cosine terms for the most widely
separated energies begin to increase. Magic may still grow,
but the sign of the weighted sum now depends on how much
each energy pair contributes.

\paragraph{The Schwarzian limit at complex time.}
We start from the exact DSSYK partition function in
Eq.~\eqref{eq:DSSYK_Z_exact}. Writing out the spectral measure gives
\[
 Z_q(z)=\int_0^\pi\frac{d\theta}{2\pi}\,
 (q;q)_\infty
 \prod_{m=0}^\infty|1-q^m e^{2i\theta}|^2\,
 e^{zE_0\cos\theta},
 \qquad q=e^{-\lambda},
\]
where $(q;q)_\infty=\prod_{m=1}^\infty(1-q^m)$.
We have taken the double-scaling limit at fixed $\lambda>0$.
The integral still covers the full spectrum, from $-E_0$ at
$\theta=0$ to $E_0$ at $\theta=\pi$.

At low temperature, the energy pairs that set the bandwidth
bound carry very little weight because one member lies near
the upper edge. To follow the evolution for $t$ of order $\beta$,
we must instead resolve the energies near the lower edge and
track their relative phases. In the energy variable the same
integral reads
\[
 Z_q(\beta/2+it)=\int_{-E_0}^{E_0}dE\,
 \underbrace{\rho_q(E)e^{-\beta E/2}}_{\text{nonnegative weight}}\,
 \underbrace{e^{-itE}}_{\text{oscillating phase}} .
\]
At $t=0$ all energies contribute with the same sign. At nonzero
$t$ their contributions can nearly cancel. An error small compared
with $Z_q(\beta/2)$ can then be large compared with the remaining
amplitude. Accuracy on the positive real axis alone therefore
does not guarantee the relative accuracy we need at complex time.

\textit{We must control the error after these phase cancellations,
uniformly over the entire time interval on which we compare
stabilizers.} Together with Appendix~\ref{app:uniform-km}, this
control has three consequences in the ordered limits.
\begin{itemize}
 \item \textbf{Closest stabilizer.} At fixed $b=\beta/C_\lambda>0$,
 the original KM state remains uniquely closest throughout any
 fixed compact interval of $t/\beta$ with probability tending to one.
 \item \textbf{Growth of magic.} The ratio of Schwarzian partition
 functions at $\beta/2+it$ and $\beta/2$ determines the real-time
 increase in the min-relative entropy of magic.
 \item \textbf{Classical gravity.} The classical part of this
 increase equals twice the real part of the change in the
 on-shell JT disk action (Section~\ref{sec:jt-disk-action}).
\end{itemize}

We first identify the range of $\theta$ that contributes at
Schwarzian energies. Multiplying $Z_q(z)$ by $e^{-E_0z}$ shifts
the energy origin to the lower edge. With
$C_\lambda=1/(E_0\lambda^2)$ from Eq.~\eqref{eq:ds-schwarzian-scale},
the excitation energy in Schwarzian units is
\[
 C_\lambda\bigl(E(\theta)+E_0\bigr)
 =\frac{1-\cos\theta}{\lambda^2}
 =\frac{\theta^2}{2\lambda^2}\bigl[1+O(\theta^2)\bigr]
 \qquad(\theta\to0).
\]
A fixed nonzero $\theta$ would send this energy to infinity.
Setting $\theta=\lambda k$ keeps it finite at fixed $k$.
Measuring time in the same units, $w=z/C_\lambda$, we obtain
\[
 z\bigl(E(\lambda k)+E_0\bigr)
 =w\,\frac{1-\cos(\lambda k)}{\lambda^2}
 \xrightarrow[\lambda\to0]{}\frac{wk^2}{2}.
\]
For $z=\beta/2+it$, keeping $b$ and $t/\beta$ fixed holds
$w=b/2+ib(t/\beta)$ fixed as well.

We next separate the overall spectral weight from the dependence
on $k$. The $m=0$ factor is $|1-e^{2i\theta}|^2=4\sin^2\theta$.
For $m\geq1$ we have
\[
 \begin{aligned}
 |1-q^m e^{2i\theta}|^2
 &=1-2q^m\cos(2\theta)+q^{2m}\\
 &=(1-q^m)^2+4q^m\sin^2\theta\\
 &=(1-q^m)^2\left(1+
 \frac{\sin^2\theta}{\sinh^2(m\lambda/2)}\right),
 \end{aligned}
\]
where $1-q^m=2e^{-m\lambda/2}\sinh(m\lambda/2)$.
The factors independent of $\theta$ combine with the prefactor
in the original measure to give
\[
 (q;q)_\infty\prod_{m=1}^\infty(1-q^m)^2=(q;q)_\infty^3 .
\]
The $m=0$ factor supplies two powers of $\lambda$ and the
Jacobian supplies a third,
\[
 \frac{4\sin^2\theta}{2\pi}\,d\theta
 =\frac{2\lambda^3}{\pi}
 \left(\frac{\sin(\lambda k)}{\lambda}\right)^2 dk .
\]
Thus the overall normalization is
$A_\lambda=2\lambda^3(q;q)_\infty^3/\pi$. Dividing the shifted
amplitude by this factor gives the exact identity
\begin{align}
 Z_{\rm edge}^{(\lambda)}(w)&:=\frac{e^{-E_0 C_\lambda w}Z_q(C_\lambda w)}{A_\lambda}
 =\int_0^{\pi/\lambda} e^{-w(1-\cos\lambda k)/\lambda^2}
 W_\lambda(k)\,dk,\label{eq:ds-rescaled-integral}\\
 W_\lambda(k)&=\left(\frac{\sin\lambda k}{\lambda}\right)^2
 \prod_{m=1}^{\infty}\left(1+
 \frac{\sin^2\lambda k}{\sinh^2(m\lambda/2)}\right).
\end{align}
At finite $\lambda$ this change of variables retains all energies.
We now take the limit in two stages, first in the infinite product
at fixed $k$ and then in the integral over $k$.

For each fixed $k$ and $m\geq1$,
\[
 \frac{\sin(\lambda k)}{\lambda}\xrightarrow[\lambda\to0]{} k,
 \qquad
 \frac{\sin^2(\lambda k)}{\sinh^2(m\lambda/2)}
 \xrightarrow[\lambda\to0]{}\frac{4k^2}{m^2}.
\]
The inequalities $|\sin x|\leq |x|$ and $\sinh x\geq x$ for
$x\geq0$ bound the second ratio by $4k^2/m^2$. Since
$0\leq\log(1+x)\leq x$ for $x\geq0$, the same summable bound
controls the logarithms of the product factors. We may therefore
take the limit inside their sum and exponentiate. Using Euler's
product
\[
 \frac{\sinh(\pi x)}{\pi x}
 =\prod_{m=1}^\infty\left(1+\frac{x^2}{m^2}\right)
\]
at $x=2k$ gives
\[
 W_\lambda(k)\xrightarrow[\lambda\to0]{}
 k^2\prod_{m=1}^\infty\left(1+\frac{4k^2}{m^2}\right)
 =k^2\frac{\sinh(2\pi k)}{2\pi k}
 =\frac{k\sinh(2\pi k)}{2\pi}=:W_{\rm Sch}(k).
\]
The same factorwise inequalities give
$0\leq W_\lambda(k)\leq W_{\rm Sch}(k)$ throughout the integration range.

Convergence at fixed $k$ leaves open whether the growing range
$0\leq k\leq\pi/\lambda$ contributes an additional term at large
$k$. To control this tail uniformly in time, fix a compact set
$\mathcal K$ in $\operatorname{Re}w>0$ and choose $\delta>0$ such
that $\operatorname{Re}w\geq\delta$ on $\mathcal K$. For example,
on the physical time interval at fixed $b>0$ we can take $\delta=b/2$.
Since $1-\cos\theta=2\sin^2(\theta/2)\geq2\theta^2/\pi^2$
on $[0,\pi]$, we obtain
\[
 \begin{aligned}
 \left|e^{-w(1-\cos(\lambda k))/\lambda^2}W_\lambda(k)\right|
 &=e^{-(\operatorname{Re}w)(1-\cos(\lambda k))/\lambda^2}W_\lambda(k)\\
 &\leq e^{-2\delta k^2/\pi^2}W_{\rm Sch}(k).
 \end{aligned}
\]
This bound is independent of $\lambda$ and $w$. It is integrable
because the Gaussian decay dominates the growth of
$W_{\rm Sch}(k)$, which is asymptotic to $ke^{2\pi k}/(4\pi)$.

Extend the integrand by zero beyond $\pi/\lambda$. For each
fixed $k$, it converges to $e^{-wk^2/2}W_{\rm Sch}(k)$ uniformly
in $w\in\mathcal K$ because $w$ is bounded there. The supremum
over $\mathcal K$ of the absolute difference of the two integrands
therefore tends to zero and is bounded by twice the integrable
function above. The supremum of the integral error is at most
the integral of this supremum. Dominated convergence thus gives
\[
 \sup_{w\in\mathcal K}\left|
 Z_{\rm edge}^{(\lambda)}(w)
 -\int_0^\infty e^{-wk^2/2}W_{\rm Sch}(k)\,dk
 \right|\xrightarrow[\lambda\to0]{}0 .
\]
With $C=C_\lambda$ the limiting integral is the Schwarzian
partition function,
\begin{equation}
 Z_{\rm edge}^{(\lambda)}(w)\xrightarrow[\lambda\to0]{} Z_{\rm Sch}(C_\lambda w)
 =\int_0^\infty e^{-wk^2/2}\frac{k\sinh(2\pi k)}{2\pi}\,dk
 =\sqrt{\frac{\pi}{2}}\,w^{-3/2}e^{2\pi^2/w}.
 \label{eq:edge-complex}
\end{equation}
The right-hand side is independent of $\lambda$ at fixed $w$ because
$Z_{\rm Sch}(z)$ depends only on $z/C_\lambda$.
To evaluate the integral, differentiate
\[
 \int_0^\infty e^{-wk^2/2}\cosh(ak)\,dk
 =\sqrt{\frac{\pi}{2w}}\,e^{a^2/(2w)}
\]
with respect to $a$ at $a=2\pi$ and divide by $2\pi$.
We choose the branch positive on the real axis for $w>0$.
Cauchy's formula gives convergence of
derivatives on compact subsets as well.

\KMproofStart{positive}%
Appendix~\ref{app:uniform-km} proved that $B$ remains uniquely
closest with probability tending to one, provided that $Z_q(z)$
has no zeros on the chosen compact set of times. We now verify
this condition for Schwarzian times. The issue is whether the
phases in the spectral integral can cancel completely at any
time in the interval.

We first examine the limiting function. For $w=b/2+is$ with
$b>0$, we have $\operatorname{Re}(1/w)=(b/2)/(b^2/4+s^2)$.
Taking the modulus of Eq.~\eqref{eq:edge-complex} gives
\[
 \begin{aligned}
 |Z_{\rm Sch}(C_\lambda w)|
 &=\sqrt{\frac{\pi}{2}}\,|w|^{-3/2}
   \exp\!\left(2\pi^2\operatorname{Re}\frac1w\right)\\
 &=\sqrt{\frac{\pi}{2}}\,
   \frac{\exp\!\left[\pi^2 b/(b^2/4+s^2)\right]}
        {(b^2/4+s^2)^{3/4}}>0 .
 \end{aligned}
\]
Although the modulus decreases to zero as $|s|\to\infty$, it
never vanishes at finite $s$. By continuity it has a strictly
positive minimum on every fixed compact set
$\mathcal K\subset\{\operatorname{Re}w>0\}$. For example, the
physical interval $|t|\leq L\beta$ corresponds to the segment
$w=b/2+is$ with $|s|\leq Lb$. The minimum on this segment depends
on $b$ and $L$ but is independent of $\lambda$.

We must still exclude zeros of the DSSYK amplitude at small
positive $\lambda$. A zero could move with $\lambda$ and escape
detection if we checked convergence at each fixed time separately.
The uniform estimate above controls the error even at the point
where the DSSYK amplitude is smallest. By the reverse triangle
inequality,
\[
 \begin{aligned}
 &\min_{w\in\mathcal K}|Z_{\rm edge}^{(\lambda)}(w)|\\
 &\quad\geq
 \underbrace{\min_{w\in\mathcal K}|Z_{\rm Sch}(C_\lambda w)|}
 _{\text{fixed positive minimum}}
 -
 \underbrace{\sup_{w\in\mathcal K}
 |Z_{\rm edge}^{(\lambda)}(w)-Z_{\rm Sch}(C_\lambda w)|}
 _{\text{uniform error tending to zero}} .
 \end{aligned}
\]
For all sufficiently small $\lambda>0$ the error is less than
half the minimum. It follows that
\[
 \min_{w\in\mathcal K}|Z_{\rm edge}^{(\lambda)}(w)|
 >\tfrac12\min_{w\in\mathcal K}|Z_{\rm Sch}(C_\lambda w)|>0 .
\]
Restoring the edge normalization and energy shift gives
\[
 Z_q(C_\lambda w)=A_\lambda e^{E_0 C_\lambda w}
 Z_{\rm edge}^{(\lambda)}(w).
\]
Since $A_\lambda>0$ and the exponential never vanishes, we have
$\min_{z\in C_\lambda\mathcal K}|Z_q(z)|>0$ at each such $\lambda$.
\textit{This is precisely the hypothesis needed in
Appendix~\ref{app:uniform-km} to compare every stabilizer with
$B$ throughout the interval.}

The two arguments use the same inequality at different stages.
Here we verify a property of the limiting spectrum. In
Appendix~\ref{app:uniform-km} we use that property to control
a random amplitude in a single realization.
\begin{center}
\small
\setlength{\tabcolsep}{4pt}
\renewcommand{\arraystretch}{1.35}
\begin{tabular}{@{}l p{.34\linewidth} p{.35\linewidth}@{}}
\hline
 & Appendix~\ref{app:uniform-km} & Appendix~\ref{app:complex-edge} (here)\\
\hline
Functions compared & $Z_B(z)$ and $Z_q(z)$
 & $Z_{\rm edge}^{(\lambda)}(w)$ and $Z_{\rm Sch}(C_\lambda w)$\\
Limit & Double scaling at fixed $\lambda$ & Schwarzian limit $\lambda\to0$\\
Convergence & Uniform in probability & Uniform and deterministic\\
Starting point & $Z_q$ has no zeros on $C_\lambda\mathcal K$.
 & The explicit Schwarzian function has no zeros on $\mathcal K$.\\
Conclusion & $Z_B$ has no zeros there with probability tending to one.
 & $Z_q$ has no zeros on $C_\lambda\mathcal K$ for sufficiently small $\lambda>0$.\\
\hline
\end{tabular}
\end{center}

\paragraph{Uniformity over reference stabilizers.}
To identify the closest stabilizer, we must compare the error
in each transition amplitude with the scale of the gap between
competing amplitudes. Set $z=C_\lambda w$ with $w\in\mathcal K$.
At fixed $\lambda$, Appendix~\ref{app:uniform-km} gives the
absolute error estimate
\[
 \langle\phi|e^{-zH}|B\rangle
 =\langle\phi|B\rangle Z_q(z)+o_{\mathbb P_J}(1)
\]
uniformly over $w$ and $\phi$. Substituting the Schwarzian
approximation for $Z_q(z)$ gives
\[
 \begin{aligned}
 \langle\phi|e^{-zH}|B\rangle
 &=\langle\phi|B\rangle A_\lambda e^{E_0z}Z_{\rm Sch}(z)
   \underbrace{[1+o(1)]}_{\text{spectral correction}}\\
 &\quad+\underbrace{o_{\mathbb P_J}(1)}_{\text{absolute microscopic error}} .
 \end{aligned}
\]
The spectral correction multiplies the common amplitude.
The microscopic error is additive, so dividing by the common
amplitude also divides this error by a $\lambda$-dependent factor.

\textit{For stabilizer optimization, the error must vanish after
we normalize all amplitudes by the same spectral factor.}
In these units the leading amplitude for $B$ is one, while
every competitor has modulus at most $1/\sqrt2$. Our goal is
therefore to show that
\[
 \frac{\langle\phi|e^{-zH}|B\rangle}
      {A_\lambda e^{E_0z}Z_{\rm Sch}(z)}
 =\langle\phi|B\rangle+o_{\mathbb P_J}(1)
\]
uniformly in the ordered limits. The absolute error estimate
at fixed $\lambda$ gives no rate uniform in $\lambda$.
We first control the normalized microscopic error at each fixed
$\lambda$ and only then take the Schwarzian limit.

The zero-free region established above allows us to separate
these steps by inserting $Z_q(z)$ into the ratio,
\[
 \frac{\langle\phi|e^{-zH}|B\rangle}
      {A_\lambda e^{E_0z}Z_{\rm Sch}(z)}
 =
 \underbrace{\frac{\langle\phi|e^{-zH}|B\rangle}{Z_q(z)}}
 _{\text{microscopic amplitude ratio}}
 \;\underbrace{\frac{Z_q(z)}{A_\lambda e^{E_0z}Z_{\rm Sch}(z)}}
 _{\text{spectral ratio}} .
\]
This identity is exact. Only the first factor depends on the
couplings or on the choice of $\phi$.

At fixed $\lambda$, the minimum of $|Z_q|$ on $C_\lambda\mathcal K$
is positive and independent of $N$. Dividing the uniform absolute
error in Eq.~\eqref{eq:stabilizer-amplitude-factorization} by
this minimum bounds the error in the first factor. Hence
\[
 \sup_{w\in\mathcal K}\max_{\phi\in\STAB}
 \left|\frac{\langle\phi|e^{-zH}|B\rangle}{Z_q(z)}
       -\langle\phi|B\rangle\right|
 \xrightarrow[\mathrm{DS}(\lambda)]{\mathbb P_J}0 .
\]
The second factor is the rescaled edge amplitude divided by the
Schwarzian partition function. The latter has a positive minimum
in modulus on $\mathcal K$ independent of $\lambda$. The uniform
edge estimate therefore gives
\[
 \sup_{w\in\mathcal K}
 \left|\frac{Z_{\rm edge}^{(\lambda)}(w)}{Z_{\rm Sch}(z)}-1\right|
 \xrightarrow[\lambda\to0]{}0 .
\]

To control the product uniformly in both $w$ and $\phi$, subtract
$\langle\phi|B\rangle$ and separate the errors,
\[
 \begin{aligned}
 &\frac{\langle\phi|e^{-zH}|B\rangle}
       {A_\lambda e^{E_0z}Z_{\rm Sch}(z)}-\langle\phi|B\rangle\\
 &\quad=
 \underbrace{\left(
 \frac{\langle\phi|e^{-zH}|B\rangle}{Z_q(z)}
 -\langle\phi|B\rangle\right)}_{\text{error in the double-scaling limit}}
 \frac{Z_{\rm edge}^{(\lambda)}(w)}{Z_{\rm Sch}(z)}\\
 &\qquad+
 \langle\phi|B\rangle
 \underbrace{\left(\frac{Z_{\rm edge}^{(\lambda)}(w)}{Z_{\rm Sch}(z)}-1\right)}
 _{\text{error in the Schwarzian limit}} .
 \end{aligned}
\]
For any $\epsilon>0$, choose $\lambda$ small enough that the
spectral ratio differs from one by less than
$\min(1,\epsilon/2)$ throughout $\mathcal K$. Its modulus is then
at most two, and the second term is smaller than $\epsilon/2$
for every stabilizer since $|\langle\phi|B\rangle|\leq1$.
At each such fixed $\lambda$, the double-scaling limit makes
the first parenthesis smaller than $\epsilon/4$ in modulus
simultaneously for all $w$ and $\phi$ with probability tending
to one. The sum is then smaller than $\epsilon$ in modulus.
Thus
\begin{equation}
 \begin{aligned}
 &\lim_{\lambda\downarrow0}\limsup_{\mathrm{DS}(\lambda)}
 \Pr_J\!\Bigg(
 \sup_{w\in\mathcal K}\max_{\phi\in\STAB}
 \left|\frac{\langle\phi|e^{-C_\lambda w H}|B\rangle}
 {A_\lambda e^{E_0 C_\lambda w} Z_{\rm Sch}(C_\lambda w)}
 -\langle\phi|B\rangle\right|>\epsilon\Bigg)=0 .
 \end{aligned}
\end{equation}
Reading this statement from the inside out shows why the
reference stabilizer may be chosen after seeing the couplings.
\begin{center}
\small
\renewcommand{\arraystretch}{1.4}
\begin{tabular}{@{}l p{.70\linewidth}@{}}
\hline
Operation & Meaning\\
\hline
$\max_{\phi\in\STAB}$ & Take the largest error among all reference stabilizers.\\
$\sup_{w\in\mathcal K}$ & Take the worst such error over the entire set of complex times.\\
$\Pr_J(\cdots>\epsilon)$ & Find the probability over Gaussian couplings that this error exceeds the tolerance $\epsilon$.\\
$\limsup_{\mathrm{DS}(\lambda)}$ & Take the upper limit of this probability as $N,p\to\infty$ with $2p^2/N\to\lambda$ at fixed $\lambda>0$.\\
$\lim_{\lambda\downarrow0}$ & Then take the Schwarzian limit at fixed $\mathcal K$ in Schwarzian units.\\
\hline
\end{tabular}
\end{center}

The physical content of Eq.~\eqref{eq:stabilizer-sch-factor}
is clearest when we restore the common amplitude,
\[
 \langle\phi|e^{-zH}|B\rangle
 =\Bigl[
 \underbrace{\langle\phi|B\rangle}_{\text{reference dependence}}
 +o_{\mathbb P_J}(1)\Bigr]\,
 \underbrace{A_\lambda e^{E_0z}}_{\text{microscopic normalization}}\,
 \underbrace{Z_{\rm Sch}(z)}_{\text{common Schwarzian dynamics}} .
\]
The error inside the brackets is uniform. If $\phi$ is orthogonal
to $B$, the leading term vanishes and the estimate gives no
relative accuracy for that individual amplitude.

\textit{Changing the reference stabilizer changes the overlap
with the preparation while leaving the Schwarzian time dependence
common to all references.} This separation motivates the proposal
in Section~\ref{sec:eow-stabilizers}. In a common bulk geometry,
the factor $\langle\phi|B\rangle$ could arise from the overlap
of two internal states of an EOW brane. The microscopic proof
establishes the factorization. Identifying its factors with a
bulk geometry and brane states is a gravitational interpretation.
We next use the uniform error to determine how long $B$ remains
uniquely closest.

\paragraph{Persistence of the closest stabilizer beyond the thermal time scale.}
A small return probability tells us that the evolved state has
moved far from $B$. It leaves open whether another stabilizer
has come closer. To measure how long $B$ retains its unique
status, we define $t_c$ in each realization as the first time
a competitor matches or exceeds its squared overlap,
\[
 t_c:=\inf\left\{t\geq0\,\middle|\,
 \max_{\substack{\phi\in\STAB\\\phi\ne B}}
 |\langle\phi|B(\beta;t)\rangle|^2\geq F_B(t;\beta)
 \right\}.
\]
Here $F_B(t;\beta)=|\langle B|B(\beta;t)\rangle|^2$, and we set
$t_c=\infty$ if the set is empty. This is the real-time analogue
of $\beta_c$ in Appendix~\ref{app:closest-stabilizer}.
If a competitor ties with $B$ for first place, uniqueness ends
but $\mathcal M_{\min}=\mathcal M_B$ still holds at that instant.

We measure $t_c$ in units of the black hole thermal time $\beta$.
At fixed $b=\beta/C_\lambda>0$, for every fixed $0<L<\infty$,
\[
 \lim_{\lambda\downarrow0}\liminf_{\mathrm{DS}(\lambda)}
 \Pr_J\!\left(t_c>L\beta\right)=1 .
\]
\textit{The ratio $t_c/\beta$ diverges in probability. We can
follow the black hole for as many thermal times as we choose
and still find the original KM state uniquely closest with
probability tending to one, provided we fix that number before
taking the limits.}

The crucial point is that the preceding estimate controls a
whole interval in a single realization. Indeed, $|t|\leq L\beta$
corresponds to the fixed compact segment $w=b/2+is$ with
$|s|\leq Lb$. If the uniform error in the rescaled amplitudes
is at most $\epsilon$, the triangle inequalities give, throughout
this segment,
\[
 \begin{aligned}
 \left|\frac{\langle B|e^{-zH}|B\rangle}
 {A_\lambda e^{E_0z}Z_{\rm Sch}(z)}\right|
 &\geq 1-\epsilon,\\
 \max_{\substack{\phi\in\STAB\\\phi\ne B}}
 \left|\frac{\langle\phi|e^{-zH}|B\rangle}
 {A_\lambda e^{E_0z}Z_{\rm Sch}(z)}\right|
 &\leq \frac{1}{\sqrt2}+\epsilon .
 \end{aligned}
\]
The first bound uses $\langle B|B\rangle=1$ and the second uses
the stabilizer gap of Appendix~\ref{app:closest-stabilizer}.
The two errors can narrow the gap by at most $2\epsilon$.
Choosing $2\epsilon<1-1/\sqrt2$ therefore excludes even a tie
at any time in the interval. Both the spectral factor and the
normalization of the evolved ket are common to all references.
Thus the same ordering holds for the normalized overlaps.
This event implies $t_c>L\beta$ and its probability tends to one.

\textit{The return probability for the original KM occupation
pattern, however small, determines the magic optimized over all
stabilizers throughout this interval.} On the same event,
\[
 \mathcal M_{\min}(t;\beta)=-\log F_B(t;\beta)
 \qquad (|t|\leq L\beta).
\]
Since every fixed $L$ is allowed, the limiting profile describes
every finite $t/\beta$. Only after taking the ordered limits do
we send $t/\beta$ to infinity in the classical contribution, as in
Eq.~\eqref{eq:jt-overlap-entropy-limit},
\[
 \Delta\mathcal M_{\min}^{\rm cl}(t;\beta)
 =2\bigl[S_{\rm cl}(\beta)-S_{\rm top}\bigr]
   \frac{t^2}{(\beta/2)^2+t^2}
 \xrightarrow[t/\beta\to\infty]{}
 2\bigl[S_{\rm cl}(\beta)-S_{\rm top}\bigr].
\]
This limit applies only to the classical term. The Schwarzian
fluctuation term continues to grow logarithmically.

The distinction between a fixed interval and a growing one
enters when we divide by the common amplitude. Both the
exponential and the inverse power in the Schwarzian modulus
decrease with $|s|$, so the minimum occurs at $s=\pm Lb$.
By Eq.~\eqref{eq:edge-complex},
\[
 \begin{aligned}
 \min_{|s|\leq Lb}|Z_{\rm Sch}(C_\lambda(b/2+is))|
 &=\sqrt{\frac{\pi}{2}}\,
 \frac{\exp\!\left[\pi^2/\bigl(b(1/4+L^2)\bigr)\right]}
 {b^{3/2}(1/4+L^2)^{3/4}}\\
 &\sim \sqrt{\frac{\pi}{2}}\,\frac{1}{b^{3/2}L^{3/2}}
 \qquad (L\to\infty,\ b\ \text{fixed}).
 \end{aligned}
\]
For each finite $L$ this minimum is positive. As $L$ grows,
however, division by it can amplify an absolute error in the
rescaled edge amplitude by a factor of order $L^{3/2}$. To let
$L$ grow with $N$ or with $1/\lambda$, we would need quantitative
bounds on both the microscopic and spectral errors over the
expanding interval, accurate enough to keep their combined
normalized error below the stabilizer gap.

\begin{center}
\small
\renewcommand{\arraystretch}{1.4}
\begin{tabular}{@{}p{.66\linewidth}l@{}}
\hline
Statement & Status in this analysis\\
\hline
For every fixed $L>0$, the probability of $t_c>L\beta$
tends to one in the ordered limits. & Established\\
$t_c/\beta$ diverges in probability. & Established\\
The rate at which $t_c/\beta$ grows with $N$ & Undetermined\\
Uniqueness up to the scrambling time & Undetermined\\
Uniqueness up to the Heisenberg time & Undetermined\\
Uniqueness for all times at finite $N$ & Undetermined\\
\hline
\end{tabular}
\end{center}

\paragraph{The spectral origin of the magic required to prepare a black hole.}
The original KM state remains uniquely closest even when its
overlap with the prepared state is very small. To see how
selecting low energies can produce such a small overlap, first
replace Euclidean evolution by a sharp energy projection.
Let $\Pi_{\rm low}$ project onto a low-energy interval with
$\langle B|\Pi_{\rm low}|B\rangle>0$. The normalized projection
and its squared overlap with $B$ are
\[
 |B_{\rm low}\rangle
 =\frac{\Pi_{\rm low}|B\rangle}
 {\sqrt{\langle B|\Pi_{\rm low}|B\rangle}},
 \qquad
 |\langle B|B_{\rm low}\rangle|^2
 =\langle B|\Pi_{\rm low}|B\rangle .
\]
The overlap squared is exactly the probability that a measurement
of energy in the bare KM state lands in the chosen interval.
This example explains the loss of overlap. It makes no assumption
about which stabilizer is closest to the projected state.

To relate this probability to the number of available states,
recall that $\rho_q$ integrates to one. The \emph{spectral weight}
of an interval $[E_1,E_2]$ in this normalized density is
\[
 \int_{E_1}^{E_2}\rho_q(E)\,dE .
\]
Its finite-dimensional counterpart counts energy eigenstates
with multiplicity. Writing $\Pi_{[E_1,E_2]}$ for the corresponding
spectral projector and $d=2^{N/2}$, we have
\[
 \frac{\Tr\Pi_{[E_1,E_2]}}{d}
 =\frac{\text{number of energy eigenstates in }[E_1,E_2]}
        {\text{dimension of the full Hilbert space}} .
\]
For a given Hamiltonian this fraction need not equal
$\langle B|\Pi_{[E_1,E_2]}|B\rangle$, which also depends on the
eigenvectors. In the double-scaling limit at fixed $\lambda$,
$\langle B|\Pi_{[E_1,E_2]}|B\rangle$ converges in probability
over the couplings to the integral above.

To see why the eigenvector weights approach the spectral fraction,
compare the characteristic functions of the two probability measures,
\[
 Z_B(it)=\sum_E\langle B|\Pi_E|B\rangle e^{-itE},
 \qquad
 Z_q(it)=\int\rho_q(E)e^{-itE}\,dE .
\]
Appendix~\ref{app:ds-overlap} gives uniform convergence in probability
on every bounded time interval. From any subsequence we can therefore
extract a further subsequence along which convergence holds almost
surely on all intervals $[-j,j]$ with positive integer $j$.
Indeed, choose its $j$th member so that the probability of a uniform
error above $1/j$ on $[-j,j]$ is below $2^{-j}$. Only finitely many
of these events occur almost surely. L\'evy's continuity theorem
then gives weak convergence along this further subsequence. Since
neither endpoint carries limiting probability mass, the interval
probabilities converge as well. The subsequence criterion thus gives
\[
 \langle B|\Pi_{[E_1,E_2]}|B\rangle
 \xrightarrow[\mathrm{DS}]{\mathbb P_J}
 \int_{E_1}^{E_2}\rho_q(E)\,dE .
\]
We apply this result at fixed $\lambda$ before shrinking the energy
window in the Schwarzian limit.

We now count states within a fixed excitation energy $X>0$
in Schwarzian units. The interval $0\leq x=C_\lambda(E+E_0)\leq X$
has width $X/C_\lambda$ in physical units. Its width relative to
the full bandwidth is $X/(2E_0 C_\lambda)=X\lambda^2/2$.
The fraction of states in it can be much smaller because the
density varies across the band.

With $\theta=\lambda k$, the excitation energy
$x=(1-\cos(\lambda k))/\lambda^2$ increases monotonically.
Solving for the upper endpoint gives
\[
 x=X\quad\Longleftrightarrow\quad
 k=\frac{\arccos(1-\lambda^2 X)}{\lambda}
 \xrightarrow[\lambda\to0]{}\sqrt{2X}.
\]
The exact measure in Eq.~\eqref{eq:ds-rescaled-integral} is
$\rho_q(E)\,dE=A_\lambda W_\lambda(k)\,dk$. Hence
\[
 \begin{aligned}
 \int_{-E_0}^{-E_0+X/C_\lambda}\rho_q(E)\,dE
 &= A_\lambda\int_0^{\arccos(1-\lambda^2X)/\lambda}
                 W_\lambda(k)\,dk\\
 &= A_\lambda\left[\int_0^{\sqrt{2X}}
       \frac{k\sinh(2\pi k)}{2\pi}\,dk+o(1)\right]\\
 &= A_\lambda\left[\int_0^X
       \frac{\sinh(2\pi\sqrt{2x})}{2\pi}\,dx+o(1)\right].
 \end{aligned}
\]
In the second line the integration intervals stay inside a fixed
compact interval for sufficiently small $\lambda$, so the bound
$W_\lambda\leq W_{\rm Sch}$ allows dominated convergence.
The last line uses $x=k^2/2$ in the limiting integral.
For every fixed $X>0$ the integral is finite and strictly positive.
\textit{Thus $A_\lambda$ sets the scale of the fraction of all
states in a fixed Schwarzian energy window above the lower edge.}
Changing $X$ changes the finite coefficient multiplying $A_\lambda$.

To determine how rapidly this fraction vanishes, recall that
$A_\lambda=(2\lambda^3/\pi)(q;q)_\infty^3$. Expanding the logarithm
and summing the geometric series gives
\[
 \begin{aligned}
 -\log(q;q)_\infty
 &=-\sum_{m=1}^\infty\log(1-e^{-m\lambda})\\
 &=\sum_{n=1}^\infty\frac1n\sum_{m=1}^\infty e^{-mn\lambda}
 =\sum_{n=1}^\infty\frac{1}{n(e^{n\lambda}-1)} .
 \end{aligned}
\]
All terms in the double sum are positive, so we may exchange
the sums. Each term in the last series behaves as $1/(n^2\lambda)$
at fixed $n$. Multiplying by $\lambda$ isolates the coefficient
of this divergence,
\[
 -\lambda\log(q;q)_\infty
 =\sum_{n=1}^\infty\frac{1}{n^2}
 \frac{n\lambda}{e^{n\lambda}-1}
 \xrightarrow[\lambda\to0]{}\sum_{n=1}^\infty\frac1{n^2}
 =\frac{\pi^2}{6}.
\]
Here $e^{n\lambda}-1\geq n\lambda$ supplies the summable bound
$1/n^2$. The cube in $A_\lambda$ multiplies the coefficient by
three, while $\lambda\log(2\lambda^3/\pi)$ tends to zero.

We can now return to the actual KM preparation. Euclidean
evolution weights energies smoothly, so its fidelity need not
equal the probability of any sharp window. Nevertheless, at
fixed $b=\beta/C_\lambda>0$, the ratio
$F_q(0;\beta)=Z_q(\beta/2)^2/Z_q(\beta)$ retains one factor
of $A_\lambda$. Taking its negative logarithm gives
\[
 \mathcal M_q(0;\beta)
 =-\log A_\lambda+
 \underbrace{\log Z_{\rm Sch}(\beta)-2\log Z_{\rm Sch}(\beta/2)}
 _{\text{finite at fixed }b}+o(1).
\]
Since $B$ maximizes the fidelity for this preparation with
probability tending to one, this recovers
Eq.~\eqref{eq:edge-preparation-magic} and yields
\begin{equation}
 -\lambda\log A_\lambda\xrightarrow[\lambda\to0]{}\frac{\pi^2}{2},
 \qquad
 \lambda\mathcal M_{\min}(0;C_\lambda b)
 \xrightarrow[\mathrm{DS}\ \mathrm{then}\ \lambda\to0]{\mathbb P_J}
 \frac{\pi^2}{2}.
 \label{eq:edge-weight-leading}
\end{equation}

\textit{The leading magic generated in preparing the black hole
reflects the reduction in the number of available states when
Euclidean evolution selects the low-energy region from the full
Hilbert space.} More precisely, the preparation magic and the
negative logarithm of the spectral weight of any fixed Schwarzian
window have the same leading term $\pi^2/(2\lambda)$. Their
finite contributions can differ.

\paragraph{The finite part of magic and comparisons between preparations.}
The preparation magic diverges, yet we can compare two times
or two temperatures. The reason is that the same factor
$A_\lambda$ survives in the fidelity for every preparation and
time in the Schwarzian regime. With $\beta=C_\lambda b$ and
$t=C_\lambda s$, we separate this common contribution before
taking the limit,
\begin{equation}
 \begin{aligned}
 \mathcal M_q(t;\beta)+\log A_\lambda
 &\xrightarrow[\lambda\to0]{}\mathcal M_{\rm Sch}^{\rm finite}(s;b),\\
 \mathcal M_{\rm Sch}^{\rm finite}(s;b)
 &:=\log Z_{\rm Sch}(\beta)-\log|Z_{\rm Sch}(\beta/2+it)|^2 .
 \end{aligned}
 \label{eq:shifted-optimized}
\end{equation}
The finite part need not be positive. Its differences, however,
give the corresponding differences in magic because the subtraction
is independent of both $b$ and $s$.

For a single preparation, the normalization $Z_{\rm Sch}(\beta)$
also cancels when we compare two times. In particular,
\[
 \begin{aligned}
 \mathcal M_{\rm Sch}^{\rm finite}(s;b)
 -\mathcal M_{\rm Sch}^{\rm finite}(0;b)
 &=-2\log\left|\frac{Z_{\rm Sch}(\beta/2+it)}
                         {Z_{\rm Sch}(\beta/2)}\right|.
 \end{aligned}
\]
This gives the finite increase in Eq.~\eqref{eq:optimized-ds-growth}.
When comparing two preparations, we must retain their different
initial values. Evaluating Eq.~\eqref{eq:edge-complex} at $w=b$
and $w=b/2$ gives
\[
 \mathcal M_{\rm Sch}^{\rm finite}(0;b)
 =-\tfrac12\log(\pi/2)-3\log 2+\tfrac32\log b-\frac{6\pi^2}{b}.
\]
Thus the temperature dependence of the initial magic survives
even though its leading divergence cancels from the comparison.

For the Mpemba effect we need both curves in the same realization.
Let $D$ be a compact subset of $(0,\infty)\times\mathbb R$ in
the $(b,s)$ plane. For example, $D=[b_A,b_B]\times[0,s_{\max}]$
covers both preparations over the same time interval. The points
$w=b/2+is$ and $w=b$ together range over a compact subset of
$\operatorname{Re}w>0$. The preceding estimates therefore control
the numerator and denominator of the fidelity simultaneously.
For every $\epsilon>0$ we obtain
\[
 \lim_{\lambda\downarrow0}\limsup_{\rm DS(\lambda)}
 \Pr_J\!\left[\sup_{(b,s)\in D}\left|
 \mathcal M_{\min}(C_\lambda s;C_\lambda b)+\log A_\lambda
 -\mathcal M_{\rm Sch}^{\rm finite}(s;b)\right|>\epsilon\right]=0 .
\]
Indeed, for sufficiently small $\lambda$ the deterministic error
in Eq.~\eqref{eq:shifted-optimized} is below $\epsilon/2$ throughout
$D$. At each such fixed $\lambda$, the probability that the
uniform difference between $\mathcal M_{\min}$ and $\mathcal M_q$
exceeds $\epsilon/2$ tends to zero in the double-scaling limit.

On the resulting event, the difference between the two microscopic
curves agrees with the difference between their Schwarzian finite
parts to within $2\epsilon$. If the latter difference has opposite
signs at two times and magnitude greater than $2\epsilon$ at both,
the microscopic curves must cross in between by continuity.
To exclude extra crossings near the root we also need control
of the slope. Appendix~\ref{app:cross-proof} derives this from
the same convergence on a complex neighborhood.

\paragraph{The order of the Schwarzian and classical limits.}
The uniform estimate applies on sets where $b$ stays bounded
away from zero. The classical regime, however, requires $b\ll1$.
We reach it in three stages, following Fig.~\ref{fig:ds-jt-limits}(a).
\begin{center}
\small
\renewcommand{\arraystretch}{1.4}
\begin{tabular}{@{}l p{.32\linewidth} p{.36\linewidth}@{}}
\hline
Limit & Scaling & Role in the argument\\
\hline
Double scaling & $N,p\to\infty$ with $2p^2/N\to\lambda>0$
 & Control the optimization over all stabilizers.\\
Schwarzian & $\lambda\to0$ at fixed $b>0$ and $t/\beta$
 & Resolve the lower edge and obtain the Schwarzian amplitude.\\
Classical & $b\to0$ at fixed $t/\beta$
 & Isolate the leading contribution of the classical JT disk.\\
\hline
\end{tabular}
\end{center}

To see what can go wrong if the last two limits are taken
together, consider the Euclidean normalization at $z=\beta$,
for which $w=b$. At each fixed $w>0$, the ratio of the rescaled
edge amplitude to the Schwarzian partition function tends to one.
Along the path $w=b=\lambda$, the same ratio tends to zero.

We can see this directly from the normalized spectrum.
For real $w>0$, every excitation energy $E+E_0$ is nonnegative,
so the shifted Boltzmann factor is at most one. Consequently,
\[
 \begin{aligned}
 0<Z_{\rm edge}^{(\lambda)}(w)
 &=\frac{1}{A_\lambda}\int_{-E_0}^{E_0}
 \rho_q(E)e^{-C_\lambda w(E+E_0)}\,dE\\
 &\leq\frac{1}{A_\lambda}\int_{-E_0}^{E_0}\rho_q(E)\,dE
 =\frac{1}{A_\lambda}.
 \end{aligned}
\]
At $w=\lambda$, Eqs.~\eqref{eq:edge-weight-leading}
and~\eqref{eq:edge-complex} give
\[
 \begin{aligned}
 Z_{\rm edge}^{(\lambda)}(\lambda)
 &\leq \exp\!\left[\frac{\pi^2}{2\lambda}+o(\lambda^{-1})\right],\\
 Z_{\rm Sch}(C_\lambda\lambda)
 &=\sqrt{\frac{\pi}{2}}\,\lambda^{-3/2}
   \exp\!\left(\frac{2\pi^2}{\lambda}\right).
 \end{aligned}
\]
The Schwarzian prediction exceeds even the upper bound on the
exact rescaled amplitude by an exponentially large factor. Thus
\[
 0<\frac{Z_{\rm edge}^{(\lambda)}(\lambda)}
          {Z_{\rm Sch}(C_\lambda\lambda)}
 \leq\exp\!\left[-\frac{3\pi^2}{2\lambda}+o(\lambda^{-1})\right]
 \xrightarrow[\lambda\to0]{}0 .
\]

The physical reason is visible in Fig.~\ref{fig:ds-jt-limits}(a).
Since $b=\beta/C_\lambda\simeq2\lambda\beta\mathcal J$,
the path $b=\lambda$ gives
\[
 \frac{C_\lambda}{\beta}=\frac1\lambda
 \xrightarrow[\lambda\to0]{}\infty,
 \qquad
 \beta\mathcal J\xrightarrow[\lambda\to0]{}\frac12 .
\]
\textit{Taking $b\to0$ makes the Schwarzian saddle classical,
but does not by itself ensure that the microscopic SYK system
is in its low-energy regime.} Low temperature on the microscopic
scale requires $\beta\mathcal J\gg1$, while dominance of the
classical saddle requires $C_\lambda/\beta\gg1$. Together these
conditions give the hierarchy
\[
 \mathcal J^{-1}\ll\beta\ll C_\lambda,
 \qquad\text{or equivalently at small $\lambda$}\qquad
 1\ll\beta\mathcal J\ll\frac{1}{2\lambda}.
\]
The example shows that an unrestricted simultaneous limit can
fail even on the real axis. Whether this hierarchy alone suffices
for uniform relative accuracy at complex times along a simultaneous
limit remains open here. Our proof first takes the Schwarzian
limit at fixed $b>0$ and then examines $b\ll1$ at fixed $t/\beta$.

\paragraph{Finite-$\lambda$ corrections to the Schwarzian prediction.}
The analytic argument establishes convergence but does not specify
how small $\lambda$ must be to achieve a given accuracy. We therefore
compare the exact DSSYK spectral integral in
Eq.~\eqref{eq:ds-rescaled-integral} with the Schwarzian prediction
at fixed $b=4$ and $s=1$, corresponding to $t/\beta=1/4$.

The second column measures the relative error in the complex
amplitude at $w=2+i$ and is sensitive to both its magnitude and
its phase. The third column gives the increase in magic,
\[
 \Delta\mathcal M_q
 =2\log\frac{Z_{\rm edge}^{(\lambda)}(2)}
 {|Z_{\rm edge}^{(\lambda)}(2+i)|}.
\]
The Schwarzian prediction for this increase is
$\tfrac32\log(5/4)+2\pi^2/5\simeq4.28256$.
\begin{center}
\begin{tabular}{rrr}\hline
$\lambda$ & $|Z_{\rm edge}^{(\lambda)}(2+i)/Z_{\rm Sch}(C_\lambda(2+i))-1|$ & $\Delta\mathcal M_q$\\\hline
0.05   & 0.62701 & 3.37902\\
0.01   & 0.16873 & 4.07378\\
0.002  & 0.03590 & 4.23945\\
0.0004 & 0.00727 & 4.27388\\\hline
Limit & 0 & 4.28256\\\hline
\end{tabular}
\end{center}
At $\lambda=0.002$, the relative error in the complex amplitude
is approximately $3.6\%$, while the increase in magic lies
$1.0\%$ below the Schwarzian prediction. At $\lambda=0.0004$,
the corresponding errors are $0.73\%$ and $0.20\%$.
Thus both errors decrease approximately in proportion to
$\lambda$ at the smallest values sampled. This observation at
one fixed pair $(b,s)$ does not establish a uniform convergence rate.

We used a uniform mesh on $0\le k<24$. Halving its spacing from
$0.005$ to $0.0025$ while increasing the product cutoff from
$m\lambda\le40$ to $m\lambda\le50$ changed both entries by less than
$10^{-9}$ at each $\lambda$. This checks the spectral integral after
double scaling. Appendix~\ref{app:uniform-km} gives the separate proof that the KM boundary state maximizes the overlap when $Z_q(z)\ne0$.

\subsection{The Mpemba crossing in double-scaled SYK}
\label{app:cross-proof}
For $0<\beta_A<\beta_B$, the warmer preparation $A$ starts with
less magic. To establish a reversal, we must show that its subsequent
growth more than compensates for this initial deficit. We therefore
compare the total magic of the two preparations at the same physical
time. A larger initial curvature alone cannot settle the question.

\textit{A Mpemba crossing occurs already at fixed $q$ in DSSYK.
In the Schwarzian limit, the classical JT disk also predicts a
unique crossing and gives its time analytically.}
We first derive this stronger result and show how Schwarzian
fluctuations shift the crossing. We then prove existence at fixed
$q$ using the two edges of the exact spectrum.

\begin{center}
\small
\renewcommand{\arraystretch}{1.35}
\begin{tabular}{@{}l p{.32\linewidth} p{.32\linewidth}@{}}
\hline
 & Schwarzian limit & Fixed-$q$ DSSYK \\
\hline
Spectral input & Lower edge via $Z_{\rm Sch}$ & Both edges of $\rho_q$ \\
Mechanism used & Dephasing with a scale set by the black hole entropy
above extremality & Destructive interference between the two edge contributions \\
Existence & Yes & Yes \\
Uniqueness & Yes in the limit, and with high probability on fixed
thermal intervals containing the crossing in their interior & Open \\
First crossing time & Thermal scale, with an explicit classical result
& Undetermined by the proof \\
Role of gravity & The JT disk suffices & No gravity input required \\
\hline
\end{tabular}
\end{center}

\paragraph{A unique crossing in the Schwarzian limit.}
The common $-\log A_\lambda$ cancels between the two
preparations. Their finite initial values still differ, so
we compare $\mathcal M_{\rm Sch}^{\rm finite}$ at the two
temperatures before subtracting any initial value.

The classical disk already explains the reversal. The entropy above
extremality, $S_{\rm cl}(\beta)-S_{\rm top}=4\pi^2 C/\beta$, is larger
for the warmer black hole. It enters the temperature-dependent part
of the initial magic with a negative coefficient. As the energy
components dephase, the classical increase approaches twice the same
entropy. Omitting terms common to both preparations, we thus find
in the limit $t/\beta\to\infty$ taken after the Schwarzian limit
\[
 \underbrace{-\tfrac32[S_{\rm cl}(\beta)-S_{\rm top}]}_{\text{initial magic}}
 +\underbrace{2[S_{\rm cl}(\beta)-S_{\rm top}]}_{\text{classical increase}}
 =\tfrac12[S_{\rm cl}(\beta)-S_{\rm top}] .
\]
\textit{The larger entropy of the warmer black hole accounts for
both its initial deficit in magic and the larger gain that eventually
outweighs it.} This sign change guarantees a classical crossing.
To locate it and establish uniqueness, we need the time dependence.

As a first estimate, equating the short-time expansions
of the two curves gives
\begin{equation}
 t_{\times,\mathrm{quad}}^2
 =\frac{\mathcal M_{\min}(0;\beta_B)-\mathcal M_{\min}(0;\beta_A)}
 {r(\beta_A)-r(\beta_B)} .
\end{equation}
When the classical terms dominate for both preparations, this becomes
\begin{equation}
t_{\times,\mathrm{quad}} \simeq\frac{\sqrt{3}}{4} \frac{\beta_A\beta_B}{\sqrt{\beta_A^2+\beta_A\beta_B+\beta_B^2}},
\end{equation}
which approaches $\sqrt{3}\,\beta_A/4$ for $\beta_B\gg\beta_A$.

The full classical result in Eq.~\eqref{eq:Mpemba-classical-crossing}
instead approaches $\sqrt{3}\,\beta_A/2$, so
\[
 \frac{t_{\times,\mathrm{quad}}}{t_{\times,\mathrm{cl}}}
 \xrightarrow[\beta_A/\beta_B\to0]{\beta_B\ll C}\frac12 .
\]
Even for widely separated temperatures the crossing occurs at
$t=O(\beta_A)$. Increasing the separation therefore does not put
the crossing in the short-time regime $t\ll\beta_A$ of the warmer
state. We need the full time dependence.

For $\beta_A<\beta_B$, the difference between the two
curves for $\mathcal M_{\min}$ is
\begin{align}
&\mathcal M_{\min}(t;\beta_A)-\mathcal M_{\min}(t;\beta_B) = \frac{3}{2} \log\left[ \frac{\beta_B(\beta_A^2+4t^2)} {\beta_A(\beta_B^2+4t^2)} \right] \nonumber\\
&\quad+ 2\pi^2 C \left(\frac{1}{\beta_A}-\frac{1}{\beta_B}\right) \left[ 1-\frac{ 4\beta_A\beta_B(\beta_A\beta_B-4t^2) }{ (\beta_A^2+4t^2)(\beta_B^2+4t^2) } \right].
\label{eq:Mpemba-difference}
\end{align}
At $t=0$, both terms are negative.
As $t$ increases from zero to
$\sqrt{\beta_A\beta_B}/2$, both terms increase
monotonically.
Indeed, the logarithmic term increases to zero,
while the fraction subtracted from unity in the
second term decreases monotonically to zero.
At $t=\sqrt{\beta_A\beta_B}/2$, we therefore obtain
\begin{equation}
\mathcal M_{\min}(t;\beta_A)-\mathcal M_{\min}(t;\beta_B) = 2\pi^2 C \left(\frac{1}{\beta_A}-\frac{1}{\beta_B}\right) >0.
\end{equation}
For all later times, both terms in
Eq.~\eqref{eq:Mpemba-difference} remain positive.

Setting the square bracket in Eq.~\eqref{eq:Mpemba-difference}
to zero gives the classical crossing condition
\begin{equation}
 16t^4+4(\beta_A^2+4\beta_A\beta_B+\beta_B^2)t^2
 -3\beta_A^2\beta_B^2=0 .
\end{equation}
The two roots in $t^2$ have opposite signs. The positive one gives
Eq.~\eqref{eq:Mpemba-classical-crossing}. At this root the logarithm
is strictly negative, since the bracket increases from $-3$ to $1$
on $0\leq t\leq\sqrt{\beta_A\beta_B}/2$. Together with monotonicity
of the full difference on this interval, this proves both bounds
in Eq.~\eqref{eq:Mpemba-crossing-bound}.

Thus the logarithmic one-loop term delays the crossing while
preserving its uniqueness. The full difference has strictly positive
derivative at the crossing, so the root is simple.

\textit{Uniqueness on a fixed thermal time interval.}
A sign change guarantees a crossing, but small oscillations of the
microscopic curves could in principle produce several nearby roots.
We can exclude them because we controlled the amplitudes in a
complex neighborhood of the physical times. This gives control
of the slope as well as the value of the magic difference.

Fix $0<b_A<b_B$ and compare the preparations in the same sample.
In units $s=t/C_\lambda$, write
\[
 D_N(s)=\mathcal M_{\min}(C_\lambda s;C_\lambda b_A)
       -\mathcal M_{\min}(C_\lambda s;C_\lambda b_B).
\]
Let $D_{\rm Sch}$ denote the corresponding difference of
$\mathcal M_{\rm Sch}^{\rm finite}$ and $s_\times$ its unique
positive zero. Fix $s_{\max}>s_\times$. On $[0,s_{\max}]$ the
common preparation term $-\log A_\lambda$ cancels, so the preceding
uniform estimate gives convergence of $D_N$ to $D_{\rm Sch}$.

For the derivatives, take a compact neighborhood in
$\operatorname{Re}w>0$ of both segments $w=b/2+is$, with
$b=b_A,b_B$ and $0\leq s\leq s_{\max}$. At fixed $\lambda$ the
holomorphic function
\[
 \frac{e^{-E_0 C_\lambda w}}{A_\lambda}Z_B(C_\lambda w)
\]
converges uniformly in probability there to
$Z_{\rm edge}^{(\lambda)}(w)$ in double scaling. The latter
converges uniformly to $Z_{\rm Sch}(C_\lambda w)$ as
$\lambda\downarrow0$. To see why each convergence extends to
derivatives, let $f$ be the difference of the two holomorphic
functions being compared. Choose a radius $r>0$ so that all
circles centered on either segment lie in the neighborhood.
Cauchy's formula gives
\[
 |f'(w)|=\left|\frac{1}{2\pi i}
 \oint_{|\zeta-w|=r}\frac{f(\zeta)}{(\zeta-w)^2}\,d\zeta\right|
 \leq\frac{1}{r}\sup_{|\zeta-w|=r}|f(\zeta)|.
\]
The same $r$ works at every time in the interval.
The limiting function has strictly positive minimum modulus
there, so the logarithmic derivatives converge as well.

With probability tending to one, $B$ is uniquely closest along
both segments. On this event we may differentiate the KM formula
for the optimized magic. The normalization is independent of $s$
and $dz/ds=iC_\lambda$, so with $Z_B'(z)=dZ_B(z)/dz$ we have
\[
 \frac{d}{ds}\mathcal M_{\min}(C_\lambda s;C_\lambda b)
 =2\,\operatorname{Im}
 \frac{C_\lambda Z_B'(C_\lambda w)}{Z_B(C_\lambda w)}
 \bigg|_{w=b/2+is}.
\]
The edge prefactor shifts the logarithmic derivative by the real
constant $-E_0 C_\lambda$, leaving this expression unchanged.
Consequently, on the common smooth branch, both $D_N$ and $D_N'$
converge uniformly in probability to $D_{\rm Sch}$ and
$D_{\rm Sch}'$, respectively, in the ordered limits.

Since $D_{\rm Sch}'(s_\times)>0$, choose a closed interval around
$s_\times$ inside $(0,s_{\max})$ on which the derivative has a
positive lower bound. With high probability $D_N$ is strictly
increasing there and has opposite signs at the endpoints. On
the two remaining closed intervals $|D_{\rm Sch}|$ has a positive
minimum, so uniform convergence excludes further zeros. Thus
\[
 \lim_{\lambda\downarrow0}\liminf_{\mathrm{DS}(\lambda)}
 \Pr_J\!\left(
 \#\{s\in[0,s_{\max}]:D_N(s)=0\}=1
 \right)=1 .
\]
The interval around $s_\times$ can be arbitrarily small but fixed,
so the scaled crossing time also converges in probability to
$s_\times$. This proof gives no uniform estimate as
$s_{\max}$ grows with $N$ or with $1/\lambda$.

\paragraph{Existence of a crossing at fixed $q$.}

Fix $0<\beta_A<\beta_B$. We first compare the fidelities $F_q$
computed from the limiting density for $0\leq q<1$, including
the semicircle law at $q=0$.
Strict convexity of $\log Z_q$ implies
$F_q(0;\beta_A)>F_q(0;\beta_B)$, by the argument of
Section~\ref{sec:schwarzian-overlap}. It suffices to find
one later time at which the warmer preparation has smaller
fidelity. At fixed $q$ the two edges contribute oscillating
terms. We choose times at which these terms interfere
destructively so that we can compare the remaining amplitudes
explicitly.

To see why the edges dominate at late times, write
\[
 Z_q(\beta/2+it)=\int_{-E_0}^{E_0}
 \rho_q(E)e^{-\beta E/2}e^{-itE}\,dE .
\]
With a smooth cutoff supported strictly inside the band, repeated
integration by parts makes the interior contribution decay faster
than any inverse power of $t$. The leading terms therefore depend
on how $\rho_q$ vanishes at the endpoints.

In the measure of Eq.~\eqref{eq:DSSYK_Z_exact}, the first factor
of the product is $|1-e^{2i\theta}|^2=4\sin^2\theta$.
Since $E=-E_0\cos\theta$ and $dE=E_0\sin\theta\,d\theta$, dividing
the measure by $dE$ leaves one power of $\sin\theta$,
\[
 \rho_q(E)=\frac{2(q;q)_\infty}{\pi E_0}\sin\theta
 \prod_{m=1}^\infty |1-q^m e^{2i\theta}|^2 .
\]
At fixed $q<1$ the remaining product approaches $(q;q)_\infty^2$
as $\theta\to0$, with corrections of order $\theta^2$.
The energy above the lower edge is
$u=E+E_0=E_0\theta^2/2+O(E_0\theta^4)$.
Thus the density vanishes as $\sqrt u$ there, and evenness in
$E$ gives the same coefficient at the upper edge,
\[
 \rho_q\bigl(\pm(E_0-u)\bigr)=c_q\sqrt u\,[1+O(u/E_0)],
 \qquad c_q=\frac{2\sqrt2\,(q;q)_\infty^3}{\pi E_0^{3/2}} .
\]

Near the lower edge,
$E=-E_0+u$, the oscillating factor is $e^{iE_0t}e^{-itu}$.
Near the upper edge, $E=E_0-u$, the phases are reversed. The
square-root behavior gives the leading Fourier integrals for $t>0$,
\[
 \lim_{\epsilon\downarrow0}\int_0^\infty
 u^{1/2}e^{-(\epsilon\pm it)u}\,du
 =\frac{\Gamma(3/2)}{t^{3/2}}e^{\mp 3\pi i/4}.
\]
Combining the two endpoint expansions at fixed $q$ and $\beta$ gives
\begin{equation}
\begin{aligned}
 Z_q(\beta/2+it)
 &=\frac{c_q\Gamma(3/2)}{t^{3/2}}
 \biggl[
 \underbrace{e^{\beta E_0/2+i(E_0t-3\pi/4)}}_{\text{lower edge}}
 +\underbrace{e^{-\beta E_0/2-i(E_0t-3\pi/4)}}_{\text{upper edge}}
 \biggr]\\
 &\quad+O(t^{-5/2}).
\end{aligned}
\end{equation}
The two edge weights multiply to unity, so the cross term in the
squared modulus depends only on the relative phase,
\[
\begin{aligned}
 |Z_q(\beta/2+it)|^2
 &=\frac{c_q^2\Gamma(3/2)^2}{t^3}
 \biggl[e^{\beta E_0}+e^{-\beta E_0}
 +\underbrace{2\cos(2E_0t-3\pi/2)}_{\text{interference between the edges}}
 \biggr]\\
 &\quad+O(t^{-4}).
\end{aligned}
\]
The cancellation is strongest at leading order when the cosine
equals $-1$. We therefore choose
\[
 t_n=\frac{n\pi+5\pi/4}{E_0},\qquad
 2E_0t_n-3\pi/2=(2n+1)\pi .
\]
At these times the bracket becomes
\[
 e^{\beta E_0}+e^{-\beta E_0}-2
 =\bigl(e^{\beta E_0/2}-e^{-\beta E_0/2}\bigr)^2
 =4\sinh^2(\beta E_0/2).
\]
\textit{The warmer preparation gives the two edges more nearly equal
weights, so destructive interference removes a larger fraction of
the amplitude.} In the colder preparation the lower edge dominates
more strongly, leaving less scope for cancellation.

To compare the fidelities we must also account for the normalization
of each preparation. Dividing by $Z_q(\beta)$ gives
\begin{equation}
 \lim_{n\to\infty}t_n^3 F_q(t_n;\beta)
 =4c_q^2\Gamma(3/2)^2\frac{\sinh^2(\beta E_0/2)}{Z_q(\beta)}.
\end{equation}
This limit is strictly increasing with $\beta$, since
\begin{equation}
\partial_\beta\log\frac{\sinh^2(\beta E_0/2)}{Z_q(\beta)} =E_0\coth(\beta E_0/2)-\partial_\beta\log Z_q(\beta)>0 .
\end{equation}
Indeed, $\partial_\beta\log Z_q$ is a weighted mean of $-E$
and is bounded above by $E_0$. For all sufficiently large $n$,
$F_q(t_n;\beta_A)<F_q(t_n;\beta_B)$. Continuity therefore gives
at least one positive crossing of the fidelities. The corresponding logarithms cross at the same points whenever the common fidelity
is nonzero. This argument takes the late-time limit after double
scaling at fixed $q$. The endpoint expansion need not be uniform
as $q\to1$.

The times $t_n$ establish a reversal but leave open when the curves
first cross and whether interference between the edges drives that
first crossing. To see whether a reversal can already occur on the
microscopic time scale, we evaluate the full DSSYK spectral integral
in Eq.~\eqref{eq:DSSYK_Z_exact} without using either the late-time
expansion or the Schwarzian approximation. For $q=0.5$
($\lambda=\log 2$), $\beta_A(\Delta H)_\infty=1$ and
$\beta_B(\Delta H)_\infty=3$, direct quadrature gives
\[
\log\frac{F_q(t;\beta_B)}{F_q(t;\beta_A)}
\simeq\begin{cases}
-1.210 & t(\Delta H)_\infty=0,\\
\phantom{-}0.726 & t(\Delta H)_\infty=2 .
\end{cases}
\]
The curves cross near $t(\Delta H)_\infty=1.674$.
\textit{Even away from the Schwarzian regime, the warmer preparation
can overtake the colder one on the microscopic time scale
$1/(\Delta H)_\infty$ set by the spectral standard deviation.}

For individual samples, the existence proof requires only opposite
fidelity orderings at two times. The closest stabilizer may change
in between, and we need no lower bound on $|Z_q|$ there.

To return to individual Hamiltonians, fix $0<q<1$ so that
$\lambda=-\log q$ is finite and positive. Choose $n$ large enough
that the two orderings at $0$ and $t_n$ are opposite, then hold
$n$ fixed as we take the double-scaling limit. By
Eq.~\eqref{eq:stabilizer-amplitude-factorization}, the largest
unnormalized stabilizer amplitude in modulus converges in
probability to $|Z_q(z)|$, since $\max_{\phi\in\STAB}|\langle\phi|B\rangle|=1$.
Dividing its square by $Z_B(\beta)$ gives convergence of the
stabilizer fidelity to $F_q$ at both times for both preparations.
With probability tending to one, the strict orderings therefore
persist in the same sample. Continuity gives a crossing in between.
The uniqueness result in Section~\ref{sec:Mpemba} uses the subsequent
Schwarzian limit.

\section{An EOW brane description of stabilizer overlaps}
\label{app:clifford-defect-optimization}

In the Schwarzian limit of DSSYK, the leading amplitude for a
transition from the KM state $B$ to a reference stabilizer $\phi$
takes a simple form. After removing the microscopic factor
$A_\lambda e^{E_0z}$, Eq.~\eqref{eq:stabilizer-sch-factor} gives
\[
 A_{\phi,B}^{\rm disk}(z)=\langle\phi|B\rangle\,Z_{\rm Sch}(z).
\]
The first factor determines which stabilizer is closest. The second
determines how the optimal overlap changes with time. Here we ask
how both factors could arise from a single JT disk with an explicit
EOW brane, as proposed in Section~\ref{sec:eow-stabilizers}.

\paragraph{Stabilizer optimization as a choice of boundary condition.}
Fix $B=B_{\mathbf s}$ and write $z=\beta/2+it$. The normalized state
and the transition amplitude before normalization are
\[
 |B(\beta;t)\rangle=\frac{e^{-zH}|B\rangle}{\sqrt{Z_B(\beta)}},
 \qquad A_{\phi,B}(z)=\langle\phi|e^{-zH}|B\rangle .
\]
Since the normalization is common to all references,
\begin{equation}
 \mathcal M_{\min}(t;\beta)
 =\log Z_B(\beta)-\log\max_{\phi\in\STAB}|A_{\phi,B}(z)|^2 .
 \label{eq:min_magic_alpha_path_integral}
\end{equation}
Every pure stabilizer on $n=N/2$ qubits can be written as
$|\phi\rangle=U_C|B\rangle$ for some Clifford unitary $U_C$. Thus
\begin{equation}
 \max_{\phi\in\STAB}|A_{\phi,B}(z)|^2
 =\max_{U_C\in\Cliff_n}
 \left|\langle B|U_C^\dagger e^{-zH}|B\rangle\right|^2 .
 \label{eq:projector_optimization}
\end{equation}
In the microscopic path integral, inserting $U_C^\dagger$ at the
reference end of the contour changes the bra to $\langle\phi|$.
The preparation at the other end and the evolution between the
two ends remain fixed.

Changing the KM label alone would miss some of these boundary
conditions. For example, $(|00\rangle+|11\rangle)/\sqrt{2}$ is a
stabilizer of the same parity as $|00\rangle$, yet it combines two
KM basis states. We therefore propose to associate the KM basis
with orthonormal internal states of the brane and extend this
correspondence linearly,
\begin{equation}
 \begin{aligned}
 |B_{\mathbf s}\rangle
 &\longleftrightarrow |\mathbf s\rangle_{\rm EOW},\\
 |\phi\rangle=\sum_{\mathbf s'}c_{\mathbf s'}|B_{\mathbf s'}\rangle
 &\longleftrightarrow
 |\phi\rangle_{\rm EOW}=\sum_{\mathbf s'}c_{\mathbf s'}
 |\mathbf s'\rangle_{\rm EOW}.
 \end{aligned}
 \label{eq:brane-reference-map}
\end{equation}
The preparation fixes $|\mathbf s\rangle_{\rm EOW}$ at one endpoint.
At the other, the optimization ranges over the superpositions
allowed by the stabilizer conditions.

\paragraph{Factorization of the gravitational amplitude.}
The boundary of a Euclidean JT disk with an EOW brane consists of
two curves joining the same endpoints. One is the asymptotic
boundary segment, whose renormalized length we continue to $z$.
The other is the brane itself, where the spacetime ends. We denote
this second curve by $Q$ and hold its tension $\mu$ fixed as we
vary the reference state.

How does the choice of internal state affect the disk amplitude?
In the model of Penington et al.~\cite{PSSYbrane}, a disk with
internal labels $i,j$ at the endpoints gives a common amplitude
times $\delta_{ij}$. Blommaert and Usatyuk~\cite{BlommaertUsatyuk2022}
allow interactions that change the label along the brane.
Table~\ref{tab:brane-models} compares these models with our proposal.

\begin{table}[htbp]
\centering
\small
\setlength{\tabcolsep}{4pt}
\renewcommand{\arraystretch}{1.25}
\begin{tabular}{@{}p{.19\linewidth}p{.20\linewidth}
p{.22\linewidth}p{.29\linewidth}@{}}
\hline
 & \raggedright\textbf{Penington et al.}
 & \raggedright\textbf{Blommaert and Usatyuk}
 & \raggedright\textbf{Our proposal}\tabularnewline
\hline
Gravity theory
 & JT gravity
 & JT gravity
 & JT gravity \\
\raggedright Internal states
 & \raggedright Orthogonal brane states
 & Brane flavors
 & \raggedright States associated with the KM basis\tabularnewline
\raggedright Flavor transitions
 & Absent
 & Allowed
 & \raggedright Absent for the prepared label $\mathbf s$\tabularnewline
\raggedright Reference states
 & \raggedright Fixed brane labels
 & \raggedright Incoming and outgoing flavors
 & \raggedright Stabilizer superpositions\tabularnewline
\raggedright Stabilizer optimization
 & ---
 & ---
 & \raggedright Variation of the internal brane state\tabularnewline
Observable
 & \raggedright Black hole state overlaps
 & \raggedright Radiation density matrix elements
 & \raggedright Min-relative entropy of magic\tabularnewline
\hline
\end{tabular}
\caption{EOW brane models and our proposal for stabilizer optimization
(last column). The proposed internal states reproduce the factorization
in Eq.~\eqref{eq:stabilizer-sch-factor} under the assumptions below.}
\label{tab:brane-models}
\end{table}

For a fixed configuration $Q$ of the EOW brane, let
\[
 K_{ij}[Q]={}_{\rm EOW}\langle i|K[Q]|j\rangle_{\rm EOW}
\]
denote the amplitude for an internal state $j$ at one end of the
brane to propagate into state $i$ at the other. In the proposed
description of $\langle\phi|e^{-zH}|B_{\mathbf s}\rangle$, the ket
fixes $j=\mathbf s$. The bra $\langle\phi|$ sums over the labels
$i$ at the other end with coefficients $c_i^*$, where $i$ runs
over the KM labels in Eq.~\eqref{eq:brane-reference-map}.
Thus the internal degrees of freedom contribute
\[
 {}_{\rm EOW}\langle\phi|K[Q]|\mathbf s\rangle_{\rm EOW}
 =\sum_i c_i^* K_{i\mathbf s}[Q].
\]
We denote the amplitude of the disk with an explicit brane of
tension $\mu$ by $A_{\phi,B}^{\mathrm{disk},\mu}(z)$. We keep
its full normalization so that we can compare its energy
dependence with that of $A_{\phi,B}^{\rm disk}(z)$. Schematically,
\begin{equation}
 \begin{aligned}
 A_{\phi,B}^{\mathrm{disk},\mu}(z)
 &=\int_z \mathcal Dg\,\mathcal D\Phi\,\mathcal DQ\,
 e^{-I_{\rm JT}[g,\Phi]-I_{\rm brane}[g,\Phi,Q;\mu]}\\
 &\qquad\times
 {}_{\rm EOW}\langle\phi|K[Q]|\mathbf s\rangle_{\rm EOW}.
 \end{aligned}
 \label{eq:JT_path_integral_alpha_s}
\end{equation}
The integral over $Q$ sums over the allowed shapes and positions
of the brane. The action $I_{\rm brane}$ includes the geometric
terms on the brane and at its endpoints.

When can we take the dependence on $\phi$ outside this integral?
A simple model inspired by the disk amplitude of
Penington et al.~\cite{PSSYbrane} makes two assumptions for each
configuration $Q$. First, the brane preserves its internal label,
so $K_{ij}[Q]=0$ for $i\ne j$. Second, the amplitude for retaining
a label is the same for every label, including its phase.
Together these assumptions give
\[
 K_{ij}[Q]=k_Q\delta_{ij}.
\]
The scalar $k_Q$ may depend on the shape and position of the
brane. Changing the internal label leaves the relative weights
of different brane configurations unchanged.

For our fixed preparation, a weaker condition suffices. Only the
column $j=\mathbf s$ enters the amplitude, so we need only assume
\[
 K[Q]|\mathbf s\rangle_{\rm EOW}
 =k_Q|\mathbf s\rangle_{\rm EOW}.
\]
The other labels may mix among themselves. In either case,
\[
 {}_{\rm EOW}\langle\phi|K[Q]|\mathbf s\rangle_{\rm EOW}
 =k_Q c_{\mathbf s}^*=k_Q\langle\phi|B\rangle .
\]
Only the last overlap depends on the reference. Pulling it outside
the integral gives
\begin{equation}
 A_{\phi,B}^{\mathrm{disk},\mu}(z)
 =\langle\phi|B\rangle A_{B,B}^{\mathrm{disk},\mu}(z).
 \label{eq:brane-factorization}
\end{equation}
For a fixed preparation, all nonzero amplitudes therefore share
the same gravitational saddle and its fluctuations. The microscopic
result in Eq.~\eqref{eq:stabilizer-sch-factor} constrains the leading
amplitudes after integration over geometries. It does not determine
$K[Q]$ for each brane configuration.

At fixed $z$, the common gravitational factor cancels when we compare
two references. For nonzero amplitudes we obtain
\begin{equation}
 -\log\left|\frac{A_{\phi,B}^{\mathrm{disk},\mu}(z)}
 {A_{B,B}^{\mathrm{disk},\mu}(z)}\right|^2
 =-\log|\langle\phi|B\rangle|^2=\mathcal D_{\rm FS}(\phi,B).
 \label{eq:min_magic_saddle_alpha}
\end{equation}
Since $B$ is a stabilizer, the minimum cost is zero at $\phi=B$.
Thus the optimization selects the internal state that matches the
preparation whenever $A_{B,B}^{\mathrm{disk},\mu}(z)\ne0$, even at finite tension.

\paragraph{Time dependence of the common disk amplitude.}
The common factor $A_{B,B}^{\mathrm{disk},\mu}(z)$ cancels when
we compare references at the same time. When we compare two
times, its dependence on $z$ determines the result. The factorization alone leaves this dependence
undetermined. A scalar $k_Q$ common to all labels can still
reweight different brane configurations and thereby change the
energy dependence of the disk amplitude.

We now specialize to the single disk of Penington
et al.~\cite[Eq.~(2.32) with $n=1$]{PSSYbrane}. We take the
combined weight $e^{-I_{\rm brane}}k_Q$ to be that of their brane,
up to a constant independent of $Q$ and $z$. For example, one
can use their brane action and a constant $k_Q$. This additional
choice fixes the dynamics common to all reference states.
In the conventions of Eq.~\eqref{eq:sch-physical-z},
with energies measured from the lower edge and $C=C_\lambda$,
the same amplitude has the path integral and spectral representations
\begin{equation}
 \begin{aligned}
 A_{B,B}^{\mathrm{disk},\mu}(z)
 &=\int_z\mathcal Dg\,\mathcal D\Phi\,\mathcal DQ\,
 e^{-I_{\rm JT}-I_{\rm brane}} k_Q\\
 &=\mathcal N_\mu\int_0^\infty
 \frac{k\sinh(2\pi k)}{2\pi}\,h_\mu(k)e^{-zk^2/(2C)}\,dk ,
 \end{aligned}
 \label{eq:brane-spectral-weight}
\end{equation}
where $\mathcal N_\mu$ is independent of $z$ and
\[
 h_\mu(k)=2^{1-2\mu}
 \left|\Gamma\!\left(\mu-\tfrac12+ik\right)\right|^2 .
\]
The brane assigns a weight $h_\mu(k)$ to each Schwarzian mode
of energy $k^2/(2C)$. We consider $\mu>1/2$ and divide by
$\mathcal N_\mu h_\mu(0)$ to isolate the energy dependence.

At $\mu=1$, Euler's reflection formula gives
\[
 |\Gamma(1/2+ik)|^2=\frac{\pi}{\cosh(\pi k)},\qquad
 \frac{h_1(k)}{h_1(0)}=\frac{1}{\cosh(\pi k)}.
\]
Using $\sinh(2\pi k)=2\sinh(\pi k)\cosh(\pi k)$ in
Eq.~\eqref{eq:brane-spectral-weight}, we find
\[
 \begin{aligned}
 \frac{A_{B,B}^{\mathrm{disk},1}(z)}{\mathcal N_1 h_1(0)}
 &=\int_0^\infty \frac{k\sinh(\pi k)}{\pi}\,
 e^{-zk^2/(2C)}\,dk\\
 &=\sqrt{\frac{\pi}{2}}\left(\frac{C}{z}\right)^{3/2}
 \exp\!\left(\frac{\pi^2 C}{2z}\right).
 \end{aligned}
\]
At the same $C$, the coefficient of $1/z$ in the exponent is
one quarter of the Schwarzian value $2\pi^2 C$. This difference
survives in the ratio of amplitudes at two times. Thus the brane
can select the correct stabilizer while predicting a different
classical growth rate.

In the large-tension limit the weight becomes effectively constant.
For $w=z/C_\lambda$ with $\operatorname{Re}w>0$,
\begin{equation}
 \begin{aligned}
 \frac{A_{B,B}^{\mathrm{disk},\mu}(C_\lambda w)}{\mathcal N_\mu h_\mu(0)}
 &=\int_0^\infty \frac{k\sinh(2\pi k)}{2\pi}\,
 \frac{h_\mu(k)}{h_\mu(0)}e^{-wk^2/2}\,dk\\
 &\xrightarrow[\mu\to\infty]{} Z_{\rm Sch}(C_\lambda w).
 \end{aligned}
 \label{eq:eow-heavy-weight}
\end{equation}
Indeed, for $a=\mu-1/2>0$, the integral representation of the
gamma function gives $|\Gamma(a+ik)|\leq\Gamma(a)$. At fixed $k$,
Stirling's formula gives
$\Gamma(a+ik)/\Gamma(a)=a^{ik}[1+O_k(a^{-1})]$.
Thus $h_\mu(k)/h_\mu(0)$ is bounded by one and tends to one.
For $\operatorname{Re}w\geq\delta>0$, the integrable function
$k\sinh(2\pi k)e^{-\delta k^2/2}/(2\pi)$ bounds the integrand
in modulus. Dominated convergence gives uniform convergence on
compact subsets of the right half-plane.

Combining Eqs.~\eqref{eq:brane-factorization}
and~\eqref{eq:eow-heavy-weight} gives the universal amplitude
of Section~\ref{sec:eow-stabilizers},
\[
 A_{\phi,B}^{\rm disk}(z)
 =\lim_{\mu\to\infty}
 \frac{A_{\phi,B}^{\mathrm{disk},\mu}(z)}{\mathcal N_\mu h_\mu(0)}
 =\langle\phi|B\rangle Z_{\rm Sch}(z).
\]
The large-tension limit illustrates how a particular brane model
can reproduce the Schwarzian factor. It plays no role in the
ordered limits of DSSYK, where the microscopic spectrum fixes
$A_\lambda e^{E_0z}$ separately.

To compute the growth of magic, we keep $B$
as the reference and compare two times. With $\tau=\beta/2$,
the normalization of the ket cancels, giving
\begin{equation}
 -\log\left|\frac{A_{B,B}^{\mathrm{disk},\mu}(\tau+it)}
 {A_{B,B}^{\mathrm{disk},\mu}(\tau)}\right|^2
 \xrightarrow[\mu\to\infty]{}
 -\log\left|\frac{Z_{\rm Sch}(\tau+it)}{Z_{\rm Sch}(\tau)}\right|^2 .
 \label{eq:brane-time-ratio}
\end{equation}
This recovers both the classical and the fluctuation terms in
Eq.~\eqref{eq:optimized-ds-growth}.

\paragraph{If the brane preserves its internal state, how can magic grow?}
For a KM reference state, Eq.~\eqref{eq:brane-factorization} gives
\[
 A_{B_{\mathbf s'},B_{\mathbf s}}^{\mathrm{disk},\mu}(z)
 =\delta_{\mathbf s'\mathbf s} A_{B,B}^{\mathrm{disk},\mu}(z).
\]
Since the KM states form a complete basis, we might try to reconstruct
the evolved state using
\[
 e^{-zH}|B_{\mathbf s}\rangle
 =\sum_{\mathbf s'}
 |B_{\mathbf s'}\rangle
 \langle B_{\mathbf s'}|e^{-zH}|B_{\mathbf s}\rangle .
\]
Replacing each expansion coefficient with its leading disk
contribution would leave only the term proportional to
$|B_{\mathbf s}\rangle$. After normalization, we would recover
the original stabilizer, with zero magic.
How can the disk then account for the growth of magic?

A small error in each coefficient can add up to a large error in
the norm. To see this, consider the parity sector of $B$, of
dimension $d_\pm=2^{N/2-1}$, with KM basis
$|B_1\rangle=|B\rangle,\ldots,|B_{d_\pm}\rangle$.
At a given time $t$, write $F_B=F_B(t;\beta)$.
As an illustrative example, consider a normalized state in which
the probability $1-F_B$ is distributed equally among the other
$d_\pm-1$ basis states,
\[
 |\psi(t)\rangle
 =\sqrt{F_B}\,|B\rangle
 +\sqrt{\frac{1-F_B}{d_\pm-1}}
 \sum_{i=2}^{d_\pm}e^{i\theta_i}|B_i\rangle .
\]
We assume equal probabilities only in this example.
At fixed $0<F_B<1$, each off-diagonal amplitude
vanishes in magnitude as $d_\pm\to\infty$,
\[
 |\langle B_i|\psi(t)\rangle|
 =\sqrt{\frac{1-F_B}{d_\pm-1}}
 \xrightarrow[d_\pm\to\infty]{}0,
 \qquad i=2,\ldots,d_\pm .
\]
Yet the sum of their squared magnitudes remains finite,
\[
 \sum_{i=2}^{d_\pm}|\langle B_i|\psi(t)\rangle|^2
 =(d_\pm-1)\frac{1-F_B}{d_\pm-1}
 =1-F_B .
\]
For example, if $F_B=0.01$, the component orthogonal to
$|B\rangle$ carries $99\%$ of the total probability, even though
each individual off-diagonal amplitude becomes arbitrarily small
as $d_\pm$ increases. The disk can therefore reproduce each amplitude
up to a vanishing absolute error while giving a poor approximation
to the full state in Hilbert space norm.
Keeping only the first term and normalizing would change the
squared overlap with $B$ from $F_B$ to one.

Why, then, can the disk still determine magic?
The min-relative entropy of magic depends only on the largest
squared overlap with a stabilizer,
\[
 \mathcal M_{\min}(\psi)
 =-\log\max_{\phi\in\STAB}
 |\langle\phi|\psi\rangle|^2 .
\]
We therefore need to determine whether any stabilizer can
combine the small off-diagonal amplitudes coherently enough
to have a larger overlap than $B$.

The phases $\theta_i$ in the example above are crucial.
If all $\theta_i=0$, the uniform superposition
\[
 |\phi\rangle=\frac{1}{\sqrt{d_\pm}}\sum_{i=1}^{d_\pm}|B_i\rangle
\]
is a stabilizer state, since the occupation strings in a fixed
parity sector form an affine binary subspace.
Its squared overlap with $|\psi(t)\rangle$ is
\[
 |\langle\phi|\psi(t)\rangle|^2
 =\frac{1}{d_\pm}
 \left(\sqrt{F_B}+\sqrt{(d_\pm-1)(1-F_B)}\right)^2
 \xrightarrow[d_\pm\to\infty]{}1-F_B .
\]
For $F_B<1/2$, this stabilizer has a larger overlap than $B$
at sufficiently large $d_\pm$. Thus, even if every individual
off-diagonal KM amplitude vanishes in the large-$N$ limit,
a coherent superposition of KM states may still have
an appreciable overlap with the evolved state.
Controlling the individual KM amplitudes alone is therefore
insufficient to establish that $B$ remains the closest stabilizer.

In DSSYK, we can address this question directly.
For each realization of the Hamiltonian and $z=\beta/2+it$,
write
\[
 e^{-zH}|B\rangle=Z_B(z)|B\rangle+\Pi_B^\perp e^{-zH}|B\rangle,
 \qquad \Pi_B^\perp=\Id-|B\rangle\langle B| .
\]
The fraction of the squared norm carried by the orthogonal
component is
\begin{equation}
 \frac{\|\Pi_B^\perp e^{-zH}|B\rangle\|^2}{Z_B(\beta)}
 =\sum_{\mathbf s'\ne\mathbf s}
 \frac{|\langle B_{\mathbf s'}|e^{-zH}|B_{\mathbf s}\rangle|^2}
 {Z_B(\beta)}
 =1-F_B(t;\beta).
\end{equation}
This fraction can be arbitrarily close to one.
Nevertheless, Appendix~\ref{app:uniform-km} establishes that
in the double-scaling limit, for any fixed complex time $z$,
\begin{equation}
 \max_{\phi\in\STAB}
 |\langle\phi|\Pi_B^\perp e^{-zH}|B\rangle|
 \xrightarrow[\mathrm{DS}]{\mathbb P_J}0 .
\end{equation}
This estimate controls all stabilizer states simultaneously,
including coherent superpositions of exponentially many
KM basis states.

Since every stabilizer $\phi\ne B$ satisfies
$|\langle\phi|B\rangle|\leq1/\sqrt{2}$
(Appendix~\ref{app:closest-stabilizer}), we have
\[
 |A_{\phi,B}(z)|
 \leq\frac{|Z_B(z)|}{\sqrt{2}}
 +|\langle\phi|\Pi_B^\perp e^{-zH}|B\rangle|.
\]
Consequently, $B$ remains the unique closest stabilizer whenever
\[
 \max_{\phi\in\STAB}|\langle\phi|\Pi_B^\perp e^{-zH}|B\rangle|
 <\left(1-\frac{1}{\sqrt{2}}\right)|Z_B(z)|.
\]
Appendix~\ref{app:complex-edge} shows that this inequality holds
with probability tending to one throughout any fixed finite
interval of $t/\beta$ in the ordered Schwarzian limit.
On this event,
\begin{equation}
 \mathcal M_{\min}(t;\beta)
 =-\log\frac{|Z_B(\beta/2+it)|^2}{Z_B(\beta)} .
\end{equation}
The denominator retains the full squared norm of the evolved
ket, including the contribution from $\Pi_B^\perp e^{-zH}|B\rangle$.

The gravitational disk can thus capture the growth of magic
without reconstructing the full quantum state.
It determines the decay of the optimal overlap, while the
microscopic uniform bound ensures that no other stabilizer
can capture a larger fraction of the evolved state.
This remains true even when the component missed by the disk
carries almost the entire norm.
Deriving such a uniform bound directly from gravity for a
typical realization remains an open problem.

\section{Limitations of the JT description of magic in ordinary SYK}
\label{app:sch-km}

Appendix~\ref{app:stabilizer-energy} shows that a pure state at
the energy density of a low-temperature black hole must have magic
in a typical SYK realization at large $N$. Energy conservation
makes the resulting bound independent of time. Can the JT disk
calculation of Section~\ref{sec:jt-disk-action} also tell us how
much magic the state gains as it evolves?

Consider a KM preparation in ordinary SYK at fixed even $p\geq4$.
Set $\tau=\beta/2$ and $z=\tau+it$. For each Hamiltonian,
Eq.~\eqref{eq:km-sff-growth} gives the exact identity
\[
 \Delta\mathcal M_B(t;\beta)
 =-\log\left|\frac{Z_B(z)}{Z_B(\tau)}\right|^2 .
\]
The JT disk gives the same expression with $Z_{\rm Sch}$ in place
of $Z_B$. To infer the growth of magic from gravity, we must first
justify this replacement and then determine how optimizing over
all stabilizers affects the change between $0$ and $t$.

\paragraph{From the thermal trace to the KM amplitude.}
The distinction between the two spectral sums is already visible
at a real Euclidean length $u>0$. In an energy eigenbasis,
\[
 Z(u)=\sum_n e^{-uE_n},\qquad
 Z_B(u)=\sum_n w_n e^{-uE_n},\qquad
 w_n=|\langle E_n|B\rangle|^2 .
\]
The spectrum alone determines the trace. The KM amplitude also
depends on how the chosen boundary state projects onto each level.

Completeness of the KM basis gives, for every Hamiltonian,
\[
 2^{-N/2}\sum_{\mathbf s}Z_{\mathbf s}(u)
 =2^{-N/2}Z(u).
\]
To use this average for a particular $B=B_{\mathbf s}$, we need
additional information. Kourkoulou and Maldacena
\cite[Eq.~(3.7)]{Kourkoulou:2017zaj} argued that at leading order
in large $N$ the individual amplitudes are independent of the KM
label, so $Z_B(u)\simeq 2^{-N/2}Z(u)$.

At large $N$ and $uJ\gg1$, the Schwarzian theory gives the
following approximation to the low-energy thermal trace
\cite{MaldacenaStanford2016,StanfordWittenSch},
\begin{equation}
 Z(u)\simeq \mathcal N_{N,p}\,e^{-uE_\star} Z_{\rm Sch}(u),
 \qquad C\simeq \alpha_S(p)N/J ,
 \label{eq:schwarzian_partition}
\end{equation}
where $E_\star$ is the lower spectral edge, $\alpha_S(p)$ depends
on conventions, and we normalize $Z_{\rm Sch}$ as in
Eq.~\eqref{eq:sch-physical-z}. The temperature-independent matching
factor $\mathcal N_{N,p}$ accounts for the microscopic state count.
At fixed $p$, $\log\mathcal N_{N,p}=S_0+o(N)$, where
$S_0=Ns_0(p)$ and Eq.~\eqref{eq:syk-residual-density} defines
$s_0(p)$. Combining the two approximations suggests
\[
 Z_B(u)\simeq 2^{-N/2}\mathcal N_{N,p}\,e^{-uE_\star}Z_{\rm Sch}(u).
\]
Here the approximation retains the universal Schwarzian
contribution to $\log Z_B(u)$. At fixed $uJ$, higher orders in
the low-temperature expansion of the logarithm can still be
extensive in $N$.

\paragraph{Why is continuation to real time
more subtle at fixed interaction order?}

The accuracy of the Schwarzian approximation
at real Euclidean time does not guarantee
its accuracy after analytic continuation.
While all contributions to $Z_B(\tau)$ are nonnegative,
the phases $e^{-itE_n}$ in $Z_B(\tau+it)$
can lead to substantial cancellations.

To see the size of this effect, consider $t=\tau=\beta/2$.
The Schwarzian prediction gives
\begin{equation}
 \left|
 \frac{Z_{\rm Sch}(\beta/2+i\beta/2)}
 {Z_{\rm Sch}(\beta/2)}
 \right|
 =2^{-3/4}\exp\left(-\frac{2\pi^2C}{\beta}\right).
\end{equation}
In ordinary SYK, $C\simeq\alpha_S(p)N/J$. If we hold $p$ fixed
and take $\beta J$ to be a large constant independent of $N$,
the predicted ratio is exponentially small in $N$ already on
the thermal time scale.
Even an error of order $1/N$ relative to the
Euclidean amplitude could overwhelm this signal.

In the Schwarzian limit of DSSYK we hold $b=\beta/C_\lambda$ fixed.
The same ratio approaches the nonzero value
$2^{-3/4}e^{-2\pi^2/b}$, which allows us to
control relative errors in the ordered limits
of Appendix~\ref{app:complex-edge}.

The accuracy we need depends on which term in the growth of
magic we wish to resolve. For $Z_B(\tau+it)\ne0$, define the
error in the logarithm of the normalized amplitude by
\begin{equation}
 \delta_{\rm Sch}(t;\beta)
 :=\log\left|
 \frac{Z_B(\tau+it)}{Z_B(\tau)}
 \right|
 -\log\left|
 \frac{Z_{\rm Sch}(\tau+it)}{Z_{\rm Sch}(\tau)}
 \right|.
\end{equation}
Then
\begin{align}
 \Delta\mathcal M_B(t;\beta)
 &=
 \frac{8\pi^2C}{\beta}
 \frac{t^2}{(\beta/2)^2+t^2}
 +\frac32\log\left(1+\frac{4t^2}{\beta^2}\right)
 -2\delta_{\rm Sch}(t;\beta).
 \label{eq:KM-Schwarzian-realtime}
\end{align}
At fixed nonzero $t/\beta$ and $C/\beta\to\infty$, the classical
term grows as $C/\beta$ while the one-loop term stays finite.
Thus $\delta_{\rm Sch}=o(C/\beta)$ suffices to recover the
leading classical growth of $\mathcal M_B$. Resolving the
one-loop term requires $\delta_{\rm Sch}=o(1)$.

The low-temperature expansion of quartic SYK illustrates the
difference. Arguello Cruz and Tarnopolsky
\cite[Eq.~(10) and Table~II]{ArguelloCruzTarnopolsky2023}
found a nonzero term $c_3/(uJ)^3$ in the large-$N$ thermal
energy per Majorana in units of $J$. The value of $c_3$ depends
on the coupling convention. Since
$\langle H\rangle_u=-\partial_u\log Z(u)$, this term contributes
$c_3 N/[2(uJ)^2]$ to $\log Z(u)$.

Suppose, for illustration, that the same term occurs in
$\log Z_B(u)$ and can be continued to $u=\tau+it$.
At $t=\tau$, its contribution to $\delta_{\rm Sch}$ would be
\[
 \frac{c_3 N}{2J^2}
 \left[\operatorname{Re}\frac{1}{(\tau+i\tau)^2}
       -\frac{1}{\tau^2}\right]
 =-\frac{2c_3 N}{(\beta J)^2}.
\]
The real part vanishes at the complex time, leaving the entire
correction from the Euclidean denominator. For a large fixed
$\beta J$, this correction is small relative to $C/\beta$ but
has the same scaling in $N$. Its relative size tends to zero
when $\beta J\to\infty$. To make the correction itself $o(1)$
without subtracting it, we would need $\beta J/\sqrt N\to\infty$.
Requiring classical dominance as well would then give the
window $\sqrt N\ll\beta J\ll N$.

This estimate concerns only the displayed thermal correction
under the assumed continuation. Controlling the full error
$\delta_{\rm Sch}$ for a typical KM state at fixed interaction
order remains open.

\paragraph{Must the original KM state remain closest?}

Even if the Schwarzian approximation accurately
reproduces the KM overlap, another stabilizer may
have a larger overlap with the evolved state.
How accurately must we control this optimization
to recover the classical growth of magic?

For $F_B(t;\beta)>0$, define the improvement obtained by optimizing
over all stabilizers,
\begin{equation}
 \varepsilon_B(t;\beta)
 :=\mathcal M_B(t;\beta)-\mathcal M_{\min}(t;\beta)
 =\log\frac{F_{\rm stab}(t;\beta)}{F_B(t;\beta)}
 \geq0.
\end{equation}
The difference between the two increases is then
given exactly by
\begin{equation}
 \Delta\mathcal M_B(t;\beta)
 -\Delta\mathcal M_{\min}(t;\beta)
 =\varepsilon_B(t;\beta)-\varepsilon_B(0;\beta).
 \label{eq:fixed-gap-change}
\end{equation}
Although $\mathcal M_B$ bounds $\mathcal M_{\min}$ from above at
each time, their increases have no definite ordering. Combining
this identity with Eq.~\eqref{eq:KM-Schwarzian-realtime} gives
\[
 \begin{aligned}
 \Delta\mathcal M_{\min}(t;\beta)
 &=\Delta\mathcal M_{\rm Sch}(t;\beta)
 -\underbrace{2\delta_{\rm Sch}(t;\beta)}_{\text{KM amplitude error}}\\
 &\quad-\underbrace{\big[\varepsilon_B(t;\beta)-\varepsilon_B(0;\beta)\big]}
 _{\text{change in the gain from optimization}} .
 \end{aligned}
\]
Here $\Delta\mathcal M_{\rm Sch}$ denotes the sum of the classical
and one-loop terms in Eq.~\eqref{eq:KM-Schwarzian-realtime}.
Only the sum of the two corrections enters the prediction.
Bounding each separately is sufficient, though they could also
partially cancel.

Suppose the Schwarzian approximation reproduces
$\Delta\mathcal M_B$ to leading classical order.
At fixed nonzero $t/\beta$ and $C/\beta\gg1$,
the same prediction holds for
$\Delta\mathcal M_{\min}$ provided that
\begin{equation}
 \varepsilon_B(t;\beta)-\varepsilon_B(0;\beta)
 =o(C/\beta).
\end{equation}
For example, if optimization improves the fidelity by at most a
polynomial factor in $N$ at each endpoint, the change in
$\varepsilon_B$ is at most $O(\log N)$. This is subleading
whenever $C/\beta\gg\log N$. To recover the one-loop term as
well, it suffices that both $\delta_{\rm Sch}$ and the change in
$\varepsilon_B$ be $o(1)$.

\emph{The original KM boundary state need not
remain the closest stabilizer for JT gravity
to reproduce the leading growth of magic.}
It is sufficient that the time dependence of
the improvement from stabilizer optimization
be subleading in the semiclassical limit.

In the Schwarzian limit of DSSYK, we establish
the stronger result that $\varepsilon_B$ vanishes
with probability approaching one throughout any
fixed finite interval of $t/\beta$.
Whether the weaker condition above holds in
ordinary SYK remains an open question.

\section{Finite-\texorpdfstring{$N$}{N} tests of the Mpemba effect in quartic SYK}
\label{app:opt-large}

In the Schwarzian limit of DSSYK, Appendix~\ref{app:ds-to-mpemba}
shows that the original KM boundary state $B$ remains uniquely
closest throughout any fixed finite interval of $t/\beta$ with
probability tending to one. The crossing of the two curves for
$\mathcal M_B$ is then a crossing of the optimized magic
$\mathcal M_{\min}$. For quartic SYK at finite $N$, another
stabilizer may have a larger overlap. Optimizing can lower
$\mathcal M_B$ by different amounts at the two temperatures,
potentially erasing the reversal. We test whether the warmer
preparation still overtakes the colder one after optimization.

The number of stabilizer states grows as $\exp[\Theta(N^2)]$.
As direct optimization becomes impractical, we use bounds to
answer two questions separately. Can we establish a reversal
without finding the closest stabilizer? In individual samples,
can we also verify that $B$ remains uniquely closest at both
measurement times?

\begin{center}
\small
\renewcommand{\arraystretch}{1.35}
\begin{tabular}{@{}l p{.34\linewidth} p{.45\linewidth}@{}}
\hline
$N$ & Method & Result for the computed states \\
\hline
$12$--$20$ & Direct optimization of the stabilizer fidelity
& Reversal of the disorder-averaged magic at each size tested \\
$36$ & Upper and lower bounds on the optimized fidelities
& Reversal in each of 64 samples \\
$36$--$52$ & Bound on all competitors to $B$
& Reversal and a unique optimum at $B$ at both times in individual samples \\
\hline
\end{tabular}
\end{center}

The final test in Appendix~\ref{app:numerics} concerns a different
observable. We keep the reference state fixed at $B$ and ask how
much of the late-time temperature dependence survives when the
energy components acquire independent random phases.

\subsection{Ordering reversals after stabilizer optimization}
\label{sec:opt-test}
For each realization $r$ we use the same Hamiltonian and even KM
boundary state for the warmer ($\beta_A J=1$) and colder
($\beta_B J=3$) preparations. We maximize the fidelity separately
for each state before taking the disorder average,
\[
 D_{\min}(t)=\overline{D_{\min}^{(r)}(t)}
 =\overline{\mathcal M_{\min}^{(r)}(t;\beta_A)
            -\mathcal M_{\min}^{(r)}(t;\beta_B)} .
\]
Thus a change from negative to positive means that the warmer
state has overtaken the colder one. By sign-flip symmetry, any
fixed even KM label gives the same disorder mean as a uniform
average over all even labels.

Direct optimization at $N=12,14,16,18,20$ gives two results
(Table~\ref{tab:quartic-optimized-ordering}).
\begin{itemize}
\item \textit{The early reversal survives stabilizer optimization
at every size tested.} The mean difference is negative initially
and positive at the intermediate time.
\item \textit{The late-time ordering depends on $N$.} The mean
returns to a negative value at $N=12$ and remains positive at
the sampled late times on average for $N=14,16,18,20$. These
measurements do not determine the infinite-time ordering.
\end{itemize}
The small reversal at $N=12$ prompted an independent check with
$262{,}144$ Hamiltonians. We obtain
$D_{\min}(1.5/J)=0.00111\pm0.00019$ and a mean of
$-0.00118\pm0.00010$ over $tJ=100,300,700,1000$.
At $N=20$ we report the first 32 realizations, with a single
late time $tJ=1000$. The quoted errors are one standard error
over Hamiltonians.

\begin{table}[htbp]
\centering\small
\begin{tabular}{rrrrr}\hline
$N$ & Samples & Initial & Intermediate & Late\\\hline
12 & 131,072 & $-0.62242\pm0.00025$ & $+0.00111\pm0.00026$ & $-0.00091\pm0.00014$ \\
14 & 32,768 & $-0.85415\pm0.00049$ & $+0.00840\pm0.00047$ & $+0.00530\pm0.00024$ \\
16 & 4,096 & $-1.07284\pm0.00153$ & $+0.05033\pm0.00139$ & $+0.05112\pm0.00078$ \\
18 & 1,024 & $-1.24886\pm0.00373$ & $+0.06149\pm0.00239$ & $+0.05486\pm0.00119$ \\
20 & 32 & $-1.37012\pm0.02530$ & $+0.07864\pm0.00979$ & $+0.07217\pm0.00825$ \\
\hline
\end{tabular}
\caption{Reversal of $D_{\min}$ in quartic SYK (warmer minus colder,
$\beta_A J=1$, $\beta_B J=3$). Errors give one standard error over
Hamiltonians. For $N\leq18$, we use $tJ=1.5$ and the mean over
$tJ=100,300,700,1000$ for the last two columns. For $N=20$ we use
$tJ=2$ and $1000$, respectively.}
\label{tab:quartic-optimized-ordering}
\end{table}

\paragraph{Comparing the same states before and after optimization.}
At $N=18$ we use the Fock vacuum for all $1{,}024$ Hamiltonians
in Fig.~\ref{fig:opt-large}(b). Figure~\ref{fig:km-reversal}(c)
uses the first 512 of these Hamiltonians, averages over all 256
even KM states and groups times into five-point windows.
To isolate the effect of optimization, we evaluate both
$\mathcal M_B$ and $\mathcal M_{\min}$ on the vacuum preparations
for all $1{,}024$ Hamiltonians at $tJ=100,300,700,1000$.
For each Hamiltonian we subtract the colder value from the warmer
one and average over the four times. The disorder means are
\[
 \begin{aligned}
 \text{Before optimization}\quad &-0.01992\pm0.02028,\\
 \text{After optimization}\quad  &+0.05486\pm0.00119 .
 \end{aligned}
\]
Taking the difference within each sample gives an increase of
$0.07477\pm0.02028$. The sign before optimization is unresolved
because the mean lies within one standard error of zero.

The earliest of these times, $tJ=100$, precedes the return to
negative values in Fig.~\ref{fig:km-reversal}(c). As an exploratory
check, averaging only over $tJ=300,700,1000$ in the same samples
gives $-0.04835\pm0.02345$ before optimization and
$+0.05513\pm0.00138$ after optimization.

\paragraph{Certifying the reversal at $N=36$.}
For a given sample and time, let $f_i$ be the squared overlap
of preparation $i=A,B$ with the original KM state and let $U_i$
bound its optimized fidelity from above. Since $B$ itself is
a candidate in the maximization,
\[
 f_i\leq F_{\rm stab}(t;\beta_i)\leq U_i,\qquad i=A,B .
\]
By Eq.~\eqref{eq:finite-magic-difference}, the difference in magic
is the logarithm of the colder fidelity divided by the warmer one.
The smallest ratio allowed by these bounds uses the smallest
numerator and the largest denominator. Reversing these choices
gives the upper bound,
\begin{equation}
 \underbrace{\log(f_B/U_A)}_{\text{lower bound}}
 \leq D_{\min}^{(r)}(t)
 =\log\frac{F_{\rm stab}(t;\beta_B)}{F_{\rm stab}(t;\beta_A)}
 \leq\underbrace{\log(U_B/f_A)}_{\text{upper bound}} .
\end{equation}
For every one of the 64 samples in Fig.~\ref{fig:opt-large}(c),
the upper bound is negative at $t=0$ and the lower bound is
positive at $tJ=0.95$. Thus the computed states have opposite
orderings in each sample. Since the maximum of finitely many
continuous fidelities is continuous, these signs imply at least
one crossing in between, even if the maximizing stabilizer changes.
We discuss the accuracy of the numerical evolution below.

\paragraph{Identifying the closest stabilizer at $N=52$.}
For one realization we can go further and identify the maximizer
at $tJ=0$ and $1$ for both temperatures. For each numerically
propagated state $|\psi\rangle$, we compare
\[
 f=|\langle B|\psi\rangle|^2,\qquad
 U_{\rm other}\geq
 \max_{\substack{\phi\in\STAB\\ \phi\ne B}}
 |\langle\phi|\psi\rangle|^2 .
\]
If $f>U_{\rm other}$, every competing stabilizer has strictly
smaller fidelity. Hence $B$ is uniquely closest and
$\mathcal M_{\min}=-\log f$. We test the inequality before
rounding the values shown below.
\begin{table}[htbp]
\centering
\begin{tabular}{cccc}
$tJ$ & $\beta J$ & $f$ & $U_{\rm other}$ \\
\hline
0 & 1 & 0.183772 & 0.103431 \\
0 & 3 & 0.011390 & 0.010453 \\
1 & 1 & 0.002299 & 0.001878 \\
1 & 3 & 0.004255 & 0.003356
\end{tabular}
\caption{Comparison with all competing stabilizers for one
$N=52$ realization. At each time and temperature, the squared
KM overlap $f$ exceeds the upper bound $U_{\rm other}$ for
the numerically propagated state.}
\label{tab:km52-bounds}
\end{table}
The inequality holds in all four cases in Table~\ref{tab:km52-bounds}.
\textit{For the warmer preparation at $tJ=1$, the original KM
boundary state is still uniquely closest even though its squared
overlap is only $0.23\%$.} This sample illustrates in ordinary
quartic SYK how a small overlap can remain the largest among all
stabilizers, as found analytically in Appendix~\ref{app:ds-to-mpemba}
in the Schwarzian limit of DSSYK.

Using the two KM fidelities at each time, we obtain
$D_{\min}^{(r)}(0)=-2.7810$ and $D_{\min}^{(r)}(1/J)=+0.6157$.
The endpoint tests leave open which stabilizer is closest at
the crossing itself and how often this reversal occurs at $N=52$.

\begin{table}[htbp]
\centering
\begin{tabular}{rrrrr}\hline
$N$ & $D_{\min}^{(r)}(0)$ & $D_{\min}^{(r)}(1/J)$ & $f_A(1/J)$ & $U_{\rm other,A}(1/J)$\\\hline
36 & $-1.9828$ & $+0.3577$ & $0.015392$ & $0.015266$ \\
40 & $-2.0778$ & $+0.3167$ & $0.012705$ & $0.010937$ \\
44 & $-2.4682$ & $+0.5025$ & $0.005093$ & $0.004910$ \\
48 & $-2.5491$ & $+0.5209$ & $0.004034$ & $0.003889$ \\
52 & $-2.7810$ & $+0.6157$ & $0.002299$ & $0.001878$ \\
\hline
\end{tabular}
\caption{In each realization shown, $B$ is uniquely closest at $tJ=0,1$
for both $\beta J=1,3$. The last two columns verify this for the warmer
state at $tJ=1$ through $f_A>U_{\rm other,A}$. The $N=36$ sample is
separate from the 64-sample test. These examples do not establish
how often this occurs.}
\end{table}
\subsection{Optimizing and bounding the stabilizer fidelity}

We use $\overline{J_A^2}=6J^2/N^3$ for independent centered
Gaussian couplings and take the Fock vacuum as the even KM boundary state.
A Clifford basis change isolates parity in one qubit, leaving
$n-1=N/2-1$ unconstrained qubits. Projection onto the target parity
maps any stabilizer to zero or to a stabilizer after normalization,
without reducing its overlap with the target in the latter case.
It therefore suffices to optimize on the $n-1$ logical qubits.

When we exclude $B$, however, a different stabilizer can project
onto $B$ itself. Let $U_{\mathrm{other},+}$ bound the squared
overlap with every even stabilizer except $B$. Odd stabilizers
have zero overlap with the even target. For a stabilizer of
indefinite parity, measuring the parity Pauli operator gives either
outcome with probability $1/2$. Its squared overlap with the target
is therefore half that of its normalized even projection. This
gives $f/2$ if the projection is $B$ and at most
$U_{\mathrm{other},+}/2$ otherwise. An upper bound over all
competitors is thus
\[
 U_{\rm other}=\max\{U_{\mathrm{other},+},f/2\}.
\]
In every example reported above, $U_{\mathrm{other},+}\geq f/2$.

\paragraph{Finite search.}
In the computational basis a stabilizer has uniform modulus on
an affine binary subspace. Indeed, its diagonal stabilizers impose
linear constraints, while the translation parts of its remaining
generators act transitively on the solutions. In affine coordinates
$y\in\mathbb F_2^r$ the phase has the form
$i^{\sum_j a_j y_j+2\sum_{j<k}b_{jk}y_j y_k}$,
where $a_j\in\mathbb Z_4$ and $b_{jk}\in\mathbb F_2$.
This follows by applying the translation generators in a fixed
order, since each supplies a constant phase and a linear sign.
Conversely these phases are generated by phase and controlled-$Z$
gates. We enumerate the supports using reduced row echelon form
and sum over one binary variable at a time. After each sum,
the sum of absolute values of the remaining amplitudes bounds
the final absolute sum. A branch is discarded only if this bound,
including the support normalization, cannot improve the current
maximum. This avoids materializing all stabilizer vectors.

At $N=18$ and $tJ=1.5$ the difference between the two temperatures
drops from $0.581$ for $\overline{\mathcal M_B}$ to $0.0615$ for
$\overline{\mathcal M_{\min}}$.
The reversal survives despite a substantial reduction in its magnitude.

\paragraph{Pauli bounds.}
For a normalized state $v$ write $c_P=|\langle v|P|v\rangle|$
for unsigned Pauli labels. The projector onto a candidate
stabilizer $\phi$ is the average of the $2^{n-1}$ signed Pauli
operators in its stabilizer group $\mathcal S_\phi$. Hence
\[
 |\langle\phi|v\rangle|^2
 =2^{-(n-1)}\sum_{P\in\mathcal S_\phi}\langle v|P|v\rangle
 \leq 2^{-(n-1)}\sum_{j=1}^{2^{n-1}}c_{(j)},
\]
where the $c_{(j)}$ are sorted in decreasing order. Taking absolute
values removes the signs, and using the largest entries relaxes
the requirement that the selected operators form a group.

We can also measure some qubits in the computational basis.
Write $v_j$ and $\phi_j$ for the unnormalized conditional vectors
for outcome $j$. Each nonzero $\phi_j$ is proportional to a
stabilizer. If $U_j$ bounds the squared overlap of $v_j$ with any
normalized stabilizer on the remaining qubits, then
\[
 |\langle\phi|v\rangle|
 \leq\sum_j\|\phi_j\|\sqrt{U_j}
 \leq\left(\sum_j U_j\right)^{1/2},
\]
since $\sum_j\|\phi_j\|^2=1$. We use $F_{\rm stab}\leq\sum_j U_j$
at $t=0$ for $N=36$, with blocks of 512 amplitudes.

\paragraph{Restricting the Pauli sum.}
Computing every Pauli expectation is expensive. To obtain an
upper bound from a smaller set, we use the fact that dropping
stabilizer constraints enlarges the space onto which we project.
For example, $|000\rangle$ is fixed by $Z_1,Z_2,Z_3$. Keeping
only $Z_1,Z_2$ admits both $|000\rangle$ and $|001\rangle$, so
the probability of satisfying the two remaining constraints is
\[
 |\langle000|v\rangle|^2+|\langle001|v\rangle|^2
 \geq |\langle000|v\rangle|^2 .
\]
The challenge is to retain enough constraints for \emph{every}
candidate without knowing which one maximizes the fidelity.

For the $N=36$ real-time test we first apply a fixed Clifford
change of basis consisting of a binary linear permutation and
diagonal Clifford phases, followed by coordinate permutations.
Write a Pauli label as $(x,z)\in\mathbb F_2^{2(n-1)}$. Keep all
translations $x$ and restrict $z$ to an $\ell$-dimensional
coordinate subspace, with $\ell=10$. The retained labels form
a space $W$ of dimension $n-1+\ell$. Ignoring signs, the labels
of $\mathcal S_\phi$ form a space $V_\phi$ of dimension $n-1$.
Since their sum lies in the full Pauli label space,
\[
 \begin{aligned}
 \dim(V_\phi\cap W)
 &=\dim V_\phi+\dim W-\dim(V_\phi+W)\\
 &\geq(n-1)+(n-1+\ell)-2(n-1)=\ell .
 \end{aligned}
\]
Choose $\ell$ independent labels in the intersection and restore
their signs from $\mathcal S_\phi$. They generate a subgroup $S$
of size $L=2^\ell$. Its common $+1$ eigenspace contains $\phi$,
so its projector $\Pi_S=L^{-1}\sum_{P\in S}P$ satisfies
\[
 \begin{aligned}
 |\langle\phi|v\rangle|^2
 &\leq\langle v|\Pi_S|v\rangle
 =\frac1L\sum_{P\in S}\langle v|P|v\rangle\\
 &\leq\frac1L\sum_{P\in S}c_P
 \leq\frac1L\sum_{j=1}^L c_{(j)}^{\rm retained}.
 \end{aligned}
\]
The subgroup may differ for each candidate. The final bound uses
only the sorted coefficients in $W$ and thus holds for all of them.

We tighten the bound by limiting how many of the $L$ operators
can be diagonal. Cover the $n-1$ coordinates by
$g=\lceil(n-1)/\ell\rceil$ sets of $\ell$ coordinates. For an
affine support of dimension $r$, let $r_i$ be the rank of the
projection of its translation space onto set $i$. Together the
projections recover every coordinate, so their combined map is
injective. Hence
\[
 r\leq\sum_{i=1}^g r_i,\qquad
 \max_i r_i\geq s:=\lceil r/g\rceil.
\]
A diagonal stabilizer $(0,z)$ must have the same phase on every
point of the support. Thus $z$ is orthogonal modulo two to every
translation. On a set with $r_i\geq s$, these are $r_i$ independent
linear constraints on $\ell$ bits, leaving at most
$2^{\ell-r_i}\leq 2^{\ell-s}$ diagonal labels, including the identity.

For each set we maximize the mean of $L$ retained coefficients
subject to this cap. We take the largest bound across sets because
the set with $r_i\geq s$ depends on the unknown candidate.
Independently, the equal moduli on its support imply
\[
 |\langle\phi|v\rangle|^2
 \leq 2^{-r}\left(\sum_{j=1}^{2^r}|v|_{(j)}\right)^2,
\]
where $|v|_{(j)}$ are the sorted component magnitudes. At each
$r$ both bounds hold, so we keep the smaller one. Taking the
largest of these results over all possible $r$, including $r=0$,
covers every candidate.

For clarity, let $V$ denote one of the chosen coordinate subspaces
of phase labels. For each translation $x$, form
$h_x(u)=\sum_{y:\,y|_V=u}\bar v_{y+x}v_y$, where $y|_V$ denotes
restriction to the chosen coordinates. Then
\[
 c_{(x,z)}=\left|\sum_{u\in\mathbb F_2^\ell}(-1)^{z\cdot u}h_x(u)\right|,
 \qquad z\in\mathbb F_2^\ell .
\]
The absolute value removes the Pauli phase. A Walsh--Hadamard
transform yields the retained coefficients for this $x$. One can
keep just the largest $L$ diagonal and off-diagonal entries separately
while scanning translations. This reduces storage but the work can
still be exponential in the number of logical qubits.

\paragraph{Numerical checks.}
We checked the search against explicit stabilizer matrices for
three and four logical qubits and tested the bounds against
optimized fidelities for three through seven logical qubits.
For the 64 realizations at $N=36$ we compared Lanczos spaces
of dimensions 26 and 36. The largest relative change of the
unnormalized propagated vectors was below $6\times10^{-10}$.
This convergence test does not rigorously bound the error in
Hamiltonian evolution. For comparison, the smallest positive
lower bound on the log ratio at $tJ=0.95$ was above $0.012$.

\paragraph{Comparison at two times for $N=52$.}
For the four rows of Table~\ref{tab:km52-bounds}, in order,
we used $\ell=5,8,12,10$. We excluded the initial computational
basis vector from the candidates with $r=0$, retaining all
other basis vectors and all supports of positive dimension.
The even sector has $2^{25}$ amplitudes. We applied the
Hamiltonian by grouping terms with identical bit flips and
computed the complex-time evolution in a Krylov space of
dimension 34. The maximum relative change from dimension 29
was $3.76\times10^{-9}$ before normalization.
For the warmer preparation at $tJ=1$, repeating the test
in a second Clifford basis gave $U_{\rm other}=0.001846$,
again below $f=0.002299$ for the same state.

For any even candidate we can apply a Clifford transformation on
the logical qubits to send it to the vacuum. Excluding this
singleton support gives the bound within the even sector.
The parity argument above then covers all other stabilizers.
\FloatBarrier

\subsection{Late-time KM overlaps and the independent-phase test}
\label{app:numerics}
Here we compare the late-time difference in $\mathcal M_B$ with
the independent-phase prediction of Section~\ref{sec:phases}.
For both calculations we use the same 512 quartic SYK Hamiltonians
at $N=18$ and all 256 even KM boundary states per Hamiltonian.
We diagonalize each Hamiltonian in the even sector and pair the
two temperatures at fixed Hamiltonian and KM label. For each
state we include the initial fidelity in
$\mathcal M_B=-\log[F_B(0;\beta)\,g_B(t;\beta/2)]$
before averaging. For the trace form factor we replace each
$w_n$ by $1/256$ in the normalized amplitude.

\paragraph{Time windows.}
For $\beta_A J=1$ and $\beta_B J=3$, linear interpolation of
the mean curves gives the first crossing at $tJ\simeq0.93$.
To resolve the later return of the initial ordering in
Fig.~\ref{fig:km-reversal}(c), we average the warmer minus colder
difference $D(t)$ over $tJ=u,u+10,\ldots,u+40$ and plot it at
$u+20$, for $u=100,150,\ldots,950$. Three consecutive windows
bracket the return,
\begin{center}
\begin{tabular}{@{}lccc@{}}
\hline
$tJ$ & $150$--$190$ & $200$--$240$ & $250$--$290$\\ \hline
Mean $D$ & $+0.044\pm0.007$ & $-0.004\pm0.008$ & $-0.044\pm0.008$\\ \hline
\end{tabular}
\end{center}
The middle window is consistent with zero. We use the later
times $tJ=300,310,\ldots,1000$ to estimate the mean difference
$D_{\rm late}$ after the ordering has reversed again.

\paragraph{Paired comparison and uncertainties.}
For each Hamiltonian we draw 128 independent sets of phases,
each with one independent uniform angle in $[0,2\pi)$ per
eigenstate. We use each set for both temperatures and all KM
labels. With brackets denoting the average over phases, KM
states and disorder, the quantity corresponding to $D_{\rm late}$ is
\[
 D_{\rm ph}=\left\langle
 \log F_B^{\rm ph}(\beta_B)-\log F_B^{\rm ph}(\beta_A)
 \right\rangle .
\]
We average over KM labels and over times or phase draws within
each Hamiltonian. We then estimate standard errors across the
512 independent Hamiltonians, taking the difference within each
Hamiltonian to retain the covariance between the two estimates.
We find
\begin{align}
 D_{\rm ph}&=-0.0383\pm0.0017,& D_{\rm late}&=-0.0369\pm0.0020,\nonumber\\
 D_{\rm late}-D_{\rm ph}&=+0.0013\pm0.0026 .
 \label{eq:phase-control}
\end{align}
The quoted uncertainties are one standard error. We compute
the paired difference for each Hamiltonian before averaging and
rounding. Its mean is $0.00134858$ to the digits shown, which
explains the last-digit difference from subtracting the two
rounded means.
Figures~\ref{fig:km-late-time} and~\ref{fig:km-reversal} show two
standard errors, with linear error propagation for
$-\log\langle F_B\rangle_{\rm KM}$. The paired difference is consistent with
zero. This comparison concerns the magnitude of the difference
after the return. Only the time evolution resolves the sign change
in the three windows above.

\FloatBarrier

\apptocmd{\thebibliography}{\setlength{\itemsep}{3pt plus .5pt minus .5pt}}{}{}
\IfFileExists{JHEP.bst}{\bibliographystyle{JHEP}}{\bibliographystyle{unsrt}}
\bibliography{references}

\end{document}